\pdfoutput=1
\documentclass[12pt]{article}
\usepackage{amssymb,amsmath,dsfont,mathrsfs}
\usepackage{physics}
\usepackage{slashed}
\usepackage[normalem]{ulem}
\usepackage{epsfig}
\usepackage{epstopdf}
\usepackage{latexsym}
\usepackage{tikz}
\usepackage{tikz-cd, graphicx}
\usetikzlibrary{calc, shapes.geometric, positioning, arrows.meta, decorations.pathreplacing}
\usepackage{booktabs}
\usepackage{bbm}
\usepackage{xspace}
\usepackage{cancel}
\usepackage[utf8]{inputenc}
\usepackage{csquotes}
\usepackage{enumitem}
\usepackage{braket}
\usepackage[numbers,compress]{natbib}
\usepackage[T1]{fontenc}
\usepackage[margin=20pt,small]{caption}
\usepackage[toc]{appendix}
\usepackage{color}
\usepackage{float}
\usepackage{yfonts}
\usepackage{datetime}
\usepackage[
colorlinks=false,
linkcolor=darkblue,  
urlcolor=blue,    
filecolor=blue,     
citecolor=red,
linktocpage=true,
pdfstartview=FitV,
bookmarksopen=true,
pdfencoding=auto,
pagebackref]{hyperref}
\numberwithin{equation}{section}
\usepackage{anyfontsize}
\usepackage{subcaption}

\usepackage[scr=dutchcal]{mathalpha}

\usepackage{simpler-wick}

\definecolor{cardinal}{rgb}{0.6,0,0}
\definecolor{darkgreen}{rgb}{0,0.5,0}
\definecolor{golden}{rgb}{0.92, 0.7, 0}
\definecolor{midnight}{rgb}{0, 0, 0.5}
\definecolor{darkblue}{rgb}{0.2, 0, 0.8}
\definecolor{AdSblue}{HTML}{236DAB}
\definecolor{AdSfill}{HTML}{DFEDF9}
\definecolor{massred}{HTML}{A44B42}
\definecolor{massfill}{HTML}{F8E1DC}
\definecolor{ink}{HTML}{252A31}

\begin{document}  

	\begin{titlepage}

		\bigskip
		\begin{center} 
			{\fontsize{22pt}{0pt} \bf Symmetry Breaking in 
            QED$_3$ \vskip 15pt from Anti-de Sitter Space}

			\vskip30pt

			{\large Lorenzo Di Pietro$^{a,b}$, 
            Stefano C. Lanza$^{b,c}$,
            Pierluigi Niro$^{b,c}$\\}
			\bigskip
                ${}^{a}$
            	Dipartimento di Fisica, Universit\`{a} di Trieste, Strada Costiera 11, 34151 Trieste, Italy\\
                \vskip 2mm
                ${}^{b}$
            	INFN, Sezione di Trieste, Via Valerio 2, 34127 Trieste, Italy\\
                \vskip 2mm           
                ${}^{c}$ SISSA, Via Bonomea 265, 34136 Trieste, Italy \\
                \vskip 5mm

			\texttt{ldipietro@units.it,~slanza@sissa.it,~pniro@sissa.it}\\
		\end{center}
		
		\bigskip
		\bigskip

        
		\begin{abstract}
        
\noindent 
We study 3d QED with an even number $N_f$ of fermions and gauge coupling $e^2$ in rigid AdS$_3$ with radius $L$.
The massless theory preserves parity, the $SU(N_f)$ flavor and the $U(1)_m$ magnetic symmetries.
Working perturbatively in $e^2L \ll 1$, we derive the two-point functions of the tilt operators associated with the conserved currents, which depend on the choice of the AdS-invariant boundary conditions.
From these two-point functions we extract the pattern of spontaneous symmetry breaking, and we compute the Zamolodchikov metric on the conformal manifold of boundary conditions.
If the theory spontaneously breaks its global symmetry in the flat-space limit $e^2L \gg 1$, only one boundary condition is expected to extrapolate smoothly to this limit.
Using monotonicity arguments, we propose that this is the AdS boundary condition that minimizes the free energy density, which we compute perturbatively in $e^2L$.
We show that the preferred boundary condition preserves parity, and corresponds (locally) to the breaking pattern $SU(N_f) \times U(1)_m \to SU(N_f/2) \times SU(N_f/2) \times U(1)_u$, where $U(1)_u$ mixes the magnetic and flavor symmetries.
We argue that this symmetry breaking pattern persists to all orders in perturbation theory.
This gives rise to a target space which is an $S^1$ fibration over a Grassmannian, whose metric we compute at leading order in $e^2L$, reducing to a squashed $S^3$ in the case $N_f=2$.
Finally, we show how fermion masses modify the preferred boundary condition.
For $N_f=2$, we obtain indications of a continuous transition to a trivially gapped phase at a pair of parity-related critical points for the singlet fermion mass, where the $S^3$ target space becomes round, suggesting an enhancement of the $U(2)$ global symmetry to $O(4)$.

		\end{abstract}

	\end{titlepage}
	
	
	\setcounter{tocdepth}{2}	

\tableofcontents


\section{Introduction and Summary of Results}
\label{sec:introduction}

The study of quantum field theory (QFT) and in particular gauge theories on an Anti-de Sitter (AdS) background offers a powerful window into their dynamics. One motivation, articulated long ago in \cite{Callan:1989em}, is the improved infrared behavior due to the curvature, which effectively acts as a cutoff. In more modern language, this is manifested by the presence of a timelike conformal boundary that allows to clearly define the possible asymptotic behaviors and to distinguish different phases. As is familiar from holography, the AdS isometry group acts as the conformal group on the boundary. The infrared tameness is reflected in the discreteness of the spectrum of energy eigenstates, or equivalently, by virtue of the state/operator correspondence, in the discrete set of boundary scaling operators. Using the boundary operator expansion (BOE) when bulk operators approach the boundary, and the operator product expansion (OPE) between boundary operators, all correlation functions can be expressed in terms of the scaling dimensions, BOE and OPE coefficients, i.e.~the so-called {\it QFT data} \cite{Loparco:2026fki, DeCesare:2026bor}.   

The QFT data depend on the choice of a boundary condition for the bulk theory and on the bulk couplings in units of the AdS radius. When the latter are small, perturbation theory can be used to compute the data. In the most interesting case of asymptotically-free gauge theories this happens in the regime of small AdS radius. How can we hope to learn something about flat-space physics, which is approached in the opposite limit of large AdS radius? Some boundary conditions may not even admit a continuous extrapolation to flat space: for instance, this is expected for the Dirichlet boundary condition on the gauge fields in a confining gauge theory \cite{Aharony:2012jf, Ciccone:2024guw, Ciccone:2025dqx}. Some others, for instance the Neumann boundary condition, are instead expected to extrapolate continuously. 

One possibility is to use the weak-coupling results as the first input for the implementation of a non-perturbative technique, such as the ordinary differential equation (ODE) approach of \cite{Loparco:2026fki, DeCesare:2026bor}, or the numerical conformal bootstrap \cite{Poland:2018epd, Rychkov:2023wsd}, applied in this context in \cite{DiPietro:2025ozw}, or a resummation of the perturbative expansion \cite{Gabai:2025hwf, Gabai:2026myo}. This approach can in principle be used to show that the discontinuous boundary conditions undergo a transition, or to obtain quantitative results about the flat-space spectrum if a continuous boundary condition is considered. 

A second possibility, that applies to continuous boundary conditions, is that some important qualitative aspects of the flat-space physics might persist from large to small AdS radii, and they can be studied already at weak coupling in AdS. An interesting example in this class is chiral symmetry breaking. As observed in \cite{Allen:1986qj}, fermions in AdS form symmetry-breaking condensates even in the free theory, because the boundary always breaks part of the symmetries. The consequences of this phenomenon for chiral gauge theories were studied in \cite{Rattazzi:2009ux}, while in \cite{Ciccone:2025dqx} this was used to argue that when quantum chromodynamics (QCD) is placed in AdS$_4$, with Neumann boundary conditions for the gauge field, the chiral condensate can be computed in perturbation theory. Notice the stark distinction with studying the theory compactified in a finite volume, without boundaries: in the latter case it would be impossible to discuss symmetry breaking before taking the strongly-coupled large-volume limit.

In this paper we show that this second method can be used effectively to shed light on the pattern of symmetry breaking in another notable example of UV-free gauge theory: three-dimensional quantum electrodynamics (QED). This is the theory of a Maxwell $U(1)$ gauge field $A_\mu$ (without a Chern-Simons term) coupled to an even number $N_f$ of two-component Dirac fermions $\Psi$ of unit charge in three spacetime dimensions. The gauge coupling $e^2$ has positive mass dimension, therefore this theory is free at high energies and flows to strong coupling at low energies. Parity and the flavor symmetry protect from generating a fermion mass. The nature of the IR dynamics of the massless theory is a long-standing question. In the limit of large $N_f$ with fixed $N_f e^2$, the RG flow can be solved exactly and the theory flows to an interacting conformal field theory (CFT) with unbroken global symmetry. As first conjectured in \cite{Pisarski:1984dj}, for small $N_f$, namely $N_f \leq N_f^*$ for some unknown critical value $N_f^*$, the theory is instead believed to flow to a spontaneous symmetry breaking (SSB) phase of Goldstone bosons. The value of $N_f^*$ was estimated with a variety of approaches, see e.g.~Table 5 of \cite{Gukov:2016tnp}, Table 3 of \cite{Metayer:2023lay}, and also \cite{Grover:2012sp, Chester:2016ref, DiPietro:2017kcd, Benvenuti:2018cwd}. The most conclusive results came from the conformal bootstrap: the study \cite{Albayrak:2021xtd} found solid evidence that the theory with $N_f = 4$ is an interacting CFT in the IR, while \cite{Li:2021emd} showed that the theory with $N_f=2$ is incompatible with a CFT. This suggests that the theory is conformal for $N_f \geq 4$ and in a symmetry-breaking phase for $N_f = 2$.

More recently, new refined proposals appeared regarding the symmetry-breaking phase: \cite{Dumitrescu:2024jko} analyzed the possible patterns and argued that, if indeed SSB takes place for any $N_f$, it cannot be due simply to the condensate of a fermion bilinear, but rather a monopole operator \cite{Borokhov:2002ib} must also get a vacuum expectation value (vev). The same conclusion was reached for $N_f=2$ in \cite{Chester:2024waw}, which also proposed a phase diagram as a function of the flavor-singlet, parity-breaking mass for the fermions, containing points with enhanced $O(4)$ symmetry. These observations lead to a more intricate pattern compared to what had been previously proposed, with a mixing between the $U(1)_m$ magnetic symmetry under which the monopoles are charged and the flavor symmetry acting on the Dirac fermions. As a result, in the coset target space the circle associated with the breaking of $U(1)_m$ is nontrivially fibered over the manifold associated with the flavor symmetry breaking. Concretely, for $N_f = 2$, this means that the expected pattern is (including the correct global form of the symmetry)
\begin{equation}
U(2)_{\rm QED} = \frac{SU(2)\times U(1)_m}{\mathbb{Z}_2} \to U(1)_u~,
\end{equation}
where $U(1)_u$ is a combination of the flavor Cartan and $U(1)_m$. The resulting coset geometry is a squashed three-sphere. The analysis of \cite{Dumitrescu:2024jko} is based on deforming the theory by a parity-even mass $m_e$ for the fermions, that explicitly breaks the $SU(N_f)$ flavor symmetry to $SU(N_f/2)\times SU(N_f/2)\times U(1)_f$. In the weakly-coupled regime $e^2/m_e \ll 1$ a one-loop calculation shows a SSB mixing between $U(1)_f$ and $U(1)_m$. Then \cite{Dumitrescu:2024jko} uses a Vafa-Witten-type argument \cite{Vafa:1983tf, Vafa:1984xh}, together with anomaly matching constraints, to show that the same pattern persists at any $m_e\neq 0$, motivating the above scenario in the limit $m_e \to 0$.

\begin{figure}[t]
    \centering
\begin{tikzpicture}[
  x=1cm,y=1cm,
  line cap=round,line join=round,
  every node/.style={inner sep=2pt,text=ink},
  axis/.style={line width=0.8pt,-{Stealth[length=2.4mm,width=1.7mm]}},
  pattern/.style={font=\fontsize{10}{7.5}\selectfont,text=black,inner sep=0pt},
  leader/.style={draw=black!55,line width=0.45pt}
]

  \coordinate (blue) at (0,3.35);
  \coordinate (red) at (6,0);
  \fill[AdSfill] (blue) ellipse[x radius=0.38,y radius=0.64];
  \fill[massfill] (red) ellipse[x radius=0.64,y radius=0.38];

  \draw[axis,ink] (0,0) -- (7.05,0);
  \draw[axis,ink] (0,0) -- (0,4.30);
  \fill[ink] (0,0) circle[radius=1.5pt];

  \node[anchor=south] at (0,4.47) {$\dfrac{1}{e^2L}$};
  \node[anchor=west] at (7.22,0) {$\dfrac{m_e}{e^2}$};
  \node[anchor=east,font=\small] at (-0.28,2.05) {$m_e=0$};
  \node[anchor=north,font=\small] at (2.55,-0.28) {$L=\infty$};
  \node[anchor=north east,align=right,font=\footnotesize]
    at (-0.17,-0.17) {massless QED\\[-1pt]in flat space};

  \node[anchor=east,text=AdSblue,font=\small]
    at (-0.72,3.35) {$e^2L\ll1$};
  \node[anchor=north,text=massred,font=\small]
    at (6,-0.71) {$e^2/m_e\ll1$};

  \node[pattern,anchor=west] (bluepattern) at (1.00,3.65)
    {$SU(N_f)\times U(1)_m\;\longrightarrow\;
      SU(N_f/2)\times SU(N_f/2)\times U(1)_u$};
  \draw[leader] (0.18,3.35) -- ($(bluepattern.west)+(-0.16,0)$);

  \node[pattern] (redpattern) at (4.45,1.35)
    {$U(1)_f\times U(1)_m\;\longrightarrow\;U(1)_u$};
  \draw[leader] (5.82,0.16) -- ($(redpattern.south)+(0.65,-0.12)$);
\end{tikzpicture}
    \caption{Two different deformations of massless QED$_3$ that lead to calculable regimes and can be used to investigate the pattern of SSB (assuming that it happens for the given $N_f$). In \cite{Dumitrescu:2024jko} the deformation is a parity-even mass $m_e$ for the fermions. This deformation breaks explicitly $SU(N_f)\times U(1)_m$ to $SU(N_f/2)\times SU(N_f/2)\times U(1)_f\times U(1)_m$. In the calculable regime $e^2 /m_e \ll 1$ the authors prove that the symmetries $U(1)_f\times U(1)_m$ break spontaneously to a certain mixed $U(1)_u$, due to the condensation of a monopole operator. They then argue why this pattern survives for all $m_e\neq 0$, leading to the symmetry breaking scenario in the limit $m_e\to 0$. In this work, we work at $m_e=0$ and turn on the AdS radius $L$ instead. In the calculable regime $e^2 L\ll 1$ we show that the residual symmetry involves precisely the same group $U(1)_u$ found in \cite{Dumitrescu:2024jko}. We then argue why this pattern persists to all orders in $e^2 L$.}
    \label{fig:ads-mass-deformations}
\end{figure}
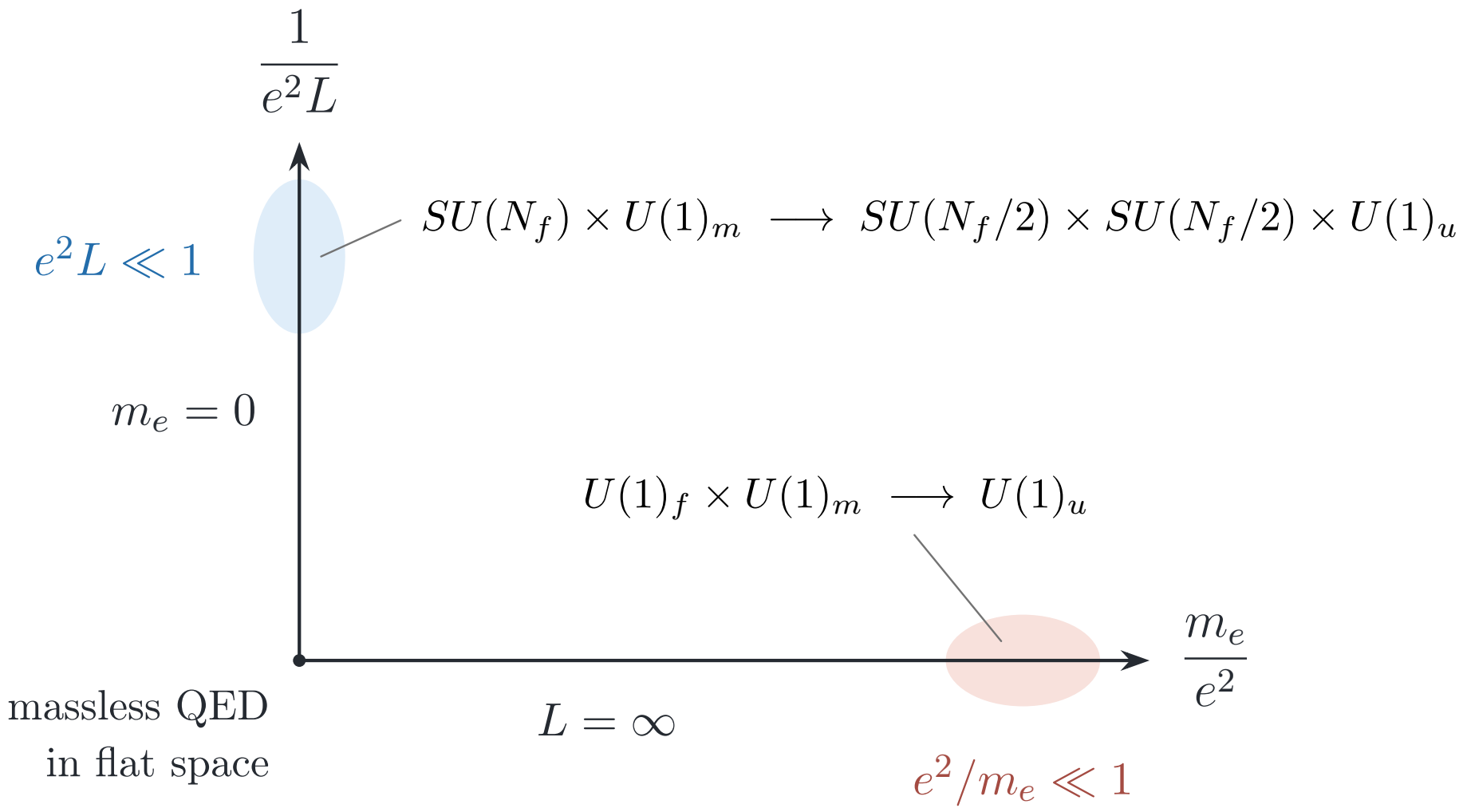

Using the AdS background, here we present an independent argument in favor of the same symmetry-breaking pattern, working directly in the massless theory $m_e=0$ and in the perturbative regime $e^2 L \ll 1$, where $L$ is the AdS radius, as illustrated in figure \ref{fig:ads-mass-deformations}. 
Unlike $m_e$, the radius $L$ does not break any symmetry explicitly. As we review in detail, SSB in AdS is associated with a choice of boundary condition that breaks the symmetry, and for continuous symmetries it implies the existence of a marginal tilt operator in the boundary spectrum. The conformal manifold $\mathcal{M}$ associated to these operators is then the AdS analogue of the target space manifold for the Goldstone bosons in flat space. Therefore, to detect the symmetry breaking pattern we compute the Zamolodchikov metric on $\mathcal{M}$, i.e.~the two-point functions between the tilt operators, at the leading non-trivial order. Our main technical tool to perform this calculation is the spectral representation for the two-point function of the bulk currents \cite{Costa:2014kfa, Ankur:2023lum}, both because it simplifies the calculation of loop corrections and because the evaluation of the spectral function at a point directly encodes the two-point function of the tilt operators \cite{Castellani:2026wwh}. Taking a parity-preserving boundary condition on the fermions, and the Neumann boundary condition on the photon, we obtain that, for small $e^2 L$, the geometry is locally (i.e.~up to discrete quotients) 
\begin{equation}
  \mathcal{M} =\frac{SU(N_f) \times U(1)_m}{SU(N_f/2) \times SU(N_f/2) \times U(1)_u} \,,
\end{equation}
associated with a circle fibration over the Grassmannian
\begin{equation}
S^1 \ \hookrightarrow \ \mathcal{M} \
\longrightarrow \ 
\mathrm{Gr}\left(\frac{N_f}{2},N_f\right) = \frac{SU(N_f)}{SU(N_f/2) \times SU(N_f/2) \times U(1)_f}~,
\end{equation}
perfectly consistent, for any $N_f$, with the pattern seen by \cite{Dumitrescu:2024jko, Chester:2024waw} in the massive theory. Although we explicitly compute the metric at the leading order in $e^2 L$, we are able to show that this pattern persists to all orders in perturbation theory, as long as we start from a parity preserving boundary condition for the fermions.

This result has different implications depending on whether the value of $N_f$ is such that the theory is in the SSB phase ($N_f \leq N_f^*$) or in the interacting CFT phase ($N_f > N_f^*$). In the first case, in the flat-space limit the conformal manifold coincides with the target space of the Goldstone bosons. The agreement with \cite{Dumitrescu:2024jko, Chester:2024waw} is then a strong additional evidence for the persistence of their proposed pattern in the massless theory. In the second case instead, the limit of large $e^2 L$ is expected to settle in a conformal boundary condition (BCFT) for the IR CFT. Therefore, rather than telling us about symmetry breaking in flat space, our results for $N_f > N_f^*$ hint towards the existence of a BCFT with the above pattern of symmetry breaking in half flat space. While it is also interesting to study the possible BCFTs for the IR fixed point, this means that the geometry of $\mathcal{M}$ by itself does not allow us to put constraints on the value of $N_f^*$. We note in passing that \cite{Dumitrescu:2025vfp} found that turning on a magnetic field gives another symmetry-preserving deformation that admits a strong-field perturbative limit, and also in that limit the authors found a continuous set of degenerate states organized by the same coset geometry. 

In addition, we note that for small AdS several other choices are possible for the fermionic boundary condition, parametrized by a matrix $B$ such that
\begin{equation}
\Psi^I\vert_{\partial \text{AdS}} = {B^I}_J \gamma_\perp \Psi^J\vert_{\partial \text{AdS}}~,~~
\overline\Psi_I\vert_{\partial \text{AdS}} = - \overline{\Psi}_J\gamma_\perp {B^J}_I \vert_{\partial \text{AdS}}\,, 
\end{equation}
where $I=1,\dots,N_f$ and $\perp$ denotes the normal to the boundary. The matrix satisfies $B^2 = \mathds{1}$ and it can always be diagonalized using broken flavor transformations. The boundary condition is then characterized by the number $N_+$ and $N_-$ of eigenvalues $+1$ and $-1$, with $N_++N_-=N_f$. Parity is preserved by $N_+=N_- = \frac{N_f}{2}$, i.e.~$\mathrm{Tr} B=0$. Parity-breaking boundary conditions with $\mathrm{Tr} B\neq0$ lead to a boundary $U(1)$ anomaly \cite{Dimofte:2017tpi, Aitken:2017nfd,Prochazka:2019bhv} and therefore they are not compatible with the Neumann boundary condition for the gauge field (in the absence of additional boundary modes) \cite{Carmi:2026pqm}. In the case $\mathrm{Tr} B\neq0$ we instead impose a chiral Dirichlet boundary condition, analogous to the one of the Maxwell theory with a Chern-Simons level $k= -\frac 12 \Tr B$ \cite{Bhattacharya:2025udq, Carmi:2026pqm}. This has the consequence that the magnetic symmetry is unbroken by this boundary condition, a result that we show to hold to all orders in $e^2 L$. 

We perform a next-to-leading order calculation of the AdS free energy density, showing that it is minimized by $\mathrm{Tr} B=0$ with Neumann gauge field. The monotonicity of the free energy density under boundary RG flows, conjectured in \cite{Bason:2025sxb}, implies that this boundary condition is the most RG-stable. This is in agreement with the expectation that it admits a smooth extrapolation to the flat-space limit, while the other boundary conditions are expected to undergo an instability.

We also study the phase diagram of the theory as a function of two mass parameters: the parity-even mass $m_e$, that preserves a $SU(N_f/2)\times SU(N_f/2)\times U(1)_f$ subgroup, and the parity-breaking mass $m_o$, that preserves the full flavor symmetry. We compute the AdS free energy density at next-to-leading order in $e^2 L$, and derive which phase minimizes it as a function of the masses.   
Starting from the massless theory with $\Tr B = 0 $ and Neumann gauge field and turning on $m_e$ lifts the part of the conformal manifold associated to the flavor symmetries, leaving only the $S^1$ fiber associated to the spontaneous breaking of the magnetic symmetry. 

If we instead turn on a small $m_o>0$ (the case with $m_o<0$ is simply related by a parity transformation) the whole conformal manifold is intact but its geometry is affected, in a way that we compute at leading order in $e^2 L$. Unitarity constrains the SSB boundary condition to exist in the range $m_o \leq m^{\text{unit}}=\frac{1}{2 L} + \mathcal{O}(e^2)$. As $m_o\to (m^{\text{unit}})^-$, we observe that the whole conformal manifold shrinks to zero size, as the SSB boundary condition continuously merges with another boundary condition with unbroken symmetry. The latter is defined at weak coupling using the Neumann boundary condition for the gauge field and adding boundary chiral modes to cancel the gauge anomaly. 

The precise nature of the transition as we increase $m_o$ depends on the number of flavors $N_f$. For $N_f > 4$, the SSB boundary condition and the chiral Dirichlet condition with $\Tr B = -N_f $ exchange stability at a value $m_o^{\rm crit}<m^{\text{unit}}$, signaling a first order transition to a non-trivially gapped phase with preserved flavor symmetry. This is consistent with the $U(1)_{N_f/2}$ pure Chern-Simons phase which is visible semiclassically at large fermion mass in flat space.
For $N_f = 2$, instead, the chiral Dirichlet condition with $\Tr B = -N_f $ is always disfavored compared to Neumann with $\Tr B = 0 $, in the whole range $m_o \leq m^{\text{unit}}$. Therefore, the SSB phase stops precisely at $m_o = m^{\text{unit}}$, where it continuously transitions to the symmetric boundary condition with additional edge modes. This phase is trivially gapped in the bulk, and is consistent with the $U(1)_1$ pure Chern-Simons phase in flat space. We find that precisely at the point of the continuous transition the metric of the conformal manifold becomes that of a round $S^3$, with enhanced $O(4)$ symmetry, in agreement with the phase diagram proposed in flat space by \cite{Chester:2024waw}. Remarkably, here we reproduce it by a controlled perturbative calculation. The case of $N_f = 4$ is special because, at the order we are computing, we see that the free energies of the SSB phase and of the chiral Dirichlet condition with $\Tr B = - N_f$ match precisely at $m_o = m^{\text{unit}}$. Hence, a higher-order calculation is required to determine the nature of the transition. The two-dimensional $(m_e, m_o)$ phase diagrams encompassing these results can be found in figures \ref{fig:phasediagram_Nf2}, \ref{fig:phasediagrams_Nf}.

The rest of the paper is organized as follows: in section \ref{sec:SSBinAdS} we give a detailed review of spontaneous symmetry breaking in an AdS background, explaining in particular how to compute the Zamolodchikov metric from the current two-point function; in section \ref{sec:fermions_ads3} we discuss the basics of Dirac fermions in AdS, focusing on the $3d$ case, with an emphasis on the different possible boundary conditions, the associated patterns of symmetry breaking, and the current correlators; in section \ref{sec:photon_ads3} we discuss Maxwell theory in AdS$_3$, in particular explaining how the Neumann boundary condition breaks the magnetic 0-form symmetry; finally in section \ref{sec:qed_ads3} we move to QED$_3$ and derive the results outlined above. Several appendices provide additional details of the calculations. In the rest of the introduction, we collect our conventions.

\subsection{Conventions for AdS\texorpdfstring{$_{d+1}$}{d+1}}
\label{subsec:conventions}
We consider Euclidean AdS$_{d+1}$ spacetime, whose metric can be written in Poincaré coordinates as
\begin{equation}
ds^2 = \frac{L^2}{z^2} \left(dz^2+d\vec{x}^2\right) \,, \qquad z \geq 0 \,, 
\end{equation}
where $\vec{x}=x^{i=1,\dots,d}$ denotes the $d$ directions parallel to the $d$-dimensional (conformal) boundary, located at $z=0$. We denote a point in AdS$_{d+1}$ as $x^\mu=(z,\vec{x})$ and we take $L=1$ unless specified otherwise.
Given two points $x_1$ and $x_2$ we can form the quantity
\begin{equation}
    u(x_1,x_2) = \frac{(z_1-z_2)^2+\vec{x}^{\,2}_{12}}{2z_1z_2} \,,
    \qquad \vec{x}^{\,2}_{12} \equiv (\vec{x}_1-\vec{x}_2)^2 \,,
\end{equation}
that is invariant under isometries, since $2u$ is the square of the chordal distance between the points. We denote with $\mu,\nu=1,\dots,d+1$ and with $m,n=1,\dots,d+1$ the curved-space and the tangent-space indices, respectively, related by the inverse vielbein $e^\mu_m = z \, \delta^\mu_m$.  For $d=2$, the AdS$_3$ Levi-Civita tensor $\varepsilon^{\mu\nu\rho}(x)$ is related to the Levi-Civita symbol $\epsilon^{\mu\nu\rho}$ (such that $\epsilon^{12z}=1$) by ${\varepsilon}^{\mu\nu\rho}(x)=z^3 \, {\epsilon}^{\mu\nu\rho}$. We use the following notation for integration in the bulk,
\begin{equation}
\int \! dx \, f(x) \equiv \int_{\text{AdS}_{d+1}} \! d^{d+1}x \,\sqrt{g} \, f(x) \,,
\end{equation}
where $g$ is the determinant of the AdS$_{d+1}$ metric (in Poincaré coordinates it reads $\sqrt{g}=1/z^{d+1}$).

We will also use embedding space coordinates $X^{A=0,\dots,d+1}$, starting from the $(d+2)$-dimensional Minkowski metric,
\begin{equation}
    ds^2 = \eta_{AB} dX^A dX^B = - dX^+ dX^- + \delta_{ij} \, dX^i dX^j \,,
\end{equation}
where $\eta_{AB}=(-,+,\dots,+)$ and $X^\pm=X^0\pm X^{d+1}$ are the usual light-cone coordinates. Points $X^A$ in AdS$_{d+1}$ can be represented as
\begin{equation}
    X^A=(X^+,X^-,X^i) = \frac{1}{z}\left(1,z^2+\vec{x}^2,x^i\right) \,,
    \qquad X \cdot X = \eta_{AB}X^AX^B= -1 \,,
\end{equation}
whereas the chordal AdS distance can be written as
\begin{equation}
    u(X_1,X_2) = \frac{(X_1-X_2)^2}{2}= -1 - X_1 \cdot X_2 \,.
\end{equation}
A symmetric traceless tensor $h_{\mu_1\dots\mu_\ell}(x)$ in AdS$_{d+1}$ can be encoded in a symmetric traceless tensor $H_{A_1\dots A_\ell}(X)$ in embedding space, which is defined on the hypersurface $X\cdot X=-1$ and satisfies
\begin{equation}
X^{A_1} H_{A_1 \dots A_\ell}   (X) = 0 \,. 
\end{equation}
One can obtain the components of $h_{\mu_1\dots\mu_\ell}(x)$ by applying the following projection,
\begin{equation}
h_{\mu_1\dots\mu_\ell}(x) = \frac{\partial X^{A_1}}{\partial x^{\mu_1}} \cdots \frac{\partial X^{A_\ell}}{\partial x^{\mu_\ell}} H_{A_1 \dots A_\ell}(X) \,.   
\end{equation}
In $d=2$ we will also need the uplift to embedding space of the totally antisymmetric AdS$_3$ Levi-Civita tensor  $\varepsilon^{\mu\nu\rho}(x)$. This can be obtained by applying the same projection above to the embedding space tensor \cite{Bhattacharya:2025udq}
\begin{equation}\label{two-epsilons-relation}
\varepsilon^{BCD} (X) \equiv X_A \varepsilon^{ABCD} \,, 
\end{equation}
where $\varepsilon^{ABCD}$ is the 4$d$ Minkowski Levi-Civita tensor.

\section{Spontaneous Symmetry Breaking in AdS}
\label{sec:SSBinAdS}

In this section we review some basic facts about spontaneous symmetry breaking (SSB) for QFT in rigid AdS background. 

\subsection{Spontaneous Symmetry Breaking from AdS Boundary Conditions}
In order to place a QFT in AdS one needs to specify a choice of boundary condition at the conformal boundary. We restrict to boundary conditions that are compatible with the isometry of the background, that we call AdS-invariant boundary conditions. More precisely, ``boundary conditions'' are asymptotic decay conditions for fields/operators, since the boundary is at infinite distance. In a weakly coupled setting, these conditions are imposed on the elementary fields, and need to satisfy the AdS isometries and the stationarity of the action, possibly supplemented by local boundary terms. More generally, an AdS-invariant ``boundary condition'' can be thought of as the datum of a set of boundary operators, with a self-consistent set of conformal correlation functions, and a consistent boundary operator expansion (BOE) for the bulk operators. In a UV complete setting, the consistency of the latter requires that: (i) the BOE coefficients satisfy the crossing equations in the unperturbed UV boundary CFT (BCFT) \cite{Cardy:1991tv, Liendo:2012hy}, and (ii) their value in the massive theory is determined, up to scheme-dependence, by the renormalization group (RG) flow. A quantitative approach to follow the evolution of the BOE coefficients and of the boundary conformal data along the RG has been recently put forward in \cite{Loparco:2026fki} and elaborated in \cite{DeCesare:2026bor}. Conceptually, the choice of boundary condition in AdS corresponds to fixing the vacuum state, and it is analogous to the choice of a Poincar\'e invariant vacuum in flat space, since both amount to fixing the asymptotic decay at infinity of fields, or correlation functions. The flat space limit establishes a direct connection between the two concepts. However, this does not mean that there is one-to-one correspondence between vacua of the QFT in flat space and boundary conditions in AdS: the expectation is that the IR regulator offered by the radius of AdS allows for more options, some of which become unavailable in the flat space limit. A typical example is the Dirichlet boundary condition for Yang-Mills theory in AdS$_4$ \cite{Aharony:2012jf, Ciccone:2024guw, DiPietro:2025ozw}.

When the QFT has a global symmetry, the boundary condition may or may not satisfy the global symmetry. SSB in AdS is precisely the statement that the boundary condition does not satisfy the bulk global symmetry. This is a natural definition once the connection with the choice of vacuum is understood. To make this definition more concrete, we need to clarify what it means for a boundary condition to not satisfy the symmetry. For this purpose it is convenient to take a Euclidean approach and think of the symmetry in terms of topological operators \cite{Gaiotto:2014kfa}. We will restrict to an ordinary, zero-form symmetry, with codimension-one topological operator, though much of what we discuss can be readily generalized to the higher-form case (see \cite{Ankur:2026ylr} for a discussion of the one-form case). We will refer to the boundary condition of the QFT in AdS$_{d+1}$ as $\mathcal{B}$: this letter denotes the full set of operators on the $d$-dimensional boundary, their correlators, and the BOE coefficients of the bulk operators. The topological operator associated to a codimension one submanifold $\Sigma_d$ is denoted with $U(\Sigma_d)$. SSB, or the non-invariance of $\mathcal{B}$ under $U(\Sigma_d)$, is then the statement that the topological operator does not trivialize when $\Sigma_d$, or parts of it, are pushed to the boundary. This definition of (non-)invariance under a symmetry using the topological operator has been discussed for defects in \cite{Antinucci:2024izg}.

\begin{figure}[t]
    \centering
    \includegraphics[width=\linewidth]{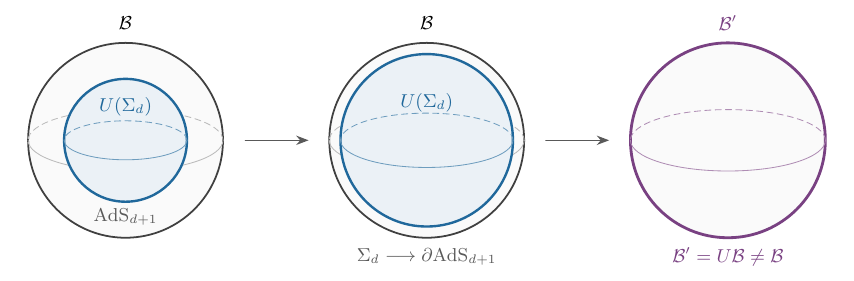}
    \caption{Moving the topological symmetry operator to the boundary of AdS gives a non-trivial action $\mathcal{B} \to \mathcal{B}'$ on the set of boundary conditions: this is the definition of SSB in AdS.
    }
    \label{fig:SSB-whole-boundary}
\end{figure}

\begin{figure}[t]
    \centering
    \includegraphics[width=\linewidth]{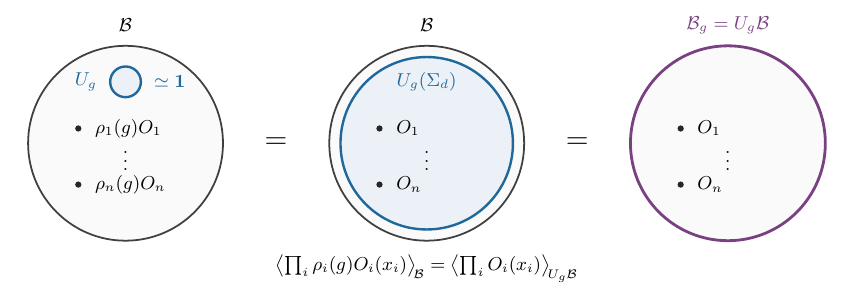}
    \caption{How symmetry selection rules are affected by the spontaneous breaking: they relate correlation functions with different boundary conditions, obtained from each other with a symmetry transformation. 
    }
    \label{fig:SSB-bulk-selection-rules}
\end{figure}

If, for instance, one takes the limit in which the full support of the topological operator approaches the boundary, $\Sigma_d\to \partial\mathrm{AdS}_{d+1}$, this defines a new boundary condition $\mathcal{B}' = U \mathcal{B}\neq \mathcal{B}$, see figure \ref{fig:SSB-whole-boundary}. This means that one cannot prove selection rules on bulk correlation functions by nucleating $U(\Sigma_d)$, allowing it to cross the bulk insertions, and pushing it to the boundary. These selection rules will then be violated in general. This is illustrated in figure \ref{fig:SSB-bulk-selection-rules}. 
A particular case is the one-point function of a charged local operator $O(x)$, in some representation $\rho$ of the symmetry: by nucleating $U(\Sigma_d)$, letting it cross $x$ and pushing it to the boundary, one finds
\begin{equation}
\rho \langle O(x) \rangle_\mathcal{B} = \langle O(x) \rangle_\mathcal{B'}~,
\end{equation}
and the latter is in general $\neq \langle O(x) \rangle_\mathcal{B}$, thus allowing a nonzero one-point function for the charged operator. 

\begin{figure}[t]
    \centering
    \includegraphics[width=\linewidth]{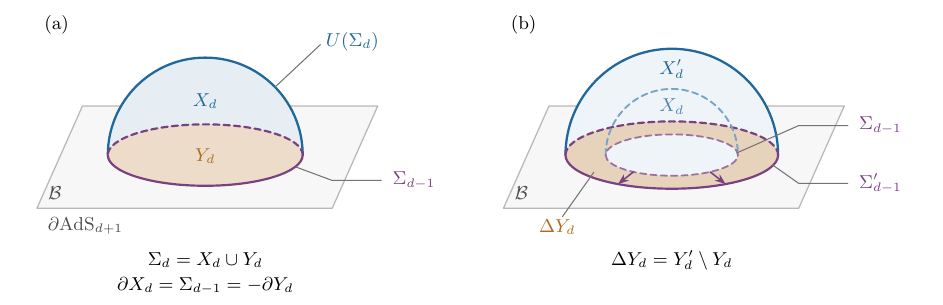}
    \caption{$(a)$: the topological operator $U(\Sigma_d)$ is supported on the union $\Sigma_d= X_d \cup Y_d$ of a bulk region $X_d$ and of a boundary region $Y_d$, with common boundary $\Sigma_{d-1}$. Symmetry breaking means that the component on $Y_d$ does not trivialize. $(b)$: if the symmetry were unbroken, deforming $\Sigma_{d-1}$ to $\Sigma'_{d-1}$ would be a topological operation from the point of view of the boundary. This setup would define a boundary topological operator supported on $\Sigma_{d-1}$ that we could use to organize the boundary spectrum and derive selection rules. However this fails when the symmetry is spontaneously broken, because the component of the bulk topological operator supported on $\Delta Y_d$ fails to trivialize.
    }
    \label{fig:SSB-anchored-operator}
\end{figure}

If instead one takes $\Sigma_d$ as the gluing along the common boundary of a bulk open submanifold $X_d$ and a boundary one $Y_d \subset \partial\mathrm{AdS}_{d+1}$, with $\partial X_d = \Sigma_{d-1} = - \partial Y_d$, as illustrated in figure \ref{fig:SSB-anchored-operator}, this condition tells us that $U(\Sigma_d)$ does not depend topologically on $X_d$ alone, because its $Y_d$ component is nontrivial. A topological operator associated to $X_d$ would, from the point of view of the boundary, be equivalent to a zero-form symmetry topological operator supported on $\Sigma_{d-1}$, and its existence would allow to prove symmetry selection rules for boundary correlation functions. As a result, the non-invariance implies that such selection rules on boundary correlators do not exist in general.

A possible source of confusion regarding this definition of SSB in AdS is that it includes boundary conditions that are obtained starting from a symmetric one, and turning on a deformation in the boundary action by an operator that is charged under the symmetry. One may want to call this type of breaking ``explicit'' rather than ``spontaneous'' since the symmetry is broken by a term in the boundary action. However, it is more correct to use the terminology ``spontaneous'' also in this case, for the following reasons: (i) terms in the boundary action in AdS should be thought of merely as parameters in the boundary condition, rather than actual interactions; (ii) the breaking still happens at infinity in space, as is always the case with spontaneous breaking; more technically, inside the bulk the operator implementing the symmetry remains topological; (iii) as we discuss in the next section, this is the definition that implies the existence of tilt operators, which is the AdS analogue of Goldstone theorem, when the symmetry is continuous. Another equivalent way to put things is that an ``explicit'' breaking at the boundary is ``spontaneous'' from the point of view of the bulk theory in AdS.

\subsection{Continuous Symmetry and Tilt Operator} 

Let us now further specify the discussion to the case of a continuous symmetry associated to a Lie group $G$. Noether's theorem\footnote{This is only a theorem for QFTs that admit a Lagrangian, but it is widely believed to hold more generally in local theories.} implies the existence of  a conserved current, i.e.~a one-form operator $J= J_\mu dx^\mu$ satisfying $d\star J = 0$ (in the sense of an operator equation, with violations at coincident points fixed by the Ward Identity, possibly with additional contributions from 't Hooft anomalies) valued in the Lie algebra of $G$. The topological operator is expressed in terms of the current as
\begin{equation}
U(\alpha,\Sigma_d) = \exp(\alpha\,\int_{\Sigma_d}\star J)~.
\end{equation}
Here the continuous parameter $\alpha$ is valued in the dual of the Lie algebra and is paired with $J$. It labels the element of $G$ that the topological operator is implementing.

The statement that $U$ does not trivialize when a component $Y_d\subseteq \partial\mathrm{AdS}_{d+1}$ is pushed to the boundary can be then rewritten in terms of $J$ as
\begin{equation}
\int_{Y_d} d^d \vec{x} \,\lim_{z\to 0}\left( \frac{1}{z^d} z J_z(z,\vec{x}) \right)\neq 0~. 
\end{equation}
Here for definiteness we are using Poincar\'e coordinates. The factors of $z^{d}$ and $z$ can be understood as arising respectively from the square root of the determinant of the induced boundary metric $d\vec{x}^{\,2}/z^2$ and from the contraction with the unit vector normal to the boundary $n^\mu=(z,\vec{0})$. Given the arbitrariness of $Y_d$, this condition is simply enforcing that the limit in the integrand defines a nontrivial boundary operator. Equivalently, the BOE of $J_z(z,\vec{x})$ must contain a nontrivial operator $t(\vec{x})$ called \emph{tilt operator}
\begin{equation}\label{eq:BOEJbrok}
J_z(z,\vec{x}) \underset{z \to 0}{\sim} z^{d-1} t(\vec{x}) + \dots~,
\end{equation}
where the dots denote descendants and other primary operators with higher powers of $z$. This equation implies that $t(\vec{x})$ is a scalar operator of scaling dimension $\Delta_t = d$, valued in the Lie algebra of $G$. The precise power of $z$ appearing in \eqref{eq:BOEJbrok}, which determines $\Delta_t$, can be also derived based on the conservation equation, since
\begin{equation}
\nabla^\mu J_\mu
=
z^2
\left(
\partial_z J_z+\partial_i J_i
-\frac{d-1}{z}J_z
\right)~,
\end{equation}
and by rotational invariance $t(\vec{x})$ can only enter the BOE of $J_i$ with a subleading power $\propto z^d \partial_i t$. Therefore, the existence of a protected boundary scalar operator with $\Delta_t = d$ is a robust consequence of SSB in AdS. A similar statement is well-known for conformal defects and conformal boundaries in CFTs \cite{Bray:1977tk, Herzog:2017xha, Padayasi:2021sik, Cuomo:2021cnb, Drukker:2022pxk}. In particular the latter is a special case of SSB in AdS because, by Weyl rescaling, the conformal boundary condition defines also a way to place the bulk CFT in the AdS background. The presence of this boundary operator also for massive theories with SSB in AdS has been observed in \cite{Carmi:2018qzm, Copetti:2023sya}.

Since $t$ has protected dimension equal to the boundary dimension, it is exactly marginal: adding to the action of the theory a boundary deformation proportional to $t$ preserves the AdS isometries. This deformation has the interpretation of acting with the symmetry operator on the boundary condition, namely
\begin{equation}
Z_\mathcal{B} \, \langle U(\alpha,\Sigma_d) \rangle_\mathcal{B} \xrightarrow[\Sigma_d \to \partial \mathrm{AdS}_{d+1}]{} Z_\mathcal{B} \, \left\langle \exp{\int_{\partial\mathrm{AdS}_{d+1}} d^d\vec{x} \,\alpha\, t(\vec{x}
)} \right\rangle_\mathcal{B} \equiv Z_\mathcal{B_\alpha}~.
\end{equation}
Therefore the conformal boundary condition obtained from $\mathcal{B}$ by adding $t$ to the boundary action with coupling $\alpha$ is $\mathcal{B}_\alpha = U(\alpha) \mathcal{B}$. As is familiar from SSB in flat space, the set of unbroken transformations, which satisfy $U(\alpha) \mathcal{B} = \mathcal{B}$, form a subgroup $H$ of the full symmetry group $G$. The generators of $H$ correspond to the currents that do not have a tilt in their BOE. The continuous set of distinct boundary conditions $\mathcal{B}_\alpha$ is therefore in one-to-one correspondence with the elements of the coset $G/H$. This is expected in light of the previous observation that the choice of boundary condition corresponds to a choice of ground state, and $G/H$ is precisely the set of ground states for a theory with SSB.  There is thus a $G/H$ conformal manifold of AdS-invariant boundary conditions \cite{Carmi:2018qzm, Copetti:2023sya}, and adding $t$ to the boundary action moves between different points in this space. The coupling constant defines a set of coordinates on $G/H$ and $t$ can be thought of as valued in the tangent space. As emphasized in \cite{CalderonInfante:NoShiftSherlock}, the fact that different points in this conformal manifold can be related by a symmetry transformation of the bulk theory implies that all the conformal data are identical, and the difference is simply a reshuffling of the boundary operators induced by the symmetry transformation. In the terminology of \cite{Ranganathan:1993aj,Behan:2017mwi} this is an example of a ``trivial conformal manifold''.\footnote{In the context of defect and boundary conformal field theory, the triviality of the conformal manifold associated to symmetry breaking has been discussed in \cite{Herzog:2023dop, Kong:2024Thesis}.}

The two-point correlator of the tilt operator is
\begin{equation}
\langle t(\vec{x}_1) t(\vec{x}_2) \rangle = \frac{C_t}{(\vec{x}_{12}^{\,2})^{d}}~.
\end{equation}
Since the normalization of the bulk current is fixed by the Ward identity, the relation \eqref{eq:BOEJbrok} fixes the normalization of the operator $t$. As a result, the coefficient $C_t$ is an observable piece of data of the boundary condition. Reflection positivity gives $C_t > 0$. Restoring the indices in the tangent space of $G/H$, $C_t$ defines a positive-definite symmetric matrix, i.e.~a metric on $G/H$. This is the so-called Zamolodchikov metric on the conformal manifold. This is an important quantity characterizing the symmetry breaking boundary condition. For instance, the overall scale of the matrix $C_t$ controls the size of the conformal manifold. For simplicity, in the following we simply refer to $C_t$ being large or small, but more precisely we mean the overall scale of the matrix. 

This has implications for the validity in AdS of an EFT of Goldstone bosons with $G/H$ target space. Since scalar fields are dimensionful in $d+1>2$, $C_t$ controls the size of the target space in units of the AdS radius. In order to have a description in terms of an AdS Lagrangian of Goldstone bosons, reliable and weakly coupled at the scale of the AdS radius $L$, one needs $C_t \gg 1$. In this case, one can think of $t$ as the operator ``dual'' to the massless Goldstone boson, with systematic $\frac{1}{C_t}$ corrections. If instead $C_t \lesssim 1$, while SSB still implies existence of the tilt, there is no clear way to map it to some massless scalar field in the bulk. Heuristically, one can say that in this case the Goldstone bosons are strongly coupled at the AdS scale. If the theory in consideration admits a symmetry breaking phase in flat space, this means that there must exist a way to take the flat-space limit such that $C_t$ goes to $\infty$ and one recovers the familiar statement of the Goldstone theorem. 

The constant $C_t$ can be related to boundary conformal data and BOE coefficients (i.e.~the ``QFT data'' in the terminology of \cite{Loparco:2026fki}) in at least two ways. The first way is simply to rewrite \eqref{eq:BOEJbrok} in terms of the unit-normalized boundary operator $\hat{t} = t/\sqrt{C_t}$
\begin{equation}
J_z(z,\vec{x})  \underset{z \to 0}{\sim} b_{J \hat{t}}\,z^{d-1} \, \hat{t}(\vec{x}) + \dots~,
\end{equation}
which gives that
\begin{equation}
 C_t  =b^2_{J \hat{t}}~.
\end{equation}
Note that we are keeping the normalization of the bulk $J_\mu$ to be the one coming from the Ward identities. A second way was obtained in \cite{Ankur:2026ylr}, and previously for boundary CFTs in \cite{Padayasi:2021sik}, by applying the Ward identity to a bulk two-point correlation function $\langle J_\mu \,O \rangle$. The relation reads\footnote{This expression looks superficially different from the one in \cite{Ankur:2026ylr}, because the right-hand side has an additional square, but this is simply due to the fact that here on the right-hand side we are using the BOE coefficient $b_{O\hat{t}}$ between $O$ and the unit-normalized tilt operator $\hat{t}$, while the formula in \cite{Ankur:2026ylr} contained $b_{Ot}$.}
\begin{equation}\label{eq:CtVEV}
C_t  = \left(\frac{2^{d-1} \Gamma(\frac{d+1}{2})}{\pi^{\frac{d+1}{2}}} \frac{a_{O'}}{b_{O \hat{t}}}\right)^2~.
\end{equation}
Here, $O'$ is the operator obtained by applying an infinitesimal symmetry transformation to $O$, and 
\begin{equation}
\langle O' \rangle = a_{O'}~,~~O(z,\vec{x})\underset{z\to 0}{\sim} b_{O\hat{t}} \, z^d \, \hat{t}(\vec{x}) + \dots~.
\end{equation}
The relation \eqref{eq:CtVEV} connects $C_t$ directly to a symmetry-breaking vacuum expectation value $\langle O' \rangle$.

\subsection{\texorpdfstring{$C_t$}{Ct} from Current Two-point Function}\label{subsec:CtCurrent}

The coefficient $C_t$ can also be obtained from the bulk two-point function of the conserved current. We can express the bulk two-point function of conserved currents via the following integral representation \cite{Costa:2014kfa} (see also \cite{Ankur:2023lum})\footnote{The definition of $\mathscr{B}(\nu)$ has the same sign as in \cite{Castellani:2026wwh} and an opposite sign compared to \cite{Ankur:2023lum, Ankur:2026ylr}, this explains why some formulas appear with flipped signs compared to the latter references.}
\begin{equation}
\langle J_\alpha(z,\vec{x}) J_\beta(z',\vec{x}\,') \rangle = \int_{-\infty}^{+\infty}d\nu\,\mathscr{B}(\nu)\,\left(\Omega^{(1)}_\nu\right)_{\alpha\beta}(z,\vec{x};z',\vec{x}\,')~,
\end{equation}
which we refer to as {\it spectral representation}. Here $\Omega^{(1)}_\nu$  denotes the complete set of spin-1 harmonic functions in AdS. These are eigenfunctions of the spin-1 Laplacian, they satisfy
\begin{equation}
\nabla^\alpha \left(\Omega^{(1)}_\nu\right)_{\alpha\beta} = 0 = {\nabla'}^\beta \left(\Omega^{(1)}_\nu\right)_{\alpha\beta}~,
\end{equation}
and they are also even in $\nu$, since $\nu\geq0$ is sufficient to label the full spectrum of the Laplacian. While in this section we are working in general $d$, the rest of this work focuses on AdS$_3$, and in the appendix \ref{appendix:spectral} we provide a much more detailed account of the spectral representation in that case, including explicit expressions for the harmonic functions. Moreover, in AdS$_3$ an additional parity-odd structure can appear in the spectral representation (see section \ref{subsec:fermion_spectral}), but this does not affect the general arguments of this section.

Using this representation, the two-point function gets encoded in the coefficient function $\mathscr{B}(\nu)$ (we leave implicit that it is a matrix in the adjoint indices of $G$). This function is the limit to the real axis of a meromorphic function, whose poles encode the scaling dimensions of spin 1 operators appearing in the BOE of the current. In \cite{Castellani:2026wwh}, a simple contour argument was used to show that the function $\mathscr{B}(\nu)$ also encodes whether the symmetry associated to $J_\mu$ is spontaneously broken, i.e.~whether a tilt operator appears in the BOE. In particular it was found that
\begin{equation}\label{eq:CtB}
C_t = -\frac{\Gamma(d+1)}
{\pi^{d/2}\Gamma\!\left(\frac{d}{2}\right)}
\mathscr{B}\!\left(i\left(\tfrac{d}{2}-1\right)\right)~,
\end{equation}
implying that for a symmetry to be unbroken, the corresponding $\mathscr{B}(\nu)$ needs to have a zero at $i\left(\tfrac{d}{2}-1\right)$. In the later sections we apply extensively this formula to compute the Zamolodchikov metric and determine the pattern of symmetry breaking in QED$_3$.

The relation \eqref{eq:CtB} has a simple manifestation in the theory in which the symmetry is weakly gauged: thanks to the nice properties of the spectral representation under convolution, one can easily resum the corrections to the gauge field propagator due to the interaction with the QFT with symmetry $J_\mu$. In particular the spectral representation of the transverse part of the gauge field propagator changes as \cite{Ankur:2023lum, Ankur:2026ylr}
\begin{equation}
\frac{e^2}{\nu^2 + (\frac{d}{2}-1)^2} \longrightarrow \frac{e^2}{\nu^2 + (\frac{d}{2}-1)^2 - e^2 \mathscr{B}(\nu)}~,
\end{equation}
where $e^2$ denotes the gauge coupling. The tree-level pole at $\nu = \pm i(\tfrac{d}{2}-1)$ associated to a massless gauge field is then shifted precisely when $\mathscr{B}(i(\tfrac{d}{2}-1)) \neq 0$. In this case there is a Higgs mechanism and the gauge field gets a mass-squared $M^2_\gamma$, that using \eqref{eq:CtB} is proportional to $e^2 C_t$ with a positive coefficient, ensuring $M^2_\gamma \geq 0$.

While the final formula \eqref{eq:CtB} turns out to be valid also for $d=2$, which is the main interest of this paper, the contour argument used to derive it runs into some subtleties. They are due to the fact that the singularity associated to the tilt operator at $d=2$ hits the integration contour in the spectral representation. For this reason, we find it useful to provide an alternative derivation of \eqref{eq:CtB} that does not run into this subtlety (and it is actually the easiest) when $d=2$. It can be found in section \ref{appendix:spectral_SSB} of the appendix \ref{appendix:spectral}.

\subsection{Match with the Metric of the Goldstone Bosons}

As discussed above, when the energy scale set by the SSB vev is much larger than the AdS scale, we expect to have a good description in terms of an effective field theory (EFT) of massless scalars in the bulk, i.e.~the Goldstone bosons. The target space of the scalar fields, controlling the kinetic term in the EFT, has the same coset geometry as the conformal manifold, computed by the 2-point function of the tilt, possibly up to a constant rescaling. In this section we fix this constant. 

To this end, take a sigma model in AdS$_{d+1}$ described by thesì Lagrangian $\mathcal{L}=\frac{1}{2}G_{ab}(\phi) \partial_\mu\phi^a\partial^\mu\phi^b$, which is invariant under $\delta \phi^a = \epsilon K^a(\phi)$, where $K$ is a Killing vector of the target space of the sigma model. For each Killing vector $K_A$ we have a conserved current $J^\mu_A = G_{ab}(\phi) K^a_A(\phi) \partial^\mu \phi^b$. In the Abelian case we normalize $K_A$ by requiring that the current assigns integer charges. In the non-Abelian case instead we require the algebra of Lie derivatives $[K_A,K_B]=f_{AB}^C K_C$ where $K_A=K_A^a \frac{\partial}{\partial \phi^a}$. This also fixes the normalization of $\phi^a$ and of the metric in the kinetic term.

We consider the Dirichlet boundary condition for the scalars $\phi^a\big|_{\partial}=\phi^a_0$ and expand in the bulk at leading order $\phi^a =\phi_0^a +\pi^a$, where $\pi^a$ is the field of the massless Goldstone boson. Expanding the currents gives $J_A^\mu = G_{ab}(\phi_0) K^a_A(\phi_0) \partial^\mu \pi^b + \mathcal{O}(\pi^2)$. Note that the leading order vanishes for generators of linearly realized symmetries. The $\pi^a$'s are massless scalars with propagator $\langle \pi^a \pi^b \rangle = G^{ab}(\phi_0) G_d(u)$. Using this, we compute the two-point function of the currents at leading order and get
\begin{equation}
    \langle J_A^\alpha(x_1) J_B^\beta(x_2) \rangle = G_{ab}(\phi_0) K_A^a(\phi_0) K_B^b(\phi_0) 
    \left(
    \nabla^\alpha_{x_1}\nabla^\beta_{x_2} G_{d}(u)
    - g^{\alpha\beta} \delta^{(d+1)}(x_1,x_2)
    \right) \, ,
\end{equation}
where we added a contact term to ensure conservation also at coincident points. This fixes the spectral representation to be the constant
\begin{equation}
    \mathscr{B}_{AB}(\nu) = - G_{ab}(\phi_0) K_A^a(\phi_0) K_B^b(\phi_0) \, . 
\end{equation}
Using \eqref{eq:CtB}, the normalization of the tilt two-point function, i.e.~the Zamolodchikov metric, is
\begin{equation}
C_{AB} = \frac{\Gamma(d+1)}
{\pi^{d/2}\Gamma\!\left(\frac{d}{2}\right)}
G_{ab}(\phi_0) K_A^a(\phi_0) K_B^b(\phi_0) ~.
\end{equation}
Starting from a reference value $\phi_0$ we can reach another equivalent one acting with the broken symmetries
\begin{equation}
    \phi_0^a \xrightarrow[]{K_A} \phi_0^a - \epsilon^A K_A^a(\phi_0)
    \qquad
    \Rightarrow
    \qquad
    d\phi_0^a = -d\epsilon^A K^a_A(\phi_0) \, ,
\end{equation}
and then we can recover the sigma model metric by
\begin{equation}
\begin{split}
    C_{AB} d\epsilon^A d\epsilon^B
    & =
    \frac{\Gamma(d+1)}{\pi^{d/2}\Gamma\!\left(\frac{d}{2}\right)} G_{ab}(\phi_0) K_A^a(\phi_0) K_B^b(\phi_0) d\epsilon^A d\epsilon^B
    \\
    \ &
    =
    \frac{\Gamma(d+1)}{\pi^{d/2}\Gamma\!\left(\frac{d}{2}\right)} G_{ab}(\phi_0)    
    d\phi_0^a  d\phi_0^b
    =
    \frac{\Gamma(d+1)}{\pi^{d/2}\Gamma\!\left(\frac{d}{2}\right)} ds^2 \, .
\end{split}
\end{equation}
In the case of our interest where $d=2$ we get
\begin{equation}\label{metricsigmavsZam}
ds^2 = \frac{\pi}{2} C_{AB} d\epsilon^A d\epsilon^B \,.     
\end{equation}

\section{Free Fermions in AdS\texorpdfstring{$_3$}{3}}
\label{sec:fermions_ads3}

In this section we discuss some facts about free fermions in AdS$_3$. The Euclidean action for $N_f$ free (complex two-component) Dirac fermions in AdS$_3$ is
\begin{equation}\label{action_freefermions}
S_{\rm f} = -\int d^3x \sqrt{g} \, \overline\Psi_I \left(\frac{\Gamma^\mu}{2}(\overrightarrow{\nabla}_\mu-\overleftarrow{\nabla}_\mu) {\delta^I}_J + {M^I}_{J}\right)\Psi^J \,,  
\end{equation}
where $g$ is the determinant of the AdS$_3$ metric, $I=1,\dots,N_f$ is a flavor index, and $\nabla_\mu$ denotes the curved-space covariant derivative acting as
\begin{equation}\label{covariantderivativefermions}
    \begin{split}
    \overrightarrow{\nabla}_\mu \Psi^I &= \partial_\mu \Psi^I + \frac{\omega_\mu^{mn}}{8} [\gamma_m,\gamma_n] \Psi^I    \,, \\
    \overline\Psi_I \overleftarrow{\nabla}_\mu &= \partial_\mu \overline\Psi_I - \overline\Psi_I \frac{\omega_\mu^{mn}}{8} [\gamma_m,\gamma_n]   \,,
    \end{split}
\end{equation}
where in Poincaré coordinates the spin connection $\omega_\mu^{mn}$ is given by
\begin{equation}
\omega_\mu^{mn} = \frac{1}{z} \left( \delta^m_\mu \delta^n_z - \delta^m_z \delta^n_\mu \right) \,.    
\end{equation}
The curved-space and the flat-space gamma matrices are $\Gamma^\mu$ and $\gamma^m$, respectively, and they are related by the inverse vielbein as $\Gamma^\mu = e^\mu_m \gamma^m=z\gamma^m \delta^\mu_m$.
When needed, we will take the following representation for the flat-space gamma matrices,
\begin{equation}\label{gamma_conventions}
\gamma^m = (\sigma_x,\sigma_y,\sigma_z) = (\gamma^m)^\dagger \,.   
\end{equation}
We will always work in a basis where the Hermitian mass matrix ${M^I}_J$ is diagonal,
\begin{equation}
{M^I}_J = m^I \delta^I_J \,, \qquad m^I \in \mathbb{R} \,.
\end{equation}

\subsection{Boundary Conditions and Propagators}
\label{subsec:fermions_bc&prop}

A well-posed variational principle requires adding the following boundary term to the action,
\begin{equation}\label{action_boundary_fermions}
S_\partial = \frac{1}{2\varepsilon^2} \int_{z\,=\,\varepsilon} \!d^2\vec{x} \ \overline{\Psi}_I {B^I}_J \Psi^J \,,  
\end{equation}
at a radial cutoff $z=\varepsilon \ll 1$. Here, ${B^I}_J$ is a Hermitian flavor matrix that constitutes a free parameter of the boundary action. By varying the total action $S_{\rm f} + S_\partial$ we get the usual Dirac equation in the bulk and the boundary conditions
\begin{equation}\label{fermions_boundaryconditions}
\begin{split}
\Psi^I(\varepsilon,\vec{x}) &= {B^I}_J \gamma_z \Psi^J(\varepsilon,\vec{x})  \,, \\
\overline\Psi_I(\varepsilon,\vec{x}) &= - \overline{\Psi}_J(\varepsilon,\vec{x})\gamma_z {B^J}_I \,. \\ 
\end{split}
\end{equation}
Applying the boundary condition twice and using that $\gamma_z^2=1$, we get that $B$ must satisfy
\begin{equation}
{B^I}_K {B^K}_J = \delta^I_J \,,    
\end{equation}
namely its eigenvalues are $\pm 1$.

Let us first consider the case where $m^I \neq 0$. The bulk Dirac equation can be expanded for small $z$, resulting in the following near-boundary expansion of the bulk fields,
\begin{equation}
\begin{split}
\Psi^I(z,\vec{x}) &\underset{z\to 0}{\sim} z^{1+m^I} \psi^I_{+}(\vec{x}) + z^{1-m^I} \psi^I_{-}(\vec{x}) + \dots \,, \\
\overline{\Psi}_I(z,\vec{x}) &\underset{z\to 0}{\sim} z^{1+m^I} \overline\psi_{+I}(\vec{x}) + z^{1-m^I} \overline\psi_{-I}(\vec{x}) + \dots \,,
\end{split}
\end{equation}
where $\psi_\pm^I(\vec{x})$ and $\overline\psi_{\pm I}(\vec{x})$ are boundary operators with scaling dimensions $1\pm m^I$ that satisfy $\psi_\pm^I=\mp \gamma_z \psi_\pm^I$ and $\overline\psi_{\pm I}=\pm \overline\psi_{\pm I} \gamma_z$. Requiring that the boundary conditions \eqref{fermions_boundaryconditions} preserve the AdS isometries implies that $[M,B]=0$ (see below), namely ${B^I}_J$ is also diagonal in the basis we are choosing, ${B^I}_J=b^I \delta^I_J$ with $b^I=\pm 1$. In this way, the resulting conditions on the boundary modes are
\begin{equation}\label{freefermions_bc}
\begin{split}
\psi_\pm^I(\vec{x}) &= b^I \gamma_z \psi_\pm^I(\vec{x}) \,, \\
\overline\psi_{\pm I}(\vec{x}) &= - \overline\psi_{\pm I}(\vec{x}) \gamma_z b^I  \,,
\end{split}
\end{equation}
which can be combined with the defining properties of the boundary operators to conclude that
\begin{equation}
(1\pm b^I)\psi_\pm^I(\vec{x}) =  0 \,, \qquad  (1\pm b^I)\overline\psi_{\pm I}(\vec{x}) =  0  \,.
\end{equation}
This implies that when $b^I=1$ or $b^I=-1$, the boundary conditions set $\psi^I_+=\overline{\psi}_{+I}=0$ or $\psi^I_-=\overline{\psi}_{-I}=0$, respectively. Thus, the boundary conditions do not mix boundary operators with different scaling dimensions,\footnote{One can show that this mixing instead generically happens when $[M,B] \neq 0$. Thus, in this case one is required to introduce an explicit dimensionful parameter in the boundary condition and the AdS isometries are broken.} and the AdS isometries are preserved.

Let us now consider the case where $m^I=0$. The near-boundary expansion of the bulk fields simplifies to
\begin{equation}\label{freefermions_nearboundary}
\begin{split}
\Psi^I(z,\vec{x}) &\underset{z\to 0}{\sim} z \, \psi^I(\vec{x}) \,, \\
\overline{\Psi}_I(z,\vec{x}) &\underset{z\to 0}{\sim} z \, \overline\psi_{I}(\vec{x}) \,,
\end{split}
\end{equation}
where $\psi^I(\vec{x})$ and $\overline\psi_I(\vec{x})$ are boundary operators with unit scaling dimension, satisfying the same constraint as in \eqref{freefermions_bc} for each choice of $b^I=\pm 1$.

To summarize, we have shown that each bulk Dirac fermion $\Psi^I$ (with the corresponding $\overline\Psi_I$) with mass $m^I \in \mathbb{R}$ and associated boundary condition $b^I=\pm 1$, gives rise to boundary operators $\psi^I(\vec{x})$ and $\overline\psi_I(\vec{x})$. These satisfy
\begin{equation}
\begin{split}
\psi^I(\vec{x}) &= b^I \gamma_z \psi^I(\vec{x}) \,, \\
\overline\psi_{I}(\vec{x}) &= - \overline\psi_{I}(\vec{x}) \gamma_z b^I  \,,
\end{split}
\end{equation}
and have scaling dimension
\begin{equation}
\Delta_I = 1 - b^I m^I \qquad (\text{no sum over }I) \,. 
\end{equation}
The unitarity bound requires $\Delta_I \geq 1/2$, implying that if $|m^I| > 1/2$ only the boundary condition $b^I=-\text{sign}(m^I)$ is unitary, whereas if $|m^I| \leq 1/2$ both choices $b^I=\pm 1$ are allowed.\footnote{The boundary conditions $b^I=\pm\text{sign}(m^I)$ are usually referred to as alternate and standard quantization, respectively, in the AdS/CFT literature.}

The fermion propagator is diagonal in the flavor basis we are choosing, and can be computed to be \cite{Kawano:1999au, Mueck:1998iz, Nishida:2018opl, Giombi:2021cnr}
\begin{align}\label{fermion_propagator}
\begin{split}
{S^I}_J(x_1,x_2)  & \equiv \braket{\Psi^I(x_1)\overline\Psi_J(x_2)} \\ & = 
\frac{1}{\sqrt{z_1z_2}} \left( \gamma_m (x_1-x_2)^m A_1^I(u) + b^I \gamma_z \gamma_m (\bar{x}_1-x_2)^m A_2^I(u)\right) \delta^I_J \,,
\end{split}
\end{align}
where $\bar{x} \equiv (-z,\vec{x})$ is the image of the point $x$ with respect to the boundary $z=0$, and
\begin{equation}\label{A1A2massivedef}
\begin{split}
    A^I_1(u) & =  
    - \frac{2^{\Delta_I-9/2}}{\pi u^{3/2}}
    \left(1+2(\Delta_I-1)\sqrt{\frac{u}{u+2}}\right) {\left(\sqrt{u}+\sqrt{u+2}\right)^{2-2\Delta_I}} \,,
    \\
    A^I_2(u) & =  
    - \frac{2^{\Delta_I-9/2}}{\pi(u+2)^{3/2}}
    \left(1+2(\Delta_I-1)\sqrt{\frac{u+2}{u}}\right) {\left(\sqrt{u}+\sqrt{u+2}\right)^{2-2\Delta_I}} \,. \\
\end{split}
\end{equation}
Notice that in the massless case $m^I = 0$, we have $\Delta_I=1$ and the functions above simplify as
\begin{equation}\label{massless_A(u)}
A_1^I(u) \xrightarrow{m^I=0} A(u) \,, \quad
A_2^I(u) \xrightarrow{m^I=0} A(u+2) \,, \qquad 
A(u) \equiv - \frac{1}{8\sqrt{2}\pi} \frac{1}{u^{3/2}} \,.
\end{equation}
One can easily check that these functions can be also written as
\begin{equation}\label{fermions-become-scalars}
\begin{split}
    A_1^{I}(u) & = \frac{1}{2}  \left(G'_{\Delta_I -\frac{1}{2}}(u) + G'_{\Delta_I +\frac{1}{2}}(u) \right) \,, \\
    A_2^{I}(u) & = \frac{1}{2} \left(G'_{\Delta_I-\frac{1}{2}}(u) -G'_{\Delta_I+\frac{1}{2}}(u) \right) \,,
\end{split}
\end{equation}
where $G_{\Delta}(u)$ is the propagator of a free complex scalar in AdS$_3$ with mass $m^2=\Delta(\Delta-2)$,
\begin{equation}\label{sc-prop}
    G_\Delta(u) = \frac{1}{2^{1+\Delta}\pi\,u^\Delta} \, {}_2F_1\left(\Delta,\Delta-\frac{1}{2},2\Delta-1,-\frac{2}{u}\right) =
    \frac{2^{\Delta-3}{\left(\sqrt{u}+\sqrt{u+2}\right)^{2-2\Delta}}}{\pi\sqrt{u(u+2)}}
    \,,
\end{equation}
and the prime superscript denotes the derivative with respect to $u$.

\subsection{Free Energy Density}
\label{subsec:fermions_freeenergy}
We have seen that there are several possible distinct boundary conditions for the Dirac fermions, parametrized by the matrix $B$. In order to better characterize and distinguish them, a natural quantity to consider is the AdS free energy. This quantity has been conjectured in \cite{Bason:2025sxb} to be monotonic along boundary RG flows for a given fixed bulk theory, inspired by the analogous statements for boundary CFTs \cite{Gaiotto:2014gha, Giombi:2020rmc, Giombi:2025pxx} and by the role of this quantity in supersymmetric examples \cite{Bason:2025zpy}. Recall that different boundary conditions can be thought of as different (possibly metastable) ground states. This monotonicity statement relates the concept of boundary RG stability to the minimization of the free energy density by the most stable state.

The free energy $\mathcal{F} = -\log Z$ of $N_f$ free Dirac fermions in AdS$_3$ is given by \cite{Giombi:2021cnr} 
\begin{align}
\begin{split}\label{free_energy_free_fermions}
\mathcal{F}_{\rm free \, fermions} & = \mathrm{Vol}(\mathrm{AdS}_3)\sum_{I=1}^{N_f} \frac{(\Delta_I-1)\left(4(\Delta_I-1)^2-3\right)}{24\pi} \\ & = \mathrm{Vol}(\mathrm{AdS}_3)\sum_{I=1}^{N_f} \frac{b^I m^I\left(3-4(m^I)^2\right)}{24\pi} \,.
\end{split}
\end{align}
The free energy has a volume IR divergence, that  can be regulated e.g.~with a radius cutoff \cite{Graham:1999jg} or with dimreg \cite{Diaz:2007an, Giombi:2020rmc}. In the present case of odd-dimensional AdS space, the result has a logarithmic IR divergence, and the physical answer is the coefficient of this logarithm. Moreover, this coefficient has UV divergences. The answer given here is obtained using dimreg to regulate the UV divergences. When we use the free energy to compare different boundary conditions, as long as the same UV regulator is used for all of them, the dependence on the UV regulators cancels in the difference \cite{Bason:2025sxb}. 

Let us comment on the answer \eqref{free_energy_free_fermions}. We have already seen that if $|m^I|>1/2$ only the boundary condition $b^I=-\text{sign}(m^I)$ is unitary. By contrast, if $|m^I|\leq 1/2$ both boundary conditions are allowed. However, we easily see that the free energy is minimized when $b^I=-\text{sign}(m^I)$, namely when all fermions satisfy the standard quantization for any $m^I \neq 0$. Notice that in the flat space limit $L\rightarrow\infty$ we have $|m^I| \gg 1$ and $b^I=-\text{sign}(m^I)$, so that
\begin{equation}
    \mathfrak{f}_{\rm free \, fermions} 
    \equiv \frac{\mathcal{F}_{\rm free \, fermions}}{\mathrm{Vol}(\mathrm{AdS}_3)}  \xrightarrow[]{L\rightarrow\infty} \frac{1}{6\pi}\sum_{I=1}^{N_f} |m^I|^3 \,, 
\end{equation}
which is the well-known flat space result.\footnote{This is the regularized value of the integral
\begin{equation}
   -\int \!\frac{d^3p}{(2\pi)^3} \Tr_{\rm flavor, \,spin} \log \left( i \slashed{p} + M \right) \,.
\end{equation}
}

\subsection{Global Symmetries and Tilt Operators for Massless Fermions}
\label{subsec:fermions_globalsymm}

Let us now discuss the global symmetries in the massless case, where all $m^I=0$. The theory of $N_f$ free Dirac fermions has a $U(N_f)$ continuous global symmetry\footnote{The global symmetry of $N_f$ free fermions is actually $O(2N_f)$, as they can be written in terms of $2N_f$ Majorana components. Since we will be interested in gauging the diagonal $U(1)$ subgroup under which all fermions carry the same (unit) charge, we only discuss the $U(N_f)$ part of the global symmetry.}  acting as
\begin{equation}
    \Psi^I \to {(e^{i\Lambda_a T^a})^I}_J \Psi^J \ ,
\end{equation}
where $\Lambda_a \in \mathbb{R}$ is a real parameter and we normalize the $U(N_f)$ Hermitian generators $T^a$, with $a=1,\dots,N_f^2$, as $\Tr (T^a T^b) = \frac{1}{2} \delta^{ab}$. The corresponding Noether currents are
\begin{equation}\label{free_fermions_current}
    J_\mu^a = i \overline{\Psi}_I \Gamma_\mu {(T^a)^I}_J \Psi^J \ .
\end{equation}
In the massless case, we can use permutations in $U(N_f)$ to order the eigenvalues of $B$ such that, without loss of generality,
\begin{equation}\label{B_massless}
    {B^I}_J = \text{diag}(1,\dots,1,-1,\dots,-1) \,,
\end{equation}
where the $\pm 1$ entry is repeated $N_\pm$ times, with $N_++N_-=N_f$. Clearly, this is just a choice of basis, and given a representative $B_0$ as in \eqref{B_massless} we can generate all choices of $B$ that belong to the same $SU(N_f)$ orbit (and thus describe the same physics) via conjugation with $SU(N_f) \subset U(N_f)$ elements $U$ as
\begin{equation}\label{B-orbit}
B = U^\dagger B_0 U \,.    
\end{equation}
Notice that $\Tr B$ and $\det B$ do not depend on the choice of representative, but only on the orbit.

The boundary condition corresponding to a given orbit breaks \textit{spontaneously} the $U(N_f)$ symmetry as\footnote{As explained in section \ref{sec:SSBinAdS}, we refer to this symmetry breaking as spontaneous because the bulk theory is invariant under $U(N_f)$ and the symmetry breaking is only due to the boundary condition.} (up to discrete factors)
\begin{equation}\label{B_induced_SSB}
U(N_f) \quad \longrightarrow \quad SU(N_+) \times SU(N_-) \times U(1)_f \times U(1)_g \,,  
\end{equation}
where we chose the representative of each family as in \eqref{B_massless}. This can be seen explicitly by computing the one-point function of the fermion bilinear \cite{Allen:1986qj}
\begin{equation}
\left\langle \overline{\Psi}_I \Psi^J \right\rangle
= -\frac{1}{8\pi}\,{B_I}^J \,,
\end{equation}
that can be obtained by the regularized coincident points limit of the fermion propagator.

The unbroken group is the subgroup generated by the $T^a$ that commute with $B$,\footnote{If $N_+ N_- = 0$, namely if ${B^I}_J = \pm \delta^I_J$, the full $U(N_f)$ global symmetry is preserved. This is consistent with the symmetry breaking pattern, as in that limit $U(1)_f$ trivializes (as it can be seen from the explicit form of its generator below), as well as one of the two $SU$ factors. On the right-hand side we are left with $SU(N_f) \times U(1)_g \sim U(N_f)$.}
\begin{equation}
[T^a_{\rm unbroken},B] = 0 \,.    
\end{equation}
Using the boundary conditions it is easy to show that the following boundary operators vanish,
\begin{equation}\label{vanish_unbroken_tilt}
\overline{\psi}_I \gamma_z {(T^a_{\rm unbroken})^I}_J\psi^J = 0 \,, \qquad \overline{\psi}_I {(T^a_{\rm unbroken})^I}_J \psi^J = 0 \,,    
\end{equation}
for all unbroken generators.
In particular, we have $N_+^2+N_-^2$ unbroken generators, which are as follows.
\begin{itemize}
\item The $U(1)_g$ factor is the diagonal $U(1) \subset U(N_f)$ (it is gauged in QED$_3$), generated by
\begin{equation}\label{generator_unbroken_gauge}
{(T_g)^I}_J=\frac{1}{\sqrt{2N_f}}{\delta^I}_J \,.
\end{equation}
Notice that this diagonal $U(1)_g$ is always unbroken, for any choice of boundary conditions.

\item The $U(1)_f$ factor is generated by
\begin{equation}\label{generator_unbroken_u(1)}
{(T_f)^I}_J= \sqrt{\frac{N_f}{8N_+N_-}}\left(
{B^I}_J - \frac{N_+ -N_-}{N_f}{\delta^I}_J\right) \,,    
\end{equation}
namely its generator is $B$ with its trace removed, suitably normalized.

\item The $SU(N_+)$ and $SU(N_-)$ factors are generated by
\begin{equation}\label{generator_unbroken_su}
{(T^a_+)^I}_J =  \begin{pmatrix}
        t^a_+ & 0 \\
        0 & 0 \\
    \end{pmatrix} \,, \qquad 
{(T^a_-)^I}_J =  \begin{pmatrix}
        0 & 0 \\
        0 & t^a_- \\
    \end{pmatrix} \,,
\end{equation}
where $a=1,\dots,N_{\pm}^2-1$, respectively, and $t^a_\pm$ are the conventionally normalized Hermitian generators of $SU(N_\pm)$.
\end{itemize}
By contrast, the number of broken generators is $2N_+N_-$. As explained in section \ref{sec:SSBinAdS}, their associated Noether currents give rise to the boundary tilt operators $t^a(\vec{x})$ with protected scaling dimension $\Delta_t=2$
\begin{equation}\label{tilt_fromcurrent}
J_z^a(z,\vec{x}) \underset{z\to 0}{\sim} z \, t^a(\vec{x}) \,.  
\end{equation}

Using the relation between bulk and boundary fermions \eqref{freefermions_nearboundary} and the relation $\gamma_z=z\,\Gamma_z$, we get
\begin{equation}\label{tilt_definition}
    t^a = i \overline{\psi}_I \gamma_z {(T^a)^I}_J \psi^J \,.
\end{equation}
Notice that the tilt operators vanish identically for the unbroken generators due to \eqref{vanish_unbroken_tilt}. Using the boundary conditions we can express the tilt operators as
\begin{equation}
     t^a  
     = i {(T^a)^I}_J {B^J}_K \overline{\psi}_I \psi^K 
      = -i {B^K}_I {(T^a)^I}_J \overline{\psi}_K  \psi^J \,,
 \end{equation}
which implies that
\begin{equation}
\{T^a_{\rm broken},B\} = 0 \,.
\end{equation}
This can be explicitly checked in our basis \eqref{B_massless} by using the fact that the broken generators can be written as Hermitian off-diagonal matrices, 
\begin{equation}
{(T^a_{\text{broken}})^I}_J =  \begin{pmatrix}
        0 & M^a \\
        (M^a)^\dagger & 0 \\
        \end{pmatrix} \,,
\end{equation}
where $M^a$ is an $N_+ \times N_-$ complex matrix, which depends on $2N_+N_-$ real parameters, matching the number of broken generators.
A convenient basis is described by using a notation where $a=(p,q)$ with $p=1,\dots,N_+$ and $q=1,\dots,N_-$, and introducing the matrices ${E_p}^{q}$ such that
\begin{equation}
{({E_p}^{q})^I}_J = \delta^I_{p} \delta^q_{J} \,.  
\end{equation}
We have two classes of broken generators, $N_+N_-$ of them are purely real,
\begin{equation}\label{generator_broken_real}
{(T_{\text{Re}})_p}^q = \frac{1}{2} \left( {E_p}^{N_++q} + {E_{N_++q}}^{p} \right) \,,     
\end{equation}
whereas $N_+N_-$ of them are purely imaginary,
\begin{equation}\label{generator_broken_imaginary}
{(T_{\text{Im}})_p}^q = -\frac{i}{2} \left( {E_p}^{N_++q} - {E_{N_++q}}^{p} \right) \,.  
\end{equation}
It is easy to show that these generators are traceless, Hermitian, and conventionally normalized. As a consistency check, notice that in the case of $U(2)$ broken to $U(1) \times U(1)$, namely when $N_+=N_-=1$ and $B=\sigma_z$, we get the usual generators of $U(2)$,
\begin{equation}
T_g = \frac{\mathds{1}_2}{2} \,, \qquad 
T_f = \frac{\sigma_z}{2} \,, \qquad
(T_{\text{Re}})_1^1 = \frac{\sigma_x}{2} \,, \qquad
(T_{\text{Im}})_1^1 = \frac{\sigma_y}{2} \,.
\end{equation}

\subsection{Charge Conjugation and Parity}
\label{subsec:fermions_candp}
Let us now discuss two global $\mathbb{Z}_2$ symmetries, charge conjugation and parity (or reflection).

Charge conjugation is a unitary internal symmetry of the massless bulk Lagrangian (we include a minimal coupling to a $U(1)$ gauge field $A_\mu$ under which all fermions carry unit charge, which will be relevant for QED) that acts as
\begin{equation}\label{charge-conj}
\Psi^I \to C \, \overline \Psi^t_I  \,, \qquad \overline\Psi_I \to -(\Psi^I)^t C^{-1} \,, \qquad A_\mu \to - A_\mu \,,
\end{equation}
where $t$ indicates the transposition of spinor indices and $C$ (with $C^{-1}=C^\dagger=-C$) is a matrix in spinor space satisfying $C^{-1} \gamma^m C = -(\gamma^m)^t$. (In our basis, we can choose $C=i\gamma^2$.) The spin-0 and spin-1 fermion bilinears transform as
\begin{equation}
\overline{\Psi}_I \Psi^J \to \overline{\Psi}_J \Psi^I \,, \qquad \overline{\Psi}_I \Gamma^\mu \Psi^J \to -\overline{\Psi}_J \Gamma^\mu \Psi^I \,. 
\end{equation}
Charge conjugation thus acts on the matrices $M$ and $B$ of bulk masses and boundary conditions (seen as spurions) by\footnote{This is consistent with applying charge conjugation to the boundary conditions \eqref{fermions_boundaryconditions}. These are invariant when $B=B^t$.}
\begin{equation}\label{charge-conj-MB}
M \to M^t \,, \qquad B \to B^t \,.    
\end{equation}
For any choice of $M$ and $B$ such that $[M,B]=0$, one can always combine charge conjugation with an $SU(N_f)$ transformation $U$ that acts on $M$ and $B$ as in \eqref{charge-conj-MB},\footnote{Let $V$ be the $SU(N_f)$ matrix that diagonalizes simultaneously $M$ and $B$, namely $M=V M_{\rm diag}V^\dagger$ and $B=V B_{\rm diag}V^\dagger$. Then we have $U^\dagger M U = M^t$ and $U^\dagger B U = B^t$, where $U=e^{i\theta} VV^t$ is an $SU(N_f)$ matrix (the overall phase is chosen such that $\det U=1$). We combine \eqref{charge-conj} with such $SU(N_f)$ rotation to get charge-conjugation invariant mass term and boundary conditions.} thus establishing that a suitable definition of charge conjugation is always preserved with any choice of $M$ and $B$. This is straightforward in our flavor basis where $M$ and $B$ are diagonal.

Parity is a unitary space-time symmetry of the massless bulk Lagrangian that reverses the sign of one of the space coordinates parallel to the boundary, say $x^1$, such that every operator $\mathcal{O}(z,x^1,x^2)$ is mapped by a parity transformation into $\mathcal{O}'(z,-x^1,x^2)$. Omitting the spacetime argument for brevity, we have the following action of parity on the fundamental fields,
\begin{equation}\label{parity}
\Psi^I \to \gamma^1 \, \Psi^I  \,, \qquad \overline\Psi_I \to -\overline\Psi_I \, \gamma^1 \,, \qquad A_{\mu=1} \to -A_{\mu=1} \,, \qquad A_{\mu=2,3} \to A_{\mu=2,3} \,,
\end{equation}
and on the fermion bilinears,
\begin{equation}
\overline{\Psi}_I \Psi^J \to - \overline{\Psi}_I \Psi^J \,, \qquad \overline{\Psi}_I \Gamma^{\mu=1} \Psi^J \to -\overline{\Psi}_I \Gamma^{\mu=1} \Psi^J \,, \qquad
\overline{\Psi}_I \Gamma^{\mu=2,3} \Psi^J \to \overline{\Psi}_I \Gamma^{\mu=2,3} \Psi^J \,.
\end{equation}
Parity thus acts on the matrices $M$ and $B$ of bulk masses and boundary conditions (seen as spurions) by
\begin{equation}\label{parity-MB}
M \to -M \,, \qquad B \to -B \,.    
\end{equation}
It follows that parity is a symmetry of the mass term and the boundary condition when it can be combined with an $SU(N_f)$ rotation that acts as in \eqref{parity-MB}. This requires non-zero eigenvalues of $M$ and $B$ to come in pairs with opposite signs,\footnote{This is because unitary transformations on $M$ and $B$ preserve their eigenvalues. Hence, $M$ and $B$ must have the same spectrum as $-M$ and $-B$, respectively.} where each pair of opposite mass eigenvalues $(m_I,-m_I)$ must be associated to opposite $B$ eigenvalues $(b_I,-b_I)$.  Indeed, if the corresponding $B$ eigenvalues were the same, we would have that $(m_I;b_I) \to (m_I;-b_I)$, which is not a symmetry. The diagonalized mass matrix must then be of the form
\begin{equation}\label{M-parity-invariant}
M =
\begin{cases}
\text{diag}(m_1,\dots,m_{N_f/2},-m_1,\dots,-m_{N_f/2})  \qquad &\text{if $N_f$ even} \,,  \\
\text{diag}(m_1,\dots,m_{r},-m_1,\dots,-m_{r},0)  \qquad &\text{if $N_f$ odd} \,.  \\
\end{cases}
\end{equation}
In particular, the singlet mass corresponding to $M=m \mathds{1}$ always breaks parity explicitly.
Concerning the boundary conditions, since $B$ is constrained to have eigenvalues $\pm 1$, the requirement above in the massless case is equivalent to
\begin{equation}\label{parity_invariant_bc}
    M=0 \,, \quad \Tr B = 0 \,, \quad N_f \text{ even} \,,
\end{equation}
which characterizes the full orbit of parity-invariant boundary conditions in the massless case.
In the presence of a nontrivial parity-invariant mass, the matrix of boundary conditions $B$ preserves parity if and only if $N_f$ is even and, in the basis where $M$ reads as in \eqref{M-parity-invariant}, $B$ can be rotated (using an element of the global symmetry that commutes with $M$) to
\begin{equation}
B = \text{diag}(b_1,\dots,b_{N_f/2},-b_1,\dots,-b_{N_f/2}) \,, \qquad b_{1,\dots,N_f/2}=\pm 1 \,.  
\end{equation}
Notice that, generically, this is a more stringent condition than only requiring $\Tr B=0$ (the only situation where these conditions are equivalent is when all $|m_I|$ are equal, which is always the case when $N_f=2$).
When $|m_I| > 1/2$, there is the further correlation that $b_I=-\text{sign}(m_I)$ for unitarity.

As is well-known, for free massless Dirac fermions there is a mixed 't Hooft anomaly between parity and the global $U(N_f)$ symmetry, with anomaly-inflow action
\begin{equation}
S_{\rm anomaly} = \frac{i}{8\pi} \int_{X_4} \mathrm{Tr}(\mathcal{F} \wedge \mathcal{F}) \,,    
\end{equation}
where $\mathcal{F}$ is the field strength of the background gauge field for the $U(N_f)$ global symmetry. Here we are considering the theory on a compact manifold $\mathcal{M}_3$ with $\partial X_4 = \mathcal{M}_3$. Specifying this anomaly to the diagonal $U(1)_g$ subgroup with background gauge field $\mathcal{A}_\mu = A_\mu \mathds{1}$ (the normalization is fixed such that $A_\mu$ couples to the conventionally normalized $U(1)_g$ current $\sqrt{2N_f} J^\mu_g = i\,\overline\Psi_I \Gamma^\mu \Psi^I$ under which $\Psi^I$ carries unit charge), we get\footnote{This result can also be interpreted as regularizing the theory in a $U(N_f)$-preserving and parity-breaking fashion, with a Chern-Simons term at level $1/2$ for each massless Dirac fermion.}
\begin{equation}
S_{\rm anomaly} = \frac{iN_f}{8\pi} \int_{X_4} F \wedge F \,,    
\end{equation}
where $F=dA$, implying that the anomaly trivializes when $N_f$ is even. Thus, we can gauge $U(1)_g$ and obtain QED$_3$ with parity as a global symmetry only when $N_f$ is even. This is the case we will focus on in section \ref{sec:qed_ads3}. 

\subsection{Flavor Current Two-point Function for Massless Fermions}
\label{subsec:fermion_bubble_real}
Using Wick contractions and the expression \eqref{fermion_propagator} for the fermion propagator in the massless case, the bulk two-point function of the $U(N_f)$ current \eqref{free_fermions_current} can be computed to be
\begin{equation}\label{bubble-fermions-0}
\begin{split}
N^{ab}_{\mu\nu}(x_1,x_2) &\equiv \langle J_\mu^a (x_1)  J_\nu^b (x_2)\rangle =
{(T^a)^I}_J {(T^b)^K}_L
\Tr \left(\Gamma_\mu {S^J}_K(x_1,x_2)\Gamma_\nu {S^L}_I(x_2,x_1)\right) \\
&= \Tr (T^a  T^b) A^2(u) \, U_{\mu\nu} + \Tr (T^a B T^b B) A^2(u+2) \, V_{\mu\nu} \\
&+ i\Tr (T^a T^b B + T^a B \, T^b) A(u)A(u+2) \, W_{\mu\nu} \,,
\end{split}
\end{equation}
where the trace is over flavor indices, $A(u)$ is given in \eqref{massless_A(u)}, and
\begin{equation}
\begin{split}
    U_{\mu\nu} &= \frac{e_\mu^m(x_1) e_\nu^n(x_2)}{z_1z_2}
    \Tr \left(\gamma_m 
    (\slashed{x_1}-\slashed{x_2})
    \gamma_n
    (\slashed{x_2}-\slashed{x_1}) \right) \,, \\
    V_{\mu\nu} &= \frac{e_\mu^m(x_1) e_\nu^n(x_2)}{z_1z_2}
    \Tr \left(\gamma_m\gamma_z (\slashed{\bar{x}_1}-\slashed{x_2})
    \gamma_n \gamma_z
    (\slashed{\bar{x}_2}-\slashed{x_1}) \right) \,, \\
    W_{\mu\nu} &= \frac{e_\mu^m(x_1) e_\nu^n(x_2)}{z_1z_2}
    \frac{1}{i} \Tr \left(\gamma_m \gamma_z (\slashed{\bar{x}_1}-\slashed{x_2}) \gamma_n (\slashed{x_2}-\slashed{x_1}) \right)
    \,, \\
\end{split}
\end{equation}
where the traces are over spinor indices. Using that $e_\mu^m(x)=z^{-1}\delta_\mu^m$ and the representation \eqref{gamma_conventions} for the flat-space gamma matrices, we get
\begin{equation}\label{UVWexpr}
\begin{split}
    U_{\mu\nu} &= 4 \left(
    -u\frac{\partial^2 u}{\partial x_1^\mu \partial x_2^\nu} + 
    \frac{\partial u}{\partial x_1^\mu}
    \frac{\partial u}{\partial x_2^\nu} 
    \right) \,, \\
   V_{\mu\nu} &=  4\left(
    -(u+2)\frac{\partial^2 u}{\partial x_1^\mu \partial x_2^\nu} +
    \frac{\partial u}{\partial x_1^\mu}
    \frac{\partial u}{\partial x_2^\nu} 
    \right) \,, \\
   W_{\mu\nu} &= -4 \,{\varepsilon_\mu}^{\sigma\rho}(x_1) \frac{\partial u}{\partial x_1^\rho}
    \frac{\partial^2 u}{\partial x_1^\sigma \partial x_2^\nu} \,,
\end{split}
\end{equation}
where $\varepsilon^{\mu\nu\rho}(x)$ is the Levi-Civita tensor in AdS$_3$.

The expression for the current two-point function can be conveniently written in terms of three scalar functions $N^{ab}_{i}(u)$ with $i=0,1,2$, as (see appendix \ref{app:spin1_correlators} for details)
\begin{equation}\label{two-point-fermions-final}
    N^{ab}_{\mu\nu}(x_1,x_2)=
    - \frac{\partial^2 u}{\partial x_1^\mu \partial x_2^\nu} N^{ab}_0(u) +
    \frac{\partial u}{\partial x_1^\mu}
    \frac{\partial u}{\partial x_2^\nu} N^{ab}_1(u) 
    +\varepsilon_\mu^{\ \sigma\rho}(x_1) \frac{\partial^2 u}{\partial x_1^\sigma \partial x_2^\nu} \frac{\partial u}{\partial x_1^\rho} N^{ab}_2(u)
    \,.
\end{equation}
From the computation of $N^{ab}_{\mu\nu}(x_1,x_2)$ above we can use the results in appendix \ref{app:spin1_correlators} to extract $N^{ab}_{i}(u)$ as
\begin{equation}
\begin{split}
    N^{ab}_0(u) &= 4 \left( \Tr (T^a T^b) u A^2(u) + \Tr (T^a B T^b B) (u+2) A^2(u+2) \right) \,, \\
    N^{ab}_1(u) &= 4 \left( \Tr (T^a T^b) A^2(u) + \Tr (T^a B T^b B) A^2(u+2) \right) \,, \\
    N^{ab}_2(u) &= - 4i \Tr (T^a T^b B + T^a B \, T^b) A(u)A(u+2) \,.
\end{split}
\end{equation}
Let us now specify the result above to the cases where the boundary conditions, encoded in $B$ as in \eqref{B_massless}, preserve or break the symmetries generated by $T^{a,b}$. If at least one of the two generators $T^a$ or $T^b$ is broken by $B$, namely $\{T^a,B\}=0$ or $\{T^b,B\}=0$, we have
\begin{equation}\label{B-psi-broken}
\begin{split}
    N^{ab}_0(u)\big|_{\rm broken} & =     
    \frac{1}{64\pi^2} \left(\frac{1}{u^2} - \frac{1}{(u+2)^2}\right) \delta^{ab} \,,
    \\
    N^{ab}_1(u)\big|_{\rm broken} & = 
    \frac{1}{64\pi^2} \left(\frac{1}{u^3} - \frac{1}{(u+2)^3}\right) \delta^{ab} \,,
    \\
    N^{ab}_2(u)\big|_{\rm broken} & = 0 \,. \\
\end{split}
\end{equation}
Instead, if both generators $T^a$ and $T^b$ are unbroken by $B$, namely $[T^a,B]=[T^b,B]=0$, we have
\begin{equation}\label{B-psi-unbroken}
\begin{split}
    N^{ab}_0(u)\big|_{\rm unbroken} & = 
    \frac{1}{64\pi^2} \left(\frac{1}{u^2} + \frac{1}{(u+2)^2}\right) \delta^{ab} \,,
    \\
    N^{ab}_1(u)\big|_{\rm unbroken} & = 
    \frac{1}{64\pi^2} \left(\frac{1}{u^3} + \frac{1}{(u+2)^3}\right) \delta^{ab} \,,
    \\
    N^{ab}_2(u)\big|_{\rm unbroken} &  = -
    \frac{i}{16\pi^2}
     \frac{1}{(u(u+2))^{3/2}} \Tr (B \, T^a T^b)
    \,. \\
\end{split}
\end{equation}
Let us compute the group-theoretical factor $\Tr(B \, T^a T^b)$, which is symmetric in $a$ and $b$, for each possible combination of unbroken generators. The non-vanishing ones are
\begin{equation}\label{ferm-tr-N-generic}
\begin{split}
&\Tr(B\,T_g T_g) = - \Tr(B\,T_f T_f) =  \frac{\Tr B}{2N_f}\,, \qquad \Tr(B\,T_g T_f) = \frac{\sqrt{N_f^2-(\Tr B)^2}}{2N_f} \,,  \\
&\Tr(B\,T^a_+ T^b_+) = -\Tr(B\,T^a_- T^b_-) = \frac{\delta^{ab}}{2} \,.
\end{split}
\end{equation}
It is straightforward to check that the current two-point function is divergenceless,
\begin{equation}
\nabla^\mu_{x_1} \braket{J^a_\mu(x_1) J^b_\nu(x_2)} = 0 \,.   
\end{equation}

\subsubsection{Tilt Two-point Function for Massless Fermions}
Recall from \eqref{tilt_definition} that the boundary tilt operator associated to broken generators is
\begin{equation}
    t^a = i \overline{\psi}_I \gamma_z {(T^a)^I}_J \psi^J \,.
\end{equation}
The boundary two-point function of the tilt operator can be extracted from the near-boundary expansion of the two-point function of broken currents as
\begin{equation}\label{tilt_general2point}
    \langle t^{a}(\vec{x}_1) t^{b}(\vec{x}_2) \rangle = \lim_{z_1,z_2\to 0} \frac{1}{z_1z_2} \langle J_z^a(z_1,\vec{x}_1) J_z^b (z_2,\vec{x}_2)\rangle \,.
\end{equation}
Using \eqref{UVWexpr}, \eqref{matrix-onesecondder}, and \eqref{matrix-twofirstder}, we have
\begin{equation}\label{UVWatboundary}
U_{zz}\xrightarrow{z_1,z_2 \rightarrow 0} \frac{2 \vec{x}_{12}^{\,2}}{(z_1 z_2)^2} \,, \qquad V_{zz} \xrightarrow{z_1,z_2 \rightarrow 0} -\frac{2 \vec{x}_{12}^{\,2}}{(z_1 z_2)^2}  \,, \qquad
W_{zz}(z_1=z_2=0) = 0   \,,  
\end{equation}
while from \eqref{massless_A(u)} we have
\begin{equation}
    A(u),A(u+2) \xrightarrow{z_1,z_2 \rightarrow 0}  -\frac{1}{4\pi} \left(\frac{z_1z_2}{{\vec{x}_{12}^{\,2}}}\right)^{\! 3/2} \,.
\end{equation}
These imply that
\begin{equation}\label{tilt-psi}
\langle t^{a}(\vec{x}_1) t^{b}(\vec{x}_2) \rangle  = \frac{C_t^{ab}}{(\vec{x}_{12}^{\,2})^{2}}  \,, \qquad C_t^{ab} = \frac{\delta^{ab}}{8\pi^2} \,.
\end{equation}
Notice that the coefficient is positive as required by unitarity.

We can also write the generic form of the tilt two-point function without referring to an explicit choice of $B$ in a given $SU(N_f)$ orbit (which in turn corresponds to an explicit basis for broken and unbroken generators). Using \eqref{bubble-fermions-0} and \eqref{UVWatboundary} we get
\begin{equation}\label{free-fermions-genericB-tilt}
C_t^{ab}  
= 
\frac{1}{8\pi^2} 
\Tr\left( T^a T^b-T^aBT^b B \right) \,.
\end{equation}
It is instructive to specify this formula to two interesting cases as follows.

\begin{itemize}
    \item If the boundary condition preserves the $SU(N_f)$ symmetry, then $B=\pm \mathds{1}$ (where the two different possibilities belong to distinct $SU(N_f)$ orbits, but are related by the spontaneously broken parity symmetry). In this case, we clearly have
    \begin{equation}
    \langle t^{a}(\vec{x}_1) t^{b}(\vec{x}_2) \rangle \big|_{B=\pm\mathds{1}} = 0 \,,    
    \end{equation}
    as there is no spontaneously broken continuous symmetry.
    \item If the boundary condition preserves the parity symmetry, then $B$ is traceless and can be expanded in the basis of $SU(N_f)$ generators $T^a$ as (denoting with $d^{abc}$ and $f^{abc}$ the totally symmetric and antisymmetric constants of the algebra, respectively)
    \begin{equation}\label{B-parametrization}
    B = \sqrt{2N_f} \, n^a T^a \,, \qquad n^an^a=1 \,, \ d^{abc}n_a n_b=0 \,,
    \end{equation}
    where the two constraints on $n^a$ follow from imposing $B^2=\mathds{1}$.\footnote{Obviously this matrix can always be diagonalized and put in the form \eqref{B_massless} with $N_+=N_-=N_f/2$.} We then have
    \begin{align}
    \begin{split}
    \langle t^{a}(&\vec{x}_1) t^{b}(\vec{x}_2) \rangle\big|_{\Tr B=0}   = 
    \frac{C_t^{ab}}{(\vec{x}_{12}^{\,2})^{2}} ~,\\
    C_t^{ab} & = \frac{1}{8\pi^2}\left(
    \frac{1}{2}\left( \delta^{ab} - n^a n^b \right) +
    \frac{N_f}{4} \left( f^{ace} f^{bde} - d^{ace}d^{bde} \right) n_c n_d
    \right) \\
    & = \frac{N_f}{16\pi^2} f^{ace} f^{bde} n_c n_d \,,
    \end{split}
    \end{align}
    where in the last step we used that $2(\delta^{ab}-n^an^b) = N_f(f^{ace} f^{bde} + d^{ace}d^{bde})n_cn_d$.\footnote{This relation follows from the identity $\Tr(\{B,H\}^2-[B,H]^2)=4\Tr(H^2)$, which holds for any $H=h^a T^a$.}
    As explained in section \ref{sec:SSBinAdS}, $C_t^{ab}$ is the metric on the conformal manifold of SSB boundary conditions, which can be thought of equivalently (up to an overall constant, see \eqref{metricsigmavsZam}) as the metric on the space of SSB vacua, in units of the AdS radius $L$. In particular, this gives the standard homogeneous metric on the complex Grassmannian
    \begin{equation}
    \text{Gr}\left( \frac{N_f}{2},N_f\right) = \frac{U(N_f)}{U(N_f/2)\times U(N_f/2)} = \frac{SU(N_f)}{SU(N_f/2)\times SU(N_f/2)\times U(1)_f} \,,  
    \end{equation}
    associated to the SSB pattern in \eqref{B_induced_SSB} in the case $\Tr B=0$, i.e.~$N_+=N_-=N_f/2$.
    
    In the special case $N_f=2$, we have that $T^a=\sigma^a/2$, $d^{abc} = 0$, and $f^{abc}=\varepsilon^{abc}$. This means that
    \begin{equation}
    B = n^a \sigma^a \,, \qquad n^an^a=1 \,,    
    \end{equation}
    and
    \begin{equation}
    \langle t^{a}(\vec{x}_1) t^{b}(\vec{x}_2) \rangle\big|_{\Tr B=0}^{N_f=2}  
    = 
    \frac{1}{(\vec{x}_{12}^{\,2})^{2}}
    \frac{1}{8\pi^2}\left( \delta^{ab} - n^a n^b \right)  \,.
    \end{equation}
    This gives the metric on Gr$(1,2) \simeq S^2$, associated to the SSB pattern $SU(2)_f \to U(1)_f$.
    We will discuss how the metric on the moduli space of vacua of the full interacting theory is modified in section \ref{subsec:free_energy_total_massless}.
\end{itemize}

\subsection{Spectral Representation of the Flavor Current Two-point Function}
\label{subsec:fermion_spectral}

We now compute the spectral representation of the current two-point function. Following the discussion in section \ref{subsec:CtCurrent}, we then use it to re-obtain the two-point function coefficient $C_t$ for the broken currents, reproducing the result of the previous section. Besides checking this free theory result, the spectral representation will be especially useful for the calculations in the interacting theory, as we will see in section \ref{sec:qed_ads3}. Compared to the general discussion in section \ref{subsec:CtCurrent}, here we will also need to include an additional parity-odd structure, that is special to $d+1=3$. We refer the reader to appendix \ref{appendix:spectral} for technical details about the spectral representation for vector operators in AdS$_3$. We then have
\begin{equation}\label{two-point-spectral-conservedcurrent}
\braket{J_\alpha(x_1) J_\beta(x_2)} =  \int_{-\infty}^{+\infty} \! d\nu  \left( \mathscr{B}(\nu) (\Omega_\nu^{(1)})_{\alpha\beta}(x_1,x_2) + \mathscr{B}_{\rm odd}(\nu) (\Omega_\nu^{(1,o)})_{\alpha\beta}(x_1,x_2)  \right) \,,
\end{equation}
where $(\Omega_\nu^{(1)})_{\alpha\beta}$ and $(\Omega_\nu^{(1,o)})_{\alpha\beta}$ are the parity-even and parity-odd spin-1 harmonics, respectively, satisfying $\nabla^\alpha (\Omega_\nu^{(1)})_{\alpha\beta}=\nabla^\alpha (\Omega_\nu^{(1,o)})_{\alpha\beta}=0$. 

In appendix \ref{appendix:spectral_spin1} we explain how to compute the functions $\mathscr{B}(\nu)$ and $\mathscr{B}_{\rm odd}(\nu)$ from the knowledge of the scalar functions $N_{i}(u)$ that encode the current two-point function in position space as in \eqref{two-point-fermions-final}. First, one determines an auxiliary function $n(\sigma)$, where $\sinh\sigma=\sqrt{u(u+2)}$, by solving a first-order differential equation which depends on $N_i(u)$. Then, one integrates $n(|\sigma|)$ over $\sigma$ with a specific $\nu$-dependent measure to determine $\mathscr{B}(\nu)$ (and analogously for $\mathscr{B}_{\rm odd}(\nu)$). We now apply this procedure to both broken and unbroken currents in the massless case.

\subsubsection{Massless Case, Broken Currents}
When at least one of the currents in the two-point function is associated to a generator broken by the matrix $B$ of boundary conditions, the scalar functions $N^{ab}_i(u)$ are given in \eqref{B-psi-broken}. To compute the spectral representation, we first solve the differential equation \eqref{sol-even-sigma} to get the auxiliary function
\begin{equation}
    n^{ab}(\sigma) 
    = -\frac{\delta^{ab}}{64\pi^2}
    \frac{\cosh \sigma}{\sinh^2\sigma}
    \,.
\end{equation}
Then, we extract the parity-even spectral representation $\mathscr{B}^{ab}(\nu)$ from \eqref{even-spectral-finalformula} as
\begin{equation}\label{spectral_massless_broken_even}
\mathscr{B}^{ab}(\nu) = 2\pi i \nu \int_{-\infty}^{+\infty} \!\! 
    d\sigma \, e^{-i\nu\sigma} \sinh\sigma \, n^{ab}(|\sigma|) =
    - \frac{\nu}{32} 
    \coth\left(\frac{\pi\nu}{2}\right) \delta^{ab}  \,. 
\end{equation}
Instead, the parity-odd spectral representation vanishes for broken currents, $\mathscr{B}^{ab}_{\rm odd}=0$. As a consistency check, using \eqref{eq:CtB} we obtain
\begin{equation}
C_t^{ab} = -\frac{2}{\pi} \mathscr{B}^{ab}(0) = \frac{\delta^{ab}}{8\pi^2} \,,    
\end{equation}
which matches \eqref{tilt-psi}.

\subsubsection{Massless Case, Unbroken Currents}
When both currents in the two-point function are unbroken by $B$, the scalar functions $N_i^{ab}(u)$ are given in \eqref{B-psi-unbroken}. For the parity-even part, we solve the differential equation \eqref{sol-even-sigma} to get the auxiliary function
\begin{equation}
    n^{ab}(\sigma) = -\frac{\delta^{ab}}{64\pi^2}
    \frac{1}{\sinh^2(\sigma)}
    \,.
\end{equation}
Then, we extract the parity-even spectral representation $\mathscr{B}^{ab}(\nu)$ from \eqref{even-spectral-finalformula} as
\begin{equation}\label{spectral_massless_unbroken_even}
\mathscr{B}^{ab}(\nu) = 2\pi i \nu \int_{-\infty}^{+\infty} \!\! 
    d\sigma \, e^{-i\nu\sigma} \sinh\sigma \, n^{ab}(|\sigma|) =
    - \frac{\nu}{32} 
    \tanh\left(\frac{\pi\nu}{2}\right) \delta^{ab}  \,. 
\end{equation}
Notice that $\mathscr{B}^{ab}(0)=0$, consistently with the fact that the associated currents are unbroken. For the parity-odd part, we solve the differential equation \eqref{diff-eq-odd-sigma} to get the auxiliary function
\begin{equation}
    n^{ab}_{\rm odd}(\sigma) = \frac{ie^{-\sigma}}{16\pi^2 \sinh\sigma} \Tr (T^a T^b B)  \,.
\end{equation}
Then, we extract the parity-odd spectral representation $\mathscr{B}^{ab}_{\rm odd}(\nu)$ from \eqref{odd-spectral-finalformula} as
\begin{equation}\label{spectral_massless_unbroken_odd}
    \mathscr{B}^{ab}_{\rm odd}(\nu) = \frac{2\pi i}{\nu} \int_{-\infty}^{+\infty} \!\! 
    d\sigma \, e^{-i\nu\sigma} \sinh\sigma \, n^{ab}_{\rm odd}(|\sigma|) = 
    \frac{i}{4\pi} \Tr (T^a T^b B) \frac{1}{1+\nu^2} \,.
\end{equation}
We computed the group-theoretical factor for all possible combinations of unbroken generators in \eqref{ferm-tr-N-generic}.

For future use, we write down the spectral representation of the current two-point functions for the unbroken $U(1)_g$ and $U(1)_f$ subgroups, with associated currents $J^g_\alpha(x)$ and $J^f_\alpha(x)$, and generators as in \eqref{generator_unbroken_gauge} and \eqref{generator_unbroken_u(1)}, respectively. Omitting the spacetime dependence for brevity, we have
\begin{equation}\label{spectral_bubble_gauge_0}
\begin{split}
\langle J_{\alpha}^g J_{\beta}^g \rangle
&=
\int_{-\infty}^{+\infty} d\nu \left(- \frac{\nu}{32} \tanh\left(\frac{\pi\nu}{2}\right)
    (\Omega^{(1)}_\nu)_{\alpha\beta}
    + \frac{i\Tr B}{8\pi N_f} 
    \frac{1}{1+\nu^2}
    (\Omega^{(1,o)}_\nu)_{\alpha\beta}
\right) \,, \\
\langle J_{\alpha}^f J_{\beta}^f \rangle
&=
\int_{-\infty}^{+\infty} d\nu \left(- \frac{\nu}{32} \tanh\left(\frac{\pi\nu}{2}\right)
    (\Omega^{(1)}_\nu)_{\alpha\beta}
    - \frac{i\Tr B}{8\pi N_f} 
    \frac{1}{1+\nu^2}
    (\Omega^{(1,o)}_\nu)_{\alpha\beta}
\right) \,, \\
\langle J_{\alpha}^g J_{\beta}^f \rangle
&= 
\frac{i}{8\pi N_f}
    \sqrt{N_f^2-(\Tr B)^2} \int_{-\infty}^{+\infty} d\nu \,
    \frac{1}{1+\nu^2}
    (\Omega^{(1,o)}_\nu)_{\alpha\beta} \,.
\end{split}
\end{equation}

\subsection{The Massive Case: Spectral Representation and Tilt}
\label{subsec:fermion_bubble_massive_real}

We now consider the massive case with a diagonal mass matrix, ${M^I}_J = m_I \,{\delta^I}_J$. Depending on the choice of $m_I$ we have a different pattern of explicit breaking of the $U(N_f)$ global symmetry. When the distinct eigenvalues of the mass matrix $m_1,\dots,m_r$ have multiplicity $n_1,\dots,n_r$, respectively, the $U(N_f)$ global symmetry is explicitly broken to $U(n_1) \times \dots \times U(n_r)$. If $r=N_f$, all eigenvalues are distinct, and the symmetry is maximally broken to $U(1)^{N_f}$. Recall that the $B$ matrix must commute with $M$ to preserve AdS$_3$ isometries. Within each block of constant mass $m_1,\dots,m_r$, the matrix $B$ restricted to that block tells us which generators of $U(n_1), \dots , U(n_r)$ are preserved (the ones that commute with $B$) and which ones are spontaneously broken. This is also visible in the form of the bilinear condensate
\begin{equation}\label{eq:chconmass}
\braket{\overline{\Psi}_I \Psi^J} = -\frac{1-4m_I^2}{8\pi} B_I^{~J}~,
\end{equation}
that is aligned with $B$ within any constant mass block.

Using the expression \eqref{fermion_propagator} for the massive fermion propagator, the bulk two-point function of the $U(N_f)$ current \eqref{free_fermions_current} can be computed to be (notice that only some components are genuine conserved currents for a given choice of masses $m_I$)
\begin{equation}\label{bubble-fermions-massive-N=2}
\begin{split}
N^{ab}_{\mu\nu}(x_1,x_2) &\equiv \langle J_\mu^a (x_1)  J_\nu^b (x_2)\rangle =
{(T^a)^I}_J {(T^b)^K}_L
\Tr \left(\Gamma_\mu {S^J}_K(x_1,x_2)\Gamma_\nu {S^L}_I(x_2,x_1)\right) \\
&= \Tr \left( T^a \mathbb{A}_1(u) T^b \mathbb{A}_1(u) \right) \, U_{\mu\nu} + \Tr \left( T^a B\mathbb{A}_2(u) T^b B\mathbb{A}_2(u) \right) \, V_{\mu\nu} 
\\
& + i \Tr \left( 
T^a \mathbb{A}_1(u) T^b B\mathbb{A}_2(u) 
+
T^a B\mathbb{A}_2(u) T^b \mathbb{A}_1(u)
\right) \, W_{\mu\nu} \,,
\end{split}
\end{equation}
where we defined for simplicity the flavor matrices
\begin{equation}
\begin{split}
    {(\mathbb{A}_1(u))^I}_J & = A_1^I(u) \delta^I_J \, , \\
    {(\mathbb{A}_2(u))^I}_J & = A_2^I(u) \delta^I_J \, , \\
\end{split}
\end{equation}
with $A_{1,2}^I(u)$ given in \eqref{A1A2massivedef}, whereas $U_{\mu\nu}$, $V_{\mu\nu}$, and $W_{\mu\nu}$ are given in \eqref{UVWexpr}.
As in the massless case, this expression can be conveniently written as in \eqref{two-point-fermions-final} in terms of the following three scalar functions $N^{ab}_{i}(u)$ (with $i=0,1,2$),
\begin{equation}
\begin{split}
    N^{ab}_0(u) &= 4 \left( 
    u \Tr \left( T^a \mathbb{A}_1(u) T^b \mathbb{A}_1(u) \right) 
    + (u+2) \Tr \left( T^a B\mathbb{A}_2(u) T^b B\mathbb{A}_2(u) \right) 
    \right) \,, \\
    N^{ab}_1(u) &= 4 \left( 
    \Tr \left( T^a \mathbb{A}_1(u) T^b \mathbb{A}_1(u) \right) 
    + \Tr \left( T^a B\mathbb{A}_2(u) T^b B\mathbb{A}_2(u) \right) \right) \,, \\
    N^{ab}_2(u) &= -4i 
    \left(
    \Tr \left( 
    T^a \mathbb{A}_1(u) T^b B\mathbb{A}_2(u) 
    +
    T^a B\mathbb{A}_2(u) T^b \mathbb{A}_1(u)
    \right)
    \right)\,.
\end{split}
\end{equation}
To compute the traces it is convenient to represent the adjoint indices as a pair of antifundamental/fundamental indices, and pick as the $U(N_f)$ generators $T^a$ the $N_f^2$ elementary matrices ${E_I}^{J}$ defined as
\begin{equation}
{({E_I}^{J})^K}_{L}= \delta^K_{I}\delta^J_{L} \, ,
\end{equation}
which satisfy
\begin{equation}
    \Tr({E_I}^{J}{E_K}^{L})=\delta^L_{I} \delta^J_{K} \, .
\end{equation}
Notice that the generator ${E_I}^{J}$ is preserved by the mass term if and only if $m_I=m_J$, since one can easily compute for any $I,J$ the following commutator,
\begin{equation}
[{E_I}^{J},M] = (m_J-m_I) {E_I}^{J} \,.
\end{equation}
Notice that the diagonal elements ${E_I}^{I}$ are always preserved, as expected from the fact that they correspond to the generators of $U(1)^{N_f} \subset U(N_f)$.

In this basis with $(a,b) \to (IJ,KL)$, the three scalar functions above become (with no sum over repeated indices)
\begin{equation}
\begin{split}
    (N_0)_{IK}^{\ JL}(u) &= 4 \,\delta^L_{I} \delta^J_{K} \Big( 
    u A_1^I(u) A_1^J(u) 
    + (u+2) b_I b_J A_2^I(u) A_2^J(u) 
    \Big) \,, \\
    (N_1)_{IK}^{\ JL}(u) &= 4 \,\delta^L_{I} \delta^J_{K} \Big( 
    A_1^I(u) A_1^J(u) 
    + b_I b_J A_2^I(u) A_2^J(u) \Big) \,, \\
    (N_2)_{IK}^{\ JL}(u) &= -4i \,\delta^L_{I} \delta^J_{K} 
    \Big(
    b_I A_2^I(u) A_1^J(u) + b_J A_1^I(u) A_2^J(u)
    \Big)\,.
\end{split}
\end{equation}
We can now compute the spectral representation of the two-point function of the conserved currents in the massive case, which read
\begin{equation}
{(J_\mu)_I}^J = i \overline{\Psi}_I \Gamma_\mu \Psi^J \,.  
\end{equation}
As explained above, in order for the currents ${(J_\mu)_I}^J$ and ${(J_\nu)_K}^L$ to be preserved by the mass term we must have that
\begin{equation}\label{masspreservingcondition}
m_I=m_J \,, \qquad m_K=m_L \,.
\end{equation}
Following the same procedure that we used in the massless case (we collect the technical details of this computation in appendix \ref{appendix:spectral_massive}), the results for the parity-even and the parity-odd part of the spectral representation as in \eqref{two-point-spectral-conservedcurrent} are, respectively,
\begin{equation}\label{spectral-even-massive}
\begin{split}
    & \mathscr{B}_{IK}^{\ JL}(\nu) =
    \frac{\delta^L_{I} \delta^J_{K}}{32\pi(1+\nu^2)} 
    \bigg(
    (b_Ib_J-1)(1+\nu^2-4m_I^2) \pi \nu \coth\left(\frac{\pi \nu}{2}\right) \\
    &+(b_Ib_J+1)\left( 4b_I m_I \nu^2+ (1+\nu^2-4m_I^2)i\nu
    \left(
    \psi\left(\tfrac{1-2b_Im_I+i\nu}{2}\right)
    -
    \psi\left(\tfrac{1-2b_Im_I-i\nu}{2}\right)
    \right)
    \right)
    \bigg) \,,
\end{split}
\end{equation}
and
\begin{equation}\label{spectral-odd-massive}
\begin{split}
    (\mathscr{B}_{\rm odd})_{IK}^{\ JL}(\nu) &=
    \frac{i \,\delta^L_{I} \delta^J_{K}}{8\pi(1+\nu^2)} 
    \bigg(
    (b_Ib_J-1) m_I \pi \nu \coth\left(\frac{\pi \nu}{2}\right)\\
    &+(b_Ib_J+1)\left(
    b_I + im_I\nu
    \left(
    \psi\left(\tfrac{1-2b_Im_I+i\nu}{2}\right)
    -
    \psi\left(\tfrac{1-2b_Im_I-i\nu}{2}\right)
    \right)
    \right)
    \bigg) \, ,
\end{split}
\end{equation}
where $\psi(w)=\Gamma'(w)/\Gamma(w)$ is the digamma function, and the index structure implies that $b_I=b_L$, $b_J=b_K$, and (together with \eqref{masspreservingcondition}) that all masses coincide, $m_I=m_J=m_K=m_L$.

As a consistency check, one can easily verify that for spontaneously broken and unbroken conserved currents (namely when $b_I=-b_J$ and $b_I=b_J$, respectively) the results above in the case $m_I=0$ agree with the massless results \eqref{spectral_massless_broken_even}, \eqref{spectral_massless_unbroken_even}, and \eqref{spectral_massless_unbroken_odd}.\footnote{We use that
\begin{equation}\label{footnote_digamma}
    i\nu\left(\psi\left(\tfrac{1+i\nu}{2}\right)
    -
    \psi\left(\tfrac{1-i\nu}{2}\right)\right) = -\pi \nu \tanh\left( \frac{\pi \nu}{2} \right) \,.  
\end{equation}
}

Using the relation \eqref{eq:CtB}, we get the coefficient of the two-point function of the boundary tilt operators associated to the conserved currents that are spontaneously broken by the boundary conditions (i.e.~when $b_I=b_L=-b_J=-b_K$) as
\begin{equation}\label{massive-tilt-generic}
(C_t)_{IK}^{\ JL} = - \frac{2}{\pi} \mathscr{B}_{IK}^{\ JL}(0) =
\frac{1-4m_I^2}{4\pi^2} \delta^L_{I} \delta^J_{K} \,.
\end{equation}
Consistently, this quantity instead vanishes for unbroken currents (i.e.~when $b_I=b_L=b_J=b_K$). A few comments are in order:

\begin{itemize}
    \item The result \eqref{massive-tilt-generic} in the massless case $m_I=0$ correctly reduces to \eqref{tilt-psi}.
    
    \item The result \eqref{massive-tilt-generic} is exact in $m_I$ and it is valid for $|m_I| \leq 1/2$. For $|m_I|>1/2$ there is only one allowed boundary condition, namely $b_I=-\text{sign}(m_I)$ for all $I$, which means that all $b_I$'s corresponding to equal masses $m_I$'s are the same, so that the global symmetry preserved by the mass term is unbroken. As a result, the coefficient $(C_t)_{IK}^{\ JL}$ vanishes when $|m_I| \geq 1/2$, and it is strictly positive when $|m_I|<1/2$, consistently with unitarity.
    
    \item Note that $(C_t)_{IK}^{\ JL}$ approaches continuously $0$ as $|m_I| \to (1/2)^-$, meaning that the symmetry is restored in this limit, as can be seen from the fact that the condensate \eqref{eq:chconmass} vanishes. The symmetry restoration in this limit can be derived also from the following observation: in this limit one between $\psi^I$ and $\psi^J$ hits the unitarity bound, and gives a free chiral fermion at the boundary, decoupled from the bulk. At the same time, the correlators of the corresponding bulk fermion coincide with those obtained with alternate quantization \cite{Starinets:1998dt, Ohl:2012bk, Bashmakov:2016pcg}, i.e.~opposite sign of $b$, for which indeed the current is unbroken.  
    
    \item In the case of a singlet mass term ${M^I}_J=m_o\, {\delta^I}_J$, we can use the original basis of generators $T^a$ of $U(N_f)$, and the expression \eqref{massive-tilt-generic} simplifies to
    \begin{equation}\label{tiltfermion_singletmass}
    C_t^{ab} = \frac{1-4m_o^2}{8\pi^2} \Tr(T^a T^b - T^a B T^b B) \,,    
    \end{equation}
    which vanishes if at least one of the two generators is unbroken, whereas it is proportional to $\delta^{ab}$ when both generators are broken by $B$. This formula is the (exact) singlet-mass correction to \eqref{free-fermions-genericB-tilt}.
    
    If we further have $\Tr B=0$, we can use the parametrization \eqref{B-parametrization} to get
    \begin{equation}\label{tiltfermion_singletmass_tracelessB}
    C_t^{ab} = \frac{N_f(1-4m_o^2)}{16\pi^2} f^{ace}f^{bde}n_cn_d \,.    
    \end{equation}
    
\end{itemize}

For future use, we write down the spectral representation of the two-point function of the current $J^g_\alpha$ for the unbroken $U(1)_g$. In the ${E_I}^{J}$ basis, its generator reads
\begin{equation}
   T^g=\frac{1}{\sqrt{2N_f}} \sum_{I=1}^{N_f} {E_I}^{I} 
   \,.
\end{equation}
Using \eqref{spectral-even-massive} and \eqref{spectral-odd-massive}, we get
\begin{equation}\label{ggspectral-massive}
\langle J_{\alpha}^g J_{\beta}^g \rangle
=  \int_{-\infty}^{+\infty} d\nu
    \left( \mathscr{B}^{gg}(\nu)(\Omega^{(1)}_\nu)_{\alpha\beta} +
    \mathscr{B}^{gg}_{\rm odd}(\nu)(\Omega^{(1,o)}_\nu)_{\alpha\beta} \right)\,,    
\end{equation}
where
\begin{equation}\label{ggspectral-massive-even}
\begin{split}
\mathscr{B}^{gg}(\nu) = \frac{1}{32\pi N_f (1+\nu^2)} 
\sum_{I=1}^{N_f} \bigg( 4b_Im_I \nu^2 + (1+\nu^2-4m_I^2)i\nu\left(
    \psi\left(\tfrac{1-2b_Im_I+i\nu}{2}\right)
    -
    \psi\left(\tfrac{1-2b_Im_I-i\nu}{2}\right)
    \right)\bigg)\,, 
\end{split}
\end{equation}
and
\begin{equation}\label{ggspectral-massive-odd}
    \begin{split}
    \mathscr{B}^{gg}_{\rm odd}(\nu) &= \frac{i}{8\pi N_f (1+\nu^2) } \sum_{I=1}^{N_f}\bigg( b_I + im_I\nu\left(
    \psi\left(\tfrac{1-2b_Im_I+i\nu}{2}\right)
    -
    \psi\left(\tfrac{1-2b_Im_I-i\nu}{2}\right)
    \right)\bigg)\,. \\
    \end{split}
\end{equation}
Notice that in the massless case $m_I=0$, these correctly reproduce (using the relation in footnote \eqref{footnote_digamma}) the first equation in \eqref{spectral_bubble_gauge_0}. Moreover, these match the calculation of \cite{Carmi:2026pqm}, performed in the particular case of $M=m\mathds{1}$ and $B=\pm \mathds{1}$. The expansion of these functions close to $\nu=0$ is
\begin{equation}\label{ggspectral_smallnu}
\begin{split}
\mathscr{B}^{gg}(\nu) &= \frac{\nu^2}{32\pi N_f} 
\sum_{I=1}^{N_f} \bigg( 4b_Im_I - (1-4m_I^2) \psi^{(1)}(\tfrac{1-2b_Im_I}{2}) \bigg) + \mathcal{O}(\nu^4)\,, \\ 
\mathscr{B}^{gg}_{\rm odd}(\nu) &= \frac{i \Tr B}{8\pi N_f} + \mathcal{O}(\nu^2) \,,
\end{split}
\end{equation}
where $\psi^{(1)}(z) \equiv \tfrac{d}{dz}\psi(z)$.

As a consistency check, let us verify that the results \eqref{ggspectral-massive-even} and \eqref{ggspectral-massive-odd} match the flat space limit. For simplicity, we consider the bubble diagram for $N_f$ fermions with the same mass $m$, which in flat space reads
    \begin{equation}
    \begin{split}
        &\langle J_\alpha^g(p) J_\beta^g(-p)\rangle
        =
        \left(-p^2 \delta_{\alpha \beta}
        + p_\alpha p_\beta\right)
        h(p)
        +
        \epsilon_{\alpha\beta\gamma} p^\gamma
        h_{\text{odd}}(p) \,,
        \\
        h(p)
         =
        \frac{1}{16\pi p^3} & \left( 2 |m| p + (p^2-4m^2)\arctan(\tfrac{p}{2|m|}) \right)
        \,, \quad
        h_{\text{odd}}(p)
        =
        -\frac{m}{4\pi p} \arctan(\tfrac{p}{2|m|}) \,,
    \end{split}
    \end{equation}
    where $p \equiv \sqrt{p^2}$ in the second line.
    To compare it with our expressions for $\mathscr{B}^{gg}(\nu)$ and $\mathscr{B}_{\rm{odd}}^{gg}(\nu)$, we need to take the boundary condition $b_I=-\text{sign}(m_I)$, which is the only unitary one that extrapolates to flat space where $|m_I| \gg 1$. Using the results in \cite{Ankur:2023lum}, we get
    \begin{equation}
    \begin{split}
    \lim_{L\to +\infty}
         \mathscr{B}^{gg}(\nu=p)\big|_{\begin{subarray}{l} m_I = m \\ b_I=-\text{sign}(m) \end{subarray}}
         =
        - p^2 h(p) \,,
        \qquad
    \lim_{L\to +\infty}
        \mathscr{B}^{gg}_{\rm odd}(\nu=p)\big|_{\begin{subarray}{l} m_I = m \\ b_I=-\text{sign}(m) \end{subarray}}
         = \,
        i h_{\rm odd}(p) \,.
    \end{split}
    \end{equation}

Let us now compute the spectral representation for the mixed correlator between a generic ${(J_{\alpha})_I}^{J}$ current and the unbroken $J_\beta^g$. It is given by
\begin{equation}\label{mixedspectral-massive}
\langle {J_{\alpha \,I}}^{J} J_{\beta}^g \rangle
=  \delta_I^{J}\int_{-\infty}^{+\infty} d\nu
    \left( \mathscr{B}^{Ig}(\nu)(\Omega^{(1)}_\nu)_{\alpha\beta} +
    \mathscr{B}^{Ig}_{\rm odd}(\nu)(\Omega^{(1,o)}_\nu)_{\alpha\beta} \right)\,,    
\end{equation}
where
\begin{equation}\label{mixedspectral-massive-even}
\begin{split}
\mathscr{B}^{Ig}(\nu) = \frac{1}{16\pi \sqrt{2N_f} (1+\nu^2)} 
 \bigg( 4b_Im_I \nu^2 + (1+\nu^2-4m_I^2)i\nu\left(
    \psi\left(\tfrac{1-2b_Im_I+i\nu}{2}\right)
    -
    \psi\left(\tfrac{1-2b_Im_I-i\nu}{2}\right)
    \right)\bigg)\,, 
\end{split}
\end{equation}
and
\begin{equation}\label{mixedspectral-massive-odd}
    \begin{split}
    \mathscr{B}^{Ig}_{\rm odd}(\nu) &= \frac{i}{4\pi \sqrt{2N_f} (1+\nu^2) } \bigg( b_I + im_I\nu\left(
    \psi\left(\tfrac{1-2b_Im_I+i\nu}{2}\right)
    -
    \psi\left(\tfrac{1-2b_Im_I-i\nu}{2}\right)
    \right)\bigg)\,. \\
    \end{split}
\end{equation}
The expansion of these functions close to $\nu=0$ is (with no sum over $I$)
\begin{equation}\label{mixedspectral_smallnu}
\begin{split}
\mathscr{B}^{Ig}(\nu) &= \frac{\nu^2}{16\pi \sqrt{2N_f}} 
\bigg( 4b_Im_I - (1-4m_I^2) \psi^{(1)}(\tfrac{1-2b_Im_I}{2})  \bigg) + \mathcal{O}(\nu^4) \,, \\ 
\mathscr{B}^{Ig}_{\rm odd}(\nu) &= \frac{i \, b_I}{4\pi \sqrt{2N_f}} + \mathcal{O}(\nu^2) \,.
\end{split}
\end{equation}
Notice that the presence of $\delta_I^{J}$ in \eqref{mixedspectral-massive} implies that $b_I=b_J$ and only currents generated by ${E_I}^{I}$ (whose linear combinations form the generators of $U(1)^{N_f-1} \subset SU(N_f)$) can mix with $U(1)_g$. These currents are always preserved by choice of $M$ and $B$, namely they do not break explicitly nor spontaneously. We will see in section \ref{subsec:SBPQED} how this result gets modified in the interacting QED theory.

\section{Free Photon in AdS\texorpdfstring{$_3$}{3}}
\label{sec:photon_ads3}

In this section we discuss some facts about $U(1)$ Maxwell theory in AdS$_3$, namely the theory of a free photon $A_\mu$ with gauge coupling $e^2$ (which has the dimension of a mass) and no Chern-Simons term. The Euclidean action is
\begin{equation}\label{action_freeMaxwell}
S_{\rm g} = \int \! d^3x\, \sqrt{g} \left( \frac{1}{4e^2} F^{\mu\nu} F_{\mu\nu} + \frac{1}{2\xi e^2} (\nabla_\mu A^\mu)^2 \right) \,,  
\end{equation}
where $F_{\mu\nu}=\nabla_\mu A_\nu-\nabla_\nu A_\mu=\partial_\mu A_\nu-\partial_\nu A_\mu$ and we have introduced a covariant $\xi$-gauge fixing. The AdS$_3$ covariant derivative acts on a vector through the usual Christoffel symbols, which in Poincaré coordinates are
\begin{equation}
\nabla_\mu V^\rho = \partial_\mu V^\rho + \Gamma^\rho_{\mu\nu}V^\nu \,, \qquad \Gamma^\rho_{\mu\nu} = \frac{1}{z} \left( \delta_{\mu\nu}\delta^{\rho z} - \delta^\rho_\mu \delta^z_\nu - \delta^\rho_\nu \delta^z_\mu \right) \,. 
\end{equation}
Writing the equations of motion in Poincaré coordinates, the near-boundary expansion of the gauge field compatible with the equations of motion is
\begin{equation}\label{photon-boundary-exp}
A_i(z,\vec{x}) \underset{z\to 0}{\sim} (\log z)  \, j_i (\vec{x}) + a_i(\vec{x}) \,.    
\end{equation}

\subsection{Pathology of the Dirichlet Boundary Condition}
\label{subsec:NoDirichlet3d}

In analogy to what happens for $d>2$, one would expect to be possible to choose the Dirichlet boundary condition by setting $a_i(\vec{x})=0$. This would lead to the absence of a dynamical gauge field at the boundary and to the existence of a $U(1)$ global symmetry with conserved current $j_i(\vec{x})$, a boundary operator with scaling dimension $d-1=1$. (Allowing for $a_i(\vec{x})$ to be a fixed c-number function corresponds to switching on a background gauge field for the boundary $U(1)$ global symmetry.) However, this choice is incompatible with AdS$_3$ isometries. Indeed, under a dilatation $(z,\vec{x}) \to (\lambda z,\lambda \vec{x})$ the bulk gauge field $A_i(z,\vec{x})$ transforms like a vector, $A_i(z,\vec{x}) \to \lambda A_i(\lambda z,\lambda\vec{x})$. Using the Dirichlet boundary condition we thus get
\begin{equation}
\lambda A_i(\lambda z,\lambda\vec{x}) \underset{z\to 0}{\sim} (\log z)  \, \lambda \, j_i (\lambda\vec{x}) + \lambda \log\lambda \, j_i (\lambda\vec{x}) \,.     
\end{equation}
The first term gives the expected dilatation transformation for $j_i(\vec{x})$ as a boundary operator of unit scaling dimension. However, the second term generates an $\mathcal{O}(z^0)$ contribution to the near-boundary expansion that we set to zero when defining the Dirichlet boundary condition. This choice is then inconsistent with AdS$_3$ isometries.\footnote{It is straightforward to show that this does not happen for $d>2$, where the near-boundary expansion of the gauge field is
\begin{equation}
A_i(z,\vec{x}) \underset{z\to 0}{\sim} z^{d-2}  \, j_i (\vec{x}) + a_i(\vec{x}) \,.     
\end{equation}
The Dirichlet boundary condition $a_i(\vec{x})=0$ is then compatible with AdS$_{d+1}$ isometries and gives rise to a boundary conserved current with scaling dimension $d-1$.
}

A complementary point of view on this issue is the following. Since $j_i(\vec{x})$ has unit scaling dimension, one can form the classically marginal interaction $\kappa j^ij_i$ at the boundary. One finds a divergence which must be regularized by renormalizing the boundary coupling $\kappa$, which thus acquires a nontrivial beta function (which at leading order is $\beta_\kappa=-e^2$) \cite{Ankur:2023lum}.\footnote{The running of the boundary double-trace operator $j^i j_i$ can also be understood as a consequence of the mixing under dilatation between the $\mathcal{O}(\log z)$ and the $\mathcal{O}(z^0)$ modes that we analyzed above. Consistency with AdS$_3$ isometries requires both modes to correspond to boundary operators, giving rise to a mixed boundary condition that forces the inclusion of the double-trace (marginal) coupling at the boundary. See \cite{Witten:2001ua,Vecchi:2010dd,Heemskerk:2010hk,Aharony:2015afa} for examples of this phenomenon in the context of the AdS/CFT correspondence.\label{foot:DirPath}} As a consequence, the Dirichlet boundary condition for the gauge field does not preserve the isometries of AdS$_3$ and does not allow to define conformal boundary correlators.\footnote{Notice that if $d>2$, the double-trace operator $j_ij^i$ has scaling dimension $2d-2>d$, so that it is irrelevant at the boundary. Thus, for $d>2$ the Dirichlet boundary condition is stable and preserves the isometries of AdS$_{d+1}$.}

The fact that the conventional Dirichlet boundary condition does not exist in AdS$_3$ has a physical interpretation in terms of the behavior of Maxwell theory in three dimensions. This theory is classically confining, in the sense that its $U(1)$ electric one-form symmetry is unbroken (contrarily to the case of Maxwell theory in $d+1>3$ bulk dimensions). Indeed, the Coulomb attraction between a pair of oppositely charged probe particles increases logarithmically with the distance, giving rise to a log-confining classical potential $V(r) \sim e^2\log r$. On general grounds, we expect this behavior to correspond to the absence of a Dirichlet boundary condition for the gauge field. While in the case of 4$d$ Yang-Mills the disappearance of the Dirichlet boundary condition has been argued to occur at some finite value of $\Lambda_{\rm YM}L$ (which can be interpreted as a transition from the UV theory of free gluons, with spontaneously broken one-form symmetry, to the IR confining gapped phase with unbroken one-form symmetry), in the 3$d$ Maxwell case this is the case for any value of $e^2L$.
Indeed, the Dirichlet boundary condition would break spontaneously the electric one-form symmetry, but this is not possible  \cite{Lake:2018dqm, Brennan:2023mmt}. As explained above, it is a consequence of the fact that ``confinement'' is already a property of the free gauge theory.

\subsection{The Neumann Boundary Condition}
The analysis of the previous section shows that we must consider a Neumann boundary condition for the gauge field. Schematically, it corresponds to setting $j_i(\vec{x})=0$ in the near-boundary expansion \eqref{photon-boundary-exp}. In this way, we obtain a dynamical gauge field $a_i(\vec{x})$ at the boundary with unit scaling dimension. In terms of the gauge-invariant field strength, the Neumann boundary condition corresponds to
\begin{equation}\label{boundary_F_naive}
F_{zi}(z=0,\vec{x}) = 0 \,, \qquad
F_{ij}(z=0,\vec{x}) = \partial_i a_j(\vec{x})-\partial_ja_i(\vec{x}) = \text{free} \,.
\end{equation}
However, with our choice of covariant $\xi$-gauge fixing, a careful analysis of the near-boundary expansion of the equations of motion shows that the $\mathcal{O}(\log z)$ mode of $A_i$ must also be present in the Neumann boundary condition, with a coefficient which must be the gradient of a scalar boundary operator $\beta(\vec{x})$. Including also the leading order of the near-boundary expansion of $A_z$, we get that the Neumann boundary condition corresponds to 
\begin{equation}\label{full-neumann-bc}
\begin{cases}
    A_i(z,\vec{x}) \underset{z\to 0}{\sim} (\log z)  \, \partial_i\beta (\vec{x}) + a_i (\vec{x}) \,, \\
    A_z(z,\vec{x}) \underset{z\to 0}{\sim} z \left( a_z(\vec{x}) + \tfrac{\xi}{2} (\log z)\partial^2 \beta(\vec{x}) - ( \log z)\partial^i a_i(\vec{x})
    - \tfrac{1}{2} (\log^2 z) \partial^2 \beta(\vec{x})  
    \right)  \,,   
\end{cases} 
\end{equation}
where $\partial^2 \equiv \partial^i \partial_i$ is the flat-space Laplacian on the 2$d$ boundary. A few comments are in order:

\begin{itemize}
    \item Using \eqref{full-neumann-bc}, we can compute in Poincaré coordinates the following near-boundary expansion,
    \begin{equation}
    \nabla_\mu A^\mu = z^2 \left(\partial_z A_z + \partial_i A_i \right) - z A_z \underset{z\to 0}{\sim} 
    z^2 \frac{\xi}{2}\partial^2 \beta(\vec{x}) \,,  
    \end{equation}
    which shows that $\partial^2\beta(\vec{x})$ is BRST-exact. Actually, one can prove that $\beta(\vec{x})$ is also BRST-exact \cite{DiPietroLanzaNiro:upcoming}.
    
    \item In contrast to the case of the Dirichlet boundary condition, here the simultaneous presence of the $\mathcal{O}(\log z)$ and the $\mathcal{O}(z^0)$ modes in the $A_i$ expansion is compatible with AdS$_3$ isometries due to the $U(1)$ gauge redundancy of the boundary gauge field, $a_i(\vec{x}) \to a_i(\vec{x}) - \partial_i \alpha (\vec{x})$. Indeed, applying a dilatation we get
    \begin{equation}
    \lambda A_i(\lambda z,\lambda \vec{x}) \underset{z\to 0}{\sim} (\log z) \lambda \,\partial_i\beta(\lambda\vec{x}) + \lambda \left( a_i(\lambda \vec{x}) + \log\lambda \,\partial_i\beta(\lambda \vec{x}) \right) \,,   
    \end{equation}
    and the additional term on the right-hand side can be absorbed by a gauge transformation with $\alpha(\vec{x})=(\log\lambda)\beta(\lambda \vec{x})$. A similar analysis holds for $A_z$, showing that the Neumann boundary condition indeed preserves the AdS$_3$ isometries. Moreover, one can check with a proper BRST treatment that $\beta(\vec{x})$ and $a_z(\vec{x})$ do not enlarge the spectrum of physical boundary operators, and there is no marginal operator that runs \cite{DiPietroLanzaNiro:upcoming}. 

    \item The near-boundary expansion of the gauge-invariant field strength is
    \begin{equation}\label{boundary_F_true}
    \begin{cases}
    F_{zi}(z,\vec{x}) \underset{z\to 0}{\sim}
    \dfrac{1}{z} \, \partial_i\beta (\vec{x}) \,, \\
    F_{ij}(z,\vec{x}) \underset{z\to 0}{\sim}\partial_i a_j(\vec{x})-\partial_ja_i(\vec{x}) \equiv f_{ij} (\vec{x})  \,,   
    \end{cases} 
    \end{equation}
    which implies that $f_{ij}(\vec{x})$ is a gauge invariant operator which is free at the boundary, and $F_{zi}(z=0,\vec{x})=0$ up to a BRST-exact operator. Thus it is unphysical and gives a vanishing result in any correlator with gauge-invariant operators. This property is the correct way to interpret the naive statement in \eqref{boundary_F_naive}.
    
\end{itemize}

\subsubsection{The Photon Propagator}
The bulk-to-bulk photon propagator in $\xi$-gauge can be written as a (parity-even) spin-1 two-point function,
\begin{equation}\label{free_neumann_propagator}
\Pi_{\mu\nu}(x_1,x_2) \equiv \braket{A_\mu(x_1)A_\nu(x_2)} =  e^2 \left( - \frac{\partial^2 u}{\partial x_1^\mu \partial x_2^\nu} g_0(u) +
    \frac{\partial u}{\partial x_1^\mu}
    \frac{\partial u}{\partial x_2^\nu} g_1(u) \right)
    \,,
\end{equation}
where we decompose $g_{0,1}(u)$ as
\begin{equation}
    g_{0,1}(u) = g_{0,1}^\perp(u) + \xi \, g_{0,1}^L(u) \,.
\end{equation}
Solving the equations of motion,
\begin{equation}
    \left(- {\delta_\mu}^\rho\,(\nabla^2+2) + \left(1-\tfrac{1}{\xi}\right) \nabla_\mu \nabla^\rho  \right) \Pi_{\rho\nu}(x_1,x_2) = e^2 g_{\mu\nu} \delta^{(3)}(x_1,x_2) \,,
\end{equation}
with the Neumann boundary condition, leads to 
\begin{equation}\label{Neum-prop-d-2}
\begin{split}
g_{0,\perp}(u) &=
\frac{2u(u+2)-2(u+1)\sqrt{u(u+2)}\text{arcsinh}\sqrt{u(u+2)}+\text{arcsinh}^2\sqrt{u(u+2)}}{8\pi(u(u+2))^{3/2}} \,, \\
g_{1,\perp}(u) &=  
\frac{u+1}{u(u+2)} \left( g_{0,\perp}(u)
+ \frac{\text{arcsinh}\sqrt{u(u+2)}}{4\pi u(u+2)}
\left(\frac{\text{arcsinh}\sqrt{u(u+2)}}{\sqrt{u(u+2)}}
- \frac{2}{u+1}\right)
\right)
\,, \\
g_{0,L}(u) &=
\frac{u(u+2)+(u+1)\sqrt{u(u+2)}-\text{arcsinh}\sqrt{u(u+2)}}{8\pi(u(u+2))^{3/2}} \,, \\
g_{1,L}(u) &= - g'_{0,L}(u) \,.
\end{split}
\end{equation}
This expression agrees with the one presented in the appendix E of \cite{Moga:2025gdy}, for the particular choice $c=\frac{\xi}{4\pi}$ of the constant $c$ appearing there. Recall that a longitudinal vector two-point function takes the form \eqref{free_neumann_propagator} with $g_1(u)=-g_0'(u)$. Consistently, the $\xi$-dependence in \eqref{Neum-prop-d-2} is entirely encoded in the longitudinal part of the photon propagator, which does not contribute to gauge-invariant quantities.

As we review in appendix \ref{app:spin1_correlators}, the photon propagator can be conveniently written in the embedding space formalism as
\begin{equation}\label{photon_prop_embedding}
    \braket{A_A(X_1)A_B(X_2)} = e^2
    G_{AA'}(X_1)G_{BB'}(X_2)
    \left( \eta^{A'B'} g_0(u) +
    X_1^{B'} X_2^{A'} g_1(u) \right) \,,
\end{equation}
where $G_{AB}(X) \equiv \eta_{AB}+X_A X_B$ satisfies $G_{AB}(X)X^B=0$. From this expression, it is easy to derive the two-point function of the field strength with itself as
\begin{equation}
    \langle F_{AB}(X_1) F_{CD}(X_2) \rangle
    = \nabla_A^{X_1} 
    \langle A_{B}(X_1) F_{CD}(X_2) \rangle
    -
    \nabla_B^{X_1} 
    \langle A_{A}(X_1) F_{CD}(X_2) \rangle \,,
\end{equation}
where
\begin{equation}
    \langle A_{A}(X_1) F_{CD}(X_2) \rangle
    = \nabla_C^{X_2} \langle A_{A}(X_1) A_D(X_2) \rangle
    -
    \nabla_D^{X_2} \langle A_{A}(X_1) A_C(X_2) \rangle \,.
\end{equation}
Using \eqref{photon_prop_embedding} we get
\begin{equation}\label{FF_bulktwopoint}
\begin{split}
    \langle F_{AB}(X_1) F_{CD}&(X_2) \rangle
    = e^2
    G_{AA'}(X_1)G_{BB'}(X_1)
    G_{CC'}(X_2)G_{DD'}(X_2)
    \\
    \times 
    \Bigg( &
    2(
    \eta^{A'D'}\eta^{B'C'}
    -
    \eta^{A'C'}\eta^{B'D'}
    )(g_0'+g_1)
    \ + \\   
    &\left(
    (\eta^{B'D'}X_1^{C'} -
    \eta^{B'C'}X_1^{D'} )X_2^{A'}
    -
    (\eta^{A'D'}X_1^{C'} -
    \eta^{A'C'}X_1^{D'} )X_2^{B'}
    \right)
    (g_0''+g_1')
    \Bigg)
    \,.
\end{split}
\end{equation}
Notice that this two-point function depends only on the combination $g'_0(u)+g_1(u)=g'_{0,\perp}(u)+g_{1,\perp}(u)$, as dictated by gauge invariance.

\subsection{Magnetic Current Two-point Function and Tilt Operator}
\label{subsec:magnetic_tilt}
$U(1)$ Maxwell theory in three dimensions admits a $U(1)_m$ magnetic (or topological) symmetry, whose current is
\begin{equation}
    J_m^\mu = \frac{i}{4\pi} \varepsilon^{\mu\nu\rho} F_{\nu\rho} \,,
\end{equation}
which is (covariantly) conserved, $\nabla_\mu J^\mu_m=0$, due to the Bianchi identity $dF=0$. Charged operators are pointlike monopole operators in the bulk, $\mathcal{M}_{q_m}(x)$, with magnetic charge
\begin{equation}
q_m = \oint_{S^2(x)} \frac{F}{2\pi} \in \mathbb{Z} \,,    
\end{equation}
where $S^2(x)$ is a two-sphere around the point $x$.

The Neumann boundary condition spontaneously breaks the $U(1)_m$ magnetic symmetry, because
\begin{equation}
    \frac{1}{z}J^m_{\mu=z}(z,\vec{x}) \underset{z\to 0}{\sim} t^{(m)}(\vec{x}) = \frac{i}{4\pi}\,\varepsilon^{ij} \,f_{ij}(\vec{x}) \neq 0 \,, 
\end{equation}
where $\varepsilon^{ij}$ is the Levi-Civita tensor of the flat 2$d$ boundary, i.e.~there is a magnetic tilt operator.
This is consistent with the expectation from the flat space theory, where the photon serves as the Nambu-Goldstone boson for the spontaneously broken magnetic symmetry.

We now extract the coefficient $C_t^{(m)}$ of the two-point function of its corresponding tilt operator.
It is convenient to start from the expression of the magnetic current in embedding space, namely 
\begin{equation}
    J_m^A(X) = -\frac{i}{4\pi} \varepsilon^{ABCD}X_B F_{CD}(X) \,.
\end{equation}
Using \eqref{FF_bulktwopoint} and projecting to AdS$_3$ indices we get
\begin{equation}\label{magnetic_current_realspace}
\begin{split}
    \langle J^m_\mu(x_1) J^m_\nu(x_2) &\rangle
    = \frac{e^2}{16\pi^3} \frac{1}{(u(u+2))^{3/2}}
    \left(-\frac{\partial^2 u}{\partial x_1^\mu \partial x_2^\nu}
    + \frac{3(u+1)}{u(u+2)} \frac{\partial u}{\partial x_1^\mu}
    \frac{\partial u}{\partial x_2^\nu} \right) \,.
\end{split}
\end{equation}
As a consistency check, we can obtain this result by recalling that a photon in three dimensions is dual to a real compact scalar $\Phi \sim \Phi +e$ with a canonically normalized kinetic term, via\footnote{In this dual picture, the $U(1)_m$ magnetic symmetry is mapped to the shift symmetry of the compact scalar, whereas the Neumann boundary condition for the photon is mapped to the Dirichlet boundary condition for the compact scalar, whose boundary value is fixed. Consistently, this breaks the $U(1)_m$ symmetry.}
\begin{equation}
    J^m_\mu = \frac{i}{4\pi} \varepsilon_{\mu\nu\rho} F^{\nu\rho}
    = \frac{e}{2\pi} \partial_\mu \Phi \,.
\end{equation}
One can then use the scalar propagator $G_\Delta(u)$ in \eqref{sc-prop} in the massless case $\Delta=2$ to compute
\begin{equation}\label{Jm-Jm-dualized}
 \langle J^m_\mu(x_1) J^m_\nu(x_2) \rangle
    = \frac{e^2}{4\pi^2} \nabla_\mu^{x_1}\nabla_\nu^{x_2} G_{2}(u) = \frac{e^2}{4\pi^2}  \left(\frac{\partial^2 u}
     {\partial x_1^\mu \partial x_2^\nu} G'_2(u)
     +
     \frac{\partial u}{\partial x_1^\mu}
     \frac{\partial u}{\partial x_2^\nu} G''_2(u)\right) \,, 
\end{equation}
which indeed gives \eqref{magnetic_current_realspace}.

Notice that these expressions are valid at separated points $x_1 \neq x_2$, as it always happens for currents associated to Goldstone bosons (namely that are linear in the derivative of the corresponding field). In the absence of self-anomalies, and in order to be consistent with the Ward identity, one has to impose the conservation rule $\nabla^\mu_{x_1}\braket{J_\mu(x_1)J_\nu(x_2)}=0$ even at coincident points $x_1=x_2$. Using that $\Box G_2(u) = - \delta^{(3)}(x_1,x_2)$, we get that the full two-point function is\footnote{The appearance of the delta function is related to the fact that the (generalized) Stueckelberg Lagrangian includes a seagull term in the action of the form $A \wedge \star A$, which is fixed by gauge invariance and unambiguously gives the contact term in the current two-point function.}
\begin{equation}\label{magnetic_current_realspace_2}
\begin{split}
    \langle J^m_\mu(x_1) J^m_\nu(x_2) &\rangle
    = \frac{e^2}{16\pi^3} \frac{1}{(u(u+2))^{3/2}}
    \left(-\frac{\partial^2 u}{\partial x_1^\mu \partial x_2^\nu}
    + \frac{3(u+1)}{u(u+2)} \frac{\partial u}{\partial x_1^\mu}
    \frac{\partial u}{\partial x_2^\nu} \right) - \frac{e^2}{4\pi^2} g_{\mu\nu} \delta^{(3)}(x_1,x_2) \,.
\end{split}
\end{equation}
The tilt operator $t^m(\vec{x})$ for the magnetic symmetry can be defined by the near-boundary expansion of the transverse component of the magnetic current as we did for fermions in \eqref{tilt_fromcurrent}, and then extract the boundary two-point function of the magnetic tilt operator as
\begin{equation}
    \langle t^m(\vec{x}_1) t^m(\vec{x}_2) \rangle = \lim_{z_1,z_2\to 0} \frac{1}{z_1z_2} \langle J_z^m(z_1,\vec{x}_1) J_z^m (z_2,\vec{x}_2)\rangle \,.
\end{equation}
Using \eqref{magnetic_current_realspace_2} at separated points, we get 
\begin{equation}\label{magnetic-tilt-maxwell}
    \langle t^m (\vec{x}_1) t^m (\vec{x}_2)
    \rangle  
    = 
    \frac{C_t^{(m)}}{(\vec{x}_{12}^{\,2})^2} \,, \qquad C_t^{(m)} = \frac{e^2}{2\pi^3} \,.
\end{equation}
The fact that we get a nontrivial tilt operator confirms that $U(1)_m$ is spontaneously broken in AdS$_3$ with Neumann boundary condition. Moreover, the magnetic symmetry is completely broken with no discrete unbroken subgroup, as in pure Maxwell theory all monopole operators condense, so that $\braket{\mathcal{M}_{q_m}}\neq0$ for all $q_m \in \mathbb{Z}$.

\subsection{The Boundary Theta Term}
\label{subsec:thetaboundary}

The general arguments of section \ref{sec:SSBinAdS} tell us that, due to the breaking of the magnetic symmetry, the Neumann boundary condition is actually a continuous family of boundary conditions, labeled by a point of the symmetry breaking coset, in this case $U(1)\sim S^1$. The coordinate on this space is the coupling associated to the exactly marginal tilt operator, which in this case corresponds to deforming the boundary action by
\begin{equation}\label{action_boundary_theta}
S_{\theta} = \frac{i\theta}{2\pi} \int_{\partial\text{AdS}_3} F =
\frac{i\theta}{4\pi} \int_{\partial\text{AdS}_3} d^2\vec{x} \, \varepsilon^{ij} f_{ij} \,.
\end{equation}
Notice that this is a topological term, subject to the
identification $\theta \sim \theta + 2\pi$, so that indeed $\theta$ is the coordinate of an $S^1$. The metric on the $S^1$ target space can be written using \eqref{metricsigmavsZam} as
\begin{equation}\label{metric_pure_maxwell}
ds^2 = \frac{\pi}{2} C_t^{(m)} d\sigma^2 = \frac{e^2}{4\pi^2} d\sigma^2 \,,    
\end{equation}
where $d\sigma$ parametrizes the infinitesimal shift along the $S^1$, generated by the spontaneously broken $U(1)_m$ symmetry.

In contrast to the case of the $B$ matrix for free fermions, here $\theta$ does not modify the Neumann photon propagator (because it is a total derivative), nor does it affect quantities like the free energy and the scaling dimensions. This follows from the fact that such quantities can only depend on the orbit of boundary parameters modulo the action of the spontaneously broken global symmetry.\footnote{See the discussion around \eqref{B-orbit} in the case of the fermion boundary conditions encoded in the choice of $B$.}
Clearly, the vacuum expectation value of condensing monopole operators $\mathcal{M}_{q_m}$, which have charge $q_m$ under $U(1)_m$, is shifted by $\theta$ in the obvious way, $\braket{\mathcal{M}_{q_m}}_\theta = e^{iq_m\theta} \braket{\mathcal{M}_{q_m}}_{\theta=0} \neq 0$.

As in the general discussion of section \ref{sec:SSBinAdS}, the spontaneously broken $U(1)_m$ magnetic symmetry acts on $\theta$ as the shift $\theta \rightarrow \theta + \alpha$. This can be used to fix the $\theta$ dependence of observables, e.g.~to derive that bulk correlation functions of operators with zero total magnetic charge must be $\theta$-independent. 
Moreover, it implies that one can always combine the definitions \eqref{charge-conj} and \eqref{parity} of charge conjugation and parity, acting on \eqref{action_boundary_theta} as $\theta\to-\theta$, with an element of the broken $U(1)_m$ symmetry such that the theta term is invariant under both. This means that charge conjugation and parity are not spontaneously broken for any choice of $\theta$, simply their definition needs to be adjusted as $\theta$ varies.

\subsection{Spectral Representation of the Neumann Photon Propagator}
\label{subsec:photon_spectral}
The spectral representation of the photon propagator is
\begin{equation}\label{spectral-photon}
    \langle A_\alpha(x_1) A_\beta(x_2) \rangle
    =
    e^2
    \int_{-\infty}^{+\infty} \!d\nu \, \mathcal{H}\left(\frac{1}{\nu^2}\right)
    {(\Omega^{(1)}_\nu)}_{\alpha\beta}(x_1,x_2) + \text{longitudinal} \,,
\end{equation}
where we omitted $\xi$-dependent longitudinal terms, and we denoted with $\mathcal{H}(1/\nu^2)$ the Hadamard finite part distribution, which is related to the Cauchy principal value distribution PV as
\begin{equation}
\mathcal{H}\left(\frac{1}{\nu^2}\right) = - \frac{d}{d\nu} \text{PV} \left(\frac{1}{\nu}\right) \,. 
\end{equation}
Indeed, the spectral representation of the transverse part of the photon propagator in AdS$_{d+1}$ is given by (the difference between Neumann and Dirichlet is encoded in the integration contour) \cite{Ciccone:2024guw}
\begin{equation}
    \frac{1}{\nu^2+\left(d/2-1\right)^2} \,,
\end{equation}
so that the limit $d\rightarrow 2$ gives $1/\nu^2$. The presence of the finite part distribution is needed to regularize the behavior of $1/\nu^2$ close to $\nu=0$ when performing the integral over the $\nu$ real axis.\footnote{Equivalently, one can regularize the integral by slightly deforming the integration contour in the $\nu$ complex plane to avoid the origin $\nu=0$, and then take the limit in an appropriate way. As a consistency check, the result \eqref{spectral-photon} matches the limit $k\rightarrow 0$ of the Maxwell-Chern-Simons propagator in eq.~(3.40) of \cite{Bhattacharya:2025udq} (see also appendix E of \cite{Moga:2025gdy}).}
One can also perform the $\nu$ integral explicitly in \eqref{spectral-photon} and verify that we get the Neumann propagator \eqref{Neum-prop-d-2} in position space, up to the longitudinal part.

We can also derive the result \eqref{spectral-photon} by considering the two-point function of the magnetic current. Using the expression \eqref{Jm-Jm-dualized} and the spectral representation of the scalar propagator in \eqref{scalar_prop_spectral}, we get
\begin{equation}
\begin{split}\label{spectral_magnetic_current}
 \langle J^m_\alpha(x_1) J^m_\beta(x_2) \rangle
    &= -\frac{e^2}{4\pi^2} g_{\alpha\beta} \delta^{(3)}(x_1,x_2)+ \frac{e^2}{4\pi^2} \int \!d\nu \,\frac{1}{1+\nu^2} \nabla_\alpha^{x_1}\nabla_\beta^{x_2} \Omega_\nu(x_1,x_2) \\
    &= -\frac{e^2}{4\pi^2} \int \!d\nu \, {(\Omega_\nu^{(1)})}_{\alpha\beta}(x_1,x_2) \,,
\end{split}
\end{equation}
where in the second step we used a completeness relation for the harmonics (see, e.g., eq.~(3.30) of \cite{Castellani:2026wwh}). A few consequences of the relation \eqref{spectral_magnetic_current} are the following.
\begin{itemize}
    \item Using the fact that the spin-1 harmonic is transverse, it is straightforward to verify that $\nabla^\alpha_{x_1}\braket{J_\alpha(x_1)J_\beta(x_2)}=0$ even at coincident points. As expected, the contact term proportional to $\delta^{(3)}(x_1,x_2)$ is crucial for the Ward Identity to be satisfied.
    \item Using the relation \eqref{eq:CtB}, we can extract the coefficient of the boundary two-point function of the magnetic tilt operator as (denoting with $\mathscr{B}^{mm}(\nu)$ the spectral representation of the two-point function of the magnetic current)
    \begin{equation}\label{eq:ctmag}
    C_t^{(m)} = - \frac{2}{\pi} \mathscr{B}^{mm}(0) = \frac{e^2}{2\pi^3} \,,    
    \end{equation}
    matching \eqref{magnetic-tilt-maxwell}.
\end{itemize}
We can now use the fact that
\begin{equation}
    \langle J^m_\alpha(x_1) J^m_\beta(x_2) \rangle
    =
    -\frac{1}{4\pi^2} 
    {\mathscr{D}_\alpha}^\rho {\mathscr{D}_\beta}^\sigma
    \langle A_\rho(x_1) A_\sigma(x_2) \rangle \,,
\end{equation}
where we defined the Chern-Simons derivative operator as
\begin{equation}\label{D2-epsi}
\mathscr{D}^{\mu\nu} \equiv -\varepsilon^{\mu\nu\rho}\nabla_\rho \,,    
\end{equation}
and plug in the generic expression for the (transverse part of the) spectral representation of the photon propagator,
\begin{equation}
    \langle A_\alpha(x_1) A_\beta(x_2) \rangle
    = 
    \int_{-\infty}^{+\infty} \!d\nu \, \Pi_e(\nu)
    {(\Omega^{(1)}_\nu)}_{\alpha\beta}(x_1,x_2) \,.
\end{equation}
Using from \eqref{conversion_CS} the relation ${\mathscr{D}_\alpha}^\rho {\mathscr{D}_\beta}^\sigma {(\Omega^{(1)}_\nu)}_{\rho\sigma} = \nu^2 {(\Omega^{(1)}_\nu)}_{\alpha\beta}$, we finally get
\begin{equation}\label{distribution_equation_perp}
    \nu^2 {\Pi}_e(\nu) = e^2 \,.
\end{equation}
The most general solution to this equation in the space of distributions is
\begin{equation}
\Pi_e(\nu) = e^2\,\mathcal{H}\left( \frac{1}{\nu^2}\right) + c_1\,\delta(\nu)+c_2\,\delta'(\nu) \,,    
\end{equation}
where $c_{1,2}$ are arbitrary constants. Since $(\Omega_\nu^{(1)})_{\alpha\beta}$ is an even function of $\nu$, there is no contribution from the $\delta'(\nu)$ term, hence we can set $c_2=0$ (equivalently, we can impose that the regularization preserves the $\nu\rightarrow-\nu$ symmetry). Instead, the $\delta(\nu)$ term contributes to the propagator in position space with a term proportional to $(\Omega_{\nu=0}^{(1)})_{\alpha\beta}$. However, this term is purely longitudinal, because
\begin{equation}
 \left((\Omega_{\nu}^{(1)})_1(u) +  (\Omega_{\nu}^{(1)})'_0(u)\right)\big|_{\nu=0}  = 0 \,,
\end{equation}
as it can be explicitly checked using \eqref{spin-1-harmonics-even} and \eqref{spin-1-2d-even}. Thus, we get \eqref{spectral-photon} as sought.

\section{QED in AdS\texorpdfstring{$_3$}{3}}
\label{sec:qed_ads3}

In this section we study QED$_3$, the theory of an even number $N_f$ of Dirac fermions minimally coupled to a $U(1)$ gauge field $A_\mu$. The bulk action is the sum of \eqref{action_freefermions} and \eqref{action_freeMaxwell},
\begin{equation}
S_{\rm QED} = S_f + S_g \,,    
\end{equation}
with the replacement $\partial_\mu \to D_\mu = \partial_\mu + i A_\mu$ for all fermions, so that they all carry gauge charge $q_I^g=-1$. The $U(1)_g$ symmetry of the theory of free fermions, with current $\sqrt{2N_f} \,J^g_\mu = i\overline\Psi_I \Gamma_\mu \Psi^I$ normalized to give integer charges, is gauged, whereas $SU(N_f)$ (or a subgroup thereof if the fermion mass matrix ${M^I}_J$ is nontrivial) is still present as a global flavor symmetry. The theory further admits a $U(1)_m$ magnetic symmetry, corresponding to the conservation of magnetic flux, together with a $\mathbb{Z}_2$ charge conjugation symmetry.\footnote{The precise form of the internal global symmetry is \cite{Benini:2017dus}
\begin{equation}
\frac{SU(N_f) \times U(1)_m}{\mathbb{Z}_{N_f}} \rtimes \mathbb{Z}_2^\mathcal{C} \,,    
\end{equation}
but we will mostly omit the discrete quotient in the following, when it is not relevant for our (perturbative) purposes. See appendix \ref{appendix:current_normalization} for more details.
}
Since we consider an even number $N_f$ of Dirac fermions and we do not include any dynamical Chern-Simons term for the gauge field, the massless theory is invariant under parity. When we add a mass $M$ for the fermions, the theory preserves parity if and only if its eigenvalues come in opposite pairs, as we discussed in section \ref{subsec:fermions_candp}.

We take the Neumann boundary condition \eqref{full-neumann-bc} for the gauge field, and we supplement the bulk action with the boundary terms \eqref{action_boundary_fermions} and \eqref{action_boundary_theta}, with parameters ${B^I}_J$ and $\theta$, respectively. At tree level, the flavor matrix ${B^I}_J$ of fermionic boundary conditions encodes the pattern of spontaneous symmetry breaking of the flavor and parity symmetries (charge conjugation is always unbroken), whereas $\theta$ parametrizes the $S^1$ orbit under the magnetic symmetry, which is spontaneously broken due to the Neumann boundary condition.\footnote{Recall that the boundary theta term is always invariant under charge conjugation and parity, once they are suitably combined with an element of the spontaneously broken $U(1)_m$ symmetry.} We will discuss how these conclusions are modified when the electromagnetic interaction is taken into account.

The gauge coupling $e^2$ (in units of $1/L$) acts as a perturbative parameter. Hereafter, we study the regime $e^2 \ll 1$. In the absence of interactions, the inequivalent orbits of boundary conditions under the action of the global symmetry are labeled by the number of positive eigenvalues of the $B$ matrix, $N_+ \in [0,N_f]$, or equivalently by $\Tr B=N_+-N_-=2N_+-N_f$.  The only $SU(N_f)$-invariant boundary conditions are $B=\pm\mathds{1}$.

We will study both the massless theory, and the theory deformed by a fermion mass. If the mass matrix is chosen such that the theory preserves parity, it can always be put in the form $M=\text{diag}(m_1,\dots,m_{N_f/2},-m_1,\dots,-m_{N_f/2})$ with all $m_1,\dots,m_{N_f/2} \geq 0$. Parity is unbroken if and only if, up to a flavor rotation commuting with $M$, $B=\text{diag}(b_1,\dots,b_{N_f/2},-b_1,\dots,-b_{N_f/2})$ with $b_{1,\dots,N_f/2}=\pm 1$. (Recall that in the massive case $M\neq 0$, this is generically a more stringent condition than $\Tr B=0$ only, because it requires each pair of fermions with opposite masses to have opposite eigenvalues of $B$.) When $|m_I| > 1/2$, only $b_I=-\text{sign}(m_I)$ is compatible with unitarity. 

We will consider the following aspects of the interacting theory:

\begin{enumerate}
    \item The exact photon propagator in terms of the fermion bubble.
    \item The existence of a tilt operator in the BOE of the flavor and magnetic currents (for arbitrary choices of $M$ and $B$), which determines the pattern of spontaneous symmetry breaking.
    \item The coefficients of the nontrivial tilt two-point functions in the interacting theory, which allow us to derive the metric on the space of vacua (in the sense of section \ref{sec:SSBinAdS}).
    \item The energetics of the boundary conditions, identifying which choice of $B$ is the most stable in the sense of the boundary RG flow, as detected by minimizing the free-energy density. (Recall instead that $\theta$ does not affect observable quantities.)
    \item The candidate phase diagram of the theory as a function of the fermion masses, at leading order in $e^2$.
\end{enumerate}

\subsection{Exact Photon Propagator and Magnetic Symmetry} \label{subsec:ExPhProp}

In this section, we compute the structure of the photon propagator to all orders in $e^2$, in the generic case where fermions have masses $m_I$. The main building block is the spectral representation \eqref{ggspectral-massive} of the 1PI two-point function of the gauge current,
\begin{equation}
\langle J_{\alpha}^g J_{\beta}^g \rangle
=  \int_{-\infty}^{+\infty} d\nu
    \left( \mathscr{B}^{gg}(\nu)(\Omega^{(1)}_\nu)_{\alpha\beta} +
    \mathscr{B}^{gg}_{\rm odd}(\nu)(\Omega^{(1,o)}_\nu)_{\alpha\beta} \right)\,.    
\end{equation}
The functions $\mathscr{B}^{gg}(\nu)$ and $\mathscr{B}^{gg}_{\rm odd}(\nu)$ are computed at leading order in \eqref{ggspectral-massive-even} and \eqref{ggspectral-massive-odd}. In the following, we will leave them unspecified and investigate how the full photon propagator depends on them. To avoid cluttering the notation, from now on we also omit to explicitly write the Hadamard finite part regularization of the $1/\nu^2$ spectral representation of the tree-level photon propagator.
The full propagator is given by the geometric sum of the usual 1PI bubble diagram $2N_f\braket{J^g_\alpha J^g_\beta}$ attached to two tree-level photon propagators. It is convenient to define
\begin{equation}
\mathscr{B}_\pm^{gg}(\nu) = \mathscr{B}^{gg}(\nu) \pm \nu \, \mathscr{B}^{gg}_{\rm odd}(\nu) \,.
\end{equation}
Using the orthogonality relations \eqref{orthogonality} of the spin-1 harmonics we get, up to longitudinal terms,
\begin{equation}\label{exactphotonpropagator}
\begin{split}
\braket{A_\alpha A_\beta} &=
\int dy \int_{-\infty}^{+\infty} \! d\nu_1 \,\frac{e^2}{\nu_1^2} (\Omega^{(1)}_{\nu_1})_{\alpha\gamma} \ g^{\gamma\delta}
\int_{-\infty}^{+\infty} \! d\nu_2 \sum_{k=0}^{\infty} \left( \frac{2e^2 N_f}{\nu_2^2}\right)^k \times 
\\
&\left( \frac{1}{2} \left((\mathscr{B}_+^{gg}(\nu_2))^k +(\mathscr{B}_-^{gg}(\nu_2))^k\right)(\Omega^{(1)}_{\nu_2})_{\delta\beta} +
\frac{1}{2\nu_2} \left((\mathscr{B}_+^{gg}(\nu_2))^k-(\mathscr{B}_-^{gg}(\nu_2))^k\right) (\Omega^{(1,o)}_{\nu_2})_{\delta\beta}\right) 
\\
&= \int_{-\infty}^{+\infty} \! d\nu \left( \Pi_e(\nu) (\Omega^{(1)}_{\nu})_{\alpha\beta} +  \Pi_o(\nu) (\Omega^{(1,o)}_{\nu})_{\alpha\beta}   \right) \,,
\end{split}
\end{equation}
where the even and odd spectral representation of the exact photon propagator read
\begin{equation}
\begin{split}
\Pi_e(\nu) &=
\frac{e^2}{\nu^2}  \frac{1-2e^2N_f\,\tfrac{\mathscr{B}^{gg}(\nu)}{\nu^2}}{(1-2e^2N_f\,\tfrac{\mathscr{B}^{gg}(\nu)}{\nu^2})^2-(2e^2 N_f \, \tfrac{\mathscr{B}^{gg}_{\rm odd}(\nu)}{\nu} )^2}\,, \\
\Pi_o(\nu) &=
\frac{e^2}{\nu^2}\frac{2e^2N_f\,\tfrac{\mathscr{B}_{\rm odd}^{gg}(\nu)}{\nu^2}}{(1-2e^2N_f\,\tfrac{\mathscr{B}^{gg}(\nu)}{\nu^2})^2-(2e^2 N_f \, \tfrac{\mathscr{B}^{gg}_{\rm odd}(\nu)}{\nu} )^2}\,.
\end{split}
\end{equation}
Let us consider the limit $\nu\to 0$ of these functions, which in turn depends on the asymptotics of $\mathscr{B}^{gg}(\nu)$ and $\mathscr{B}^{gg}_{\rm odd}(\nu)$ for $\nu \to 0$. 
Defining 
\begin{equation}\label{eq:limB}
\underset{\nu\to0}{\lim}\frac{\mathscr{B}^{gg}(\nu)}{\nu^2} = f(e^2,M,B)~,
\end{equation}
we see from \eqref{ggspectral_smallnu} that 
\begin{equation}\label{eq:fdef}
f(e^2,M,B) = \frac{1}{32\pi N_f} 
\sum_{I=1}^{N_f} \bigg( 4b_Im_I - (1-4m_I^2) \psi^{(1)}(\tfrac{1-2b_Im_I}{2}) \bigg) + \mathcal{O}(e^2) \,.
\end{equation}
When all fermions are massless, $m_I=0$ and it simplifies to
\begin{equation}
f(e^2,0,B) = - \frac{\pi}{64} + \mathcal{O}(e^2) \,.
\end{equation}
Note in particular that $\mathscr{B}^{gg}(0) = 0$, consistently with the fact that the (now gauged) $U(1)_g$ is not spontaneously broken. On the other hand for the odd part we have 
\begin{equation}
\mathscr{B}^{gg}_{\rm odd}(0) = \frac{i}{8\pi N_f} \Tr B~.
\end{equation}
As we discuss below, this result is not affected by perturbative corrections. As a result, we have
\begin{equation}\label{eq:limBodd}
\underset{\nu\to0}{\lim} \frac{\mathscr{B}^{gg}_{\rm odd}(\nu)}{\nu}  = \begin{cases}
0~,~~ &\text{if}~\mathrm{Tr}B = 0~,\\
\pm i\infty~,~~&\text{if}~\mathrm{Tr}B \neq 0~,
\end{cases}
\end{equation}

Here we need to make an important qualification about the boundary condition for the photon in the case in which the boundary condition for the Dirac fermions has $\Tr B \neq 0$. As we discuss in the appendix \ref{sec:nonren}, the fact that $\mathscr{B}^{gg}_{\rm odd}(0) \neq 0$ signals that in the theory of free Dirac fermions with this boundary condition there is a boundary anomaly, meaning that the partition function is not invariant under background $U(1)$ gauge transformations such that the parameter is a nontrivial function of the boundary coordinates. The anomaly can be understood as a consequence of the existence of $|\Tr B|$ unbalanced chiral fermionic modes on the 2d boundary. This means that Dirac fermions with this boundary condition cannot be coupled consistently with a gauge field with Neumann boundary condition, see also the discussion in \cite{Carmi:2026pqm}. To understand the correct boundary condition, note that the resummed propagator \eqref{exactphotonpropagator} behaves for small $\nu$ (and at leading order in $e^2$) as
\begin{equation}\label{eq:shiftpole}
\begin{split}
\Pi_e(\nu) &\underset{\nu \to 0}{\sim}
\frac{e^2}{\nu^2 + \frac{e^4}{16 \pi^2} (\Tr B)^2}\,, \\
\Pi_o(\nu) &\underset{\nu \to 0}{\sim} 
\frac{i \Tr B}{4\pi}\frac{e^4}{\nu^2(\nu^2 + \frac{e^4}{16 \pi^2} (\Tr B)^2)}\,.
\end{split}
\end{equation}
We see that the photon pole at $\nu = 0$ is shifted by $\Tr B \neq 0$, and the expressions \eqref{eq:shiftpole} have precisely the form of the photon propagator in Maxwell theory with a Chern-Simons term $\tfrac{ik}{4\pi} a \wedge da$ in the action, at level $k = -\frac{1}{2}\Tr B$ \cite{Bhattacharya:2025udq, Carmi:2026pqm}, which is an integer for even $N_f$. This implies that near the boundary the photon propagator is modified due to the interactions with the Dirac fermions with this (parity-breaking) boundary condition, and takes the same form as in Maxwell-Chern-Simons theory with this level. The boundary conditions that can be consistently imposed on the gauge field are then the same as those in a Maxwell-Chern-Simons theory, namely the chiral Dirichlet conditions \cite{Andrade:2011sx, Carmi:2026pqm}\footnote{Another possibility would be to add $\frac 12 |\Tr B|$ chiral 2d fermions on the boundary, coupled to the Neumann mode of the bulk gauge field in such a way to cancel the anomaly. More generally, one might add any 2d CFT with a $U(1)$ symmetry with the correct anomaly. In this paper we will not consider boundary conditions with additional edge modes at weak coupling, with the exception of brief mentions in section \ref{subsec:FlavSingM} and \ref{subsec:Candid}. We leave a more complete study of these boundary conditions as an interesting direction for the future.}
\begin{equation}
A_+ \underset{z\to 0}{\sim} z^{\Delta_+-1} \, \frac{2\pi}{k}\,j_+ ~, \qquad A_- \underset{z\to 0}{\sim} \frac{2\pi}{k} \,j_-~,
\end{equation}
where $\pm$ denotes the boundary components in the coordinates $x^{\pm} = x^1\pm i x^2$. Here $j_+$ is a vector operator with only $+$ component, and scaling dimension $\Delta_+ = 1 + \frac{|k|e^2}{2\pi} +\mathcal{O}(e^4)$, while $j_-$ is a chiral conserved current of dimension 1. Note that the gauge transformations are now taken to be trivial at the boundary. One can think of $j_-$ as the current associated to the resulting boundary global symmetry, while $j_+$ is a current broken due to the anomaly
\begin{equation}
\partial_-j_+ = - \frac{i k}{8\pi} \varepsilon^{ij} f_{ij}(1+\mathcal{O}(e^2))
=
- \frac{k}{2} t^{(m)} (1+\mathcal{O}(e^2))
~,
\end{equation}
which as a result gets an anomalous dimension. Note that the magnetic tilt operator appears on the right-hand side of the anomaly equation. As a consequence, there is a multiplet recombination: the tilt becomes a descendant of $j_+$ and it stops being protected. This means that the marginal coupling $\theta$ is lifted, and that the dual photon parametrizing the $S^1$ target space gets a mass. As a consistency check, using that \cite{Carmi:2026pqm}
\begin{equation}
\langle j_+(x^+,x^-) j_+(0) \rangle = -\frac{C_+}{(x^+)^{1+\Delta_+}(x^-)^{\Delta_+-1}}~, \quad C_+ = \frac{|k|}{4\pi^2} +\mathcal{O}(e^2)~,
\end{equation}
taking the divergence and then sending $k\to 0$ at the end, one recovers the result \eqref{magnetic-tilt-maxwell} for the two-point function of the tilt operator. Note that while the ordinary Dirichlet boundary condition has a marginal operator $j_+j_-$ whose running breaks the AdS invariance (see footnote \ref{foot:DirPath}), the same operator is irrelevant for chiral Dirichlet. Note also that flipping the sign of $k$ exchanges $+$ and $-$ components. We stress that we are not claiming that $\Tr B \neq 0$ generates a bulk Chern-Simons action, but rather that the consistent boundary condition for the photon after taking into account the interaction with matter is the same as the boundary condition in the free Maxwell-Chern-Simons theory with level $k = -\frac{1}{2}\Tr B$.

It is interesting to contrast this with the flat space result for the Chern-Simons level generated by integrating out massive fermions. In AdS the shift of the photon pole induced by fermions is entirely due to the matrix $B$ having a non-vanishing trace, while it is insensitive to the fermion mass $M$, even if the latter breaks parity explicitly, as long as the mass is sufficiently small compared to the AdS scale \cite{Dimofte:2017tpi, Prochazka:2019bhv, Carmi:2026pqm}. The flat-space limit is recovered because $B$ and $M$ anti-align for large AdS radius, namely $\Tr B = -\Tr \text{sign}(M)$. In particular, when $|m_I| > 1/2$ the only unitary boundary condition for the free fermion is $b_I=-\text{sign}(m_I)$ for all $I$. In this range of masses, the parameter $k = -\frac{1}{2}\Tr B$ entering the chiral Dirichlet conditions agrees with the well-known flat-space result for the induced Chern-Simons level,
\begin{equation}
k = \frac{1}{2} \sum_{I=1}^{N_f} \text{sign}(m_I) \,.  
\end{equation}

From the exact photon propagator we can compute the spectral representation of the magnetic current two-point function in QED as
\begin{align}
\begin{split}\label{eq:JmJm}
\braket{J^m_\alpha J^m_\beta} &= -\frac{1}{4\pi^2} {\mathscr{D}_\alpha}^\rho {\mathscr{D}_\beta}^\sigma \braket{A_\rho A_\sigma} \\&=
-\frac{1}{4\pi^2} \int_{-\infty}^{+\infty} \! d\nu \left( \nu^2 \Pi_e(\nu) (\Omega^{(1)}_{\nu})_{\alpha\beta} +  \nu^2 \Pi_o(\nu) (\Omega^{(1,o)}_{\nu})_{\alpha\beta}   \right) \,, 
\end{split}
\end{align}
where we used \eqref{conversion_CS} twice. We then extract the tilt of the magnetic symmetry using \eqref{eq:CtB} as
\begin{equation}\label{formulamagnetictilt}
C_t^{(m)}  = \frac{1}{2\pi^3} \lim_{\nu\to0} \nu^2 \Pi_e(\nu)\,.   
\end{equation}
From \eqref{eq:limB}-\eqref{eq:limBodd} we see that this limit gives
\begin{equation}\label{fullmagnetictilt-2}
C_t^{(m)} = 
\begin{cases}
    \dfrac{e^2}{2\pi^3} \dfrac{1}{1-2e^2 N_f f(e^2,M,B)}  \qquad & \text{if } \Tr B=0  \\
    0 \qquad &\text{if } \Tr B \neq 0  
\end{cases} \,.
\end{equation}
We stress that this is an exact answer for $C_t^{(m)}$, though parametrized in terms of the unknown function $f(e^2,M,B)$ defined by \eqref{eq:limB}, of which we know the explicit expression \eqref{eq:fdef} at leading order. We can still make a number of interesting observations from this parametrization. 

\begin{figure}[t]
    \centering
    \includegraphics[
        scale=1,page=1,
        trim={3.45cm 21.1cm 3.63cm 2.52cm},clip
    ]{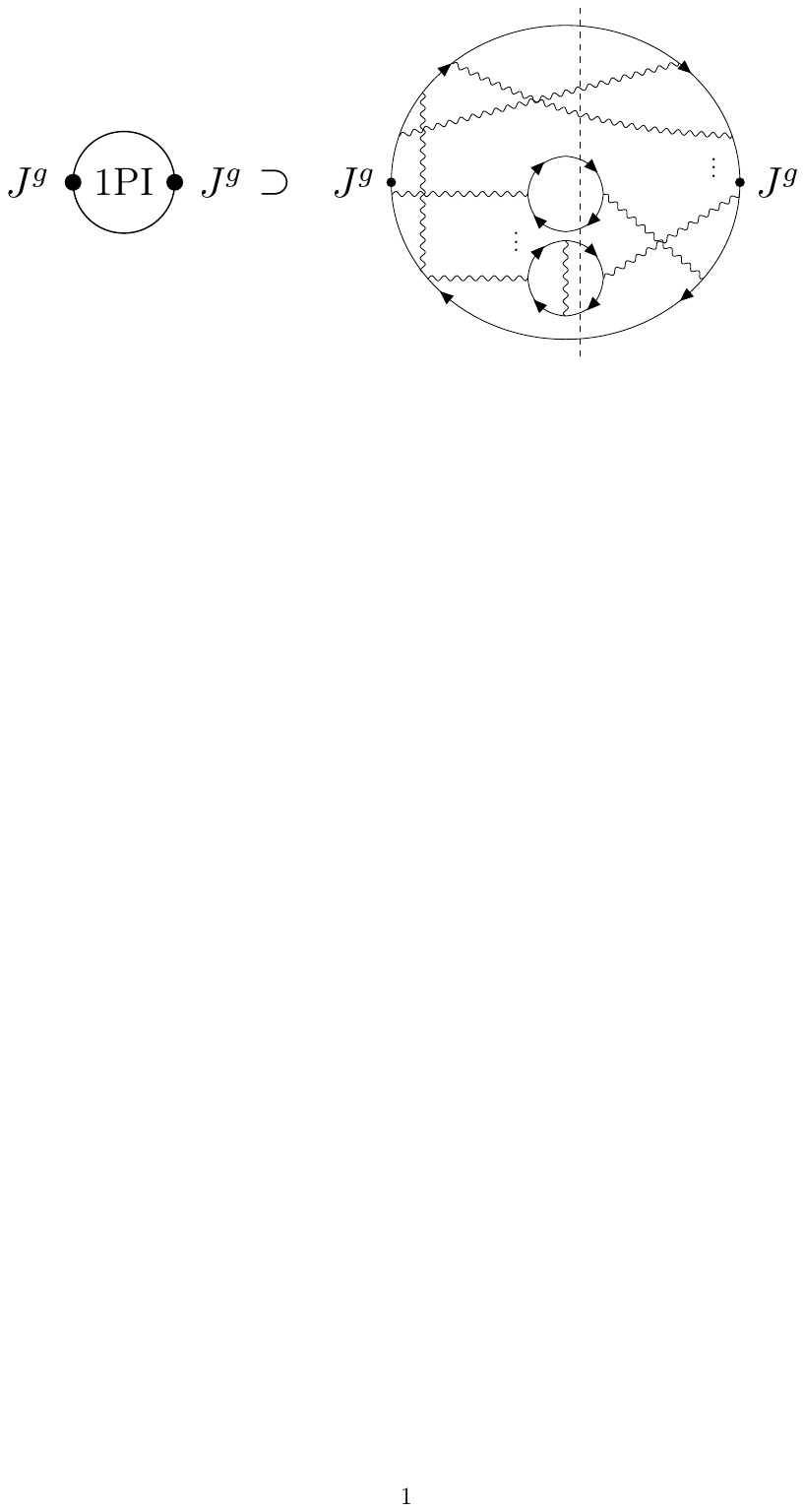}
    \caption{A generic 1PI contribution to the 2-point correlator of the gauged current. A cut through the diagram tells us what multi-particle operator of the free theory appears in the BOE expansion at this order. Lines that are not cut compute perturbative corrections to the scaling dimension and/or the BOE coefficient.}
    \label{fig:bubblecut}
\end{figure}

First, taking $\Tr B=0$, we note that if at some finite coupling the theory were to transition to a Higgs phase for the photon, with $\mathscr{B}^{gg}(0)\neq 0$, then $f = \infty$ and $C_t^{(m)} = 0$. This is consistent with the fact that the $U(1)_m$ magnetic symmetry is unbroken in the Higgs phase of 3d Abelian gauge theories. Let us explain why such a transition cannot happen at any order in $e^2$. In figure \ref{fig:bubblecut} we depict a generic contribution to the 1PI two-point function of the current.
The propagators crossed by a cut through the diagram identify a multi-particle operator of the free theory that appears in the BOE of the two-point function at this order, while the lines that are not cut compute subleading perturbative corrections to the contribution of this operator to the two-point function (i.e.~they correct the leading scaling dimension or BOE coefficient) \cite{Ponomarev:2019ofr, Meltzer:2019nbs}. 
A generic cut goes through a number $N_b$ of fermionic bubbles and $N_a$ of photon propagators. This corresponds to an operator containing fermions $\overline{\psi}_{I_a}$ and $\psi^{I_a}$ for each cut bubble, $a=1,\dots N_b$, $N_a$ powers of the operator $a_i$, and in addition may contain $k$ derivatives. In order for $a_i$ insertions to be compatible with gauge invariance, they should either arise from a covariant derivative acting on the fermions, or they should be combined with a derivative to give a field strength $f_{ij}$. This cut results in an operator with tree-level scaling dimension $\Delta = \sum_{a=1}^{N_b} (2 - 2 b^{I_a} m_{I_a}) + N_a + k$ (no sum over $I_a$). The 1PI two-point function has the same kinematical constraints as the full connected two-point function of a conserved operator, as a result operators appearing in the BOE can only have spin 0 or spin 1. As discussed in section \ref{sec:SSBinAdS} the only possibility for spin 0 is a tilt with $\Delta=2$. Therefore, if $\Delta\neq 2$, this operator can only be a spin 1 operator, and regardless of how the dimension gets corrected at higher orders in $e^2$ it can never become a tilt operator. The unitarity bound on the free fermion gives $b^{I_a} m_{I_a} < \frac{1}{2}$,\footnote{We exclude the possibility that the unitarity bound is saturated $b^{I_a} m_{I_a} = \frac{1}{2}$ because in this limit the fermionic operators become local free fermions at the boundary, decoupled from the bulk, and the bulk correlators approach the values obtained with the alternate boundary condition $b^{I_a} \to -b^{I_a}$ \cite{Starinets:1998dt, Ohl:2012bk, Bashmakov:2016pcg}.} therefore the only possibilities to obtain $\Delta = 2$ are: (1) $N_b=k=0$ and $N_a = 2$, (2) $N_b=0$ and $N_a = k = 1$, (3) $N_b=1$,  $N_a = k = 0$, and $m^{I_1}=0$. The possibility (1) is ruled out by gauge invariance, because without any fermionic operators the two $a_i$ insertions need at least $k\geq 2$ to be made gauge invariant. The possibility (2) is ruled out because the cut is going through only one propagator and by definition this is not possible in a 1PI diagram.  The possibility (3) would correspond to a cut crossing precisely the tree level $\langle J^g J^g \rangle$ bubble, and we can exclude a $\Delta=2$ scalar from this cut because we know that in the free theory this current contains no tilt operator. This implies that $\mathscr{B}^{gg}(0)=0$ to all orders in $e^2$. Since $\mathscr{B}^{gg}(\nu)$ is even and meromorphic, it must be $\mathcal{O}(\nu^2)$ for small $\nu$, and, as a result, $f$ is finite to all orders in $e^2$ when $|m_I|<1/2$. 

Secondly, if $\Tr B \neq 0$ we see that also $C_t^{(m)} = 0$. This is consistent with the observation above that with the chiral Dirichlet boundary condition there is no protected tilt operator and the magnetic symmetry is unbroken, similarly to what happens in free Maxwell theory with a Chern-Simons term. From \eqref{eq:JmJm} we also obtain
\begin{equation}
\mathscr{B}^{mm}_{\rm odd}(0)=-\frac{1}{4\pi^2}\lim_{\nu \to 0} \nu^2 \Pi_o(\nu) = \frac{1}{8\pi^2N_f \mathscr{B}^{gg}_{\rm odd}(0)} \,.
\end{equation}
Thanks to the nonrenormalization theorem for $\mathscr{B}_{\rm odd}(0)$ of a global symmetry current, discussed in appendix \ref{sec:nonren}, also $\mathscr{B}^{gg}_{\rm odd}(0)$ cannot renormalize, and the conclusion that $C_t^{(m)} = 0$ for $\Tr B \neq 0$ holds to all orders in perturbation theory.

\subsection{Mixing Between Flavor and Magnetic Currents}
\label{subsec:current_mixing}
In this section, we compute the contribution of the electromagnetic interaction to the coefficients of the tilt two-point functions associated to the mixing between flavor currents among themselves and with the magnetic current, in the generic case where fermions have masses $m_I$.

\subsubsection{Flavor/Magnetic Mixing}
\begin{figure}[t]
        \centering
        \includegraphics[scale=1.75, page=1,trim={6.3cm 18cm 11.25cm 10.58cm}, clip]{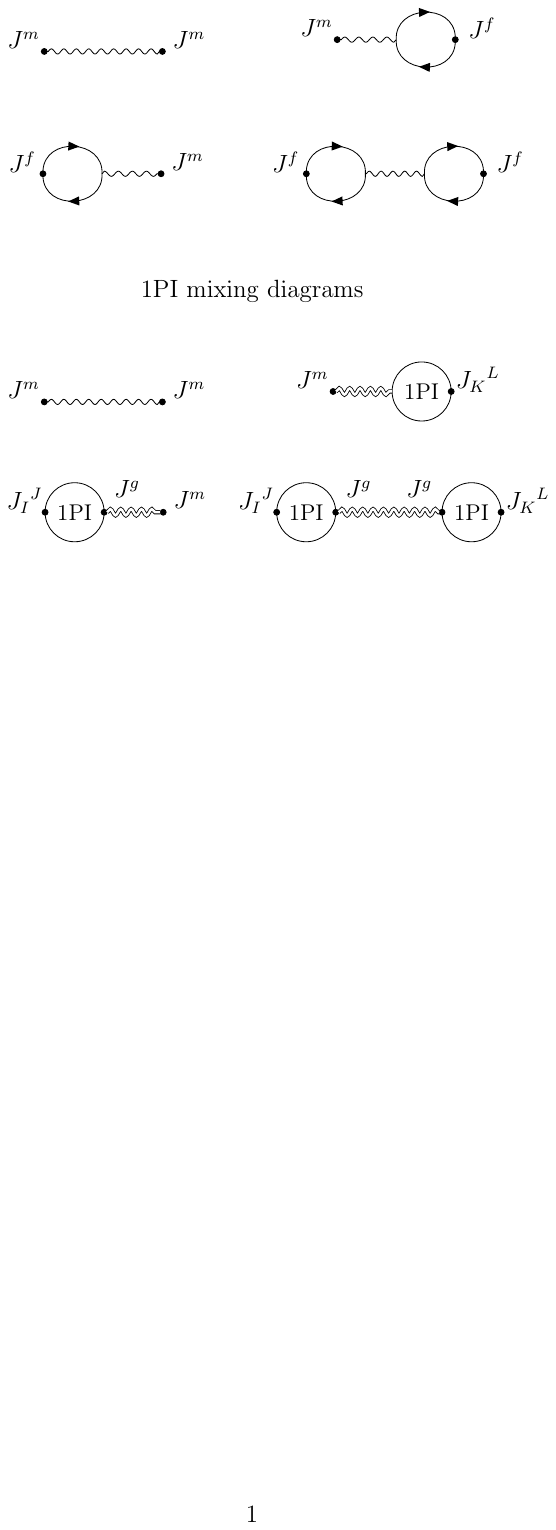}
        \caption{The diagram contributing to the mixed correlator between the flavor current ${J_{\alpha I}}^{J}$ (written in the ${E_I}^J$ basis) and the magnetic current $J^m_\beta$. The bubble represents the 1PI correlator $\braket{{J_{\alpha I}}^{J} J_\gamma^g}$, whereas the double wiggly line represents the exact photon propagator $\braket{A_\gamma A_\delta}$. The $\braket{{J_{\alpha I}}^{J}J_\beta^m}$ correlator is obtained by applying $\frac{i}{2\pi} {\mathscr{D}_\beta}^\delta$ to the $\braket{{J_{\alpha I}}^{J}A_\delta}$ correlator.}
    \label{figure:mixed_current_correlator_1PI-IJ-m}
\end{figure}
Let us start by considering the mixing between a generic flavor current ${(J_\alpha)_I}^{J}$ (written in the ${E_I}^{J}$ basis) and the magnetic current $J_\beta^m$.
At tree level this mixing obviously vanishes, whereas in the interacting theory it is captured to all orders in perturbation theory by the diagram in figure \ref{figure:mixed_current_correlator_1PI-IJ-m}. Its building blocks are the exact 1PI bubble between the flavor and the gauge currents,\footnote{The flavor structure of the exact 1PI bubble must be proportional to the available structures $\delta_I^{J}$, ${B^I}_J$, and ${M^I}_J$. In the diagonal basis we are working in this implies that it is proportional to $\delta_I^{J}$ with coefficients that depend on $I$.}
\begin{equation}\label{1PIflavorgauge}
\langle {J_{\alpha I}}^{J} J_{\gamma}^g \rangle
=  \delta_I^J\int_{-\infty}^{+\infty} d\nu
    \left( \mathscr{B}^{Ig}(\nu)(\Omega^{(1)}_\nu)_{\alpha\gamma} +
    \mathscr{B}^{Ig}_{\rm odd}(\nu)(\Omega^{(1,o)}_\nu)_{\alpha\gamma} \right)\,,    
\end{equation}
and the exact photon propagator \eqref{exactphotonpropagator}. The full correlator reads
\begin{equation}
\begin{split}
    \langle {J_{\alpha I}}^{J} J^m_\beta \rangle
    = \, & \frac{i}{2\pi} \mathscr{D}_\beta^{\ \delta} \langle {J_{\alpha I}}^{J} A_\delta \rangle
    = \frac{i}{2\pi} \int \! dy \,
   \sqrt{2N_f} \langle {J_{\alpha I}}^{J} J_\gamma^g \rangle  \,g^{\gamma\gamma'} \mathscr{D}_\beta^{\ \delta} \langle A_{\gamma'} A_\delta \rangle \\
   = \, & \frac{i\sqrt{2N_f}}{2\pi} \delta_I^{J} \int dy 
   \int_{-\infty}^{+\infty} \! d\nu_1  \left( \mathscr{B}^{Ig}(\nu_1)(\Omega^{(1)}_{\nu_1})_{\alpha\gamma} +
    \mathscr{B}^{Ig}_{\rm odd}(\nu_1)(\Omega^{(1,o)}_{\nu_1})_{\alpha\gamma} \right) \\
    &\times \ g^{\gamma\gamma'} \int_{-\infty}^{+\infty} \! d\nu_2 \left( \nu_2^2 \, \Pi_o(\nu_2) (\Omega^{(1)}_{\nu_2})_{\gamma'\beta} +  \Pi_e(\nu_2) (\Omega^{(1,o)}_{\nu_2})_{\gamma'\beta}   \right) \\
   = \, & \frac{i\sqrt{2N_f}}{2\pi} \delta_I^{J} \int_{-\infty}^{+\infty} \! d\nu
   \bigg( \nu^2 \left( \mathscr{B}^{Ig}_{\rm odd}(\nu) \Pi_e(\nu) + \mathscr{B}^{Ig}(\nu) \Pi_o(\nu) \right)(\Omega^{(1)}_{\nu})_{\alpha\beta} \\
   &+ \left( \mathscr{B}^{Ig}(\nu) \Pi_e(\nu) + \nu^2 \, \mathscr{B}^{Ig}_{\rm odd}(\nu) \Pi_o(\nu) \right) (\Omega^{(1,o)}_{\nu})_{\alpha\beta}\bigg) \,,
\end{split}
\end{equation}
We can then extract the mixed tilt of the flavor and magnetic symmetries using \eqref{eq:CtB} as
\begin{equation}
{(C_t^{(m)})_I}^J = -\frac{i \sqrt{2N_f}}{\pi^2} \delta_I^{J} \lim_{\nu\to0} \nu^2\left( \mathscr{B}^{Ig}_{\rm odd}(\nu) \Pi_e(\nu) + \mathscr{B}^{Ig}(\nu) \Pi_o(\nu) \right)\,.   
\end{equation}
In order to compute this limit, we need the $\nu=0$ values of $\mathscr{B}^{Ig}(\nu)$ and $\mathscr{B}^{Ig}_{\rm odd}(\nu)$. At leading order, we computed them in \eqref{mixedspectral_smallnu} to be
\begin{equation}\label{bubbleatnu0}
\mathscr{B}^{Ig}(0) = 0 \,, \qquad \mathscr{B}_{\rm odd}^{Ig}(0) = \frac{i \, b_I}{4\pi \sqrt{2N_f}} \,.
\end{equation}
As in the discussion of the two-point function of the gauged current in the previous section, these results are not corrected at any order in perturbation theory. For the even bubble $\mathscr{B}^{Ig}(0)$ the diagrammatic analysis of the previous section carries through, since the tree-level dimensions of operators obtained by applying any cut through the 1PI $\langle {J_{\alpha I}}^{J} J^g \rangle$ bubble coincide with those obtained by cuts of the 1PI $\langle J^g J^g \rangle$ bubble. Therefore, a tilt operator cannot appear in the BOE decomposition of this bubble, to all orders in $e^2$. For the odd bubble $\mathscr{B}_{\rm odd}^{Ig}(0)$, we can consider a theory in which the symmetry with generator $I$ is also coupled to a $U(1)$ gauge field, and relate it to the mixed coefficient $\mathscr{B}_{\rm odd}(0)$ between the magnetic currents of the two gauged $U(1)$'s. As a result, it is protected by the nonrenormalization theorem in the appendix \ref{sec:nonren}.
 
We then get
\begin{equation}\label{mixingoffdiagonal}
{(C_t^{(m)})_I}^J = -\frac{i \sqrt{2N_f}}{\pi^2} \delta_I^{J} \mathscr{B}^{Ig}_{\rm odd}(0) \lim_{\nu\to0} \nu^2 \Pi_e(\nu)
= \frac{1}{4\pi^3} \delta_I^{J} b_I \lim_{\nu\to0} \nu^2 \Pi_e(\nu) = C_t^{(m)} \frac{b_I}{2} \delta_I^{J}\,,   
\end{equation}
where $C_t^{(m)}$ is given in \eqref{fullmagnetictilt-2}. Notice that this result does not depend on the fermion mass matrix $M$, which only determines which subgroup of $SU(N_f)$ is the actual global symmetry. We can thus also write it in terms of the conventional $SU(N_f)$ generators $T^a$ and in a generic basis for $B$ as
\begin{equation}\label{mixingoffdiagonal_generic}
C_t^{(a,m)} = \frac{1}{2} C_t^{(m)} \Tr(B\,T^a) \,.   
\end{equation}

This result implies that if $\Tr B \neq 0$ there is no mixed tilt between flavor and magnetic symmetries, whereas if $\Tr B = 0$ there is a nontrivial mixing between the magnetic symmetry and the $U(1)_f \subset SU(N_f)$ Abelian flavor symmetry with generator \eqref{generator_unbroken_u(1)} (which is always preserved by any mass $M$).

To show this fact, it is convenient to write the $U(1)^{N_f}$ generators that can possibly mix with $U(1)_m$ in the basis selected by the decomposition \eqref{B_induced_SSB} in the case $\Tr B=0$, i.e.~when $N_+=N_-=N_f/2$.\footnote{According to \eqref{mixingoffdiagonal} only the Abelian generators of $U(1)^{N_f} \subset U(N_f)$ can mix with the magnetic symmetry. This must be the case because the non-Abelian currents carry flavor charge whereas the photon is neutral.} We have the following Abelian generators:
\begin{itemize}
    \item The traceless Hermitian generators of the $N_f-2$ $U(1)$ factors inside $SU(N_f/2)_+ \times SU(N_f/2)_-$ can be chosen to be proportional to
    \begin{equation}\label{basis+-}
    \begin{split}
    &H_+= {E_I}^I-{E_J}^J  \,, \quad I \neq J : \ b_I=b_J=+1 \,, \\
    &H_-= {E_I}^I-{E_J}^J  \,, \quad I \neq J : \ b_I=b_J=-1 \,. \\
    \end{split}
    \end{equation}
    There are indeed $N_f/2-1$ linearly independent generators for each of the $H_+$ and $H_-$ type (e.g.~one can fix $J$ to be any of the values corresponding to $b_J$ of the prescribed sign, and then let $I$ run over all other $N_f/2-1$ values corresponding to $b_I=b_J$). The coefficient of the tilt two-point function reads
    \begin{equation}
    C_t^{(\pm,m)} \propto C_t^{(m)} \sum_{I,J : \ b_I=b_J=\pm 1} \frac{b_I-b_J}{2} = 0 \,.  
    \end{equation}
    
    \item The generator of the (gauged) diagonal $U(1)_g$ subgroup is 
    \begin{equation}\label{basis_id}
    T_g = \frac{1}{\sqrt{2N_f}} \mathds{1} = \frac{1}{\sqrt{2N_f}}\sum_{I=1}^{N_f} {E_I}^I \,,    
    \end{equation}
    which leads to
    \begin{equation}
    C_t^{(g,m)} = \frac{1}{\sqrt{2N_f}} C_t^{(m)} \sum_{I=1}^{N_f} \frac{b_I}{2} \propto \Tr B = 0 \,.  
    \end{equation}
    
    \item The generator of the $U(1)_f$ subgroup is obtained by plugging $\Tr B=0$ (i.e.~$N_+=N_-=N_f/2$) in \eqref{generator_unbroken_u(1)}, leading to 
    \begin{equation}
    T_f = \frac{1}{\sqrt{2N_f}} B \,.    
    \end{equation}
    It is more convenient to adopt a normalization where fundamental fermions carry unit charge under $U(1)_f$, leading to a $\sqrt{2N_f}$ rescaling of the flavor generator (similar to what happens for the conventionally normalized $U(1)_g$ gauge group), namely
    \begin{equation}\label{basis_B}
    \widehat{T}_f = B = \sum_{I=1}^{N_f} b_I {E_I}^I \,.    
    \end{equation}
    This leads to
    \begin{equation}\label{eq:Ctfm}
    C_t^{(f,m)} = C_t^{(m)} \sum_{I=1}^{N_f} \frac{(b_I)^2}{2} = \frac{N_f}{2} \, C_t^{(m)} \,.  
    \end{equation}  
    Thanks to the absence of corrections to \eqref{bubbleatnu0} explained above, this relation between $C_t^{(f,m)}$ and $C_t^{(m)}$ holds to all orders in $e^2$.
\end{itemize}

\subsubsection{Flavor/Flavor Two-point Function}
\begin{figure}[t]
        \centering
        \includegraphics[scale=1.75, page=2,trim={6.04cm 25.99cm 6.06cm 2.45cm}, clip]{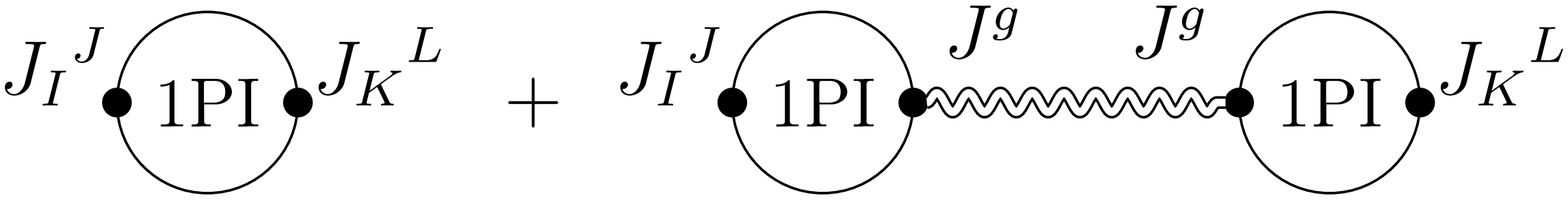}
        \caption{Diagrams contributing to the two-point function of the flavor current. The bubble on the left represents the full 1PI two-point function. The missing 1P-reducible diagrams are those on the right: the bubbles represent the 1PI correlators $\braket{{J_{\alpha I}}^{J} J_\gamma^g}$ and $\braket{J_\delta^g {J_{\beta K}}^{L}}$, whereas the double wiggly line represents the exact photon propagator $\braket{A_\gamma A_\delta}$. The latter is the only diagram contributing to the tilt of flavor currents that do not have a tilt in their BOE at the tree level.}
    \label{figure:mixed_current_correlator_1PI-IJ-KL}
\end{figure}
Let us now consider the two-point function purely in the flavor sector. In particular, we are interested in showing the appearance of a tilt due to the interaction with the gauge field, even for currents that are unbroken at tree-level. The diagrams contributing to the two-point function are depicted in figure \ref{figure:mixed_current_correlator_1PI-IJ-KL}.

For the diagrams on the left, i.e.~the 1PI $\braket{{J_{I}}^{J} {J_{K}}^{L}}$ correlator, we can apply a similar logic as in section \ref{subsec:ExPhProp}. Compared to the discussion for the $\braket{J^g J^g}$ bubble, the only difference is that now the cut can also go through an external fermionic bubble connecting ${J_{I}}^{J}$ to ${J_{K}}^{L}$, in which case the fermionic operators contributing will be $\overline{\psi}_I$ and $\psi^J$ possibly with $I\neq J$ (or with $I$ and $J$ exchanged). The dimension of the operator appearing in the BOE through this cut then has a contribution $\Delta = 2 - b^I m_I - b^J m_J + \dots$. Requiring that the current is  not explicitly broken by the bulk mass we need $m_J = m_I$, so this contribution is $\Delta =  2 - (b^I + b^J)m_I+ \dots$. If all the other contributions to the dimension are set to zero, we can then obtain $\Delta = 2$ by choosing $b^I = -b^J$. However this is precisely the condition under which the current is spontaneously broken by the boundary condition already in the free fermion theory, and we are then simply restating that in this case the current contains a tilt operator at the tree level, visible by a cut of the bubble at leading order. If instead the current is not broken in the free theory, one has $b^I = b^J$ and $\Delta$ has precisely the same expression as in the discussion of the $\braket{J^g J^g}$ bubble. This proves that to all orders in perturbation theory a tilt operator will not be generated by this diagram, unless it is already present at the tree level.

We then focus on the diagram on the right in figure \ref{figure:mixed_current_correlator_1PI-IJ-KL}, whose building blocks are the 1PI mixed correlator in \eqref{1PIflavorgauge} and the photon propagator in \eqref{exactphotonpropagator}. Notice that this diagram gives a contribution to a mixed correlator that was vanishing at tree level, because it involves only the $U(1)^{N_f} \subset U(N_f)$ currents that commute with $B$ and thus are preserved by the boundary conditions for free fermions. The explicit computation of the diagram gives
\begin{equation}
\begin{split}
    \langle {J_{\alpha I}}^{J} {J_{\beta K}}^{L} \rangle
    &=  2N_f\int \! dy \,
    \langle {J_{\alpha I}}^{J} J_\gamma^g \rangle  \,g^{\gamma\gamma'} \langle A_{\gamma'} A_{\delta'} \rangle \,g^{\delta'\delta} \langle J^g_\delta {J_{\beta K}}^{L} \rangle \\
   &= 2N_f \, \delta_I^{J} \delta_K^{L}  
   \int_{-\infty}^{+\infty} \! d\nu \left( \mathscr{B}^{f,IK}(\nu)(\Omega^{(1)}_\nu)_{\alpha\beta} +
    \mathscr{B}^{f,IK}_{\rm odd}(\nu)(\Omega^{(1,o)}_\nu)_{\alpha\beta} \right) \,,
\end{split}
\end{equation}
where
\begin{equation}
\begin{split}
\mathscr{B}^{f,IK}(\nu) &= \Pi_e(\nu) \left(\mathscr{B}^{Ig}(\nu) \mathscr{B}^{Kg}(\nu)  + \nu^2 \mathscr{B}^{Ig}_{\rm odd}(\nu) \mathscr{B}^{Kg}_{\rm odd}(\nu) \right) \\
&+ \nu^2 \, \Pi_o(\nu)\left(\mathscr{B}^{Ig}(\nu) \mathscr{B}^{Kg}_{\rm odd}(\nu)  + \mathscr{B}^{Ig}_{\rm odd}(\nu) \mathscr{B}^{Kg}(\nu) \right) \,,
\end{split}
\end{equation}
and
\begin{equation}
\begin{split}
\mathscr{B}^{f,IK}_{\rm odd}(\nu) &= \Pi_e(\nu) \left(\mathscr{B}^{Ig}(\nu) \mathscr{B}^{Kg}_{\rm odd}(\nu)  + \mathscr{B}^{Ig}_{\rm odd}(\nu) \mathscr{B}^{Kg}(\nu) \right) \\
&+ \Pi_o(\nu)\left(\mathscr{B}^{Ig}(\nu) \mathscr{B}^{Kg}(\nu)  + \nu^2 \mathscr{B}^{Ig}_{\rm odd}(\nu) \mathscr{B}^{Kg}_{\rm odd}(\nu) \right) \,.
\end{split}
\end{equation}
Using \eqref{formulamagnetictilt} and \eqref{bubbleatnu0}, we then get the coefficient of the flavor tilt two-point function induced by the electromagnetic interaction from \eqref{eq:CtB} as
\begin{equation}
(C_t)_{I K}^{\ JL}
=  -\frac{4N_f}{\pi} \delta_I^{J} \delta_K^{L}  \mathscr{B}_{\rm odd}^{Ig}(0) \mathscr{B}_{\rm odd}^{Kg}(0) \, \lim_{\nu\to0} \nu^2 \Pi_e(\nu)
= C_t^{(m)} \frac{b_I b_K}{4} \delta_I^{J} \delta_K^{L} \,,
\end{equation}
where $C_t^{(m)}$ is given in \eqref{fullmagnetictilt-2}, so that it is non-vanishing only when $\Tr B=0$.  As in the case of the flavor/magnetic mixing, also this result does not depend on the fermion mass matrix $M$, and can be written in terms of the conventional $SU(N_f)$ generators $T^a$ and in a generic basis for $B$ as
\begin{equation}\label{mixingdiagonal_generic}
C_t^{ab} = \frac{1}{4} C_t^{(m)} \Tr(B\,T^a) \Tr(B\,T^b) \,.   
\end{equation}

Using the same basis as in \eqref{basis+-}, \eqref{basis_id}, and \eqref{basis_B} for the Abelian currents, it is easy to verify that all tilt coefficients vanish, except for the diagonal one associated to the $U(1)_f$ current two-point function,
\begin{equation}
C_t^{(f)} = \sum_{I,K=1}^{N_f} b_I b_K (C_t)_{I K}^{\ IK} = \frac{C_t^{(m)}}{4}  \sum_{I,K=1}^{N_f} (b_I)^2 (b_K)^2 = \frac{N_f^2}{4} C_t^{(m)} \,.
\end{equation} 
Similarly to the relation \eqref{eq:Ctfm} above, we emphasize that the result connecting $C_t^{(f)}$ to $C_t^{(m)}$ holds to all orders in perturbation theory (though we have only computed the explicit form of the function $f(e^2,M,B)$ appearing in \eqref{fullmagnetictilt-2} at the leading order).

\subsection{Tilt Coefficients and Symmetry Breaking Patterns in QED} \label{subsec:SBPQED}
Let us summarize the results that we got so far about the tilt coefficients associated to the two-point functions of magnetic and flavor currents in the free theory and in QED.
\begin{itemize}
    \item In the theory of the free photon with no bare Chern-Simons term and Neumann boundary condition, labeled by $\theta \in [0,2\pi)$, the $U(1)_m$ magnetic symmetry is spontaneously broken, leading to the tilt coefficient in \eqref{magnetic-tilt-maxwell}. Monopole operators $\mathcal{M}_{q_m}$ condense for any value of the magnetic charge $q_m \in \mathbb{Z}$, so that $\braket{\mathcal{M}_{q_m}}_\theta = e^{iq_m\theta} \braket{\mathcal{M}_{q_m}}_{\theta=0} \neq 0$.

    \item In the theory of $N_f$ free fermions, a generic ${J_I}^J$ flavor current of the massless theory is conserved upon adding a generic diagonal mass matrix, ${M^I}_J=m_I \delta^I_J$, when $m_I=m_J$. This current is unbroken if $b_I=b_J$ (this clearly includes all $U(1)^{N_f-1}$ Abelian flavor currents, which are linear combinations of ${J_I}^{I}$). Instead, it is spontaneously broken if $b_I=-b_J$, leading to the tree-level tilt coefficient in \eqref{massive-tilt-generic}. This pattern of spontaneous symmetry breaking is due to a non-vanishing vacuum expectation value of the fermion bilinear, $\left\langle \overline{\Psi}_I \Psi^J \right\rangle = -\frac{1-4m_I^2}{8\pi}\,{B_I}^J$.
\end{itemize}

Adding the electromagnetic interaction, we need to distinguish the two cases below.

\subsubsection{$\Tr B \neq 0:$ Unbroken Magnetic Symmetry}
    When $\Tr B \neq 0$, the fermion loop changes the behavior of the photon propagator near the boundary and Neumann is not a consistent boundary condition, a minimal choice (without the addition of boundary modes) is instead the chiral Dirichlet condition, the same boundary condition one would impose in free Maxwell-Chern-Simons theory with level $k=-\frac{1}{2}\Tr B$. As a consequence, if parity were a symmetry to begin with, then it would be spontaneously broken. Instead, the magnetic symmetry is unbroken as its associated tilt vanishes. The boundary $\theta$ parameter is lifted and is not a modulus when $\Tr B \neq 0$, and all monopole operators have a vanishing vacuum expectation value.
    
    The tilt for the flavor symmetries has the same index structure as in the case of $N_f$ free fermions, with a coefficient that receives loop corrections in $e^2$. In particular, all the $U(1)^{N_f-1}$ Abelian flavor currents do not have a tilt and are unbroken. For the non-diagonal currents, only the left diagram in figure \ref{figure:mixed_current_correlator_1PI-IJ-KL} contributes, and as we discussed in section \ref{subsec:current_mixing} it gives a tilt only if it is already present at the tree-level. We thus have
    \begin{equation}\label{free-theory-summary}
    C_t^{(m)} = 0 \,, \qquad (C_t)_{I K}^{\ JL} = \begin{cases}
   \left( \dfrac{1-4m_I^2}{4\pi^2} + e^2g_I(e^2,M,B)\right)
    \delta_I^{L}\delta_K^{J} \qquad  &\text{if } b_I = -b_J  \\
    0 \qquad &\text{if } b_I = b_J
    \end{cases} \,,   
    \end{equation}
    where $g_I(e^2,M,B)$ (perturbatively computable) encodes the corrections due to the coupling for the currents that were already spontaneously broken at the tree level. Note that the tilt disappears at leading order for $|m_I| = 1/2$, for the reason we explained under equation \eqref{massive-tilt-generic}. Since the tilt cannot first appear at subleading order in $e^2$, the unknown function must satisfy
    \begin{equation}
    g_I(e^2,M,B)\big|_{|m_I|=1/2} = 0 \,.     
    \end{equation}

    The spontaneous symmetry breaking pattern is thus analogous to the case of $N_f$ massive free fermions, and is driven by the condensation of fermion bilinears only,
    \begin{equation}
    \braket{\overline{\Psi}_I \Psi^J} = C_I(e^2, M,B){B_I}^J   \,, 
    \end{equation}
    where the function $C_I(e^2, M, B)$ (with $C_I(0, M,B)=-\frac{1-4m_I^2}{8\pi}$) can be computed order by order in perturbation theory.

\subsubsection{$\Tr B=0:$ Unbroken Combination of Magnetic and Flavor Symmetries}
\label{subsection:brokenunbrokencurrents}

    When $\Tr B = 0$, we can retain the Neumann boundary condition for the dynamical gauge field. If parity were a symmetry to begin with, it is unbroken if and only if each pair of fermions with opposite masses has opposite eigenvalues of $B$. This is automatic when all $|m_I|$ are equal, including the massless case, otherwise it is a stronger requirement than $\Tr B=0$ (see the discussion in section \ref{subsec:fermions_candp}). The tilt for the flavor symmetries has the same index structure as in the case of $N_f$ free fermions, with a coefficient that receives loop corrections in $e^2$ as in \eqref{free-theory-summary}. The only difference is that there is a non-diagonal sector of $U(1)$ symmetries that mix, involving (for any mass matrix $M$) the $U(1)_m$ magnetic symmetry and the $U(1)_f$ flavor symmetry generated by $B$, as
    \begin{equation}\label{matrixtilt}
        \begin{pmatrix}
        C_t^{(m)} &  C_t^{(m,f)} \\
        C_t^{(m,f)} & C_t^{(f)}
        \end{pmatrix} = \frac{e^2}{2\pi^3} \frac{1}{1-2e^2 N_f f(e^2,M,B)}
        \begin{pmatrix}
        1 &  N_f/2 \\
        N_f/2 & N_f^2/4
        \end{pmatrix} \,,
    \end{equation}
    where
    \begin{equation}\label{f_function_formula}
    f(e^2,M,B) = \lim_{\nu\to 0} \frac{\mathscr{B}^{gg}(\nu)}{\nu^2} = \frac{1}{32\pi N_f} 
\sum_{I=1}^{N_f} \bigg( 4b_Im_I - (1-4m_I^2) \psi^{(1)}(\tfrac{1-2b_Im_I}{2}) \bigg) + \mathcal{O}(e^2) \,.
    \end{equation}

Let us further analyze the consequences of the mixing between the magnetic and flavor currents in \eqref{matrixtilt}, which are normalized as
\begin{equation}
J^m_\mu = \frac{i}{4\pi} \varepsilon_{\mu\nu\rho} F^{\nu\rho} \,, \qquad J^f_\mu = i \,\overline{\Psi}_I \Gamma_\mu {B^I}_J \Psi^J \,, 
\end{equation}
where $\Tr B=0$. In this way, in our basis where $B$ is diagonal, the flavor charge of each fundamental fermion is $q_I^f=-b_I$. The matrix \eqref{matrixtilt} has vanishing determinant with exactly one vanishing eigenvalue. This implies that its null eigenvector corresponds to an unbroken current,
\begin{equation}\label{Abelianunbroken}
J_\mu^\text{unbroken} = \frac{1}{2} \left( \frac{N_f}{2} J^m_\mu - J^f_\mu \right) \,,
\end{equation}
where we chose the normalization such that gauge invariant bulk operators carry integer unbroken charges. (Of course the overall sign is arbitrary but we fix it to be positive.)

All other linear combinations of $J_\mu^m$ and $J_\mu^f$ have vanishing mixed tilt with $J_\mu^{\rm unbroken}$ and are spontaneously broken, with a value of $C_{t}$ that depends on the choice of linear combination. We fix the normalization of the broken current such that it has the same tilt coefficient $C_t^{(m)}$ as the magnetic current, so that its spontaneous breaking is associated to a dual compact scalar with $2\pi$ periodicity, as in the Maxwell case. This does not fix uniquely the broken combination of $J_\mu^m$ and $J_\mu^f$, but gives the following family (up to an arbitrary overall sign which we fix to be positive), labeled by a parameter $r$, 
\begin{equation}\label{Abelianbroken_general}
J_\mu^{\text{broken},r} = J_\mu^m - rJ_\mu^{\rm unbroken} = \frac{1}{2} \left( \left(2-\frac{N_f}{2}r\right) J^m_\mu + r J^f_\mu \right) \,,
\end{equation}
and the further requirement that gauge invariant bulk operators carry integer broken charge imposes $r\in\mathbb{Z}$. A convenient choice is to parametrize the $U(1)_{u} \times U(1)_{b}$ charge lattice such that the two primitive coordinate charges are both realized by monopoles with $q_m=1$, which leads to $r=1$ and
\begin{equation}\label{Abelianbroken}
J_\mu^{\text{broken}} = J_\mu^m -J_\mu^{\rm unbroken} = \frac{1}{2} \left( \left(2-\frac{N_f}{2}\right) J^m_\mu + J^f_\mu \right) \,.
\end{equation}
In appendix \ref{appendix:current_normalization} we give more details about these choices and explain how they are related to the charges of bulk gauge invariant operators.

Given that the magnetic symmetry is spontaneously broken, the symmetry breaking pattern discussed above must be induced by the condensation of magnetically-charged operators, i.e.\ by spin-0 monopole operators. Given the unbroken symmetry in \eqref{Abelianunbroken}, the monopole operators that condense must have
\begin{equation}
q_u=0 \quad \to \quad q_f= \frac{N_f}{2} q_m \,, \quad q_b = q_m \,.
\end{equation}
Thus, when monopole operators with minimal magnetic charge $q_m=1$ (and $q_f=\tfrac{N_f}{2}$) condense, $U(1)_{b}$ is completely broken with no unbroken discrete $\mathbb{Z}_{q_m}$ subgroup. In a weakly-coupled setup like ours, one can compute the monopole vevs to show that -- at least in perturbation theory -- all monopole operators subject to the constraint $q_u=0$ condense, for all $q_m \neq 0$ \cite{DiPietroLanzaNiro:upcoming}. (This is similar to Maxwell theory where all monopoles get a vev.) Thus, the $U(1)_m$ magnetic symmetry as well as $U(1)_b$ are completely broken. As we discussed above, the fermion bilinear also condenses, in an aligned fashion with monopole operators, such that $U(1)_u$ is unbroken. This matches the expected scenario in flat space \cite{Chester:2024waw,Dumitrescu:2024jko}.

\subsection{Free Energy Density}
\label{subsec:free_energy_total}

In this section we compute the free energy density of QED$_3$ perturbatively in $e^2$ as a function of the possible boundary conditions, encoded in the $B$ matrix, with eigenvalues $b^I=\pm 1$.\footnote{Clearly the free energy only depends on the orbit of $B$ under the spontaneously broken global symmetry. For the analogous reason, it does not depend on the boundary $\theta$ parameter, which is a modulus only when $\Tr B=0$.} As explained in the introduction, the goal of this computation is finding out which boundary condition is most stable and therefore a more likely candidate to extrapolate continuously to flat space. Here stability is in the boundary RG sense, and the partition function is sensitive to it through the monotonicity conjecture \cite{Bason:2025sxb}.

Using that the free energy $\mathcal{F}$ is given by
\begin{equation}
\mathcal{F}_{\rm QED} = -\log Z \,, \qquad Z=\int\! \mathcal{D}A\,\mathcal{D}\Psi^I\, \mathcal{D}\overline{\Psi}_I \exp(-S_{\rm QED}) \,,   
\end{equation}
we get that
\begin{equation}
\frac{\partial\mathcal{F}_{\rm QED}}{\partial(\tfrac{1}{e^2})} =
\frac{1}{4}\int_{{\rm AdS}_3} dx \,\braket{F_{\mu\nu}(x)F^{\mu\nu}(x)} \,.
\end{equation}
Using that
\begin{equation}
\braket{F_{\mu\nu}(x)F^{\mu\nu}(x)} = \lim_{x_2 \to x_1} 2g^{\alpha\beta} \, {\mathscr{D}_\alpha}^\rho {\mathscr{D}_\beta}^\sigma \braket{A_\rho(x_1)A_\sigma(x_2)} \,,    
\end{equation}
together with the spectral representation \eqref{exactphotonpropagator} of the exact photon propagator and the relations \eqref{conversion_CS}, \eqref{even-coincident}, and \eqref{odd-vanishes-coincident}, we obtain that the free energy density $\mathfrak{f}_{\rm QED}=\mathcal{F}_{\rm QED}/\text{Vol(AdS}_3)$ can be computed as
\begin{equation}
-e^2 \frac{\partial \mathfrak{f}_{\rm QED}}{\partial e^2} = \frac{1}{4\pi^2} \int_{-\infty}^{+\infty} \! d\nu\, (1+\nu^2) \frac{\nu^2 \,\Pi_e(\nu)}{e^2} \,,
\end{equation}
where
\begin{equation}\label{integrandF}
\frac{\nu^2 \, \Pi_e(\nu)}{e^2} = \frac{1-2e^2N_f\,\tfrac{\mathscr{B}^{gg}(\nu)}{\nu^2}}{\left(1-2e^2N_f\,\tfrac{\mathscr{B}^{gg}(\nu)}{\nu^2}\right)^2-\left(2e^2 N_f \, \tfrac{\mathscr{B}^{gg}_{\rm odd}(\nu)}{\nu}\right)^2}\,,
\end{equation}
and, to all orders in perturbation theory,
\begin{equation}\label{exactbubbleszero}
\mathscr{B}^{gg}(0) = 0 \,, \qquad \mathscr{B}^{gg}_{\rm odd}(0) = \frac{i}{8\pi N_f} \Tr B \,.
\end{equation}

Notice that at leading order in $e^2$ the expression \eqref{integrandF} is equal to one, indeed it is just the spectral representation of the free photon propagator with Neumann boundary condition. This gives a UV divergence in the region $|\nu|\to\infty$ in $\mathfrak{f}_{\rm QED}$, which is proportional to $\log e^2$. However, this does not depend on the $B$ matrix, while we are interested in comparing $\mathfrak{f}_{\rm QED}$ for different choices of boundary conditions, so we can simply subtract it and consider
\begin{equation}\label{FQED_integralformula}
-e^2 \frac{\partial \mathfrak{f}_{\rm QED}}{\partial e^2} = \frac{1}{4\pi^2} \int_{-\infty}^{+\infty} \! d\nu\, (1+\nu^2) \left(\frac{\nu^2 \,\Pi_e(\nu)}{e^2}-1\right) \,.
\end{equation}
Naively, one expands the integrand on the right-hand side in a perturbative expansion in $e^2$ at fixed $\nu$, retains only the terms that do depend on $B$, and then matches term by term in a perturbative expansion of the left hand-side,
\begin{equation}
\mathfrak{f}_{\rm QED} = \sum_{n=0}^{\infty} e^{2n} \,\mathfrak{f}_{\rm QED}^{(n)} \,.
\end{equation}
This determines all the coefficients $\mathfrak{f}_{\rm QED}^{(n)}$ with $n\geq 1$.\footnote{The constant term $\mathfrak{f}_{\rm QED}^{(0)}$ requires more care and is discussed below.} In particular, the leading term in the perturbative expansion of the right-hand side is
\begin{equation}\label{taylorexpansion}
\frac{1}{4\pi^2} \int_{-\infty}^{+\infty} \! d\nu\, (1+\nu^2) \left(2e^2 N_f \frac{\mathscr{B}^{gg}(\nu)|_{e^2=0}}{\nu^2} + \mathcal{O}(e^4)\right) \,.    
\end{equation}

However, the perturbative expansion of the integrand at fixed $\nu$ does not capture the full perturbative expansion of the integral, since the perturbative limit $e^2 \to 0$ does not generically commute with the integral over $\nu$, due to the presence of IR singularities. In particular, while $\mathscr{B}^{gg}(\nu)/\nu^2$ is regular at $\nu=0$, we have that $\mathscr{B}^{gg}_{\rm odd}(\nu)/\nu$ is singular at $\nu=0$ when $\Tr B \neq 0$. In this case, the limit $\nu\to 0$ of \eqref{integrandF} does not commute with its naive $e^2 \to 0$ limit.\footnote{We already encountered the same phenomenon in the computation of the tilt of the magnetic symmetry. A naive perturbative expansion of the exact photon propagator in \eqref{formulamagnetictilt} \emph{before} taking the $\nu\to 0$ limit does not yield the correct result \eqref{fullmagnetictilt-2} for $C_t^{(m)}$, but would give instead $C_t^{(m)}=\tfrac{e^2}{2\pi^3} + \mathcal{O}(e^4)$ independently of $\Tr B$.} To account for this phenomenon we must take the limit $e^2\to 0$ in a distributional sense, rather than pointwise. To this end, it is useful to rewrite \eqref{integrandF} as
\begin{equation}\label{integral_distribution}
\frac{\nu^2 \, \Pi_e(\nu)}{e^2} =
\frac{\nu^2}{\nu^2-2e^2N_f\,\mathscr{B}^{gg}(\nu)}
\frac{\nu^2}{\nu^2-\left(\frac{2e^2 N_f \,\nu^2 \,\mathscr{B}^{gg}_{\rm odd}(\nu)}{\nu^2-2e^2N_f\,\mathscr{B}^{gg}(\nu)}\right)^2}\,.
\end{equation}
Due to \eqref{exactbubbleszero}, the first factor is uniform as $\nu\to 0$ so it can be expanded in an ordinary Taylor expansion in $e^2$. The second factor has qualitatively different expansions as $\nu\to 0$ depending on whether $\Tr B = 0$ or $\Tr B \neq 0$. In the latter case, it behaves for small $\nu$ as (taking the leading order in $e^2$ afterwards)
\begin{equation}\label{smallnupropagator}
\frac{\nu^2}{\nu^2 + \left(\frac{e^2 \Tr B}{4\pi}\right)^2} \,.
\end{equation}
If we were to perform a naive perturbative expansion in $e^2$ we would get
\begin{equation}
1 - \left(\frac{e^2 \Tr B}{4\pi\nu}\right)^2 + \left(\frac{e^2 \Tr B}{4\pi\nu}\right)^4 + \dots \,.  
\end{equation}
Every perturbative correction is singular when $\nu\to 0$ giving rise to an IR divergence of the integral \eqref{FQED_integralformula}, for any $e^2 \neq 0$, however small. (An analogous reasoning can be applied to the complete expression given by the second factor in \eqref{integral_distribution}.) This means that in the region $|\nu| \lesssim \tfrac{e^2}{4\pi}|\Tr B|$ perturbation theory breaks down, and one must resum the whole perturbative series in $e^2$. An apparent contribution of order $e^4$ in \eqref{smallnupropagator} is enhanced by the IR divergence to give rise to an order $e^2$ contribution to $\mathfrak{f}_{\rm QED}$ upon integration over the region $|\nu|\lesssim e^2$.

Notice that \eqref{smallnupropagator} is precisely the result we would get for the photon propagator of a Maxwell-Chern-Simons theory at level $k=-\tfrac{1}{2}\Tr B$, consistently with our findings in section \ref{subsec:ExPhProp}. Physically, this result means that the IR divergence of the full integral should be cured with the natural IR regulator which is furnished by the theory, which can be thought of as the photon mass $\tfrac{e^2}{4\pi}|\Tr B|$ induced by the Chern-Simons term at level $k=-\tfrac{1}{2}\Tr B$. We should then retain the full expression in \eqref{smallnupropagator} when performing the integral close to $\nu=0$, or, equivalently, we can perform directly the $e^2 \to 0$ limit of \eqref{integral_distribution} in a distributional sense to get
\begin{equation}\label{consistent_distributional_limit}
\begin{split}
\frac{\nu^2 \, \Pi_e(\nu)}{e^2}-1 &\underset{e^2 \to 0}{\sim}
\left( 1 + 2e^2 N_f\frac{\mathscr{B}^{gg}(\nu)|_{e^2=0}}{\nu^2}+\mathcal{O}(e^4)\right)\left( 1-\frac{e^2}{4} |\Tr B| \delta(\nu) + \mathcal{O}(e^4) \right) -1 \\ 
&= 2e^2 N_f\frac{\mathscr{B}^{gg}(\nu)|_{e^2=0}}{\nu^2}-\frac{e^2}{4} |\Tr B| \delta(\nu) + \mathcal{O}(e^4) \,,
\end{split}
\end{equation}
which differs from the naive perturbative expansion in \eqref{taylorexpansion} already at order $e^2$, precisely by a term which is localized at $\nu=0$ and non-analytic in $\Tr B$. As a consistency check, notice that the latter contribution matches what we would get by plugging the $\nu\to 0$ approximation \eqref{smallnupropagator} into \eqref{FQED_integralformula}, and approximating the prefactor $1+\nu^2 \simeq 1$,
\begin{equation}
\int_{-\infty}^{+\infty} \! d\nu\, \left(\frac{\nu^2}{\nu^2 + \left(\frac{e^2 |\Tr B|}{4\pi}\right)^2}-1\right) = -\frac{e^2}{4} |\Tr B| \,.   
\end{equation}
Starting from order $e^4$ one should go back to the $\nu\to 0$ limit of the full expression \eqref{integral_distribution} and not to its approximation \eqref{smallnupropagator}, which is valid at leading order in $e^2$.

We can now finally use \eqref{consistent_distributional_limit} in \eqref{FQED_integralformula} to write
\begin{equation}
\frac{\partial \mathfrak{f}_{\rm QED}}{\partial e^2} = -\frac{1}{4\pi^2} \int_{-\infty}^{+\infty} \! d\nu\, (1+\nu^2) \left(2 N_f\frac{\mathscr{B}^{gg}(\nu)|_{e^2=0}}{\nu^2}-\frac{1}{4} |\Tr B| \delta(\nu) + \mathcal{O}(e^2)\right) \,.
\end{equation}
Using the explicit expression of $\mathscr{B}^{gg}(\nu)$ at $e^2=0$ in \eqref{ggspectral-massive-even}, the first term reads
\begin{equation}
-\frac{1}{64\pi^3} \int_{-\infty}^{+\infty} \! d\nu\, \sum_{I=1}^{N_f} \bigg( 4b_Im_I + (1+\nu^2-4m_I^2)\frac{i}{\nu}\left(
    \psi\left(\tfrac{1-2b_Im_I+i\nu}{2}\right)
    -
    \psi\left(\tfrac{1-2b_Im_I-i\nu}{2}\right)
    \right)\bigg) \,, 
\end{equation}
Notice that for large $|\nu|$ the integrand behaves as 
\begin{equation}
- \pi |\nu| -  \frac{\pi(1-4m_I^2)}{|\nu|} + \mathcal{O}\left(\frac{1}{\nu^2}\right) \,,  
\end{equation}
so that the UV divergent part does not depend on $B$ and can thus be neglected. Computing the $B$-dependent finite part yields\footnote{This can be computed by taking a derivative with respect to $b_I$ of the integrand, which gives a convergent integral that we evaluate after the change of variable $x=\nu/2$ by using (denoting $\psi^{(1)}(z)\equiv \tfrac{d}{dz}\psi(z)$)
\begin{equation}
\int_{-\infty}^{+\infty} dx \,\left(1 + x \text{ Im } \psi^{(1)}(a+ix) \right) = \pi(a-\tfrac{1}{2}) \,, \qquad
\int_{-\infty}^{+\infty}  \frac{dx}{x} \text{ Im } \psi^{(1)}(a+ix) = -\pi \psi^{(1)}(a) \,,
\end{equation}
with $a=\tfrac{1}{2}-b_I m_I$, and then integrating back in $b_I$ to obtain the final result up to $b_I$-independent terms.}
\begin{equation}
-\frac{1}{32\pi^2} \sum_{I=1}^{N_f} (1-4m_I^2) \psi\left( \frac{1-2b_I m_I}{2}\right)= \frac{1}{64\pi} \sum_{I=1}^{N_f} b_I (1-4m_I^2) \tan(\pi m_I) \,,    
\end{equation}
where the last equality is valid up to $B$-independent terms.\footnote{We use that any function of $b_I=\pm 1$ can be written as $f(b_I)=f_++b_If_-$, where $2f_\pm=f(1)\pm f(-1)$, namely as $f(b_I)=\frac{1}{2}b_I(f(1)-f(-1))$ up to $b_I$-independent terms, together with the relation in footnote \eqref{footnote_digamma} for $\nu=2im_I$.}
Notice that this result exactly vanishes in the massless case. Moreover, it only includes the sum over fermions whose mass satisfies $|m_I| \leq 1/2$, as when this is not the case $b_I=-\text{sign}(m_I)$ is the only unitary boundary condition. 

We have thus obtained, up to $B$-independent terms and for $|m_I| \leq 1/2$, the following free energy density,
\begin{equation}\label{free_energy_orderesq}
\mathfrak{f}_{\rm QED} = \mathfrak{f}_{\rm QED}^{(0)} + \frac{e^2}{16\pi^2}|\Tr B| +\frac{e^2}{64\pi} \sum_{I=1}^{N_f} b_I (1-4m_I^2) \tan(\pi m_I)  + \mathcal{O}(e^4) \,,
\end{equation}
where $\mathfrak{f}_{\rm QED}^{(0)}$ does not depend on $e^2$, but we need to retain the part that does depend on $B$.

Let us now discuss the $e^2$-independent term $\mathfrak{f}_{\rm QED}^{(0)}$. There are two contributions to this quantity. The first is the (regularized) free energy density of $N_f$ free fermions \eqref{free_energy_free_fermions}, which corresponds diagrammatically to the closed vacuum diagram with a single fermion loop. It reads
\begin{equation}
\mathfrak{f}_{\rm free \, fermions} = \frac{1}{24\pi} \sum_{I=1}^{N_f} b_I m_I(3-4m_I^2)  \,.
\end{equation}
The second is the constant part of the free energy density of a free photon. Naively, one would discard this term as it does not depend on the fermions, hence on $B$. However, we have shown that if $\Tr B=0$ the photon has the ordinary Neumann boundary condition, while for $\Tr B \neq 0$ the correct boundary condition is the chiral Dirichlet one, which contains $k = -\frac{1}{2} \Tr B$ as a parameter. At the leading order in $e^2$ the chiral Dirichlet condition is the same as an ordinary Dirichlet boundary condition. Even though the latter breaks the isometries, as we have discussed in section \ref{subsec:NoDirichlet3d}, this problem is not visible at the leading order, and indeed it gets cured by the mass $e^2|\Tr B|$ in the chiral boundary condition. The regularized difference between the Neumann and Dirichlet free energy densities for a free photon in AdS$_3$ is scheme-independent and finite, and it is given by\footnote{The difference between the free energies has been computed in AdS$_{D}$, e.g., in eq.\,(2.27) of \cite{DeCesare:2026rup}. The free energy density is obtained dividing this equation by the regularized volume of AdS$_{D}$, which is $\pi^{(D-1)/2}\Gamma((1-D)/2)$, taking the $D \to 3$ limit of the full expression, and then performing the integral over $u$. The first term in (2.27) vanishes, while the second term gives
\begin{equation}
   - \int_0^1 \!\!du\, \frac{(u-1)^2}{2\pi} = - \frac{1}{6\pi} \,.
\end{equation}
}
\begin{equation}\label{NminusD_freephoton}
\mathfrak{f}_{\rm free\,photon}^{\rm N} - \mathfrak{f}_{\rm free\,photon}^{\rm D}= - \frac{1}{6\pi}  \,.
\end{equation}
As expected, this quantity is negative, meaning that Neumann is more stable. Moreover, it can also be computed recalling that a free photon is dual to a free massless compact scalar, with Neumann and Dirichlet boundary conditions exchanged. Since we are interested in the $e^2$-independent term in the free energy, the compactness of the canonically normalized scalar (whose radius is determined by $e^2$) is irrelevant, and we can simply use the difference between the free energy densities of a free massless non-compact scalar with Dirichlet and Neumann boundary conditions (see e.g.~\cite{Diaz:2007an, Gubser:2002vv, Giombi:2014xxa}), which reproduces \eqref{NminusD_freephoton}.

We can now put all elements together. Redefining $\mathfrak{f}_{\rm QED}$ by subtracting the (potentially divergent) $B$-independent constant $\mathfrak{f}^{\rm D}_{\rm free\,photon}$ on both sides of \eqref{free_energy_orderesq}, we get our final result,
\begin{align}\label{free_energy_QED}
\begin{split}
&\mathfrak{f}_{\rm QED} = \mathfrak{f}_0+
\frac{1}{24\pi} \sum_{I=1}^{N_f} b_I m_I(3-4m_I^2) 
\\ &+ \frac{e^2}{64\pi} \sum_{I=1}^{N_f} b_I (1-4m_I^2) \tan(\pi m_I) + \frac{e^2}{16\pi^2} |\Tr B | 
+\mathcal{O}(e^4) \,,
\end{split}
\end{align}
where
\begin{equation}
\mathfrak{f}_0 = \begin{cases}
- \dfrac{1}{6\pi} \quad &\text{if } \Tr B = 0 \,, \\
0 &\text{if } \Tr B \neq  0 \,.
\end{cases}    
\end{equation}
This result is written up to terms that do not depend on $B$, but it is exact in the fermion masses $m_I$. For each flavor, it is valid when $|m_I| \leq 1/2$, otherwise the unitarity bound is violated and only $b_I=-\text{sign}(m_I)$ is an acceptable boundary condition.

We now want to determine which boundary condition, determined by the set of ${b_I}$, corresponds to the global minimum of the free energy density \eqref{free_energy_QED} as a function of the masses ${m_I}$, at leading order in perturbation theory. If we make the assumption that this leading perturbative trend of the ordering between different BCs persists at strong coupling, we can use it to draw qualitative conclusions about the flat space limit $e^2 L \to \infty$. The conclusions we can draw depend on whether the IR is an interacting symmetry-preserving CFT or not. In the first case, multiple BCs are expected to persist all the way to flat space, where they define distinct BCFTs. Our computation would then tell us about the relative stability under boundary RG of these BCFTs. Otherwise, if the theory flows to a gapped phase or a phase with SSB, we expect instead to have a unique possible asymptotic behavior, corresponding to the phase realized at infinite volume in flat space. Therefore in this case the expectation is that only one among the possible choices for the set of ${b_I}$ will extrapolate continuously. The best guess we can make is that this is the one that minimizes the free energy at leading order.

We will show that, already at the leading order in AdS$_3$ perturbation theory, the phase with minimal free energy density matches the only possible SSB pattern of the massless theory in flat space for generic even $N_f$ found in \cite{Dumitrescu:2024jko} (see also \cite{Chester:2024waw} for the case $N_f=2$ and \cite{Dumitrescu:2025vfp} for the same SSB pattern realized by QED$_3$ with generic even $N_f$ in presence of a strong magnetic field). This also allows us to compute the coefficients of the resulting sigma model reliably in AdS$_3$ perturbation theory. Finally, we will derive the two-dimensional phase diagram as a function of the flavor-singlet parity-odd mass and the maximally flavor-preserving parity-even mass.

\subsection{Global Minima and Space of Vacua in the Massless Case}
\label{subsec:free_energy_total_massless}

The free energy density of the massless theory (which preserves parity) can be read off from \eqref{free_energy_QED} to be
\begin{equation}
\mathfrak{f}_{\rm QED} = \mathfrak{f}_0 +\frac{e^2}{16\pi^2} |\Tr B| + \mathcal{O}(e^4) \,.    
\end{equation}
This is minimized when $\Tr B=0$. This implies that parity is not spontaneously broken, whereas the $SU(N_f) \times U(1)_m$ global symmetry is spontaneously broken to
\begin{equation}
SU(N_f/2) \times SU(N_f/2) \times U(1)_{u} \,,
\end{equation}
where $U(1)_u$ is associated to the conserved current \eqref{Abelianunbroken},
\begin{equation}
J_\mu^{\rm unbroken} = \frac{1}{2} \left( \frac{N_f}{2} J_\mu^m - J_\mu^f \right) \,,
\end{equation}
where $J_\mu^m$ is the $U(1)_m$ magnetic current and $J_\mu^f$ is the $U(1)_f$ flavor current with generator $\widehat{T}_f=B$.\footnote{In the previous discussion of section \ref{subsec:current_mixing} we chose the basis where $B$ is diagonal, but this can be readily generalized to a generic traceless $B$ using $SU(N_f)$ covariance.} Since all monopoles with $(q_m,q_f)=(q_m,\tfrac{N_f}{2}q_m)$ condense, the $U(1)_b$ (or, equivalently, the $U(1)_m$) symmetry is completely broken.

We have computed the purely magnetic and the mixed magnetic/flavor tilt in \eqref{fullmagnetictilt-2} and \eqref{mixingoffdiagonal_generic},
\begin{equation}\label{tiltsagain}
C_t^{(m)} = \frac{e^2}{2\pi^3} \frac{1}{1-2e^2 N_f f(e^2,M,B)} \,, \qquad C_t^{(m,a)} = C_t^{(m)} \frac{1}{2}\Tr(T^aB) \,,
\end{equation}
where $f(e^2,M,B)$ is given in \eqref{f_function_formula} and in the massless case $M=0$ it reads
\begin{equation}\label{f_function_formula_massless}
f(e^2,0,B) = - \frac{\pi}{64} + \mathcal{O}(e^2) \,,
\end{equation}
as well as the coefficients of the tilt of the spontaneously broken flavor currents, given by the sum of \eqref{free-fermions-genericB-tilt} and \eqref{mixingdiagonal_generic},
\begin{equation}
C_t^{ab} = \frac{1+\mathcal{O}(e^2)}{8\pi^2} \Tr (T^a T^b - T^a B T^b B) + C_t^{(m)} \frac{1}{4} \Tr(T^aB) \Tr (T^b B) \,,
\end{equation}
where the first term is non-vanishing only for the non-Abelian currents that are spontaneously broken by $B$ already in the theory of free fermions (namely the ones satisfying $\lbrace T^a,B\rbrace=0$), while the second term (in the conventional basis of $SU(N_f)$ generators) is non-vanishing only for the $U(1)_f$ current generated by $B$. 

We are keeping $B$ generic because we want to compute the metric on the moduli space of vacua, which is parametrized by all $B$ that satisfy $\Tr B=0$ and by the angle $\theta \in [0,2\pi)$ associated to the Neumann boundary condition of the photon. As we explained in \eqref{B-parametrization}, it is convenient to parametrize such $B$ as
\begin{equation}\label{Bfromn}
B = \sqrt{2N_f} \, n^a T^a \,, \qquad n^an^a=1 \,, \ d^{abc}n_a n_b=0 \,.
\end{equation}
The two conditions on the $N_f^2-1$ components of $n^a$ give $N_f^2/2-1$ independent constraints, which implies that the moduli space $\mathcal{M}$ (locally parametrized by the ``dual photon'' $\theta$ and the ``pions'' $n^a$) has (real) dimension
\begin{equation}
\text{dim} \, \mathcal{M} = 1 + (N_f^2-1) - (N_f^2/2-1) = 1 + \frac{N_f^2}{2} \,,
\end{equation}
which matches the difference between the dimension of $SU(N_f)\times U(1)_m$ and the one of $SU(N_f/2)\times SU(N_f/2)\times U(1)_u$.
Using the parametrization above for $B$, the tilt coefficients read
\begin{equation}
\begin{split}
C_t^{ab} = \frac{N_f}{16\pi^2}\left(1 + \mathcal{O}(e^2) \right) f^{ace} f^{bde} n_c n_d + C_t^{(m)} \frac{2N_f}{16} n^an^b \,, \qquad C_t^{(a,m)} = C_t^{(m)} \frac{\sqrt{2N_f}}{4} n^a \,.
\end{split}
\end{equation}
We can collect the results above in a single matrix $(C_t)^{AB}$, whose indices take the $N_f^2$ values $(\{a\},m)$, so that using \eqref{metricsigmavsZam} the metric on the moduli space reads
\begin{equation}
ds^2 = \frac{\pi}{2} (C_t)_{AB} \,v^A v^B \,, \qquad
(C_t)^{AB} = \begin{pmatrix}
    C_t^{ab} && C_t^{(a,m)} \\
    C_t^{(m,b)} &&  C_t^{(m)}
\end{pmatrix} \,.  
\end{equation}
To determine $v^A$, we consider a point on the moduli space of vacua, parametrized by a given ($B_0,\theta_0$).
Any other value of $(B,\theta)$ minimizing the free energy density can be reached by applying (locally) the following $(U_f,U_m) \in SU(N_f) \times U(1)_m$ transformation,
\begin{equation}\label{SUNU1_transformation}
U_f : B_0 \to B =U_f^{\dagger} \, B_0 \, U_f \,, \qquad U_m=e^{i\sigma} : \theta_0 \to \theta = \theta_0 + \sigma   \quad (\sigma \sim \sigma + 2\pi) \,.
\end{equation}
Then, $v^A=(v^a,v^m)$ is the real Maurer-Cartan one-form defined by
\begin{equation}\label{maurercartandef}
i \, v^a \,T^a = U_f^\dagger \,dU_f \,, \quad  v^m = d\sigma \,.
\end{equation}
Using that $dB=[B,U_f^\dagger \, dU_f]$ together with \eqref{Bfromn} and \eqref{maurercartandef}, we get the relation\footnote{Note that this relation can be inverted to find $v^a$ in terms of $d n^a$, but only up to the unbroken generators. This is because $f^{abc}\,n_b\,v_c=0$ does not imply $v_c=0$ but rather $v_c\,[B,T^c]=0$. Thus we get 
\begin{equation}
v^a = \frac{N_f}{2} f^{abc} \, n_b \, dn_c  + w^a \,,
\end{equation}
where we see that there is a freedom of adding a shift $w^a$ that satisfies $f^{abc} \,n_b \,w_c = 0$. Note that the projection of $v^a$ along $n_a$ is controlled by the shift, namely $n_a v^a = n_a w^a$.}
\begin{equation}\label{dnfromv}
dn^a = - f^{abc} \, n_b \, v_c \,,
\end{equation}
which implies
\begin{equation}
 n_a dn^a = 0 \,, \quad d^{abc} \,n_b \, dn_c = 0 \,.
\end{equation}
Plugging in the metric element we finally get
\begin{equation}\label{metric_n}
ds^2 = \frac{N_f}{32\pi}(1+\mathcal{O}(e^2)) dn^a dn^a + \frac{\pi}{2}C_t^{(m)} \left( d\sigma + \mathcal{A} \right)^2 \,, \qquad \mathcal{A} = \frac{\sqrt{2N_f}}{4} n_a v^a \,.
\end{equation}
and
\begin{equation}
d\mathcal{A} = - \frac{\sqrt{2N_f}}{8} f^{abc} \, n_a \, v_b \wedge v_c = - \frac{(2N_f)^{3/2}}{32} f^{abc} \, n_a \, dn_b \wedge dn_c \,, 
\end{equation}
where we used \eqref{dnfromv} and $dv^a = \tfrac{1}{2} f^{abc} \, v_b \wedge v_c$.
Notice that the metric can also be written directly in terms of $B$ as
\begin{equation}\label{metric_b}
ds^2 = \frac{1+\mathcal{O}(e^2)}{32\pi} \Tr(dB\,dB) + \frac{\pi}{2}C_t^{(m)} \left( d\sigma + \mathcal{A} \right)^2 \,, \qquad \mathcal{A} = \frac{1}{2i} \Tr(B \,U_f^\dagger \, dU_f) \,,   
\end{equation}
and
\begin{equation}
d\mathcal{A} = \frac{i}{8} \Tr (B \, dB \wedge dB) \,,
\end{equation}
In both expressions we have (using \eqref{tiltsagain})
\begin{equation}
C_t^{(m)} = \frac{e^2}{2\pi^3} \left( 1 - \frac{\pi}{32} e^2 N_f + \mathcal{O}(e^4) \right) \,.    
\end{equation}

Notice that $U_f$ in \eqref{SUNU1_transformation} is defined up to the transformation $U_f \to h(B_0) U_f$, where $h(B_0)\in SU(N_f/2) \times SU(N_f/2) \times U(1)_f$ such that $B$ is invariant. The $SU(N_f/2) \times SU(N_f/2)$ part leaves $\mathcal{A}$ invariant, while $h(B_0)=e^{i\alpha B_0} \in U(1)_f$ shifts $\mathcal{A} \to \mathcal{A} + \tfrac{N_f}{2} d\alpha$. This can be compensated in the metric by a shift $\sigma \to \sigma - \tfrac{N_f}{2}\alpha$, so $(U_f,\sigma)$ and $(e^{i\alpha B_0} U_f,\sigma - \tfrac{N_f}{2}\alpha)$ describe the same point. This is consistent with the unbroken $U(1)_u$ symmetry, generated precisely by this combination of $U(1)_f$ and $U(1)_m$. 

The metric in \eqref{metric_n} and \eqref{metric_b} thus describes a target space which is an $S^1$ fibration over the complex Grassmannian (up to discrete quotients)\footnote{More precisely, the Grassmannian base corresponds to the symmetry breaking pattern of the $PSU(N_f)$ subgroup of the flavor symmetry. See \cite{Dumitrescu:2024jko} for more details on the precise global form and discrete identifications.}
\begin{equation}
\text{Gr}\left( \frac{N_f}{2},N_f\right) = \frac{SU(N_f)}{SU(N_f/2) \times SU(N_f/2) \times U(1)_f} \,. 
\end{equation}
Notice that the latter is the coset that would be induced by the condensation of the fermion bilinear only, as
    \begin{equation}
    \braket{\overline{\Psi}_I \Psi^J} =-\frac{1+\mathcal{O}(e^2)}{8\pi}{B_I}^J   \,,  \quad \Tr B = 0 \,.
    \end{equation}
Moreover, $d\mathcal{A}$ is proportional to the K\"ahler form $\Omega$ of the Grassmannian as
\begin{equation}
d\mathcal{A} = - 4\pi^2 \, \Omega \,, \qquad \int_{\mathbb{CP}^1\subset \text{Gr}} d\mathcal{A} = -2\pi \,.
\end{equation}
The nontrivial fibration indicates that the $S^1$ circle of vacua generated by the spontaneously broken magnetic symmetry is fibered over the Grassmannian base. The fiber coordinate $\sigma$, i.e.~the dual photon, is only locally defined on the Grassmannian. It arises from the mixing between the $U(1)_m$ magnetic symmetry and the $U(1)_f \subset SU(N_f)$ flavor symmetry generated by $B$, and it implies that the moduli space of vacua is the coset (up to discrete quotients)
\begin{equation}\label{massless_moduli_space}
  \mathcal{M} =\frac{SU(N_f) \times U(1)_m}{SU(N_f/2) \times SU(N_f/2) \times U(1)_u} \,,
\end{equation}
associated with
\begin{equation}
S^1 \ \hookrightarrow \ \mathcal{M} \
\longrightarrow \ 
\mathrm{Gr}\left(\frac{N_f}{2},N_f\right) \,.
\end{equation}
This result matches with the symmetry-breaking scenario put forward in \cite{Dumitrescu:2024jko} for generic even $N_f$ (see also \cite{Dumitrescu:2025vfp} for a perturbative computation of the metric for the flat-space theory in the presence of a strong magnetic field $\gg e^2$).

\subsubsection{The $N_f=2$ Case}
It is interesting to specialize these results to $N_f=2$, where bootstrap results indicate that the flat space theory does not flow to an interacting CFT at low energies \cite{Li:2021emd}. In AdS$_3$ we get that the global minimum of the free energy density corresponds to the spontaneous symmetry breaking pattern\footnote{We restore the global form of the symmetry group, using that the monopole of minimal magnetic charge condenses, thus leaving no unbroken discrete subgroup of $U(1)_b$.}
\begin{equation}
U(2)_{\rm QED} \equiv \frac{SU(2)_f \times U(1)_m}{\mathbb{Z}_2} \ \to \ U(1)_{u} \,,    
\end{equation}
with unbroken charge conjugation and parity.
The current of the unbroken $U(1)_{u}$ symmetry can be read from \eqref{Abelianunbroken} to be
\begin{equation}
J_\mu^{\rm unbroken} = \frac{1}{2} \left( J_\mu^m - J_\mu^f \right) \,,    
\end{equation}
with $J_\mu^f$ generated by
\begin{equation}
B = U_f^\dagger \, \sigma_z \, U_f \,,    
\end{equation}
where we chose the reference point of the orbit $\Tr B=0$ as $B_0=\sigma_z$. The unbroken symmetry is thus fibered over the base of the target space, which is
\begin{equation}
\text{Gr}(1,2) = \frac{SU(2)_f}{U(1)_f} \simeq S^2 \,.    
\end{equation}
The target space is the $S^1$ fibration of the base, namely a squashed three-sphere $S^3$. Following the discussion of the previous section, we can parametrize $n^a=(\sin\theta \cos\varphi,\sin\theta \sin\varphi,\cos\theta)$ so that
\begin{equation}
n_a \sigma^a = U_f^\dagger \, \sigma_z \, U_f   \ \to \ 
    U_f =
    \begin{pmatrix}
        e^{\tfrac{i\varphi}{2}} \cos\tfrac{\theta}{2} &
        e^{-\tfrac{i\varphi}{2}} \sin\tfrac{\theta}{2} \\       
       -e^{\tfrac{i\varphi}{2}} \sin\tfrac{\theta}{2} &
        e^{-\tfrac{i\varphi}{2}} \cos\tfrac{\theta}{2} \\
    \end{pmatrix} \,,
\end{equation}
and, using \eqref{maurercartandef},
\begin{equation}
v^A = (\vec{v}, d\sigma) = (-\sin\varphi \, d\theta,\cos\varphi \, d\theta,d\varphi,d\sigma) \,, \qquad \sigma \sim \sigma + 2\pi \,.    
\end{equation}
The metric \eqref{metric_n} in the $N_f=2$ case can be thus written as 
\begin{equation}
ds^2 =\frac{1+\mathcal{O}(e^2)}{16\pi}  
    \left( d\theta^2 +\sin^2\theta \, d\varphi^2 \right)
    +
    \frac{e^2}{4\pi^2} \left(1-\frac{\pi}{16}e^2+\mathcal{O}(e^4) \right)
    \left(d\sigma + \frac{1}{2} \cos\theta\, d\varphi\right)^{\!2} \,,   
\end{equation}
which is the metric of a squashed $S^3$ (in units of the AdS$_3$ radius $L$) with squashing parameter\footnote{Since $\sigma$ has $2\pi$ periodicity, the squashing parameter $\rho$ is one-quarter of the ratio between the square radius of the fiber and the square radius of the base. When $\rho=1$ the sphere is round.}
\begin{equation}\label{squashing_massless}
\rho = \frac{e^2}{\pi} + \mathcal{O}(e^4) \,.   
\end{equation}
We thus provided an analytic expression, valid at leading order in perturbation theory in AdS$_3$, for the target space metric of the low-energy sigma model phase of QED$_3$ with $N_f=2$. Notice that $\rho \ll 1$ and hence the sphere is not round. These results match the symmetry-breaking scenario of \cite{Chester:2024waw,Dumitrescu:2024jko}, allowing for an explicit expression of the target-space metric in a controlled perturbative setup for the massless theory in AdS$_3$.

\subsection{Global Minima and Space of Vacua in the Massive Case}
\label{subsec:free_energy_massive_case}

Let us now extend these results for the theory deformed by a mass term for the fermions. We focus on the following two interesting cases. The first is the maximally flavor-preserving parity invariant mass $M_e$, which can always be put in the following diagonal form using broken $SU(N_f)$ transformations,
\begin{equation}
{(M_e)^I}_J = m_e \ \text{diag}(1,\dots,1,-1,\dots,-1) \,, \qquad m_e>0 \,.
\end{equation}
The flavor global symmetry preserved by the mass term is $SU(N_f/2) \times SU(N_f/2) \times U(1)_f$.
The second is the flavor-singlet parity breaking mass $M_o$, whose sign can be fixed without loss of generality using a broken parity transformation,
\begin{equation}
{(M_o)^I}_J = m_o \, \delta^{I}_J \,, \qquad m_o>0 \,.
\end{equation}
The flavor global symmetry is the full $SU(N_f)$. 

\subsubsection{Parity-Invariant Mass Term}
Let us first consider the parity invariant mass $m_e>0$. The free energy density \eqref{free_energy_QED}, computed in the unitary region $m_e \leq 1/2$, and up to $\mathcal{O}(e^4)$ terms, reads
\begin{equation}\label{free_energy_paritymass}
\begin{split}
\mathfrak{f}_{\rm QED} &= \mathfrak{f}_0+\left(\frac{(3-4m_e^2)m_e}{24\pi}+\frac{e^2(1-4m_e^2)\tan(\pi m_e)}{64\pi}\right)(b_+-b_-) + \frac{e^2}{16\pi^2}|b_++b_-| \\
&\equiv \mathfrak{f}_0 + A(m_e,e^2) (b_+-b_-) + \frac{e^2}{16\pi^2}|b_++b_-|  \,, 
\end{split}
\end{equation}
where we are working in the basis where $B$ is diagonal and we defined the integers
\begin{equation}\label{free_energy_bpm}
b_+ = \sum_{I=1}^{N_f/2} b^I \,, \qquad b_-=\! \sum_{I=1+N_f/2}^{N_f} b^I \,, 
\end{equation}
which satisfy the constraints
\begin{equation}\label{free_energy_constraints}
-\frac{N_f}{2} \leq b_{\pm} \leq \frac{N_f}{2} \,, \qquad b_\pm \equiv \frac{N_f}{2} \text{ mod }2 \,.   
\end{equation}
We now proceed to minimize $\mathfrak{f}_{\rm QED}$ with respect to $b_{\pm}$, varying $m_e>0$.
\begin{itemize}
    \item If $m_e>1/2$, only the boundary condition $b^I=-\text{sign}(m^I)$ is unitary. This is equivalent to $b_-=-b_+=N_f/2$, namely the $B$ matrix (anti-)aligns with $M_e$, and $\Tr B=0$.
    \item If $0<m_e \leq 1/2$, we have that the coefficient $A(m_e,e^2)$ is always positive.
    All three terms in $\mathfrak{f}_{\rm QED}$ are minimized when $b_-=-b_+=N_f/2$, hence the solution is the same as before.
\end{itemize}
Notice that this result is stronger than simply requiring that $\Tr B=0$, because it also forces the eigenvalues of $B$ and $M_e$ to be correlated. In particular, the orbit under the global symmetry of the $B$'s minimizing the free energy consists of a single point, because
\begin{equation}
B_{\rm min} = \text{diag}(-1,\dots,-1,1,\dots,1) \qquad \to \qquad U_f^\dagger \,B_{\rm min} \,U_f = B_{\rm min}
\end{equation}
for all $U_f \in SU(N_f/2) \times SU(N_f/2) \times U(1)_f$. Moreover, since opposite $M_e$ eigenvalues correspond to opposite $B$ eigenvalues, parity is also unbroken with this boundary condition. Concerning the moduli space of vacua, the fact that the orbit of $B$ consists of a single point implies that the Grassmannian base of the moduli space $\eqref{metric_n}$ is completely lifted to a single point for all $m_e>0$. The moduli space of vacua is $S^1$, with metric 
\begin{equation}\label{metricS1parityevenmass}
ds^2 = \frac{\pi}{2} C_t^{(m)} d\sigma^2 = \frac{e^2}{4\pi^2} \frac{1}{1-2e^2 N_f f_e(e^2,m_e) }d\sigma^2\,,  
\end{equation}
where $f_e(e^2,m_e)\equiv f(e^2,M_e,B=-\text{sign }M_e)$, given in \eqref{f_function_formula}, is in this case
\begin{equation}
f_e(e^2,m_e) = - \frac{1}{32\pi}\left( 4m_e+(1-4m_e^2)\psi^{(1)}\left( \tfrac{1}{2}+m_e \right) \right) + \mathcal{O}(e^2) \,,
\end{equation}
which is a monotonically increasing negative function, interpolating from $-\pi/64$ at $m_e=0$ to $0$ at $m_e=+\infty$.

This metric is associated to the spontaneous symmetry breaking pattern (up to discrete quotients)
\begin{equation}
SU(N_f/2) \times SU(N_f/2) \times U(1)_f \times U(1)_m \ \to \ SU(N_f/2) \times SU(N_f/2) \times U(1)_u \,,   
\end{equation}
so that only the $U(1)_b$ symmetry is spontaneously broken, and the dual photon $\sigma$ serves as its Goldstone boson.
A few comments are in order.
\begin{itemize}
    \item The target space in \eqref{metricS1parityevenmass} is the same as the one in \eqref{metric_pure_maxwell} in the case of pure Maxwell theory, while the coefficients of the respective metrics are different. In this sense, the coefficient of the one in \eqref{metricS1parityevenmass} can be interpreted as giving the effective gauge coupling $e^2_{\rm eff}$ as
    \begin{equation}
    e^2_{\rm eff} =\frac{e^2}{1-2e^2 N_f f_e(e^2,m_e) } \,.  
    \end{equation}
    \item The result we got is consistent with the large mass regime in flat space, where QED$_3$ flows to pure Maxwell theory with no Chern-Simons term, which is indeed an $S^1$ sigma model. Since in the large-$N_f$ limit (with fixed $e^2 N_f$) the $\mathcal{O}(e^2)$ contributions to the fermion bubble are suppressed, we get that we can take the flat-space limit $e^2 \gg 1$ of $e^2_{\rm eff}$ at large $N_f$ (with fixed $e^2 N_f$) to get 
    \begin{equation}
    \frac{1}{e^2_{\rm eff}} = 
    \frac{1}{e^2} + \frac{N_f}{12 \pi m_e} \,,    
    \end{equation}
    which matches exactly the large-$N_f$ flat-space result (see, e.g., eq.~(3.27) of \cite{Dumitrescu:2024jko}).
    \item We have shown that in perturbation theory in AdS$_3$ this pattern persists for any value of $m_e>0$, providing independent evidence of the minimal scenario (advocated in \cite{Dumitrescu:2024jko}) that there is only a massless photon at low energies and no phase transition is encountered for any $m_e\neq 0$.\footnote{This relies on the fact that for all $m_e\neq 0$ the condensing monopole has $q_u=0$ and minimal magnetic charge $q_m=1$.}
    \item If $m_e<0$ the results are analogous, and the corresponding minimum of the free energy density is simply obtained by flipping the sign of $B_{\rm min}$. Similarly, by $SU(N_f)$ covariance, any parity invariant mass matrix $M$ that preserves the maximal subgroup of the flavor symmetry can be rotated to $M_e$ and analyzed in this way.
\end{itemize}

\subsubsection{Flavor-Singlet Mass Term}\label{subsec:FlavSingM}
Let us now consider the flavor-singlet mass $m_o>0$, which explicitly breaks parity. The free energy density \eqref{free_energy_QED}, computed in the unitary region $m_o \leq 1/2$, and up to $\mathcal{O}(e^4)$ terms, reads
\begin{equation}\label{free_energy_singletmass}
\begin{split}
\mathfrak{f}_{\rm QED} &= \mathfrak{f}_0 +\left(\frac{(3-4m_o^2)m_o}{24\pi}+\frac{e^2(1-4m_o^2)\tan(\pi m_o)}{64\pi}\right) \Tr B + \frac{e^2}{16\pi^2}|\Tr B| \\
&= \begin{cases}
\left(A(m_o,e^2) + \frac{e^2}{16\pi^2}\right)\Tr B \qquad &\text{if } \Tr B >0 \,, \\
\left(A(m_o,e^2) - \frac{e^2}{16\pi^2}\right)\Tr B \qquad &\text{if } \Tr B <0 \,, \\
-\frac{1}{6\pi} \qquad &\text{if } \Tr B = 0 \,.
\end{cases}
\end{split}
\end{equation}
We now proceed to minimize $\mathfrak{f}_{\rm QED}$ with respect to $\Tr B$, varying $m_o>0$.
\begin{itemize}
    \item If $m_o>1/2$, only the boundary condition $b^I=-1$ is unitary. This is equivalent to $B=-M_o/m_o=-\mathds{1}$, namely the $B$ matrix (anti-)aligns with $M_o$. In this phase, there is a Chern-Simons term at level $-\tfrac{1}{2}\Tr B = N_f/2$, and both the $SU(N_f)$ flavor and the $U(1)_m$ magnetic symmetries are unbroken. Thus, the theory is in a gapped phase (nontrivial for $N_f \geq 4$), consistently with the phase visible semiclassically by integrating out $N_f$ fermions with the same large positive mass $m_o$.

    \item If $0<m_o \leq 1/2$, we have that $A(m_o,e^2)>0$ so the global minimum is
    \begin{equation}
    \begin{cases}
    \Tr B = 0 \qquad &\text{if } A(m_o,e^2) - \frac{e^2}{16\pi^2} < \frac{1}{6\pi N_f} \,, \\
    \Tr B = -N_f \qquad &\text{if } A(m_o,e^2) - \frac{e^2}{16\pi^2} > \frac{1}{6\pi N_f} \,.
    \end{cases}    
    \end{equation}
    Notice that the second phase is continuously connected with the one we found for $m_o>1/2$, leading to the same gapped phase with unbroken $SU(N_f)$ and $U(1)_m$ symmetries. Instead, the first phase is the same as in the massless case, with the difference that parity is now explicitly broken and that the fermion mass changes the tilt coefficients. The metric now reads 
    \begin{equation}\label{metric_n_massive}
    ds^2 = \frac{N_f(1-4m_o^2)+e^2 g(e^2,m_o)}{32\pi} dn^a dn^a 
    + \frac{e^2}{4\pi^2}
    \frac{1}{1-2e^2N_f f_o(e^2,m_o)}
    \left( d\sigma + \mathcal{A} \right)^2 \,,
    \end{equation}
    where we used \eqref{free-theory-summary}, with $g(e^2,m_o) \equiv 4 \pi^2 \sum_{I=1}^{N_f} g_I(e^2, M_o, \Tr B = 0)$ encoding the higher-order perturbative corrections. It satisfies $g(e^2,1/2)=0$. The function $f_o(e^2,m_o)\equiv f(e^2,M_o,\Tr B=0)$, given in \eqref{f_function_formula}, is in this case
    \begin{equation}
    f_o(e^2,m_o) = - \frac{1-4m_o^2}{64\pi} \frac{\pi^2}{\cos^2(\pi m_o)} + \mathcal{O}(e^2) \,,
    \end{equation}
    which is a monotonically decreasing negative function, interpolating from $-\pi/64$ at $m_o=0$ to $-\infty$ at $m_o=1/2$.
    
    \end{itemize}
    
    \noindent Let us now discuss the respective ranges of $m_o$ where each of these two phases is the minimum, and the phase transition between them. The latter happens at a critical value of $m_o$ such that the two vacua $\Tr B=-N_f$ and $\Tr B=0$ have the same free energy density, namely when
    \begin{equation}\label{critical_mass_equation}
    \frac{(3-4m_o^2)m_o}{24\pi}+e^2\left(\frac{(1-4m_o^2)\tan(\pi m_o)}{64\pi} - \frac{1}{16\pi^2} \right) + \mathcal{O}(e^4) = \frac{1}{6\pi N_f} \,. 
    \end{equation}
    We now solve this equation perturbatively in $e^2$, distinguishing three cases.

    \paragraph{$N_f > 4:$} The solution to \eqref{critical_mass_equation} is
    \begin{equation}\label{critical_mass_result}
    m^{\rm crit}_o = m^*_o + \frac{e^2}{2\pi} \left( \frac{1}{1-4(m_o^*)^2} - \frac{\pi}{4} \tan(\pi m^*_o)\right) + \mathcal{O}(e^4) \,,
    \end{equation}
    where $m^*_o$ is the unique real positive solution to the leading-order equation in the range $m_o^* \leq 1/2$, 
    \begin{equation}
    (3-4m_o^2)m_o = \frac{4}{N_f} \quad \to \quad m_o^* = \sin\left( \frac{1}{3} \arcsin\left( \frac{4}{N_f}\right)\right) \in (0,1/2) \,.  
    \end{equation}
    As a function of $N_f$, $m_o^*$ is a monotonically decreasing positive function, interpolating from $m_o^*=1/2$ when $N_f \to 4^+$ to $m_o^*=0$ when $N_f\to \infty$. In the same range, the $\mathcal{O}(e^2)$ correction to the critical mass in \eqref{critical_mass_result} is a monotonically increasing positive function of $N_f$, interpolating from $\tfrac{e^2}{8\pi}$ when $N_f\to4^+$ to $\tfrac{e^2}{2\pi}$ when $N_f\to \infty$. 
    
    The value $m_o^{\rm crit}$ gives the location of the transition between the vacuum $\Tr B=0$, realized for $m_o<m_o^{\rm crit}$, to the vacuum $\Tr B=-N_f$, realized for $m_o>m_o^{\rm crit}$. At $m_o=m_o^{\rm crit}$ there is a first-order phase transition where the two vacua coexist and are distinct. In particular, the metric \eqref{metric_n_massive} is non-degenerate, and its positive coefficients can be computed perturbatively. Note that, working at the leading order in $e^2$, we see that the vacuum $\Tr B=0$ starts existing below the unitarity threshold $m_o = \frac 12$. As we will see below around \eqref{eq:metriconehalf}, at this point it has the same realization of the bulk symmetry as the vacuum $\Tr B=-N_f$, but they are still distinct boundary conditions: the former has higher free energy density than the latter in the whole range $m_o^{\rm crit}\leq m_o \leq \frac 12$. The two vacua exchange stability at $m_o^{\rm crit}$, but the vacuum $\Tr B=-N_f$ keeps existing as a possible boundary condition for $m_o \leq m_o^{\rm crit}$.

    \paragraph{$N_f = 4:$} In this case, the solution to \eqref{critical_mass_equation} is
    \begin{equation}
    m_o^{\rm crit} = \frac{1}{2} + \mathcal{O}(e^2) \,,
    \end{equation}
    but the correction of $\mathcal{O}(e^2)$ to the critical mass cannot be computed only from our knowledge of the free energy density (because the $\mathcal{O}(e^2)$ correction in \eqref{critical_mass_equation}, defined by continuity, vanishes when $m_o = \frac{1}{2} + \mathcal{O}(e^2)$), and it requires knowing its $\mathcal{O}(e^4)$ contribution (at least when $m_o=1/2$).\footnote{This implies that the $N_f \to 4^+$ limit of the $N_f>4$ case -- which would give a non-vanishing $\mathcal{O}(e^2)$ correction already at this order -- is not uniform and cannot be used to determine the behavior at $N_f=4$.} Depending on this correction, a crossing of the free energy densities may or may not occur below the unitarity bound.
    In the former case, we have a scenario analogous to the one discussed for $N_f>4$, with a first-order phase transition between the two vacua. In the latter case, the phase transition happens when the solution $\Tr B=0$ ceases to exist, namely when the unitarity bound is violated. 

    \paragraph{$N_f = 2:$} In this case, there is no real positive solution to \eqref{critical_mass_equation}. Thus, the phase transition happens when the solution $\Tr B=0$ ceases to exist, namely when the unitarity bound is violated.
    \\
    
    Let us now study the behavior of the boundary condition $\Tr B=0$ when we approach the unitarity bound for $m_o$, which is $1/2+\mathcal{O}(e^2)$, and compare it with the boundary condition $\Tr B=-N_f$. In this limit the metric in \eqref{metric_n_massive} is degenerate, as both coefficients smoothly go to zero as\footnote{We assume that $g(e^2,m_o)$ has a simple zero in $m_o=1/2$ and that the $\mathcal{O}(e^4)$ corrections to the denominator of the fiber coefficient of the metric have at most a simple pole at $m_o=1/2$ (so that they give at most $\mathcal{O}(e^2)$ corrections to its limit $m_o \to 1/2$ at fixed non-zero $e^2$).}
    \begin{equation}\label{eq:metriconehalf}
    ds^2 \underset{m_o \to 1/2}{\sim} \frac{N_f+\mathcal{O}(e^2)}{16\pi}(1-2m_o) dn^a dn^a 
    + \frac{1+\mathcal{O}(e^2)}{\pi N_f}(1-2m_o)
    \left( d\sigma + \mathcal{A} \right)^2 \,,
    \end{equation}
    where we used that close to $m_o=1/2$ we have
    \begin{equation}\label{magnetictilt_closeto1/2}
    f_o(e^2,m_o) \underset{m_o \to 1/2}{\sim} - \frac{1}{8\pi} \frac{1}{1-2m_o}\,.
    \end{equation}
    We can compute the ratio of the two coefficients at the transition (which is a generalization of the squashing parameter $\rho$ defined in \eqref{squashing_massless} for $N_f=2$) as
    \begin{equation}\label{eq:sqpar}
    \rho = \frac{4}{N_f^2} + \mathcal{O}(e^2) \,.
    \end{equation}
    Notice that the divergence in the denominator of the magnetic tilt when $m_o \to 1/2$ renders $\rho \sim \mathcal{O}(e^0)$ instead of $\rho \sim \mathcal{O}(e^2)$, which is obviously what would happen for the sigma model in flat space. 
    
    Even though the space of vacua with $\Tr B = 0$ shrinks in the limit $m_o \to 1/2$, asymptotically restoring the global symmetry, for $N_f \neq 4$ the leading-order free energy density stays different from the one of the $\Tr B = -N_f$ boundary condition, implying that the two boundary conditions are distinct. Let us explain what other boundary condition is approached continuously by $\Tr B = 0$ in this limit. At $e^2=0$, when $m_o \to 1/2$, the boundary modes of the $N_f/2$ free Dirac fermions with positive $b_I$ hit the unitarity bound. As we already remarked in section \ref{subsec:fermion_bubble_massive_real}, in this limit they reorganize into $N_f/2$ free Dirac fermions in the bulk with flipped, negative $b_I$, and in addition $N_f/2$ 2d chiral free fermions localized at the boundary. Putting things together, this means that the boundary condition for the free fermions in this limit continuously approaches $\Tr B = - N_f$ with the addition of $N_f/2$ 2d chiral free fermions at the boundary. This boundary condition can be coupled to the Neumann gauge field because the boundary gauge anomaly cancels. Since both the matter and the gauge field sectors are continuous across $m_o = 1/2$, it is guaranteed that the transition between $\Tr B = 0$ and this boundary condition with $\Tr B = - N_f$ and additional edge modes is continuous. Note that the latter boundary condition, even though of Neumann type, has unbroken magnetic symmetry. This is expected by continuity given that the $S^1$ fiber of the $\Tr B = 0$ target space shrinks at $m_o = 1/2$. The magnetic tilt is lifted because of the chiral anomaly of the edge modes, giving a 2d current operator that satisfies 
    \begin{equation}\label{chiral_anomaly_neumann}
    \partial_i j_{\text{2d}}^i = \frac{i  N_f}{8 \pi}  \,\varepsilon^{ij}f_{ij} = \frac{N_f}{2}  \,t^{(m)} \,.
    \end{equation}
    
\begin{figure}[tb]
    \centering
    \includegraphics[width=\linewidth]{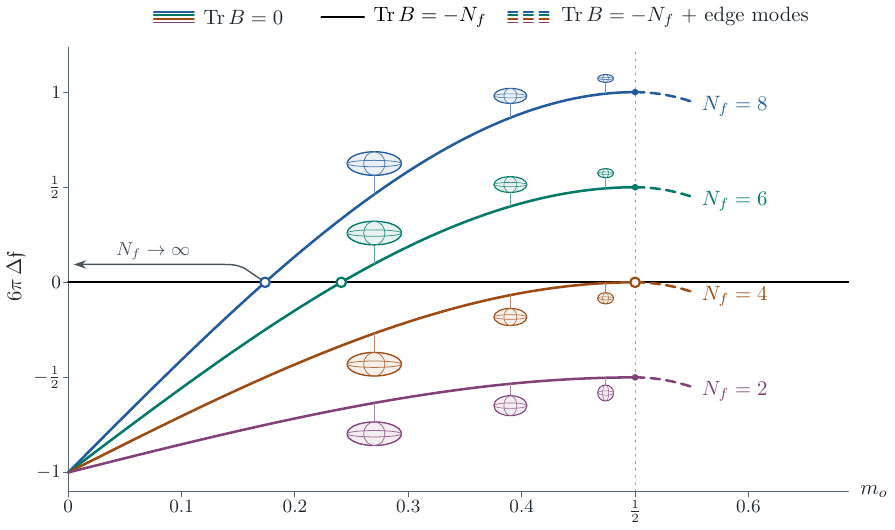}
    \caption{Free energy densities relative to the $\Tr B=-N_f$
    boundary condition at leading order in $e^2$, for various values of $N_f$. Boundary conditions with $\Tr B=0$ come in a continuous family with a geometry dictated by the tilt two-point function. These manifolds shrink to zero size at $m_o=1/2$, where the $\Tr B=0$ boundary condition reaches the unitarity threshold. For $N_f = 2$ we further observe that at this point the metric becomes round. The white dots indicate the value $m_o^{\rm crit}$ in which $\Tr B=0$ and $\Tr B=-N_f$ exchange stability. Note that $m_o^{\rm crit}\to 0$ as $N_f\to\infty$. The dashed lines indicate the existence of boundary conditions with additional edge modes continuously connected to $\Tr B=0$, though we have not computed $\mathfrak{f}$ for these.}
    \label{fig:singlet-free-energy-gap}
    \end{figure}

    In figure \ref{fig:singlet-free-energy-gap} we illustrate  the difference of free energy density between the two vacua as a function of $m_o > 0$. 
    For $N_f > 4$, at the unitarity threshold the free energy density with $\Tr B = 0$ is larger than that with $\Tr B = -N_f$, consistently with the fact discussed above that the two vacua cross stability at $m_o^{\rm crit} < 1/2$. This means that the transition from $\Tr B = 0$ to $\Tr B = -N_f$ is allowed.
    
    For $N_f = 2$ the opposite inequality holds, meaning that $\Tr B = 0$ cannot settle in the $\Tr B = -N_f$ vacuum after reaching the unitarity bound. It can instead transition to the boundary condition with additional edge modes, with a continuous transition at $m_o = 1/2$. An independent argument in favor of a continuous transition for $N_f=2$ is that when $m_o \to (1/2)^-$ the $S^3$ target space is described by a round sphere (with vanishing radius), because the squashing parameter \eqref{eq:sqpar} approaches 1. This is suggestive of an enhancement of the $U(2)_{\rm QED}$ global symmetry of the $N_f=2$ theory in the UV to  an $O(4)$ global symmetry at the transition where the $\Tr B = 0$ vacuum disappears.\footnote{The precise enhancement pattern is $U(2)_{\rm QED} \rtimes \mathbb{Z}_2^{\mathcal{C}}=\tfrac{SU(2)_f \times U(1)_m}{\mathbb{Z}_2} \rtimes \mathbb{Z}_2^{\mathcal{C}}$ to $O(4) = \tfrac{SU(2)_f \times SU(2)_m}{\mathbb{Z}_2} \rtimes \mathbb{Z}_2^{\mathcal{D}}$, where charge conjugation $\mathbb{Z}_2^{\mathcal{C}}$ is included in $SO(4) \subset O(4)$, and $\mathbb{Z}_2^{\mathcal{D}}$ swaps flavor and magnetic symmetries. The components of the vector transforming in the fundamental representation of the enhanced $O(4)$ symmetry are the four real components of the spin-0 monopole operators of unit $U(1)_m$ charge (which form a doublet of $SU(2)_f$). The two additional conserved magnetic currents are provided by the spin-1 monopole operators which are $SU(2)_f$ singlets and have $U(1)_m$ charge equal to $\pm 2$.} We expect this enhancement to signal a continuous transition to a boundary condition with larger symmetry. The scenario of a second-order phase transition with $O(4)$ enhancement is exactly the one put forward in \cite{Chester:2024waw} for the $N_f=2$ theory. Here, we reproduced the enhancement of symmetry in a perturbatively-controlled regime in AdS$_3$. 
    
    In the limiting case $N_f=4$ at this order both $\Tr B = -N_f$ and the boundary condition with additional edge modes have the same free energy as the $\Tr B = 0$ vacuum at the transition (and there is no symmetry enhancement). In order to settle if $N_f=4$ behaves as $N_f>4$ or as $N_f=2$ requires going to higher orders in $e^2$.
    
By parity, these results can be immediately extended to the $m_o < 0$ region, simply by flipping the sign of $B$ and $m_o$ in all formulae above.

\subsection{Candidate Phase Diagram and Comments on the Flat Space Limit}\label{subsec:Candid}

Let us collect our results and derive the two-dimensional phase diagram of the theory, as a function of the parity-odd and parity-even masses $m_o$ and $m_e$ introduced in the previous section. When both masses are turned on, the free energy density that needs to be minimized can be read off from \eqref{free_energy_QED} to be (taking the first $N_f/2$ fermions to have mass $m_o+m_e$ and the other $N_f/2$ ones to have mass $m_o-m_e$)
\begin{align}
\begin{split}
\mathfrak{f}_{\rm QED} = \mathfrak{f}_0 + A(m_+,e^2) \,b_+ + A(m_-,e^2)\,b_- +\frac{e^2}{16\pi^2} |b_++b_- | 
+\mathcal{O}(e^4) \,,
\end{split}
\end{align}
where $b_\pm$ are the integers defined in \eqref{free_energy_bpm}, subject to the constraints in \eqref{free_energy_constraints}, and
\begin{equation}
m_\pm = m_o \pm m_e \,, \qquad A(m,e^2) = \frac{(3-4m^2)m}{24\pi}+\frac{e^2(1-4m^2)\tan(\pi m)}{64\pi} \,. 
\end{equation}
As before, when $|m_\pm|>1/2$ only the boundary condition $b_\pm=-\text{sign}(m_\pm)N_f/2$ is allowed, for unitarity. The minimization problem is a straightforward generalization of the single-mass minimization we already performed for the theory deformed by $m_e$ or $m_o$ only. The resulting phase diagrams are shown in figures \ref{fig:phasediagram_Nf2} and \ref{fig:phasediagrams_Nf} in the cases $N_f = 2$ and $N_f > 4$ (where we also show the case $N_f \to \infty$ with fixed $e^2 N_f$), respectively. The case $N_f=4$ requires a higher-order perturbative analysis to establish if the transitions along the $m_e=0$ axis take place before or after the unitarity bound is hit, with these two alternatives corresponding to the $N_f=4$ diagram being analogous to the $N_f > 4$ or the $N_f=2$ one, respectively. We leave this analysis for a future investigation. A few comments on the phase diagrams are in order:

\begin{figure}[!htbp]
    \centering
    \vspace{-2.5cm}
    \includegraphics[width=0.5\linewidth]{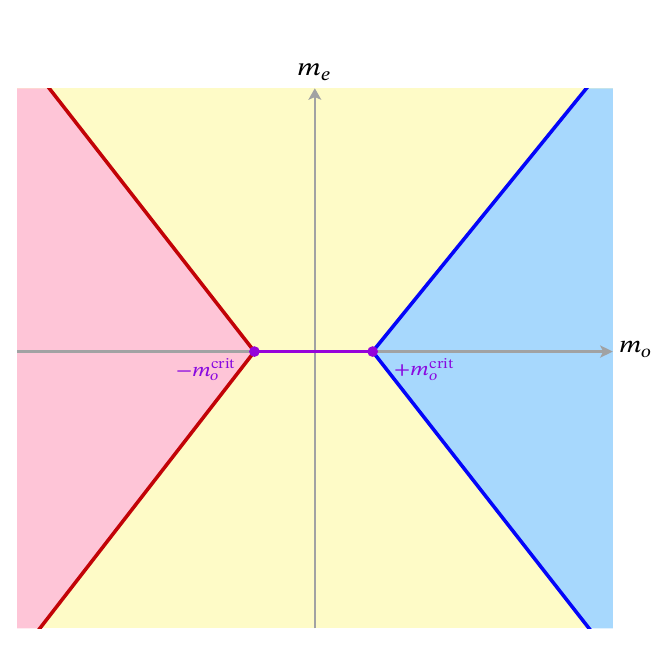}
    \caption{Phase diagram of QED$_3$ with $N_f=2$. For $m_e \neq 0$, the transition lines (red and blue) are second-order transitions between the $S^1$ phase (yellow) and the adjacent (trivially) gapped phase (red/blue). For $m_e=0$, there is a quantum phase (purple) described by a squashed $S^3$ target space. At a pair of parity-related critical points $m_o=\pm m_o^{\rm crit}$, there is a second-order phase transition where the $S^3$ becomes round. The critical value $m_o^{\rm crit}$ coincides with the value $m^{\rm unit}=1/2+\mathcal{O}(e^2)$ beyond which only one fermion boundary condition is unitary.}
    \label{fig:phasediagram_Nf2}

    \includegraphics[width=0.48\linewidth]{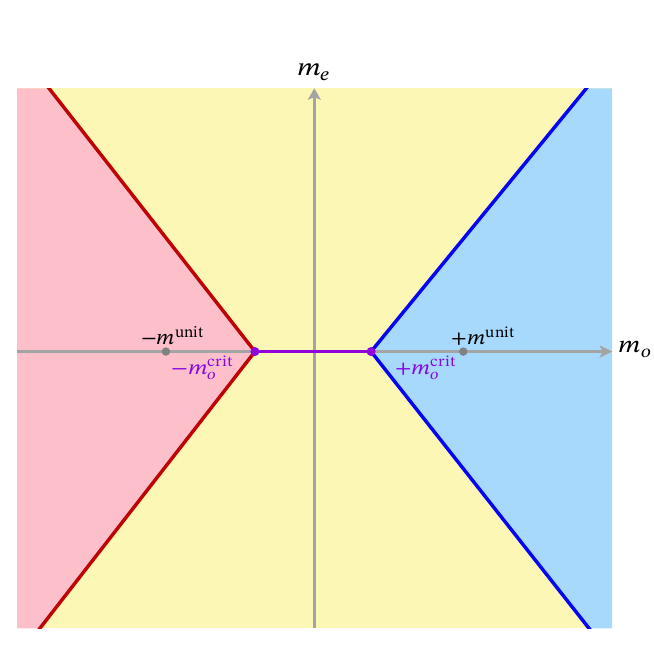}
    \hfill
    \includegraphics[width=0.48\linewidth]{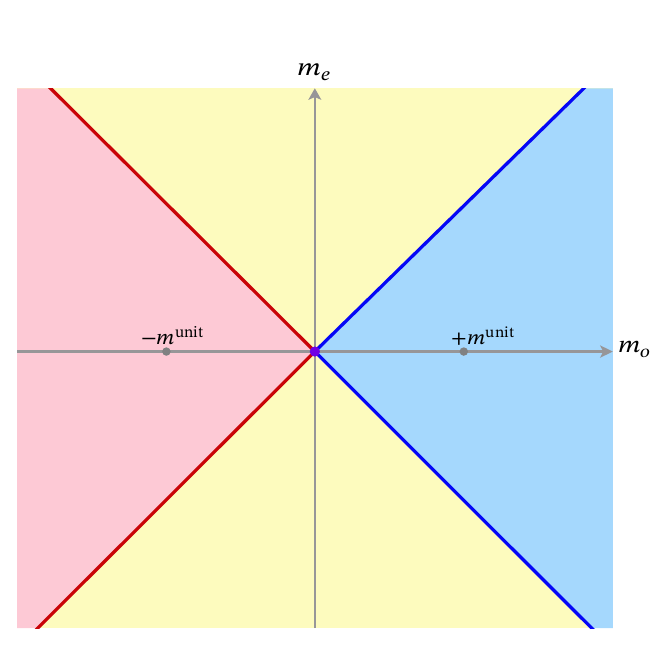}
    \caption{Phase diagram of QED$_3$ with $N_f>4$ (left) and in the limit $N_f\to \infty$ with fixed $e^2 N_f$ (right). All transitions are first-order and separate the $S^1$ phase (yellow) and the adjacent (nontrivially) gapped phase (red/blue). For $m_e=0$, the quantum phase (purple) is described by an $S^1$ fibration over the Grassmannian Gr$(N_f/2,N_f)$ and ends at a pair of parity-related critical points $m_o=\pm m_o^{\rm crit}$. The value $m_o^{\rm crit}$ is always smaller than $m^{\rm unit}=1/2+\mathcal{O}(e^2)$ and decreases monotonically as $N_f$ is increased, until reaching $m_o^{\rm crit}=0$ in the large-$N_f$ limit (right).}
    \label{fig:phasediagrams_Nf}
    \vspace{-1.2cm}
\end{figure}

\begin{itemize}

    \item The UV global symmetry at a generic point of the phase diagram (up to a discrete quotient) is $SU(N_f/2) \times SU(N_f/2) \times U(1)_f \times U(1)_m$, which becomes the full $SU(N_f) \times U(1)_m$ on the $m_e=0$ line, whereas the $m_o=0$ line further enjoys parity.
    
    \item The phase diagrams restricted to the axes $m_e=0$ and $m_o=0$ are as the ones discussed in section \ref{subsec:free_energy_massive_case}.

    \item For $N_f > 4$ the red and blue phases are characterized by $b_+=b_-=-\text{sign}(m_o)N_f/2$, so that $B$ is anti-aligned with the mass matrix, $B=-\text{sign}(m_o)\mathds{1}$. This gives a nontrivially gapped phase, with unbroken global symmetry. The photon boundary condition is the chiral Dirichlet one.

    \item For $N_f = 2$ the red and blue phases are still characterized by $b_+=b_-=-\text{sign}(m_o)$, however the boundary condition for the photon is the Neumann one, and there is one additional chiral fermion at the boundary. This gives a trivially gapped phase, with unbroken global symmetry (see \eqref{chiral_anomaly_neumann}). 

    \item The yellow phases are characterized by $b_+ = -b_-=-\text{sign}(m_e) N_f/2$, so that $\Tr B=0$. This gives (locally) the SSB pattern $U(1)_f \times U(1)_m \to U(1)_u$, namely an $S^1$ space of vacua with metric $ds^2=\tfrac{\pi}{2}C_t^{(m)}d\sigma^2$, where $C_t^{(m)}$ depends on the masses and $e^2$ as in \eqref{fullmagnetictilt-2}. The photon boundary condition is of the Neumann type. This space of vacua is dual to pure Maxwell theory with an effective gauge coupling $e^2_{\rm eff}=2\pi^3C_t^{(m)}$.

    \item The purple segment on the $m_e=0$ line is characterized by  $\Tr B=b_++b_-=0$, giving (locally) the SSB pattern $SU(N_f) \times U(1)_m \to SU(N_f/2) \times SU(N_f/2) \times U(1)_u$, namely an $S^1$ fibration of the Gr$(N_f/2,N_f)$ Grassmannian base, with metric \eqref{metric_n_massive}.

    \item The two parity-related endpoints of this segment (shown in purple in the figures) are $(m_o,m_e)=(\pm m_o^{\rm crit},0)$. When $N_f > 4$, $m_o^{\rm crit}$ is given in \eqref{critical_mass_result} and is always smaller than the unitarity bound on the fermion mass $m^{\rm unit}$ (shown in gray in the figures); at each of these points there is a first-order phase transition. When $N_f=2$, $m_o^{\rm crit}=1/2 + \mathcal{O}(e^2)$ coincides with the unitarity bound $m^{\rm unit}$ on the fermion mass, and a second-order phase transition takes place. Exactly at the transition, the squashed $S^3$ space of vacua becomes a round sphere with vanishing radius.

    \item The two parity-related red and blue curves are described by $|m_e|=|m_o|-|m_o^{\rm crit}|$. When $m_e=0$ this gives the two endpoints discussed above, whereas when $m_e \neq 0$ it gives the four 45-degree half-lines where a transition between the adjacent $S^1$ and the gapped phases takes place. As before, these transitions are first-order when $N_f>4$ and second-order when $N_f=2$.
    
    \item In the limit $N_f \to \infty$ with $e^2N_f$ fixed, one has that $m_o^{\rm crit} \to 0$, so that the purple segment shrinks to zero length and the four half-lines are described by $|m_o|=|m_e|$.
    
\end{itemize}

\noindent As we discussed in the previous sections, these phase diagrams (obtained working perturbatively in the gauge coupling $e^2$) have to be interpreted as showing the AdS boundary condition that is most stable in the sense of boundary RG flow, but they do not imply that this boundary condition is actually reached in the interacting theory. If the theory in flat space flows to a symmetry-breaking phase parametrized by Goldstone bosons or to a trivially gapped phase, we then expect that only the most stable boundary condition survives the flat-space limit $e^2 \gg 1$.

Unfortunately, our results do not inform us on whether, for the various $N_f$, the IR massless phase is an SSB phase or an interacting fixed point. However, the two-dimensional phase diagram we obtain for $N_f=2$ does enticingly reproduce the one put forward in \cite{Chester:2024waw,Dumitrescu:2024jko}, including the second-order phase transitions where (for $m_e=0$) the target space reduces to an unsquashed $S^3$ with vanishing radius, signaling the enhancement of the $U(2)$ global symmetry to $O(4)$ in the infrared at a pair of parity-related critical points for $m_o$. For $N_f \geq 4$, our results show a symmetry-breaking phase in the massless case and a Maxwell-like phase for any non-vanishing value of $m_e$, both consistent with the flat-space constraints of \cite{Dumitrescu:2024jko}, and (with the aforementioned caveat on the $N_f=4$ case) first-order phase transitions to the massive phases (which are visible semiclassically also in flat space).

The fact that the critical value of $m_o$ gets closer to zero as $N_f$ is increased at fixed $e^2 N_f$ signals that the symmetry-breaking phase is more disfavored as $N_f$ gets bigger, consistently with the expectation that all $N_f > N_f^*$ are in the conformal window. In order to estimate $N_f^*$ in our setup one needs to diagnose the RG-stability of boundary conditions, e.g.~by computing perturbatively in $e^2$ the scaling dimensions of the lightest singlet boundary operators for each choice of boundary conditions, in analogy to what has been done for QCD$_4$ in \cite{Ciccone:2025dqx}. It is worth noticing that our results already show a qualitative difference between $N_f=2$ and $N_f>4$, which leads us to hope that a perturbative computation in AdS could quantitatively shed light on the end of the conformal window of QED$_3$ in flat space. We leave these interesting open questions for future investigations.

\section*{Acknowledgments}
We thank Agnese Bissi, Riccardo Ciccone, Fabiana De Cesare, Victor Gorbenko, Shota Komatsu, Ziwen Kong, and Marco Serone for useful discussions. PN thanks Thomas Dumitrescu and Ryan Thorngren for collaboration on related topics. All the authors acknowledge support by INFN Iniziativa Specifica ST\&FI. PN is also supported by the ERC-COG grant NP-QFT No.~864583 “Non-perturbative dynamics of quantum fields: from new deconfined phases of matter to quantum black holes” and by the MUR-FARE2020 grant No.~R20E8NR3HX “The Emergence of Quantum Gravity from Strong Coupling Dynamics”. Commercially available AI models have been used to cross-check calculations and to create figures. 

\appendix
\section{Spin-1 Two-point Functions in AdS\texorpdfstring{$_3$}{3}}
\label{app:spin1_correlators}

The two-point function of a spin-1 operator $V_\alpha(x)$ in AdS$_3$ can be conveniently encoded in the embedding space formalism as
\begin{equation}
F_{\alpha\beta}(x_1,x_2) \equiv \langle V_\alpha(x_1)V_\beta(x_2) \rangle = F_{AB}(X_1,X_2) \frac{\partial X_1^A}{\partial x_1^\alpha} \frac{\partial X_2^B}{\partial x_2^\beta}  \,,
\end{equation}
where $X_1$ and $X_2$ are points in AdS$_3$ in the embedding space formalism, so that $X_1\cdot X_1=X_2\cdot X_2=-1$, and
\begin{equation}\label{2pt-spin-1-tens-embedd}
    F_{AB}(X_1,X_2) = 
    G_{AA'}(X_1)G_{BB'}(X_2)
    \left( \eta^{A'B'} F_0(u) +
    X_1^{B'} X_2^{A'} F_1(u) \right) + \varepsilon_{ABCD} X_1^C X_2^D F_2(u) \,.
\end{equation}
Here, $G_{AB}(X) \equiv \eta_{AB}+X_A X_B$ satisfies $G_{AB}(X)X^B=0$, so that
\begin{equation}\label{transverseness}
F_{AB}(X_1,X_2)X_1^A=F_{AB}(X_1,X_2)X_2^B=0 \,,   
\end{equation}
$\varepsilon_{ABCD}$ is the 4$d$ Minkowski Levi-Civita symbol, and $F_i(u)$ are functions of the AdS$_3$ invariant distance that can be read from the following polynomial in embedding space,\footnote{While the first two terms are universal for any spacetime dimension, the $\varepsilon$ term is only present in AdS$_3$, and it encodes the parity-odd term of the spin-1 two-point function.}
\begin{equation}\label{2pt-spin-1-poly}
\begin{split}
    F(X_1,X_2,W_1,W_2) &= 
    (W_1\cdot W_2) F_0(u) +
    (W_1\cdot X_2) (W_2\cdot X_1) F_1(u) \\
    \ & + \left(\varepsilon_{ABCD}
    W_1^A W_2^B X_1^C X_2^D\right) F_2(u) \,,
\end{split}
\end{equation}
where $W_i\cdot W_i=0=X_i\cdot W_i$ (separately for each $i$). The first condition follows from the fact that the original tensor $F_{AB}(X_1,X_2)$ is traceless, while the second condition encodes the fact that it is transverse \eqref{transverseness}. The polynomial can be computed from the tensor by contracting it with $W_i$ as
\begin{equation}
    F(X_1,X_2,W_1,W_2) = W_1^A W_2^B F_{AB}(X_1,X_2) \,.
\end{equation}
The inverse operation is also possible, as it is explained in \cite{Costa:2014kfa}.

The spin-1 two-point function evaluates to
\begin{equation}\label{2pt-spin-1}
    F_{\alpha\beta}(x_1,x_2)=
    - \frac{\partial^2 u}{\partial x_1^\alpha \partial x_2^\beta} F_0(u) +
    \frac{\partial u}{\partial x_1^\alpha}
    \frac{\partial u}{\partial x_2^\beta} F_1(u) 
    - \frac{\partial^2 u}{\partial x_1^\gamma \partial x_2^\beta} ({\mathscr{D}_\alpha}^\gamma u) F_2(u)
    \,,
\end{equation}
where we defined the Chern-Simons derivative operator \cite{Bhattacharya:2025udq}
\begin{equation}
    {\mathscr{D}}^{\alpha\beta} \equiv - {\varepsilon}^{\alpha\beta\gamma} \nabla_\gamma  \,,
\end{equation}
which in the expression above is evaluated at the point $x_1$. Here, $\varepsilon_{\alpha\beta\gamma}(x)$ is the Levi-Civita tensor in AdS$_3$, which is related to the Levi-Civita symbol $\epsilon_{\alpha\beta\gamma}$ by
\begin{equation}
    {\varepsilon}_{\alpha\beta\gamma}(x) = \sqrt{g} \, {\epsilon}_{\alpha\beta\gamma} = \frac{1}{z^3} \, {\epsilon}_{\alpha\beta\gamma} \,.
\end{equation}
Denoting $x_1^\alpha = (x_1,y_1,z_1)$ and $x_2^\beta = (0,0,z_2)$, the tensor structures can be evaluated explicitly,
\begin{equation}
    \frac{\partial u}{\partial x_1^\alpha} 
    = 
    \frac{1}{z_1z_2}
    \begin{pmatrix}
    x_1 \\
    y_1 \\
    z_1-(1+u)z_2
    \end{pmatrix}
    \ , \quad
    \frac{\partial u}{\partial x_2^\beta} 
    = 
    \frac{1}{z_1z_2}
    \begin{pmatrix}
    -x_1 \\
    -y_1 \\
    z_2 -(1+u)z_1
    \end{pmatrix} \ ,
\end{equation}
\begin{equation}\label{matrix-onesecondder}
    -\frac{\partial^2 u}{\partial x_1^\alpha \partial x_2^\beta}
    =\frac{1}{(z_1z_2)^2}
\begin{pmatrix}
        z_1z_2 & 0 & x_1z_1 \\
        0 & z_1z_2 & y_1z_1\\
        -x_1z_2 &
        -y_1z_2 &
        \phantom{\bigg\{}
        -z_1z_2(1+u) + z_1^2+z_2^2
\end{pmatrix} \ ,
\end{equation}
\begin{equation}\label{matrix-twofirstder}
\begin{split}
    \frac{\partial u}{\partial x_1^\alpha}&
    \frac{\partial u}{\partial x_2^\beta}
    =-\frac{1}{(z_1z_2)^2} \ \times \\ 
    \ & 
\begin{pmatrix}
        x_1^2 & x_1y_1 & 
        -x_1\big(z_2 -(1+u)z_1\big) \\
        x_1y_1 & y_1^2 & 
        -y_1\big(z_2 -(1+u)z_1\big) \\
        x_1\big(z_1 -(1+u)z_2\big) &
        y_1\big(z_1 -(1+u)z_2\big) &
        \phantom{\!\bigg\{}
        -\big(z_1 -(1+u)z_2\big)
        \big(z_2 -(1+u)z_1\big)
\end{pmatrix} \ ,
\end{split}
\end{equation}
\begin{equation}\label{D2-tensor}
\begin{split}
    -\frac{\partial^2 u}{\partial x_1^\gamma \partial x_2^\beta} ({\mathscr{D}_\alpha}^\gamma u)
    & = \frac{1}{2(z_1z_2)^2}
    \begin{pmatrix}
        -2x_1y_1 & x_1^2-y_1^2 - z_1^2 +z_2^2 & 2y_1z_2 \\
        x_1^2-y_1^2 + z_1^2 -z_2^2 & 2x_1y_1 & -2x_1z_2 \\
        -2y_1z_1 & 2x_1z_1 & 0
    \end{pmatrix}  \ .
\end{split}
\end{equation}
We can also compute the divergence of $F_{\alpha\beta}(x_1,x_2)$ with respect to one of its points as
\begin{equation}
    \nabla_{x_1}^\rho F_{\rho\beta}(x_1,x_2) = - \frac{\partial u}{\partial x_2^\beta} \text{Div}(F) \,,
\end{equation}
where
\begin{equation} \label{div-spin-1}
    \text{Div}(F) = (u+1) F_0'(u) + 3F_0(u) - u(u+2)F'_1(u) - 4(u+1)F_1(u) \,.
\end{equation}
Notice that this expression does not depend on $F_2(u)$, as the parity-odd term of $F_{\alpha\beta}(x_1,x_2)$, proportional to $\mathscr{D}$, is automatically transverse.

\section{Spectral Representation}
\label{appendix:spectral}

\subsection{Harmonic Functions in AdS\texorpdfstring{$_3$}{3}}
\label{appendix:spectral_harmonic}

In AdS$_{d+1}$ we can define the spin-$\ell$ harmonic functions as \cite{Costa:2014kfa} 
\begin{equation}\label{any-harmonic}
    (\Omega_{\nu}^{(\ell)})_{\alpha_1 \dots \alpha_\ell \beta_1 \dots \beta_\ell}(x_1,x_2)
    = \frac{i\nu}{2\pi} 
    \left(
    (G_{\tfrac{d}{2}+i\nu,\ell})_{\alpha_1 \dots \alpha_\ell \beta_1 \dots \beta_\ell}(x_1,x_2)
    -
    (G_{\tfrac{d}{2}-i\nu,\ell})_{\alpha_1 \dots \alpha_\ell \beta_1 \dots \beta_\ell}(x_1,x_2)
    \right) \,,
\end{equation}
where $G_{\Delta,\ell}$ is the bulk-to-bulk propagator of a spin-$\ell$ field with conformal dimension $\Delta$. The harmonic functions are eigenfunctions of the Laplacian
\begin{align}
-\nabla_{x_1}^2\,\Omega_{\nu}^{(\ell)} =
\left(\frac{d^2}{4}+\nu^2 + \ell \right) \Omega_{\nu}^{(\ell)} \,,
\end{align}
with zero divergence (for $\ell>0$)
\begin{align}
\begin{split}
\nabla^{\alpha_1} (\Omega_{\nu}^{(\ell)})_{\alpha_1 \dots \alpha_\ell \beta_1 \dots \beta_\ell} & =0 \,,
\end{split}
\end{align}
and they are regular as $u\to 0$.

These functions furnish a convenient basis to expand correlators. Let us now focus on AdS$_3$, and we denote with $\sigma$ the geodesic distance,
\begin{equation}
    \sigma=\text{arcsinh}\sqrt{u(u+2)}
    \quad
    \longleftrightarrow
    \quad
    u = 2 \sinh^2\left(\frac{\sigma}{2}\right) \,.
\end{equation}
In this work we need the scalar harmonic, which in AdS$_3$ reads
\begin{equation}\label{sc-harm-2d}
    \Omega_\nu(u) = \frac{\nu\sin(\nu\sigma)}{4\pi^2\sinh\sigma} \,,
\end{equation}
as well as the even spin-1 harmonic,
\begin{equation}\label{spin-1-harmonics-even}
     (\Omega_{\nu}^{(1)})_{\alpha\beta}(x_1,x_2)=
    - \frac{\partial^2 u}{\partial x_1^\alpha \partial x_2^\beta} (\Omega_{\nu}^{(1)})_0(u)  +
    \frac{\partial u}{\partial x_1^\alpha}
    \frac{\partial u}{\partial x_2^\beta} (\Omega_{\nu}^{(1)})_1(u)  \,,
\end{equation}
where in AdS$_3$ we have
\begin{align}\label{spin-1-2d-even}
\begin{split}
    (\Omega_{\nu}^{(1)})_0(u) 
    & = \frac{1}{4\pi^2 \sinh^3{\sigma}}
    \left( \cosh{\sigma} \sinh{\sigma} \cos(\nu\sigma) 
    +(\nu^2 \sinh^2{\sigma} -1) \frac{\sin(\nu \sigma)}{\nu}
    \right)  \,,
    \\
    (\Omega_{\nu}^{(1)})_1(u) 
    & = \frac{1}{4\pi^2 \sinh^5{\sigma}}
    \left( (\sinh^2{\sigma}+3)  \sinh{\sigma} \cos(\nu\sigma) 
    +\cosh{\sigma} (\nu^2 \sinh^2{\sigma} -3) \frac{\sin(\nu \sigma)}{\nu}
    \right)
    \,.
\end{split}
\end{align}
We also need the odd spin-1 harmonic (introduced in \cite{Bhattacharya:2025udq}), which is only defined in AdS$_3$,
\begin{equation}\label{spin-1-harmonics-odd}
    (\Omega_{\nu}^{(1,o)})_{\alpha\beta}(x_1,x_2)=
    -\frac{\partial^2 u}{\partial x_1^\gamma \partial x_2^\beta} ({\mathscr{D}_\alpha}^\gamma u) (\Omega_\nu^{(1,o)})_2(u)
    \,,
\end{equation}
where
\begin{equation}\label{spin-1-2d-odd}
\begin{split}
 (\Omega_\nu^{(1,o)})_2(u) &
= \frac{\nu^2}{4\pi^2 \sinh^3{\sigma} }
\left( \sinh{\sigma} \cos(\nu\sigma)
- \cosh{\sigma} \frac{\sin (\nu \sigma)}{\nu}
\right) \,.
\end{split}
\end{equation}
Notice that the odd spin-1 harmonic is also transverse, $\nabla^\alpha (\Omega_{\nu}^{(1,o)})_{\alpha\beta} = 0$.
Moreover, in the limit of coincident points where $u\rightarrow 0$, we have that \cite{Ankur:2023lum}
\begin{equation}\label{even-coincident}
g^{\alpha\beta}(\Omega_\nu^{(1)})_{\alpha\beta}(x_1,x_2) \xrightarrow{u\rightarrow 0} \frac{1+\nu^2}{2\pi^2} \,.   
\end{equation}
and, using \eqref{spin-1-2d-odd}, that
\begin{equation}\label{odd-vanishes-coincident}
(\Omega_\nu^{(1,o)})_{\alpha\beta}(x_1,x_2) \xrightarrow{u\rightarrow 0} 0 \,.   
\end{equation}

The Chern-Simons operator \eqref{D2-epsi} converts the parity-even harmonic into the parity-odd one and vice versa,
\begin{equation}\label{conversion_CS}
\begin{split}
  \mathscr{D}_{\alpha}^{~\sigma} {(\Omega_\nu^{(1)})}_{\sigma \beta} (x_1,x_2)& = {(\Omega_\nu^{(1,o)})}_{\alpha \beta} (x_1,x_2) \,, \\
  \mathscr{D}_{\alpha}^{~\sigma} {(\Omega_\nu^{(1,o)})}_{\sigma \beta} (x_1,x_2)& = \nu^2 {(\Omega_\nu^{(1)})}_{\alpha \beta} (x_1,x_2)\,.
\end{split}
\end{equation}
The two spin-1 harmonics satisfy the orthogonality conditions \cite{Costa:2014kfa,Bhattacharya:2025udq}
\begin{equation}\label{orthogonality}
\begin{split}
\int \!dy ~
{(\Omega_{\bar{\nu}}^{(1)})}_{\alpha\rho} (x_1,y) 
g^{\rho \sigma}
{(\Omega_{\nu}^{(1)})}_{\sigma \beta} (y,x_2)
&= \frac{\delta(\nu+\bar{\nu}) + \delta(\nu-\bar{\nu})}{2}  {(\Omega_{\nu}^{(1)})}_{\alpha \beta} (x_1,x_2) \,, \\
\int \!dy ~
{(\Omega_{\bar{\nu}}^{(1,o)})}_{\alpha\rho} (x_1,y) 
g^{\rho \sigma} 
{(\Omega_{\nu}^{(1)})}_{\sigma \beta} (y,x_2)
&= \frac{\delta(\nu+\bar{\nu}) + \delta(\nu-\bar{\nu})}{2} {(\Omega_{\nu}^{(1,o)})}_{\alpha \beta} (x_1,x_2) \,, \\
\int \! dy ~
{(\Omega_{\bar{\nu}}^{(1,o)})}_{\alpha\rho} (x_1,y) 
g^{\rho \sigma} 
{(\Omega_{\nu}^{(1,o)})}_{\sigma \beta} (y,x_2)
&= \nu^2 \frac{\delta(\nu+\bar{\nu}) + \delta(\nu-\bar{\nu})}{2} {(\Omega_{\nu}^{(1)})}_{\alpha \beta} (x_1,x_2) \,.
\end{split}
\end{equation}
Moreover, using the second equation in \eqref{conversion_CS} we can express the even spin-1 harmonic in terms of the scalar one as
\begin{equation}\label{even-to-scalar}
    {(\Omega_\nu^{(1)})}_{\alpha\beta}(x_1,x_2)
    = 
    \frac{1}{\nu^2} {\mathscr{D}_\alpha}^\mu(x_1) 
    \left(
    -\frac{\partial^2 u}{\partial x_1^\sigma \partial x_2^\beta} 
    {\mathscr{D}_\mu}^{\sigma}(x_1) \Omega_\nu (u) \right) \,.
\end{equation}
In components, this equation reads
\begin{equation}\label{even-to-scalar-comp}
\begin{split}
    {(\Omega_\nu^{(1)})}_0 (u) & = - \frac{1}{\nu^2} \left(
    2(1+u) \Omega_\nu'(u) + u(2+u) \Omega_\nu''(u)
    \right) \,, \\
    {(\Omega_\nu^{(1)})}_1 (u) & =
    -\frac{1}{\nu^2} \left(
    2\, \Omega_\nu'(u) + (1+u) \Omega_\nu''(u)
    \right) \,. \\
\end{split}
\end{equation}
Similarly, using that
\begin{equation}\label{harm-odd-1}
    (\Omega_\nu^{(1,o)})_2(u) =
    \Omega_{\nu}'(u) \,,
\end{equation}
one can also express the odd spin-1 harmonic in terms of the scalar one as
\begin{equation}\label{odd-from-scalar}
    {(\Omega_\nu^{(1,o)})}_{\alpha\beta}(x_1,x_2)
    =
    -
    \frac{\partial^2 u}{\partial x_1^\sigma \partial x_2^\beta} {\mathscr{D}_\alpha}^\sigma(x_1) \Omega_\nu(u)
    \,.
\end{equation}
The properties \eqref{even-to-scalar} and \eqref{odd-from-scalar} allow to easily compute the spectral representation of spin-1 two-point functions, by reducing them to a 1d Fourier transform (thanks to the fact that the scalar harmonic is $\Omega_\nu \propto \sin(\nu \sigma)$).

\paragraph{Generalization to AdS$_{d+1}$} Actually, a formula similar to \eqref{even-to-scalar-comp} can be derived in any $d$ as
\begin{equation}\label{even-to-scalar-comp-any-d}
\begin{split}
    {(\Omega_\nu^{(1)})}_0 (u) & = 
    - \frac{1}{\left(\frac{d}{2}-1\right)^2+\nu^2} 
    \left(
    d\,(1+u) \Omega_\nu'(u) + u(2+u) \Omega_\nu''(u)
    \right) \,, \\
    {(\Omega_\nu^{(1)})}_1 (u) & =
    - \frac{1}{\left(\frac{d}{2}-1\right)^2+\nu^2} 
    \left(
    d\, \Omega_\nu'(u) + (1+u) \Omega_\nu''(u)
    \right) \,,
\end{split}
\end{equation}
where these are the components of the even spin-1 harmonic in any $d$ as in \eqref{spin-1-harmonics-even}, and the scalar harmonic in AdS$_{d+1}$ is (see, e.g., \cite{Carmi:2018qzm})
\begin{equation}\label{scalar-any-d}
    \Omega_\nu(u) = \Omega_\nu(0) \, {}_{2}F_{1}\left(\tfrac{d}{2}+i\nu, \tfrac{d}{2}-i\nu,\tfrac{d+1}{2},-\tfrac{u}{2}\right) \,, \quad \Omega_\nu(0) = \frac{\Gamma(\frac{d}{2})}{4\pi^{\frac{d}{2}+1}\Gamma(d)} \frac{\Gamma(\frac{d}{2}+i\nu)\Gamma(\frac{d}{2}-i\nu)}{\Gamma(i\nu)\Gamma(-i\nu)} \,.
\end{equation}
This means that in any $d$ we can reduce the computation of the spectral representation of spin-1 two-point functions to the computation of the spectral representation of scalar two-point functions.

\subsection{Scalar Two-point Function}
\label{appendix:spectral_scalar}

Consider a scalar two-point function in spectral representation,
\begin{equation}
    f(u)=\int_{-\infty}^{+\infty}\!\! d\nu\, \widetilde{f}(\nu) \,\Omega_\nu(u) \,,
\end{equation}
where $\widetilde{f}(-\nu)=\widetilde{f}(\nu)$. Notice that $f(u)$ is defined in the physical region $u \geq 0$. It is convenient to express the spacetime dependence in terms of $\sigma = \text{arcsinh}\sqrt{u(u+2)} \geq 0$.

Using the explicit expression \eqref{sc-harm-2d} for $\Omega_\nu(u)$, we obtain
\begin{equation}
    4i\pi^2 \sinh\sigma\, f(\sigma) = \int_{-\infty}^{+\infty}\!\! d\nu \, e^{i\nu\sigma} \nu \widetilde{f}(\nu) \,.
\end{equation}
Using the fact that $\widetilde{f}(\nu)$ is even, we can invert this expression to get
\begin{equation}\label{spectral_scalar_general}
    \widetilde{f}(\nu) = 
    \frac{2\pi i}{\nu} \int_{-\infty}^{+\infty} \!\! 
    d\sigma \, e^{-i\nu\sigma} \sinh\sigma \, f(|\sigma|) \,.
\end{equation}

As an example, let us consider the spectral representation for the propagator of a free complex scalar in AdS$_3$ with conformal dimension $\Delta$. In terms of $\sigma$, the propagator \eqref{sc-prop} can be simply written as
\begin{equation}\label{sc-prop-2d}
    G_\Delta(\sigma) =
    \frac{e^{-(\Delta-1)\sigma}}{4\pi\sinh\sigma}
    \,.
\end{equation}
Therefore, its spectral representation is
\begin{equation}\label{scalar_prop_spectral}
    \widetilde{G}_\Delta(\nu) =
    \frac{i}{2\nu}
    \int_{-\infty}^{+\infty} \!\! 
    d\sigma \, e^{-i\nu\sigma} \text{sign}(\sigma)
    e^{-(\Delta-1)|\sigma|}
    =    \frac{1}{\nu^2+(\Delta-1)^2} \ ,
\end{equation}
where the result holds for $\Delta>1$ and can be analytically continued for $\Delta \leq 1$ by specifying a suitable contour prescription.

\subsection{Spin-1 Two-point Function}
\label{appendix:spectral_spin1}

Using the scalar, the spin-1 even, and spin-1 odd harmonics, we can decompose any two-point function \eqref{2pt-spin-1} of a spin-1 operator as
\begin{equation}\label{2pt-spin-1-spectral}
\begin{split}
    F_{\alpha\beta}(x_1,x_2)  =
    \int_{-\infty}^{+\infty} \! &d\nu \, \widetilde{F}^\perp(\nu) {(\Omega_\nu^{(1)})}_{\alpha\beta}(x_1,x_2)
    \, + \,
    \int_{-\infty}^{+\infty} \! d\nu \, \widetilde{F}^o(\nu) {(\Omega_\nu^{(1,o)})}_{\alpha\beta}(x_1,x_2)
    \\
    \ &  +
    \int_{-\infty}^{+\infty} \! d\nu \, \widetilde{F}^L(\nu)
    \nabla_\alpha^{x_1}\nabla_\beta^{x_2} \Omega_\nu(x_1,x_2)
    \, .
\end{split}
\end{equation}
Given that the two-point function of a conserved current is transverse, namely that it satisfies $\nabla_{x_1}^{\alpha}F_{\alpha\beta} =\nabla_{x_2}^{\beta}F_{\alpha\beta}=0$, and that both spin-1 harmonics are independently transverse, we get that $\widetilde{F}^L(\nu) = 0$ for conserved currents. The spectral representation for the two-point function of conserved currents $J_\alpha$ and $J_\alpha'$ thus reads
\begin{equation}\label{two-point-spectral-conservedcurrent-app}
\braket{J_\alpha(x_1) J'_\beta(x_2)} =  
\int_{-\infty}^{+\infty} \! d\nu  \left( \mathscr{B}(\nu) (\Omega_\nu^{(1)})_{\alpha\beta}(x_1,x_2) 
+ \mathscr{B}_{\rm odd}(\nu) (\Omega_\nu^{(1,o)})_{\alpha\beta}(x_1,x_2)  \right) \,,
\end{equation}
where we refer to the two contributions as the parity-even and parity-odd term, respectively.

\paragraph{Parity-even term.} Let us define the differential operator (see also \cite{Bhattacharya:2025udq})
\begin{equation}
    \mathbb{D}_{\alpha\beta}(x_1,x_2)=
    {\mathscr{D}_\alpha}^\mu (x_1)
    \left(
    -\frac{\partial^2 u}{\partial x_1^\sigma \partial x_2^\beta} 
    {\mathscr{D}_\mu}^{\sigma} (x_1) \right) \,,
\end{equation}
which, according to \eqref{even-to-scalar}, converts the scalar harmonic into the spin-1 harmonic as
\begin{equation}
    {(\Omega_\nu^{(1)})}_{\alpha\beta} (x_1,x_2)
    =
    \frac{1}{\nu^2}\mathbb{D}_{\alpha\beta}\,
    \Omega_\nu(u) \,.
\end{equation}
Using this relation in the spectral representation of a transverse spin-1 two-point function we get
\begin{equation}
    B_{\alpha\beta}(u) = \int_{-\infty}^{+\infty}
    \!\! d\nu \,  \mathscr{B}(\nu) \,{(\Omega^{(1)}_\nu)}_{\alpha\beta}(x_1,x_2)
    =
    \mathbb{D}_{\alpha\beta}
    \int_{-\infty}^{+\infty}
    \!\! d\nu \, \frac{1}{\nu^2}  \mathscr{B}(\nu) \, \Omega_\nu(u)
    \equiv
    \mathbb{D}_{\alpha\beta} \ b(u) \,.
\end{equation}
This implies that we can determine the scalar function $b(u)$ by solving the differential equation
\begin{equation}
    B_{\alpha\beta}(u) = \mathbb{D}_{\alpha\beta} \ b(u) \,,
\end{equation}
with the regularity condition $b(u)\xrightarrow{u\rightarrow\infty}0$. In components this is
\begin{equation}\label{diff-eq-even}
\begin{split}
    {(B)}_0 (u) & = - \left(
    2(1+u) b' + u(2+u) b''
    \right) \,, \\
    {(B)}_1 (u) & =
    -\left(
    2\, b' + (1+u) b''
    \right) \,, \\
\end{split}
\end{equation}
implying
\begin{equation}\label{sol-even-u}
    b'(u) = \frac{1}{2}  \left( -(u+1) {(B)}_0(u) +
    u(u+2) {(B)}_1(u) \right) \,,
\end{equation}
or, equivalently,
\begin{equation}\label{sol-even-sigma}
    b'(\sigma) = -\frac{1}{2}  \sinh{\sigma}\cosh{\sigma} \ {(B)}_0(\sigma) +
    \frac{1}{2} \sinh^3{\sigma} \ {(B)}_1(\sigma) \,.
\end{equation}
After determining $b(\sigma)$ we can compute its spectral representation $\widetilde{b}(\nu)$ using \eqref{spectral_scalar_general} and then extract the one of $B_{\alpha\beta}$ as
\begin{equation}\label{even-spectral-finalformula}
     \mathscr{B}(\nu)= \nu^2 \,
    \widetilde{b}(\nu) = 
    2\pi i \,\nu \int_{-\infty}^{+\infty} \!\! 
    d\sigma \, e^{-i\nu\sigma} \sinh\sigma \, b(|\sigma|) \,.
\end{equation}

\paragraph{Parity-odd term.} An analogous procedure can be used to compute the spectral representation of a parity-odd spin-1 two-point function (which is automatically transverse and conserved).
Using \eqref{odd-from-scalar}, we can write its spectral representation as
\begin{equation}
\begin{split}
    B^o_{\alpha\beta}(u) &= \int_{-\infty}^{+\infty}
    \!\! d\nu \,  \mathscr{B}_{\rm odd}(\nu) \,{(\Omega^{(1,o)}_\nu)}_{\alpha\beta}(x_1,x_2)
    =
    -\frac{\partial^2 u}{\partial x_1^\sigma \partial x_2^\beta} 
    {\mathscr{D}_\alpha}^{\sigma} 
    \int_{-\infty}^{+\infty}
    \!\! d\nu \,  \mathscr{B}_{\rm odd}(\nu) \, \Omega_\nu(u)
    \\
    &\equiv
    -\frac{\partial^2 u}{\partial x_1^\sigma \partial x_2^\beta} 
    {\mathscr{D}_\alpha}^{\sigma} \ b^o(u) \,.
\end{split}
\end{equation}
This implies that we can compute $b^o(u)$ by solving the differential equation
\begin{equation}
    B_{\alpha\beta}^o(u) = -\frac{\partial^2 u}{\partial x_1^\sigma \partial x_2^\beta} 
    {\mathscr{D}_\alpha}^{\sigma} \ b^o(u) \,,
\end{equation}
with the regularity condition $b^o(u)\xrightarrow{u\rightarrow\infty}0$, which in components reads
\begin{equation}\label{diff-eq-odd}
(b^o)'(u) = {(B^o)}_2 (u) \,,
\end{equation}
or, equivalently,
\begin{equation}\label{diff-eq-odd-sigma}
    (b^o)'(\sigma) =  \sinh{\sigma} \, {(B^o)}_2 (\sigma)\,.
\end{equation}
We can then extract the spectral representation of $B^o_{\alpha\beta}$ by computing the one of $b^o$ as
\begin{equation}\label{odd-spectral-finalformula}
     \mathscr{B}_{\rm odd}(\nu)= \widetilde{b}^o(\nu) =
    \frac{2\pi i}{\nu} \int_{-\infty}^{+\infty} \!\! 
    d\sigma \, e^{-i\nu\sigma} \sinh\sigma \, b^o(|\sigma|) \,.
\end{equation}

\subsection{Tilt Two-point Function and Spectral Representation}
\label{appendix:spectral_SSB}

In this appendix, we show how to derive the coefficient $C_{tt'}$ of the boundary two-point function of two tilt operators $t(\vec{x})$ and $t'(\vec{x})$, corresponding to the conserved currents $J_\alpha(z,\vec{x})$ and $J'_\alpha(z,\vec{x})$, from the $\nu=0$ value of the coefficient $\mathscr{B}(\nu)$ of the parity-even part of the spectral representation of $\braket{J_\alpha(x_1) J'_\beta(x_2)}$.\footnote{See \cite{Castellani:2026wwh} for a recent, alternative proof.}

Consider two currents $J$ and $J'$ whose two-point function has the spectral representation \eqref{two-point-spectral-conservedcurrent-app},
\begin{equation}
\braket{J_\alpha(x_1) J'_\beta(x_2)} =  \int_{-\infty}^{+\infty} \! d\nu  \left( \mathscr{B}(\nu) (\Omega_\nu^{(1)})_{\alpha\beta}(x_1,x_2) + \mathscr{B}_{\rm odd}(\nu) (\Omega_\nu^{(1,o)})_{\alpha\beta}(x_1,x_2)  \right) \,.
\end{equation}
The tilt two-point function can be computed as in \eqref{tilt_general2point},
\begin{equation}\label{tilt_general2point-app}
    \langle t(\vec{x}_1) t'(\vec{x}_2) \rangle = \lim_{z_1,z_2\to 0} \frac{1}{z_1z_2} \langle J_z(z_1,\vec{x}_1) J_z' (z_2,\vec{x}_2)\rangle \,.
\end{equation}
We thus need the near-boundary behavior of $(\Omega_\nu^{(1)})_{zz}(x_1,x_2)$ and $(\Omega_\nu^{(1,o)})_{zz}(x_1,x_2)$. The latter can be easily shown to vanish exactly, using \eqref{spin-1-harmonics-odd} together with \eqref{D2-tensor}. This implies that the tilt two-point function is entirely encoded in the parity-even part of the spectral representation.
Using \eqref{spin-1-harmonics-even} together with \eqref{matrix-onesecondder} and \eqref{matrix-twofirstder}, we have
\begin{equation}
\begin{split}
(\Omega_\nu^{(1)})_{zz}&(x_1,x_2) = \frac{1}{(z_1 z_2)^2}  \times \\
&\left(\left( -z_1z_2(1+u)+z_1^2+z_2^2 \right) (\Omega^{(1)}_\nu)_0+\left(z_1-(1+u)z_2 \right)\left(z_2-(1+u)z_1 \right) (\Omega^{(1)}_\nu)_1 \right) \,,
\end{split}
\end{equation}
where $(\Omega^{(1)}_\nu)_0(u)$ and $(\Omega^{(1)}_\nu)_1(u)$ can be expressed in terms of $\Omega_\nu(u)$ and its derivatives as in \eqref{even-to-scalar-comp}. This leads to
\begin{equation}
(\Omega_\nu^{(1)})_{zz}(x_1,x_2) = - 
\frac{8}{\nu^2} \frac{z_1z_2}
{\left(\vec{x}_{12}^{\,2}+(z_1-z_2)^2\right)^2}
\left( u^2 \, \Omega'_\nu(u)
+ \frac{\vec{x}_{12}^{\,2}}{2z_1z_2} u^2 \, \Omega''_\nu(u)
\right) \,.
\end{equation}
We can now take the near-boundary limit,
\begin{equation}
\lim_{z_1,z_2 \to 0} \frac{1}{z_1 z_2} (\Omega_\nu^{(1)})_{zz}(x_1,x_2) =
- \frac{1}{(\vec{x}_{12}^{\,2})^2}
\lim_{u\to+\infty} \frac{8}{\nu^2} \left( u^2 \, \Omega'_\nu(u)
+  u^3 \, \Omega''_\nu(u)
\right) \,.
\end{equation}
Using \eqref{sc-harm-2d} the limit on the right-hand side is
\begin{equation}\label{predistribution-result}
- \lim_{u\to+\infty}  \frac{8}{\nu^2}  \left( u^2 \, \Omega'_\nu(u)
+  u^3 \, \Omega''_\nu(u)
\right) = \lim_{w \to + \infty}
\frac{2 \left(\nu^2-1\right) \sin (\nu \, w)+4 \nu \cos (\nu \, w)}{\pi ^2 \nu} \,,
\end{equation}
where we defined $w \equiv \log(2u)$, which can be computed in the distributional sense to be
\begin{equation}
\lim_{w \to + \infty}
\frac{2 \left(\nu^2-1\right) \sin (\nu \, w)+4 \nu \cos (\nu \, w)}{\pi ^2 \nu}  = \frac{2}{\pi^2} \lim_{w \to + \infty} \frac{\left(\nu^2-1\right)\sin(\nu \, w)}{\nu} = - \frac{2}{\pi} \delta(\nu) \,.
\end{equation}
Hence, as a distribution in the $\nu$ variable,
\begin{equation}\label{eq:limOmzz}
\lim_{z_1,z_2 \to 0} \frac{1}{z_1 z_2} (\Omega_\nu^{(1)})_{zz}(x_1,x_2) 
=
- \frac{2}{\pi} \frac{1}{(\vec{x}_{12}^{\,2})^2} \delta(\nu) \,.
\end{equation}
Going back to \eqref{tilt_general2point-app}, we thus have shown
\begin{equation}
    \langle t(\vec{x}_1)t'(\vec{x}_2)\rangle
    =
    \frac{C_{tt'}}{(\vec{x}_{12}^{\,2})^2} \,,
\end{equation}
where
\begin{equation}\label{tilt-and-normalization}
    C_{tt'} = - \frac{2}{\pi} \int_{-\infty}^{+\infty} d\nu \, \mathscr{B}(\nu) \delta(\nu) 
    = -\frac{2}{\pi} \mathscr{B}(0) \,.
\end{equation}
Notice that when the two currents $J$ and $J'$ are the same, the result above implies that the associated continuous symmetry is spontaneously broken if and only if $\mathscr{B}(0) \neq 0$.

\paragraph{Generalization to AdS$_{d+1}$} It is interesting to generalize this argument to generic dimensions, by using the result \eqref{even-to-scalar-comp-any-d} for AdS$_{d+1}$. With the same steps as above, it is straightforward to get
\begin{equation}
(\Omega_\nu^{(1)})_{zz}(x_1,x_2) = 
- \frac{2^{d+1}}{\nu^2 + \left(\frac{d}{2}-1\right)^2} 
\frac{(z_1z_2)^{d-1}}
{\left(\vec{x}_{12}^{\,2}+(z_1-z_2)^2\right)^d}
\left( 
\frac{d}{2} u^d \, \Omega'_\nu(u)
+ 
\frac{\vec{x}_{12}^{\,2}}{2z_1z_2} u^d \, \Omega''_\nu(u)
\right) \,,
\end{equation}
and its near-boundary limit,
\begin{equation}
\lim_{z_1,z_2 \to 0} \frac{1}{(z_1 z_2)^{d-1}} (\Omega_\nu^{(1)})_{zz}(x_1,x_2) =
 - 
 \frac{1}{(\vec{x}_{12}^{\,2})^d}
\lim_{u\to+\infty} \frac{2^{d+1}}{\nu^2 + \left(\frac{d}{2}-1\right)^2} \left( \frac{d}{2}u^d \, \Omega'_\nu(u)
+  u^{d+1} \, \Omega''_\nu(u)
\right) \,.
\end{equation}
We now need to evaluate the limit using the explicit expression of $\Omega_\nu(u)$ for generic $d$ in \eqref{scalar-any-d}. This leads to
\begin{equation}
    \langle t(\vec{x}_1)t'(\vec{x}_2)\rangle
    =
    \frac{C_{tt'}}{(\vec{x}_{12}^{\,2})^{d}} \,,
\end{equation}
where
\begin{equation}
C_{tt'} = \lim_{w \to + \infty} \int_{-\infty}^{+\infty} d\nu\, \mathscr{B}(\nu) F_w(\nu)  \,,   
\end{equation}
and (defining $w \equiv \log(2u)$ as in the previous case) $F_w(\nu)$ is the following $\nu$-even function,
\begin{equation}
 F_w(\nu) = \frac{e^{(\frac{d}{2}-1)w} \sinh (\pi  \nu)}{\pi ^{\frac{d}{2}+2} \left(\nu^2+\left(\frac{d}{2}-1\right)^2\right)}
  \left(e^{i w \nu} (\nu+i)\Gamma (1+i\nu) \Gamma \left(\tfrac{d}{2}+1-i\nu\right) - (\nu \to -\nu)\right) \,.
\end{equation}
As a consistency check, notice that if $d=2$ we get
\begin{equation}
F_w(\nu)\big|_{d=2} =
\frac{2 \left(\nu^2-1\right) \sin (\nu \, w)+4 \nu \cos (\nu \, w)}{\pi ^2 \nu} \quad \xrightarrow[]{w \to +\infty} \quad - \frac{2}{\pi} \delta(\nu) \,,
\end{equation}
thus matching \eqref{predistribution-result} and leading to \eqref{tilt-and-normalization}.
For generic $d>2$, we can extract the limit as follows. First, we rewrite
\begin{equation}
F_w(\nu) = \frac{e^{(i\nu+\frac{d}{2}-1)w}}{i\nu+\frac{d}{2}-1} f(\nu) + (\nu \to - \nu) \,, \qquad
f(\nu) = \frac{\sinh (\pi  \nu)
(\nu+i)\Gamma (1+i\nu) \Gamma \left(\frac{d}{2}+1-i\nu\right)}{\pi ^{\frac{d}{2}+2} \left(-i\nu+\frac{d}{2}-1\right)} \,,
\end{equation}
so that (using $\mathscr{B}(-\nu)=\mathscr{B}(\nu)$)
\begin{equation}
C_{tt'} = 2\lim_{w \to + \infty} \int_{-\infty}^{+\infty} \!d\nu \, \mathscr{B}(\nu) f(\nu) \frac{e^{(i\nu+\frac{d}{2}-1)w}}{i\nu+\frac{d}{2}-1} \,.   
\end{equation}
Then, we use the identity
\begin{equation}
\frac{1}{i\nu + \frac{d}{2}-1} = \int_0^\infty ds \, e^{-s(i\nu + \frac{d}{2}-1)} \,,
\end{equation}
to write
\begin{equation}
C_{tt'} = 2\lim_{w \to + \infty}
\int_0^\infty ds \, e^{(\frac{d}{2}-1)(w-s)}
\int_{-\infty}^{+\infty} d\nu \, \mathscr{B}(\nu) f(\nu) e^{-i\nu (s-w)} \,,   
\end{equation}
where we recognize the inner integral as the Fourier transform FT of $\mathscr{B}(\nu)f(\nu)$ with respect to the variable $s-w$. We can then define $s'=s-w$ to get
\begin{equation}
C_{tt'} = 2\lim_{w \to + \infty}
\int_{-w}^\infty ds' \, e^{-(\frac{d}{2}-1)s'}
 \, \text{FT}[\mathscr{B}f](s') = 4\pi
\int_{-\infty}^{+\infty} \frac{ds'}{2\pi} \, e^{-(\frac{d}{2}-1)s'}
 \, \text{FT}[\mathscr{B}f](s') \,.   
\end{equation}
Assuming that the function $\mathscr{B}(\nu)f(\nu)$ is analytic in the strip $0 \leq \text{Im}(\nu) \leq \tfrac{d}{2}-1$ of the complex plane, we can interpret the integral on the right-hand side as the (analytic continuation of the) inverse Fourier transform with respect to the variable $i(\tfrac{d}{2}-1)$. We then finally get
\begin{equation}
C_{tt'} = 4\pi \,\mathscr{B}\left(i\left(\tfrac{d}{2}-1\right)\right) f\left(i\left(\tfrac{d}{2}-1\right)\right) =
-\frac{\Gamma (d+1)}{\pi ^{\frac{d}{2}} \Gamma \left(\frac{d}{2}\right)} \,\mathscr{B}\left(i\left(\tfrac{d}{2}-1\right)\right) \,.   
\end{equation}
Notice that the limit $d \to 2$ gives the expected result \eqref{tilt-and-normalization}.

\subsection{Boundary Anomaly and a Nonrenormalization Theorem} \label{sec:nonren}

Specifying to $d=2$, we will now prove a nonrenormalization theorem for the value $\mathscr{B}^{\text{odd}}\left(0\right)$ of the odd spectral representation of a conserved $U(1)$ current, under the assumption that it is not spontaneously broken. We will obtain that it is related to the coefficient of a boundary 't Hooft anomaly \cite{Callan:1984sa,Aitken:2017nfd,Dimofte:2017tpi,Prochazka:2019bhv}.

We consider a theory in AdS$_3$ with a $U(1)$ global symmetry and associated current $J_\mu$. We couple the symmetry to a background gauge field $A_\mu$ and denote with $W[A] = -\log Z_{\text{AdS}_3}[A]$ the generating functional of connected correlation functions of $J_\mu$. Its expansion up to quadratic order reads (using explicitly Poincar\'e coordinates)
\begin{equation}
    W[A] = W[0] - \frac{1}{2}\int_{\text{AdS}_3} \!dz\, d^2 \vec{x} \,\frac{1}{z^3} A^\mu(z,\vec{x}) \langle J_\mu(z,\vec{x}) \rangle_A^{(1)} + \mathcal{O}(A^3) \, ,
\end{equation} 
where $\langle J_\mu(z,\vec{x}) \rangle_A^{(1)}$ denotes the one-point function of the bulk current at linear order in the source,
\begin{equation}\label{eq:linresp}
\langle J_\mu(z,\vec{x}) \rangle_A^{(1)} = \int_{\text{AdS}_3} dz'\, d^2 \vec{x}\,' \,\frac{1}{z^{\prime3}}\, \langle J_\mu(z,\vec{x})\, J_\nu (z',\vec{x}\,')\rangle \,A^\nu(z',\vec{x}\,')~.
\end{equation}
Under a background gauge transformation we find 
\begin{align}
\begin{split}
W[A + \nabla \lambda] & = W[A] - \frac{1}{2}\int_{\text{AdS}_3} dz\, d^2 \vec{x} \,\frac{1}{z^3} \,\nabla^\mu \lambda(z, \vec{x}) \,\langle J_\mu(z,\vec{x}) \rangle_A^{(1)} \\
\ & \hspace{15.5mm}- \frac{1}{2}\int_{\text{AdS}_3} dz\, d^2 \vec{x} \,\frac{1}{z^3} \,A^\mu(z, \vec{x}) \,\langle J_\mu(z,\vec{x}) \rangle_{\nabla \lambda}^{(1)}
+\mathcal{O}(\lambda^2)~.
\\
\end{split}
\end{align}

Using that there is no 't Hooft anomaly activated by the background $A$ in the three-dimensional bulk, namely $\langle \nabla^\mu J_\mu(z,\vec{x}) \rangle_A^{(1)} = 0$, we can integrate by parts the first term leaving only a boundary term (assuming that the gauge parameter $\lambda$ approaches a nontrivial function of $\vec{x}$ at the asymptotic boundary). Under the same assumptions the second term instead vanishes since, from \eqref{eq:linresp},
\begin{equation}\label{eq:vanishing-piece}
\begin{split}
    \langle J_\mu(z,\vec{x}) \rangle_{\nabla \lambda}^{(1)}
    & =
    \int_{\text{AdS}_3} dz'\, d^2 \vec{x}\,' \,\frac{1}{z^{\prime3}}\, \langle J_\mu(z,\vec{x})\, J_\nu (z',\vec{x}\,')\rangle \,\nabla^\nu \lambda(z',\vec{x}\,')
    \\
    & =
    -\int_{\partial\text{AdS}_3}d^2 \vec{x}\,' \,\,\lambda(0, \vec{x}\,')\,\underset{z'\to 0}{\lim} \,\frac{1}{z'}
    \langle J_\mu(z,\vec{x})\, J_z (z',\vec{x}\,')\rangle
    = 0
    \, ,
    \\
\end{split}
\end{equation}
where in the last step we used that there is no tilt for the current, that is $\underset{z'\to 0}{\lim} \,\frac{1}{z'}J_z (z',\vec{x}\,')=0$, and that we can use the BOE of $J_z (z',\vec{x}\,')$ since the other insertion $J_\mu(z,\vec{x})$ stays at finite distance from the boundary. The variation of $W[A]$ is thus
\begin{equation}\label{eq:anogt}
    W[A+\nabla \lambda] =
    W[A] + \frac{1}{2}\int_{\partial\text{AdS}_3}d^2 \vec{x} \,\,\lambda(0, \vec{x})\,\underset{z\to 0}{\lim} \,\frac{1}{z}\langle J_z(z,\vec{x}) \rangle_A^{(1)} +\mathcal{O}(\lambda^2) \, .
\end{equation}
In contrast to \eqref{eq:vanishing-piece}, here the limit is taken in the presence of a source that extends to the boundary. Even though the tilt vanishes as an operator, its one-point function in the presence of the source can be a nonzero local functional of the source, due to contact terms. This is the boundary anomaly.

Taking $\mu = z$ in \eqref{eq:linresp} we get,
\begin{align}\label{eq:fluxsource}
\begin{split}
\langle J_z(z,\vec{x}) \rangle_A^{(1)} & =  \int_{\text{AdS}_3} dz'\, d^2 \vec{x}\,' \,\frac{1}{z^{\prime}} \langle J_z(z,\vec{x}) J_z (z',\vec{x}\,')\rangle \,A_z(z',\vec{x}\,') \\
& + \int_{\text{AdS}_3} dz'\, d^2 \vec{x}\,' \,\frac{1}{z^{\prime}} \langle J_z(z,\vec{x}) J_i (z',\vec{x}\,')\rangle \,A_i(z',\vec{x}\,')~.
\end{split}
\end{align} 
We then plug in \eqref{eq:fluxsource} the spectral representation \eqref{two-point-spectral-conservedcurrent-app}, and plug the result in the limit \eqref{eq:anogt}. We use the following asymptotic expansions
\begin{align}
\hspace{-0.5cm}\begin{split}
\frac{1}{z z'}(\Omega^{(1)}_\nu)_{zz}(z,\vec{x},z',\vec{x}\,') & \underset{z\to 0}{\sim}  -\delta(\nu)\,\frac{1}{2\pi}\,(\partial^{\vec{x}})^2\frac{1}{z^{\prime 2} +(\vec{x}-\vec{x}\,')^2} +\dots~, 
\\
\frac{1}{z z'}(\Omega^{(1)}_\nu)_{zi}(z,\vec{x},z',\vec{x}\,') & \underset{z\to 0}{\sim}\delta(\nu)\,\partial^{\vec{x}}_i\left[ \frac{1}{\pi}\,\mathrm{P} \frac{z'}{(z^{\prime2} + (\vec{x}-\vec{x}\,')^2)^2} - (\log(z) + \gamma_E)\delta(z') \delta^2(\vec{x}-\vec{x}\,')\right] \\
& ~~~~~+ \dots~, 
\\
\frac{1}{z z'}(\Omega^{(1,o)}_\nu)_{zi}(z,\vec{x},z',\vec{x}\,') & \underset{z\to 0}{\sim} -\delta(\nu)\delta(z')\,\epsilon_{ij} \,\partial^{\vec{x}}_j \delta^{2}(\vec{x}-\vec{x}\,')+ \dots~,
\end{split}
\end{align}
where the dots denote subleading terms that go to zero in the limit, and the principal value $\mathrm{P}$ denotes that, seen as a distribution in $(z',\vec{x}^{\,\prime})$, the function is applied to a test function $\phi(z',\vec{x}^{\,\prime})$ by inserting $\phi(z',\vec{x}^{\,\prime})-\phi(0,\vec{x})e^{-z'}$ in the integral. The first line reproduces the limit \eqref{eq:limOmzz} that we already encountered upon taking also $z'\to 0$.\footnote{In the derivation above we were only interested in contributions at separated points $\vec{x}\neq \vec{x}\,'$. Since here we are also keeping track of contact terms, we remark that the limit $z'\to 0$ of the first line further contains a divergent term at coincident points
\begin{equation}
\sim \delta(\nu)\,\log (z')\, (\partial^{\vec{x}})^2\delta^2(\vec{x}-\vec{x}\,')~.
\end{equation}
Denoting with $y$ the source for the tilt operator, such a divergent term can always be absorbed in a counterterm $\sim y \, \partial^2 y$.
} Under the assumption that the current has no tilt, by the result of the previous section we have that $\mathscr{B}(0)=0$. Since all the contributions are supported only at $\nu = 0$, this means that we can discard the terms from the even spectral representation. We are then only left with a contribution from the odd part, namely
\begin{align}
\begin{split}\label{eq:anogtfinal}
\hspace{-0.4cm}W[A + \nabla \lambda] & = W[A] - \frac{\mathscr{B}_{\rm odd}(0)}{2} \int\!\!\int_{\partial\text{AdS}_3}d^2 \vec{x} \,d^2 \vec{x}\,' \,\,\lambda(0, \vec{x}) \, \epsilon_{ij} \,\partial^{\vec{x}}_j \delta^{2}(\vec{x}-\vec{x}\,') \, A_i(0,\vec{x}\,')+\mathcal{O}(\lambda^2)\\
& = W[A] +\frac{\mathscr{B}_{\rm odd}(0)}{4} \int_{\partial\text{AdS}_3}d^2 \vec{x} \,\,\lambda(0, \vec{x}) \, \epsilon_{ij} \,F_{ij}(0,\vec{x})+\mathcal{O}(\lambda^2)~.
\end{split}
\end{align}
To get a nontrivial variation we need to assume a boundary limit of the source $A_i(0,\vec{x})$ with nonvanishing field strength $F_{ij}(0,\vec{x})$. This variation takes the same form as a chiral anomaly in a local $2d$ theory. In a more canonical normalization inspired by the $2d$ case
\begin{align}
\begin{split}
W[A + \nabla \lambda] & = W[A] +i \frac{k_\partial}{8\pi}\int_{\partial\text{AdS}_3}d^2 \vec{x} \,\,\lambda(0, \vec{x}) \, \epsilon_{ij} \,F_{ij}(0,\vec{x})+\mathcal{O}(\lambda^2)\\
& = W[A] +i \frac{k_\partial}{4\pi}\int_{\partial\text{AdS}_3}\,\,\lambda \, F +\mathcal{O}(\lambda^2)~.
\end{split}
\end{align}
we define $k_\partial$ to be the coefficient of the boundary anomaly. In the last line we adopted the notation of differential forms. We have then found that
\begin{equation}
\mathscr{B}_{\rm odd}(0) = i\frac{k_\partial}{2\pi}~.
\end{equation}

Given that $\mathscr{B}_{\rm odd}(0)$ is proportional to the coefficient of an anomaly, if it depended on a continuous coupling constant, we would run into a contradiction with the Wess-Zumino consistency condition. Indeed, imagine that $k_\partial=K(g)$ for some continuous coupling constant $g$. By locality, the anomaly can be promoted to a functional of the space-dependent source $g(\vec{x})$, by promoting $K(g)$ to $K(g(\vec{x}
))$ and possibly adding terms dependent on $\partial_i g(\vec{x}
)$. Requiring that the anomalous variation should reduce to the previous equation for constant $g$, and moreover that it should vanish when $\lambda(0,\vec{x})$ is a constant, gives the following form of the variation
\begin{align}
\begin{split}
W[A + \nabla \lambda] & = W[A] -\frac{i}{4\pi}\int_{\partial\text{AdS}_3}d^2 \vec{x} \,\partial_i\lambda(0, \vec{x}) \,K(g(\vec{x})) \, \epsilon_{ij} \,A_j(0,\vec{x})+\mathcal{O}(\lambda^2)~.
\end{split}
\end{align}
This implies
\begin{align}
\begin{split}
&W[A + \nabla \lambda_1 + \nabla \lambda_2]    \\& = W[A+\nabla \lambda_1]-\frac{i}{4\pi}\int_{\partial\text{AdS}_3}d^2 \vec{x} \,\partial_i\lambda_2(0, \vec{x}) \,K(g(\vec{x})) \, \epsilon_{ij} \,(A_j(0,\vec{x})+\partial_j \lambda_1(0,\vec{x}))+\mathcal{O}(\lambda_2^2)\\ & = W[A] -\frac{i}{4\pi}\int_{\partial\text{AdS}_3}d^2 \vec{x} \,\partial_i(\lambda_1(0, \vec{x})+\lambda_2(0, \vec{x})) \,K(g(\vec{x})) \, \epsilon_{ij} \,A_j(0,\vec{x})+\mathcal{O}(\lambda_1^2,\lambda_2^2)
\\ & -\frac{i}{4\pi}\int_{\partial\text{AdS}_3}d^2 \vec{x} \,K(g(\vec{x})) \, \epsilon_{ij}\partial_i \lambda_2(0,\vec{x})\partial_j \lambda_1(0,\vec{x}) +\mathcal{O}(\lambda_1^2,\lambda_2^2)~.
\end{split}
\end{align}
The WZ consistency condition is the observation that the l.h.s.~is symmetric under the exchange $\lambda_1\leftrightarrow\lambda_2$, so the r.h.s.~must also be. This requires that the term in the last line vanishes, which in turn gives
\begin{equation}
\partial_g K(g) = 0~.
\end{equation}
This proves the nonrenormalization theorem for $\mathscr{B}_{\rm odd}(0)$.

Note that the anomalous boundary transformation \eqref{eq:anogtfinal} can be shifted by adding a (properly quantized) Chern-Simons counterterm in AdS$_3$. However, at the same time this counterterm affects the parity-breaking contributions to the bulk two-point function at coincident points \cite{Closset:2012vp}
\begin{equation}
\langle J_\mu(x_1)   J_\nu(x_2)\rangle \supset \frac{i \kappa}{2\pi} \varepsilon_{\mu\nu\rho}(x_1)\nabla^\rho_{x_1}\delta^{(3)}(x_1,x_2)~. 
\end{equation}
Namely, adding a Chern-Simons counterterm
\begin{equation}
W[A] \to W[A] + \frac{i k}{4\pi} \int_{\text{AdS}_3} A d A~,
\end{equation}
induces the shift $(\kappa,k_\partial)\to (\kappa + k,k_\partial - k)$ (with an appropriate choice of orientation). This means that the combination
\begin{equation}
\kappa + k_\partial \in \mathbb{R}
\end{equation}
is scheme-independent. A canonical choice \cite{Closset:2012vp} is to fix the scheme ambiguity by taking $\kappa\in [0,1)$.

\begin{figure}[t]
    \centering
    \includegraphics[width=0.4\linewidth]{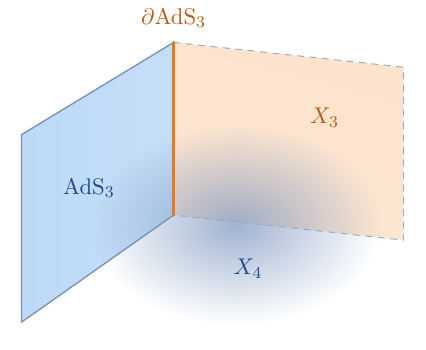}
    \caption{Anomaly inflow setup for the bulk and the boundary anomaly.}
    \label{fig:ano-inflow-setup}
\end{figure}

Note that the coefficient $\kappa$ can be interpreted as an anomaly between the $U(1)$ symmetry and the parity symmetry $R$. One can describe the inflow action, both for this anomaly and for the boundary anomaly, by considering a $4d$ invertible TQFT on a manifold $X_4$ with a corner: the $3d$ boundary $\partial X_4 = \text{AdS}_3 \cup X_3$ has two components, one being the physical space $\text{AdS}_3$ with the dynamical degrees of freedom, and the second being a $3d$ manifold $X_3$ whose boundary coincides with the conformal boundary of AdS$_3$ up to orientation, i.e.~$\partial X_3 = - \partial \text{AdS}_3$, see figure \ref{fig:ano-inflow-setup}. The topological action on $X_3$ can be thought of as the inflow for the boundary anomaly. The total source functional, including the inflow, for which the anomalies of the physical theory can be canceled takes the following form
\begin{equation}
W[A] + i\frac{\theta}{8\pi^2}\int_{X_4} F\wedge F + i\frac{k_1}{4\pi}\int_{X_3} A dA + i\frac{k_2}{4\pi}\int_{\text{AdS}_3} A dA~.
\end{equation}
In order to cancel the boundary anomaly, one then needs to identify its coefficient with the difference of the Chern-Simons level on the two boundary components, i.e.~$k_\partial = k_2 - k_1$. Note that this difference is not affected by the shifts $\theta \to \theta + 2\pi k$, $k\in\mathbb{Z}$, under which both $k_1$ and $k_2$ shift by the same integer amount. This shift represents the freedom to add a Chern-Simons counterterm on the whole boundary $\partial X_4$, and one can use it to take $\theta/2\pi \in [0,1)$. To cancel the $U(1)$-$R$ anomaly one then needs to identify $\kappa=\theta/2\pi$.

The fact that $k_\partial = k_2 - k_1$ seems to prove a stronger version of the nonrenormalization theorem for $\mathscr{B}_{\rm odd}(0)$, namely that this coefficient needs to be an integer. In the examples discussed in the main text, this is manifest for the theory of free Dirac fermions for which $k_\partial = \frac{1}{2}\Tr  B$, simply reflecting the number of chiral fermionic modes at the boundary. (Note that the chiral mode arising from a bulk fermion contributes $1/2$ to the anomaly compared to a local $2d$ chiral fermion \cite{Dimofte:2017tpi}.)
This integrality conclusion however can be modified by the presence of additional $U(1)$ symmetries that act locally on the boundary, with $2d$ $U(1)$ current, because there can also be mixed anomalies involving these symmetries and the bulk $U(1)$ symmetry. In this case, the Chern-Simons inflow action includes also mixed Chern-Simons terms with the sources of these additional symmetries, and this can spoil the integrality condition on $\mathscr{B}_{\rm odd}(0)$. In the examples in the main text, this happens for the magnetic $U(1)_m$ symmetry in QED with $\Tr B\neq 0$ and Chern-Simons boundary condition for the gauge field. In that case, there is an additional boundary $U(1)$ symmetry induced by the boundary mode of the gauge field, which has mixed bulk-boundary anomalies with $U(1)_m$. For the purpose of this paper, it is enough to use the nonrenormalization theorem of $\mathscr{B}_{\rm odd}(0)$. We leave a more complete discussion of the full set of possible boundary anomalies, and of the resulting integrality constraints, for the future.

Note that, even though we discussed the case of a single $U(1)$ bulk symmetry, the generalization to multiple symmetries is straightforward. One can have a mixed anomaly coefficient $k_\partial^{ij}$, fixed by the same argument in terms of $\mathscr{B}_{\rm odd}^{ij}(0)$, which ensures that the latter cannot renormalize.

\subsection{Spectral Representation for Massive Fermions}
\label{appendix:spectral_massive}

In this appendix, we provide more details about the derivation of the results of section \ref{subsec:fermion_bubble_massive_real} on the spectral representation of the two-point function of the $U(N_f)$ current for massive fermions, with mass matrix ${M^I}_J = m_I \,{\delta^I}_J$.
In the basis where each of the adjoint indices $(a,b)$ are replaced by a pair of antifundamental/fundamental indices $(IJ,KL)$, the current two-point function can be decomposed as in \eqref{two-point-fermions-final},
\begin{equation}
    (N_{\mu\nu})_{IK}^{\ JL}(x_1,x_2)=
    - \frac{\partial^2 u}{\partial x_1^\mu \partial x_2^\nu} (N_0)_{IK}^{\ JL}(u) +
    \frac{\partial u}{\partial x_1^\mu}
    \frac{\partial u}{\partial x_2^\nu} (N_1)_{IK}^{\ JL}(u) 
    +\varepsilon_\mu^{\ \sigma\rho}(x_1) \frac{\partial^2 u}{\partial x_1^\sigma \partial x_2^\nu} \frac{\partial u}{\partial x_1^\rho} (N_2)_{IK}^{\ JL}(u)
    \,,
\end{equation}
with $m_I=m_J$ and $m_K=m_L$ in order for the corresponding currents to be preserved by the mass term, and
\begin{equation}
\begin{split}
    (N_0)_{IK}^{\ JL}(u) &= 4 \,\delta^L_{I} \delta^J_{K} \Big( 
    u A_1^I(u) A_1^J(u) 
    + (u+2) b_I b_J A_2^I(u) A_2^J(u) 
    \Big) \,, \\
    (N_1)_{IK}^{\ JL}(u) &= 4 \,\delta^L_{I} \delta^J_{K} \Big( 
    A_1^I(u) A_1^J(u) 
    + b_I b_J A_2^I(u) A_2^J(u) \Big) \,, \\
    (N_2)_{IK}^{\ JL}(u) &= -4i \,\delta^L_{I} \delta^J_{K} 
    \Big(
    b_I A_2^I(u) A_1^J(u) + b_J A_1^I(u) A_2^J(u)
    \Big)\,,
\end{split}
\end{equation}
where $A_{1,2}^I(u)$ are given in \eqref{A1A2massivedef}, and the index structure sets all masses to be equal to the same value $m$. Following the procedure described in the appendix \ref{appendix:spectral_spin1} and using \eqref{sol-even-sigma} and \eqref{diff-eq-odd-sigma}, we compute
\begin{equation}
\begin{split}
    \left(n_{IK}^{\ JL}(\sigma)\right)' = \frac{\delta^L_{I} \delta^J_{K}}{64\pi^2}   \bigg(
    &(1-b_Ib_J)
    \left(
    1-4m_I^2+2\csch^2{\sigma}
    \right) \csch{\sigma}
    \\
    +&(1+b_Ib_J)
    \left(2\coth\sigma-4b_Im_I\right)\csch^2{\sigma} \, e^{2 b_I m_I \, \sigma}
    \bigg) \,,
\end{split}
\end{equation}
and
\begin{equation}
\begin{split}
    \left((n_{\rm odd})_{IK}^{\ JL}(\sigma)\right)' = \frac{i\delta^L_{I} \delta^J_{K}}{32\pi^2}   \bigg(
    &(1-b_Ib_J)
    4m_I \csch^3{\sigma}
    \\
    +&(1+b_Ib_J)
    \left(-b_I(1+4m_I^2)+4m_I \coth\sigma \right)\csch^2{\sigma} \, e^{2 b_I m_I \, \sigma}
    \bigg) \,.
\end{split}
\end{equation}
Imposing that both functions vanish when $\sigma \to +\infty$, we can integrate the previous equations to get
\begin{equation}
\begin{split}
    n_{IK}^{\ JL}(\sigma) &= \frac{\delta^L_{I} \delta^J_{K}}{64\pi^2}   \bigg(
    (b_Ib_J-1)
    \left(
    \coth{\sigma} \csch{\sigma}  + 4m_I^2 \log\tanh\left(\tfrac{\sigma}{2}\right)
    \right)
    \\
    &+(b_Ib_J+1)
    \left(
    -e^{2 b_I m_I \, \sigma } \csch^2{\sigma} + 4 b_I m_I \, \mathbf{B}\left( e^{-2\sigma};1-b_I m_I,-1\right)
    \right)\bigg) \,,
\end{split}
\end{equation}
and
\begin{equation}
\begin{split}
    (n_{\rm odd})_{IK}^{\ JL}(\sigma) &= \frac{i\delta^L_{I} \delta^J_{K}}{16\pi^2}   \bigg(
    (b_Ib_J-1)m_I
    \left(
    \coth{\sigma} \csch{\sigma}  + \log\tanh\left(\tfrac{\sigma}{2}\right)
    \right)
    \\
    &+(b_Ib_J+1)
    \left(
    -m_I\,e^{2 b_I m_I \, \sigma } \csch^2{\sigma} + b_I \, \mathbf{B}\left( e^{-2\sigma};1-b_I m_I,-1\right)
    \right)\bigg) \,,
\end{split}
\end{equation}
where we used the (analytic continuation of the) incomplete Euler beta function,
\begin{equation}
\mathbf{B}\left( x;a,b\right) = \int_0^x dt \, t^{a-1}(1-t)^{b-1} \,.
\end{equation}

We can finally derive the parity-even and the parity-odd part of the spectral representation as in \eqref{two-point-spectral-conservedcurrent} using \eqref{even-spectral-finalformula} and \eqref{odd-spectral-finalformula} (together with the fact that $1-b_I m_I \geq 1/2$ for unitarity),
\begin{equation}
\begin{split}
    \mathscr{B}_{IK}^{\ JL}(\nu) &=
    \frac{\delta^L_{I} \delta^J_{K}}{32\pi(1+\nu^2)} 
    \bigg(
    (b_Ib_J-1)(1+\nu^2-4m_I^2) \pi \nu \coth\left(\frac{\pi \nu}{2}\right) \\
    &+(b_Ib_J+1)\left( 4b_I m_I \nu^2+ (1+\nu^2-4m_I^2)i\nu
    \left(
    \psi\left(\tfrac{1-2b_Im_I+i\nu}{2}\right)
    -
    \psi\left(\tfrac{1-2b_Im_I-i\nu}{2}\right)
    \right)
    \right)
    \bigg) \,,
\end{split}
\end{equation}
and
\begin{equation}
\begin{split}
    (\mathscr{B}_{\rm odd})_{IK}^{\ JL}(\nu) &=
    \frac{i \,\delta^L_{I} \delta^J_{K}}{8\pi(1+\nu^2)} 
    \bigg(
    (b_Ib_J-1) m_I \pi \nu \coth\left(\frac{\pi \nu}{2}\right)\\
    &+(b_Ib_J+1)\left(
    b_I + im_I\nu
    \left(
    \psi\left(\tfrac{1-2b_Im_I+i\nu}{2}\right)
    -
    \psi\left(\tfrac{1-2b_Im_I-i\nu}{2}\right)
    \right)
    \right)
    \bigg) \, ,
\end{split}
\end{equation}
where $\psi(w)=\Gamma'(w)/\Gamma(w)$ is the digamma function. These give \eqref{spectral-even-massive} and \eqref{spectral-odd-massive}, as sought.

\section{Normalization of Abelian Currents}
\label{appendix:current_normalization}
Let us discuss the charges of gauge invariant operators in QED$_3$. Recall that the global structure of the internal symmetry in massless QED$_3$ with an even number $N_f$ of Dirac fermions is \cite{Benini:2017dus}
\begin{equation}\label{globalgroup}
\frac{SU(N_f) \times U(1)_m}{\mathbb{Z}_{N_f}} \rtimes \mathbb{Z}_2^{\mathcal{C}} \,,    
\end{equation}
where $\mathbb{Z}_2^{\mathcal{C}}$ is the charge conjugation symmetry defined in \eqref{charge-conj}, $U(1)_m$ is the magnetic symmetry with current and charge
\begin{equation}
J_\mu^m = \frac{i}{4\pi} \varepsilon_{\mu\nu\rho} F^{\nu\rho} \,, \qquad q_m = \oint_{\Sigma_2} \frac{dA}{2\pi} \in \mathbb{Z} \,,
\end{equation}
$SU(N_f)$ is the flavor symmetry, and the $\mathbb{Z}_{N_f}$ quotient enforces the identification between the center of $SU(N_f)$ and the $-1$ element of $U(1)_m$. (Notice that this quotient does not define the group $U(N_f)$, but rather $U(N_f)/\mathbb{Z}_{N_f/2}$.) It follows that gauge invariant operators with $U(1)_m$ charge $q_m \in \mathbb{Z}$ must transform in a representation $\mathcal{R}$ of $SU(N_f)$ whose $N$-ality $N_\mathcal{R}$ (which is defined modulo $N_f$) satisfies
\begin{equation}\label{Nality}
N_\mathcal{R} = \begin{cases}
    0 \qquad &\text{if } q_m \text{ is even}  \\
    N_f/2 \qquad &\text{if } q_m \text{ is odd}  \\
\end{cases} \,.
\end{equation}
The mixing between magnetic and flavor currents happens only when $\Tr B=0$, and it involves the flavor charge $q_f$ with respect to the $U(1)_f$ symmetry with generator $\widehat{T}_f$ as in \eqref{basis_B}, namely with current (in our basis where $B$ is diagonal)
\begin{equation}
J_\mu^f = i \, \overline{\Psi}_I \Gamma_\mu {B^I}_J \Psi^J =  i \, \overline{\Psi}_I \Gamma_\mu b_I \Psi^I \,,  
\end{equation}
where $\Tr B=0$. Fundamental fermions (which carry gauge charge $q^I_g=-1$) carry $q_m^I=0$ and $q_f^I=-b_I$. It follows from \eqref{Nality} that the flavor charge of gauge invariant operators satisfies the constraint
\begin{equation}\label{mod2constraint}
q_f \equiv \frac{N_f}{2}q_m \quad \text{mod }2 \,.    
\end{equation}
In section \ref{subsection:brokenunbrokencurrents} we established that the charge of the unbroken $U(1)$ symmetry must be proportional to $\frac{N_f}{2} q_m - q_f$, which is always an even integer for gauge invariant operators. In order for the unbroken charge $q_u$ to be normalized such that gauge invariant operators can carry any integer value, we must fix its normalization as
\begin{equation}\label{unbrokenabeliancharge}
q_u = \frac{1}{2} \left( \frac{N_f}{2} q_m - q_f \right) \,,  
\end{equation}
where we fixed the overall sign using charge conjugation, which acts as $q_{m,f} \to -q_{m,f}$. Instead, the family of spontaneously broken $U(1)$ currents -- having the same tilt two-point function as the $U(1)_m$ magnetic symmetry -- gives rise to the broken charge
\begin{equation}
q_b = q_m-rq_u = \frac{1}{2} \left( \left( 2- \frac{N_f}{2} r\right) q_m + r q_f \right) \,,  
\end{equation}
for arbitrary real parameter $r$. (Again, we fixed the free overall sign.) In order for this to represent a $U(1)$ charge such that gauge invariant operators can carry any integer value, we must have that $r\in\mathbb{Z}$. Then, $q_u$ and $q_b$ are independent integers, spanning the $\mathbb{Z}\times \mathbb{Z}$ charge lattice of
\begin{equation}
 \frac{U(1)_m \times U(1)_f}{ \mathbb{Z}_{2}} = U(1)_{u} \times U(1)_{b} \,,   
\end{equation}
where the embedding of the $\mathbb{Z}_2$ quotient on the left-hand side depends on $N_f/2$ mod $2$ as this is generated by $((-1)^{N_f/2},-1) \in U(1)_m \times U(1)_f$, giving rise to the charge constraint \eqref{mod2constraint}. By contrast, there are no identifications on the right-hand side.

Let us now discuss the broken and unbroken charges of monopole operators with $q_m=1$. This is a Lorentz scalar that sits in the rank-$N_f/2$ antisymmetric representation of $SU(N_f)$ \cite{Borokhov:2002ib}. It is built by dressing the bare monopole operators with $N_f/2$ zero modes coming from distinct fundamental fermions. Selecting $\ell$ fermions among the ones with $q_f=+1$ and $\frac{N_f}{2}-\ell$ fermions among the ones with charge $q_f=-1$, it follows that the monopole with charge $q_m=1$ has $q_f= 2\ell - \frac{N_f}{2}$ (consistently with \eqref{mod2constraint}) and
\begin{equation}
q_u = \frac{N_f}{2} - \ell \,, \qquad q_b = 1 - r\left( \frac{N_f}{2}-\ell\right) \,.    
\end{equation}
If we require the primitive directions in the $(q_u,q_b)$ charge lattice to be spanned by monopole operators with $q_m=1$, we must find $\ell \in [0,\frac{N_f}{2}]$ such that both $(q_u,q_b)=(0,1)$ and $(q_u,q_b)=(1,0)$ are possible. The first possibility is achieved by the choice $\ell = \frac{N_f}{2}$ for any $r$, whereas the second choice requires $r=1$ and $\ell = \frac{N_f}{2}-1$.

All in all, these requirements completely fix
\begin{equation}
q_u = \frac{1}{2} \left( \frac{N_f}{2} q_m - q_f \right) \,, \qquad
q_b = q_m-q_u= \frac{1}{2} \left( \left( 2- \frac{N_f}{2} \right) q_m + q_f \right) \,,
\end{equation}
which give \eqref{Abelianunbroken} and \eqref{Abelianbroken} of the main text.

A complementary point of view is obtained by discussing the quantization conditions for the fluxes of the background gauge fields for the magnetic and flavor symmetries, and their unbroken and broken combinations. The discrete quotient in \eqref{globalgroup} implies that one can couple the theory to background gauge fields of $U(1)_m/\mathbb{Z}_2$ and of $PSU(N_f)$, provided that they are related by
\begin{equation}\label{bundle}
\oint \frac{dA_m}{2\pi} = \frac{1}{2} \oint w_2(PSU(N_f)) \quad \text{mod } \mathbb{Z} \,.
\end{equation}
Here $A_m$ is the background gauge field for the $U(1)_m$ magnetic symmetry, which is allowed to have half-integer fluxes, and $w_2(PSU(N_f))$ is the $\mathbb{Z}_{N_f}$-valued second Stiefel-Whitney class of the $PSU(N_f)$ bundle (which signals the obstruction to lifting to an $SU(N_f)$ bundle).\footnote{Notice the fluxes of $A_m$ are integers or half-integers only depending on the parity of $w_2$ as a $\mathbb{Z}_{N_f}$ class. This is in contrast to the case of a $U(N_f)$ global symmetry where the $1/2$ factor on the right-hand side of \eqref{bundle} would instead be $1/N_f$, and the $A_m$ fluxes would be in $\mathbb{Z}/N_f$.}

This constraint can be reduced to the $U(1)_f$ subgroup of $SU(N_f)$ that has generator $\widehat{T}_f=B$ and background gauge field $A_f$, leading to
\begin{equation}\label{bundlesimple}
\oint \frac{dA_m}{2\pi} = \frac{N_f}{2} \oint \frac{dA_f}{2\pi} \quad \text{mod } \mathbb{Z} \,.
\end{equation}
Notice that the fluxes of $A_f$ are generically half-integers, so that the constraint above implies that the fluxes of $A_m$ are half-integers (correlated with the ones of $A_f$) when $N_f/2$ is odd, while they are always integers when $N_f/2$ is even.

Let us now switch to the basis of the broken and unbroken currents. Their associated background gauge fields $A_u$ and $A_b$, respectively, can be determined by imposing that
\begin{equation}
q_m A_m + q_fA_f = q_uA_u+q_bA_b \,,    
\end{equation}
which leads to (for generic $r\in\mathbb{Z}$)
\begin{equation}\label{brokunbrokU(1)fields}
\begin{split}
    A_b = A_m + \frac{N_f}{2} A_f \,, \qquad
    A_u= rA_b-2A_f =rA_m + \left( \frac{N_f}{2}r-2\right)A_f \,.
\end{split}    
\end{equation}
It follows from \eqref{bundlesimple} that the fluxes of $A_b$ and $A_u$ are uncorrelated integers, confirming that they correspond to the direct product structure $U(1)_{u} \times U(1)_{b}$.

Finally, let us check the consistency of these relations in the limit where the fermion mass is very large. In this case, $b_I=-\text{sign}(m_I)$ which implies that the $U(1)_f$ charge of each fundamental fermion is $q_f^I=\text{sign}(m_I)$, whereas the gauge charge is $q_g^I=-1$. Integrating out fermions at large mass does not generate a Chern-Simons term for the dynamical gauge field (because $\Tr B=0$), but instead it generates a mixed Chern-Simons term between the dynamical gauge field $A$ and the $U(1)_f$ background gauge field $A_f$, with level
\begin{equation}
\frac{1}{2} \sum_{I=1}^{N_f} q_g^I q_f^I \text{ sign}(m_I) = -\frac{N_f}{2} \,.    
\end{equation}
The theory also has a coupling to the $U(1)_m$ background gauge field $A_m$, which in our conventions is $-\frac{i}{2\pi}dA \wedge A_m$. At low energies, it is thus described by Maxwell theory, supplemented with the Chern-Simons terms
\begin{equation}
-\frac{i}{2\pi} dA \wedge A_m - \frac{ik_f}{2\pi} dA \wedge A_f \,, \qquad k_f=\frac{N_f}{2} \,.    
\end{equation}
These low-energy terms establish that the effective magnetic symmetry in Maxwell theory, which is spontaneously broken, is a $U(1)$ symmetry with background gauge field
\begin{equation}
A_m + k_f A_f = A_m + \frac{N_f}{2} A_f \,,    
\end{equation}
with conventionally normalized fluxes, thus matching $A_b$ in \eqref{brokunbrokU(1)fields}. Moreover, they imply that the effective $U(1)_f$ current at low energies is
\begin{equation}
j_f = \frac{k_f}{2\pi} dA = k_f j_m \,,
\end{equation}
so that the long-distance correlator of a generic linear combination $\alpha \, j_m + \beta \, j_f$ vanishes when
\begin{equation}
\alpha + \beta k_f = 0 \,,    
\end{equation}
leading to
\begin{equation}
j_{\rm unbroken} \propto  k_f j_m - j_f = \frac{N_f}{2} j_m - j_f\,,
\end{equation}
thus matching the unbroken charge $q_u$ in \eqref{unbrokenabeliancharge}.

\bibliography{refs}

@article{Giombi:2014xxa,
    author = "Giombi, Simone and Klebanov, Igor R.",
    title = "{Interpolating between $a$ and $F$}",
    eprint = "1409.1937",
    archivePrefix = "arXiv",
    primaryClass = "hep-th",
    reportNumber = "PUPT-2472",
    doi = "10.1007/JHEP03(2015)117",
    journal = "JHEP",
    volume = "03",
    pages = "117",
    year = "2015"
}

@article{Gubser:2002vv,
    author = "Gubser, Steven S. and Klebanov, Igor R.",
    title = "{A Universal result on central charges in the presence of double trace deformations}",
    eprint = "hep-th/0212138",
    archivePrefix = "arXiv",
    reportNumber = "PUPT-2069",
    doi = "10.1016/S0550-3213(03)00056-7",
    journal = "Nucl. Phys. B",
    volume = "656",
    pages = "23--36",
    year = "2003"
}

@article{Starinets:1998dt,
    author = "Starinets, Andrei",
    title = "{Singleton field theory and Flato-Fronsdal dipole equation}",
    eprint = "math-ph/9809014",
    archivePrefix = "arXiv",
    reportNumber = "NYU-TH-98-09-01",
    doi = "10.1023/A:1007644223085",
    journal = "Lett. Math. Phys.",
    volume = "50",
    pages = "283--300",
    year = "1999"
}

@article{Ohl:2012bk,
    author = "Ohl, Thorsten and Uhlemann, Christoph F.",
    title = "{Saturating the unitarity bound in AdS/CFT$_{(AdS)}$}",
    eprint = "1204.2054",
    archivePrefix = "arXiv",
    primaryClass = "hep-th",
    doi = "10.1007/JHEP05(2012)161",
    journal = "JHEP",
    volume = "05",
    pages = "161",
    year = "2012"
}

@article{Bashmakov:2016pcg,
    author = "Bashmakov, Vladimir and Bertolini, Matteo and Di Pietro, Lorenzo and Raj, Himanshu",
    title = "{Scalar Multiplet Recombination at Large N and Holography}",
    eprint = "1603.00387",
    archivePrefix = "arXiv",
    primaryClass = "hep-th",
    doi = "10.1007/JHEP05(2016)183",
    journal = "JHEP",
    volume = "05",
    pages = "183",
    year = "2016"
}

@article{Ponomarev:2019ofr,
    author = "Ponomarev, Dmitry",
    title = "{From bulk loops to boundary large-N expansion}",
    eprint = "1908.03974",
    archivePrefix = "arXiv",
    primaryClass = "hep-th",
    doi = "10.1007/JHEP01(2020)154",
    journal = "JHEP",
    volume = "01",
    pages = "154",
    year = "2020"
}

@article{Meltzer:2019nbs,
    author = "Meltzer, David and Perlmutter, Eric and Sivaramakrishnan, Allic",
    title = "{Unitarity Methods in AdS/CFT}",
    eprint = "1912.09521",
    archivePrefix = "arXiv",
    primaryClass = "hep-th",
    reportNumber = "CALT-TH-2019-052",
    doi = "10.1007/JHEP03(2020)061",
    journal = "JHEP",
    volume = "03",
    pages = "061",
    year = "2020"
}

@article{Andrade:2011sx,
    author = "Andrade, Tomas and Jottar, Juan I. and Leigh, Robert G.",
    title = "{Boundary Conditions and Unitarity: the Maxwell-Chern-Simons System in $AdS_3/CFT_2$}",
    eprint = "1111.5054",
    archivePrefix = "arXiv",
    primaryClass = "hep-th",
    doi = "10.1007/JHEP05(2012)071",
    journal = "JHEP",
    volume = "05",
    pages = "071",
    year = "2012"
}

@article{Closset:2012vp,
    author = "Closset, Cyril and Dumitrescu, Thomas T. and Festuccia, Guido and Komargodski, Zohar and Seiberg, Nathan",
    title = "{Comments on Chern-Simons Contact Terms in Three Dimensions}",
    eprint = "1206.5218",
    archivePrefix = "arXiv",
    primaryClass = "hep-th",
    reportNumber = "PUTP-2417, WIS-10-12-JUNE-DPPA",
    doi = "10.1007/JHEP09(2012)091",
    journal = "JHEP",
    volume = "09",
    pages = "091",
    year = "2012"
}

@article{Vafa:1984xh,
    author = "Vafa, Cumrun and Witten, Edward",
    title = "{Eigenvalue Inequalities for Fermions in Gauge Theories}",
    reportNumber = "Print-84-0411 (PRINCETON)",
    doi = "10.1007/BF01212397",
    journal = "Commun. Math. Phys.",
    volume = "95",
    pages = "257",
    year = "1984"
}

@article{Vafa:1983tf,
    author = "Vafa, C. and Witten, Edward",
    title = "{Restrictions on Symmetry Breaking in Vector-Like Gauge Theories}",
    reportNumber = "PRINT-83-0910 (PRINCETON)",
    doi = "10.1016/0550-3213(84)90230-X",
    journal = "Nucl. Phys. B",
    volume = "234",
    pages = "173--188",
    year = "1984"
}

@article{Carmi:2026pqm,
    author = "Carmi, Dean and Ciccone, Riccardo",
    title = "{Maxwell-Chern-Simons-Matter in AdS$_3$}",
    eprint = "2610.30260",
    archivePrefix = "arXiv",
    primaryClass = "hep-th",
    reportNumber = "CERN-TH-2026-247",
    month = "10",
    year = "2026"
}

@article{Chester:2024waw,
    author = "Chester, Shai M. and Komargodski, Zohar",
    title = "{Symmetry enhancement, symmetry-protected topological absorption, and duality in QED3}",
    eprint = "2409.17913",
    archivePrefix = "arXiv",
    primaryClass = "hep-th",
    doi = "10.1103/pgm4-dtlp",
    journal = "Phys. Rev. B",
    volume = "112",
    number = "4",
    pages = "L041113",
    year = "2025"
}

@article{Dumitrescu:2024jko,
    author = "Dumitrescu, Thomas T. and Niro, Pierluigi and Thorngren, Ryan",
    title = "{Symmetry Breaking from Monopole Condensation in QED$_3$}",
    eprint = "2410.05366",
    archivePrefix = "arXiv",
    primaryClass = "hep-th",
    month = "10",
    year = "2024"
}

@article{Grover:2012sp,
    author = "Grover, Tarun",
    title = "{Entanglement Monotonicity and the Stability of Gauge Theories in Three Spacetime Dimensions}",
    eprint = "1211.1392",
    archivePrefix = "arXiv",
    primaryClass = "hep-th",
    doi = "10.1103/PhysRevLett.112.151601",
    journal = "Phys. Rev. Lett.",
    volume = "112",
    number = "15",
    pages = "151601",
    year = "2014"
}

@article{Chester:2016ref,
    author = "Chester, Shai M. and Pufu, Silviu S.",
    title = "{Anomalous dimensions of scalar operators in QED$_{3}$}",
    eprint = "1603.05582",
    archivePrefix = "arXiv",
    primaryClass = "hep-th",
    reportNumber = "PUPT-2501",
    doi = "10.1007/JHEP08(2016)069",
    journal = "JHEP",
    volume = "08",
    pages = "069",
    year = "2016"
}

@article{DiPietro:2017kcd,
    author = "Di Pietro, Lorenzo and Stamou, Emmanuel",
    title = "{Scaling dimensions in QED$_3$ from the $\epsilon$-expansion}",
    eprint = "1708.03740",
    archivePrefix = "arXiv",
    primaryClass = "hep-th",
    doi = "10.1007/JHEP12(2017)054",
    journal = "JHEP",
    volume = "12",
    pages = "054",
    year = "2017"
}

@article{Benvenuti:2018cwd,
    author = "Benvenuti, Sergio and Khachatryan, Hrachya",
    title = "{QED's in $2{+}1$ dimensions: complex fixed points and dualities}",
    eprint = "1812.01544",
    archivePrefix = "arXiv",
    primaryClass = "hep-th",
    month = "12",
    year = "2018"
}

@article{Li:2021emd,
    author = "Li, Zhijin",
    title = "{Conformality and self-duality of Nf = 2 QED3}",
    eprint = "2107.09020",
    archivePrefix = "arXiv",
    primaryClass = "hep-th",
    doi = "10.1016/j.physletb.2022.137192",
    journal = "Phys. Lett. B",
    volume = "831",
    pages = "137192",
    year = "2022"
}

@article{Albayrak:2021xtd,
    author = "Albayrak, Soner and Erramilli, Rajeev S. and Li, Zhijin and Poland, David and Xin, Yuan",
    title = "{Bootstrapping $N_f$=4 conformal QED$_3$}",
    eprint = "2112.02106",
    archivePrefix = "arXiv",
    primaryClass = "hep-th",
    doi = "10.1103/PhysRevD.105.085008",
    journal = "Phys. Rev. D",
    volume = "105",
    number = "8",
    pages = "085008",
    year = "2022"
}

@article{Metayer:2023lay,
    author = "Metayer, Simon and Teber, Sofian",
    title = "{Critical Properties of Three-Dimensional Many-Flavor QEDs}",
    eprint = "2310.07385",
    archivePrefix = "arXiv",
    primaryClass = "hep-th",
    doi = "10.3390/sym15091806",
    journal = "Symmetry",
    volume = "15",
    number = "9",
    pages = "1806",
    year = "2023"
}

@article{Gukov:2016tnp,
    author = "Gukov, Sergei",
    title = "{RG Flows and Bifurcations}",
    eprint = "1608.06638",
    archivePrefix = "arXiv",
    primaryClass = "hep-th",
    doi = "10.1016/j.nuclphysb.2017.03.025",
    journal = "Nucl. Phys. B",
    volume = "919",
    pages = "583--638",
    year = "2017"
}

@article{Pisarski:1984dj,
    author = "Pisarski, Robert D.",
    title = "{Chiral Symmetry Breaking in Three-Dimensional Electrodynamics}",
    reportNumber = "NSF-ITP-84-19",
    doi = "10.1103/PhysRevD.29.2423",
    journal = "Phys. Rev. D",
    volume = "29",
    pages = "2423",
    year = "1984"
}

@article{Rattazzi:2009ux,
    author = "Rattazzi, Riccardo and Redi, Michele",
    title = "{Gauge Boson Mass Generation in AdS4}",
    eprint = "0908.4150",
    archivePrefix = "arXiv",
    primaryClass = "hep-th",
    doi = "10.1088/1126-6708/2009/12/025",
    journal = "JHEP",
    volume = "12",
    pages = "025",
    year = "2009"
}

@article{Allen:1986qj,
    author = "Allen, Bruce and Lutken, C. A.",
    title = "{Spinor Two Point Functions in Maximally Symmetric Spaces}",
    reportNumber = "TUTP 86-2",
    doi = "10.1007/BF01454972",
    journal = "Commun. Math. Phys.",
    volume = "106",
    pages = "201",
    year = "1986"
}

@article{Gabai:2025hwf,
    author = "Gabai, Barak and Gorbenko, Victor and Qiao, Jiaxin",
    title = "{Yang-Mills flux tube in AdS}",
    eprint = "2508.08250",
    archivePrefix = "arXiv",
    primaryClass = "hep-th",
    doi = "10.1007/JHEP06(2026)029",
    journal = "JHEP",
    volume = "06",
    pages = "029",
    year = "2026"
}

@article{Gabai:2026myo,
    author = "Gabai, Barak and Gorbenko, Victor and Offertaler, Bendeguz",
    title = "{Yang-Mills Flux Tube in AdS II: Effective String Theory}",
    eprint = "2602.16694",
    archivePrefix = "arXiv",
    primaryClass = "hep-th",
    month = "2",
    year = "2026"
}

@article{Rychkov:2023wsd,
    author = "Rychkov, Slava and Su, Ning",
    title = "{New developments in the numerical conformal bootstrap}",
    eprint = "2311.15844",
    archivePrefix = "arXiv",
    primaryClass = "hep-th",
    doi = "10.1103/RevModPhys.96.045004",
    journal = "Rev. Mod. Phys.",
    volume = "96",
    number = "4",
    pages = "045004",
    year = "2024"
}

@article{Poland:2018epd,
    author = "Poland, David and Rychkov, Slava and Vichi, Alessandro",
    title = "{The Conformal Bootstrap: Theory, Numerical Techniques, and Applications}",
    eprint = "1805.04405",
    archivePrefix = "arXiv",
    primaryClass = "hep-th",
    doi = "10.1103/RevModPhys.91.015002",
    journal = "Rev. Mod. Phys.",
    volume = "91",
    pages = "015002",
    year = "2019"
}

@article{Callan:1989em,
    author = "Callan, Jr., Curtis G. and Wilczek, Frank",
    title = "{Infrared Behavior at Negative Curvature}",
    reportNumber = "IASSNS-HEP-90-4, PUPT-1168",
    doi = "10.1016/0550-3213(90)90451-I",
    journal = "Nucl. Phys. B",
    volume = "340",
    pages = "366--386",
    year = "1990"
}

@manual{DiPietroLanzaNiro:upcoming,
  author = {Di Pietro, Lorenzo and Lanza, Stefano C. and Niro, Pierluigi},
  title = {work in progress}
}

@article{Lake:2018dqm,
    author = "Lake, Ethan",
    title = "{Higher-form symmetries and spontaneous symmetry breaking}",
    eprint = "1802.07747",
    archivePrefix = "arXiv",
    primaryClass = "hep-th",
    month = "2",
    year = "2018"
}

@article{Witten:2001ua,
    author = "Witten, Edward",
    title = "{Multitrace operators, boundary conditions, and AdS / CFT correspondence}",
    eprint = "hep-th/0112258",
    archivePrefix = "arXiv",
    month = "12",
    year = "2001"
}

@article{Vecchi:2010dd,
    author = "Vecchi, Luca",
    title = "{Multitrace deformations, Gamow states, and Stability of AdS/CFT}",
    eprint = "1005.4921",
    archivePrefix = "arXiv",
    primaryClass = "hep-th",
    reportNumber = "LA-UR-10-02182",
    doi = "10.1007/JHEP04(2011)056",
    journal = "JHEP",
    volume = "04",
    pages = "056",
    year = "2011"
}

@article{Heemskerk:2010hk,
    author = "Heemskerk, Idse and Polchinski, Joseph",
    title = "{Holographic and Wilsonian Renormalization Groups}",
    eprint = "1010.1264",
    archivePrefix = "arXiv",
    primaryClass = "hep-th",
    doi = "10.1007/JHEP06(2011)031",
    journal = "JHEP",
    volume = "06",
    pages = "031",
    year = "2011"
}

@article{Aharony:2015afa,
    author = "Aharony, Ofer and Gur-Ari, Guy and Klinghoffer, Nizan",
    title = "{The Holographic Dictionary for Beta Functions of Multi-trace Coupling Constants}",
    eprint = "1501.06664",
    archivePrefix = "arXiv",
    primaryClass = "hep-th",
    reportNumber = "WIS-11-14-DEC-DPPA",
    doi = "10.1007/JHEP05(2015)031",
    journal = "JHEP",
    volume = "05",
    pages = "031",
    year = "2015"
}

@article{Dumitrescu:2025vfp,
    author = "Dumitrescu, Thomas T. and Maldacena, Juan",
    title = "{Comments on QED$_3$ in a Magnetic Field}",
    eprint = "2508.03532",
    archivePrefix = "arXiv",
    primaryClass = "hep-th",
    month = "8",
    year = "2025"
}

@article{DeCesare:2026rup,
    author = "De Cesare, Fabiana and Giombi, Simone",
    title = "{Conformal QED in AdS as a BCFT}",
    eprint = "2607.19464",
    archivePrefix = "arXiv",
    primaryClass = "hep-th",
    month = "7",
    year = "2026"
}

@article{Bason:2025zpy,
    author = "Bason, Davide and Copetti, Christian and Di Pietro, Lorenzo and Ji, Ziming",
    title = "{$ \mathcal{N}=2 $ super Yang-Mills in AdS$_{4}$ and F$_{AdS}$-maximization}",
    eprint = "2506.05162",
    archivePrefix = "arXiv",
    primaryClass = "hep-th",
    doi = "10.1007/JHEP03(2026)254",
    journal = "JHEP",
    volume = "03",
    pages = "254",
    year = "2026"
}

@article{Gaiotto:2014gha,
    author = "Gaiotto, Davide",
    title = "{Boundary F-maximization}",
    eprint = "1403.8052",
    archivePrefix = "arXiv",
    primaryClass = "hep-th",
    month = "3",
    year = "2014"
}

@article{Giombi:2025pxx,
    author = "Giombi, Simone and Sun, Zimo",
    title = "{Higher loops in AdS: applications to boundary CFT}",
    eprint = "2506.14699",
    archivePrefix = "arXiv",
    primaryClass = "hep-th",
    doi = "10.1007/JHEP12(2025)011",
    journal = "JHEP",
    volume = "12",
    pages = "011",
    year = "2025"
}

@article{Diaz:2007an,
    author = "Diaz, Danilo E. and Dorn, Harald",
    title = "{Partition functions and double-trace deformations in AdS/CFT}",
    eprint = "hep-th/0702163",
    archivePrefix = "arXiv",
    reportNumber = "HU-EP-07-04",
    doi = "10.1088/1126-6708/2007/05/046",
    journal = "JHEP",
    volume = "05",
    pages = "046",
    year = "2007"
}

@article{Graham:1999jg,
    author = "Graham, C. Robin",
    editor = "Slov{\'a}k, Jan and Cadek, Martin",
    title = "{Volume and area renormalizations for conformally compact Einstein metrics}",
    eprint = "math/9909042",
    archivePrefix = "arXiv",
    journal = "Rend. Circ. Mat. Palermo S",
    volume = "63",
    pages = "31--42",
    year = "2000"
}

@article{Giombi:2020rmc,
    author = "Giombi, Simone and Khanchandani, Himanshu",
    title = "{CFT in AdS and boundary RG flows}",
    eprint = "2007.04955",
    archivePrefix = "arXiv",
    primaryClass = "hep-th",
    doi = "10.1007/JHEP11(2020)118",
    journal = "JHEP",
    volume = "11",
    pages = "118",
    year = "2020"
}

@article{Herzog:2023dop,
    author = "Herzog, Christopher P. and Schaub, Vladimir",
    title = "{Tilting space of boundary conformal field theories}",
    eprint = "2301.10789",
    archivePrefix = "arXiv",
    primaryClass = "hep-th",
    doi = "10.1103/PhysRevD.109.L061701",
    journal = "Phys. Rev. D",
    volume = "109",
    number = "6",
    pages = "L061701",
    year = "2024"
}

@phdthesis{Kong:2024Thesis,
  author = {Kong, Ziwen},
  title  = {{\href{https://kclpure.kcl.ac.uk/portal/en/studentTheses/trivial-and-non-trivial-defect-conformal-manifolds/}{Trivial and Non-trivial Defect Conformal Manifolds}}},
  school = {King's College London},
  year   = {2024},
  month  = feb
}

@article{Kawano:1999au,
    author = "Kawano, Teruhiko and Okuyama, Kazumi",
    title = "{Spinor exchange in AdS(d+1)}",
    eprint = "hep-th/9905130",
    archivePrefix = "arXiv",
    reportNumber = "UT-848, KEK-TH-624",
    doi = "10.1016/S0550-3213(99)00639-2",
    journal = "Nucl. Phys. B",
    volume = "565",
    pages = "427--444",
    year = "2000"
}

@article{Mueck:1998iz,
    author = "Mueck, Wolfgang and Viswanathan, K. S.",
    title = "{Conformal field theory correlators from classical field theory on anti-de Sitter space. 2. Vector and spinor fields}",
    eprint = "hep-th/9805145",
    archivePrefix = "arXiv",
    doi = "10.1103/PhysRevD.58.106006",
    journal = "Phys. Rev. D",
    volume = "58",
    pages = "106006",
    year = "1998"
}

@article{Bason:2025sxb,
    author = "Bason, Davide and Copetti, Christian and Di Pietro, Lorenzo and Ji, Ziming and Komatsu, Shota",
    title = "{F-theorem for Quantum Field Theories in Anti-de Sitter Space}",
    eprint = "2512.18392",
    archivePrefix = "arXiv",
    primaryClass = "hep-th",
    month = "12",
    year = "2025"
}

@article{Behan:2017mwi,
    author = "Behan, Connor",
    title = "{Conformal manifolds: ODEs from OPEs}",
    eprint = "1709.03967",
    archivePrefix = "arXiv",
    primaryClass = "hep-th",
    reportNumber = "YITP-SB-17-34",
    doi = "10.1007/JHEP03(2018)127",
    journal = "JHEP",
    volume = "03",
    pages = "127",
    year = "2018"
}

@article{Ranganathan:1993aj,
  author        = {Ranganathan, K. and Sonoda, H. and Zwiebach, B.},
  title         = {{Connections on the State-Space over Conformal Field Theories}},
  journal       = {Nucl. Phys. B},
  volume        = {414},
  pages         = {405--460},
  year          = {1994},
  doi           = {10.1016/0550-3213(94)90436-7},
  eprint        = {hep-th/9304053},
  archivePrefix = {arXiv}
}

@misc{CalderonInfante:NoShiftSherlock,
  author = {Calder{\'o}n-Infante, Jos{\'e} and
            C{\'o}rdova, Luc{\'i}a and
            Komatsu, Shota and
            Valenzuela, Irene},
  title = {\emph{No shift, Sherlock: Absence of shift symmetries in AdS/CFT}},
  howpublished = {In preparation}
}

@article{Bray:1977tk,
    author = "Bray, A. J. and Moore, M. A.",
    title = "{Critical behaviour of semi-infinite systems}",
    journal = "J. Phys. A",
    volume = "10",
    number = "11",
    pages = "1927--1962",
    year = "1977",
    doi = "10.1088/0305-4470/10/11/021"
}

@article{Drukker:2022pxk,
    author = "Drukker, Nadav and Kong, Ziwen and Sakkas, Georgios",
    title = "{Broken Global Symmetries and Defect Conformal Manifolds}",
    eprint = "2203.17157",
    archivePrefix = "arXiv",
    primaryClass = "hep-th",
    doi = "10.1103/PhysRevLett.129.201603",
    journal = "Phys. Rev. Lett.",
    volume = "129",
    number = "20",
    pages = "201603",
    year = "2022"
}

@article{Padayasi:2021sik,
    author = "Padayasi, Jaychandran and Krishnan, Abijith and Metlitski, Max A. and Gruzberg, Ilya A. and Meineri, Marco",
    title = "{The extraordinary boundary transition in the 3d O(N) model via conformal bootstrap}",
    eprint = "2111.03071",
    archivePrefix = "arXiv",
    primaryClass = "cond-mat.stat-mech",
    doi = "10.21468/SciPostPhys.12.6.190",
    journal = "SciPost Phys.",
    volume = "12",
    number = "6",
    pages = "190",
    year = "2022"
}

@article{Cuomo:2021cnb,
    author = "Cuomo, Gabriel and Mezei, M{\'a}rk and Raviv-Moshe, Avia",
    title = "{Boundary conformal field theory at large charge}",
    eprint = "2108.06579",
    archivePrefix = "arXiv",
    primaryClass = "hep-th",
    doi = "10.1007/JHEP10(2021)143",
    journal = "JHEP",
    volume = "10",
    pages = "143",
    year = "2021"
}

@article{Herzog:2017xha,
    author = "Herzog, Christopher P. and Huang, Kuo-Wei",
    title = "{Boundary Conformal Field Theory and a Boundary Central Charge}",
    eprint = "1707.06224",
    archivePrefix = "arXiv",
    primaryClass = "hep-th",
    doi = "10.1007/JHEP10(2017)189",
    journal = "JHEP",
    volume = "10",
    pages = "189",
    year = "2017"
}

@article{Castellani:2026wwh,
    author = "Castellani, Federico and Di Pietro, Lorenzo and Forini, Valentina and Stemplowski, Roman",
    title = "{Bremsstrahlung function from Goldstone bosons in AdS$_2$}",
    eprint = "2608.23697",
    archivePrefix = "arXiv",
    primaryClass = "hep-th",
    reportNumber = "HU-EP-26/20-RTG",
    month = "8",
    year = "2026"
}

@article{Cardy:1991tv,
    author = "Cardy, John L. and Lewellen, David C.",
    title = "{Bulk and boundary operators in conformal field theory}",
    journal = "Phys. Lett. B",
    volume = "259",
    pages = "274--278",
    year = "1991",
    doi = "10.1016/0370-2693(91)90828-E"
}

@article{Liendo:2012hy,
    author = "Liendo, Pedro and Rastelli, Leonardo and van Rees, Balt C.",
    title = "{The Bootstrap Program for Boundary CFT$_d$}",
    eprint = "1210.4258",
    archivePrefix = "arXiv",
    primaryClass = "hep-th",
    journal = "JHEP",
    volume = "07",
    pages = "113",
    year = "2013",
    doi = "10.1007/JHEP07(2013)113"
}

@article{Aharony:2012jf,
    author = "Aharony, Ofer and Berkooz, Micha and Tong, David and Yankielowicz, Shimon",
    title = "{Confinement in Anti-de Sitter Space}",
    eprint = "1210.5195",
    archivePrefix = "arXiv",
    primaryClass = "hep-th",
    reportNumber = "WIS-14-12-AUG-DPPA",
    doi = "10.1007/JHEP02(2013)076",
    journal = "JHEP",
    volume = "02",
    pages = "076",
    year = "2013"
}

@article{DiPietro:2025ozw,
    author = "Di Pietro, Lorenzo and Kousvos, Stefanos R. and Meineri, Marco and Piazza, Alessandro and Serone, Marco and Vichi, Alessandro",
    title = "{A bootstrap study of confinement in AdS}",
    eprint = "2512.00150",
    archivePrefix = "arXiv",
    primaryClass = "hep-th",
    doi = "10.1007/JHEP08(2026)057",
    journal = "JHEP",
    volume = "08",
    pages = "057",
    year = "2026"
}

@article{Loparco:2026fki,
    author = "Loparco, Manuel and Mathys, Gr{\'e}goire and Penedones, Joao and Qiao, Jiaxin and Zhao, Xiang",
    title = "{QFT as a set of ODEs}",
    eprint = "2601.04310",
    archivePrefix = "arXiv",
    primaryClass = "hep-th",
    doi = "10.1007/JHEP07(2026)153",
    journal = "JHEP",
    volume = "07",
    pages = "153",
    year = "2026"
}

@article{DeCesare:2026bor,
    author = "De Cesare, Fabiana and Loparco, Manuel",
    title = "{QFT as a set of ODEs: higher dimensions}",
    eprint = "2607.00079",
    archivePrefix = "arXiv",
    primaryClass = "hep-th",
    month = "6",
    year = "2026"
}

@article{Antinucci:2024izg,
    author = "Antinucci, Andrea and Copetti, Christian and Galati, Giovanni and Rizi, Giovanni",
    title = "{Topological constraints on defect dynamics}",
    eprint = "2412.18652",
    archivePrefix = "arXiv",
    primaryClass = "hep-th",
    doi = "10.1103/PhysRevD.111.065025",
    journal = "Phys. Rev. D",
    volume = "111",
    number = "6",
    pages = "065025",
    year = "2025"
}

@article{Brennan:2023mmt,
    author = "Brennan, T. Daniel and Hong, Sungwoo",
    title = "{Introduction to Generalized Global Symmetries in QFT and Particle Physics}",
    eprint = "2306.00912",
    archivePrefix = "arXiv",
    primaryClass = "hep-ph",
    month = "6",
    year = "2023"
}

@article{Gaiotto:2014kfa,
    author = "Gaiotto, Davide and Kapustin, Anton and Seiberg, Nathan and Willett, Brian",
    title = "{Generalized Global Symmetries}",
    eprint = "1412.5148",
    archivePrefix = "arXiv",
    primaryClass = "hep-th",
    doi = "10.1007/JHEP02(2015)172",
    journal = "JHEP",
    volume = "02",
    pages = "172",
    year = "2015"
}

@article{Ciccone:2024guw,
    author = "Ciccone, Riccardo and De Cesare, Fabiana and Di Pietro, Lorenzo and Serone, Marco",
    title = "{Exploring confinement in Anti-de Sitter space}",
    eprint = "2407.06268",
    archivePrefix = "arXiv",
    primaryClass = "hep-th",
    doi = "10.1007/JHEP12(2024)218",
    journal = "JHEP",
    volume = "12",
    pages = "218",
    year = "2024",
    note = "[Erratum: JHEP 06, 037 (2025)]"
}

@article{Ciccone:2025dqx,
    author = "Ciccone, Riccardo and De Cesare, Fabiana and Di Pietro, Lorenzo and Serone, Marco",
    title = "{QCD in AdS}",
    eprint = "2511.04752",
    archivePrefix = "arXiv",
    primaryClass = "hep-th",
    doi = "10.1007/JHEP04(2026)130",
    journal = "JHEP",
    volume = "04",
    pages = "130",
    year = "2026"
}

@article{Bhattacharya:2025udq,
    author = "Bhattacharya, Jyotirmoy and Guria, Anurag and Prakash, Shiroman and Sharma, Aditya and Sharma, Tarun",
    title = "{Chern-Simons propagators in AdS$_3$}",
    eprint = "2512.07752",
    archivePrefix = "arXiv",
    primaryClass = "hep-th",
    month = "12",
    year = "2025"
}

@article{Ankur:2026ylr,
    author = "Ankur and Di Pietro, Lorenzo and Gorbenko, Victor and Komatsu, Shota and Sacchi, Veronica",
    title = "{Dressing and Screening in Anti-de Sitter}",
    eprint = "2601.04321",
    archivePrefix = "arXiv",
    primaryClass = "hep-th",
    month = "1",
    year = "2026"
}

@article{Ankur:2023lum,
    author = "Ankur and Carmi, Dean and Di Pietro, Lorenzo",
    title = "{Scalar QED in AdS}",
    eprint = "2306.05551",
    archivePrefix = "arXiv",
    primaryClass = "hep-th",
    doi = "10.1007/JHEP10(2023)089",
    journal = "JHEP",
    volume = "10",
    pages = "089",
    year = "2023"
}

@article{Carmi:2018qzm,
    author = "Carmi, Dean and Di Pietro, Lorenzo and Komatsu, Shota",
    title = "{A Study of Quantum Field Theories in AdS at Finite Coupling}",
    eprint = "1810.04185",
    archivePrefix = "arXiv",
    primaryClass = "hep-th",
    doi = "10.1007/JHEP01(2019)200",
    journal = "JHEP",
    volume = "01",
    pages = "200",
    year = "2019"
}

@article{Costa:2014kfa,
    author = "Costa, Miguel S. and Gon{\c{c}}alves, Vasco and Penedones, Jo{\~a}o",
    title = "{Spinning AdS Propagators}",
    eprint = "1404.5625",
    archivePrefix = "arXiv",
    primaryClass = "hep-th",
    doi = "10.1007/JHEP09(2014)064",
    journal = "JHEP",
    volume = "09",
    pages = "064",
    year = "2014"
}

@article{Copetti:2023sya,
    author = "Copetti, Christian and Di Pietro, Lorenzo and Ji, Ziming and Komatsu, Shota",
    title = "{Taming Mass Gaps with Anti{\textendash}de Sitter Space}",
    eprint = "2312.09277",
    archivePrefix = "arXiv",
    primaryClass = "hep-th",
    doi = "10.1103/PhysRevLett.133.081601",
    journal = "Phys. Rev. Lett.",
    volume = "133",
    number = "8",
    pages = "081601",
    year = "2024"
}

@article{Giombi:2021cnr,
    author = "Giombi, Simone and Helfenberger, Elizabeth and Khanchandani, Himanshu",
    title = "{Fermions in AdS and Gross-Neveu BCFT}",
    eprint = "2110.04268",
    archivePrefix = "arXiv",
    primaryClass = "hep-th",
    doi = "10.1007/JHEP07(2022)018",
    journal = "JHEP",
    volume = "07",
    pages = "018",
    year = "2022"
}

@article{Nishida:2018opl,
    author = "Nishida, Mitsuhiro and Tamaoka, Kotaro",
    title = "{Fermions in Geodesic Witten Diagrams}",
    eprint = "1805.00217",
    archivePrefix = "arXiv",
    primaryClass = "hep-th",
    reportNumber = "OU-HET-969",
    doi = "10.1007/JHEP07(2018)149",
    journal = "JHEP",
    volume = "07",
    pages = "149",
    year = "2018"
}

@article{Moga:2025gdy,
    author = "Moga, Radu N. and Skenderis, Kostas",
    title = "{Bulk-to-bulk photon propagator in AdS}",
    eprint = "2510.23770",
    archivePrefix = "arXiv",
    primaryClass = "hep-th",
    doi = "10.1007/JHEP05(2026)205",
    journal = "JHEP",
    volume = "05",
    pages = "205",
    year = "2026"
}

@article{Benini:2017dus,
    author = "Benini, Francesco and Hsin, Po-Shen and Seiberg, Nathan",
    title = "{Comments on global symmetries, anomalies, and duality in (2 + 1)d}",
    eprint = "1702.07035",
    archivePrefix = "arXiv",
    primaryClass = "cond-mat.str-el",
    reportNumber = "SISSA-06-2017-FISI",
    doi = "10.1007/JHEP04(2017)135",
    journal = "JHEP",
    volume = "04",
    pages = "135",
    year = "2017"
}

@article{Borokhov:2002ib,
    author = "Borokhov, Vadim and Kapustin, Anton and Wu, Xin-kai",
    title = "{Topological disorder operators in three-dimensional conformal field theory}",
    eprint = "hep-th/0206054",
    archivePrefix = "arXiv",
    reportNumber = "CALT-68-2391",
    doi = "10.1088/1126-6708/2002/11/049",
    journal = "JHEP",
    volume = "11",
    pages = "049",
    year = "2002"
}

@article{Aitken:2017nfd,
    author = "Aitken, Kyle and Baumgartner, Andrew and Karch, Andreas and Robinson, Brandon",
    title = "{3d Abelian Dualities with Boundaries}",
    eprint = "1712.02801",
    archivePrefix = "arXiv",
    primaryClass = "hep-th",
    doi = "10.1007/JHEP03(2018)053",
    journal = "JHEP",
    volume = "03",
    pages = "053",
    year = "2018"
}

@article{Dimofte:2017tpi,
    author = "Dimofte, Tudor and Gaiotto, Davide and Paquette, Natalie M.",
    title = "{Dual boundary conditions in 3d SCFT{\textquoteright}s}",
    eprint = "1712.07654",
    archivePrefix = "arXiv",
    primaryClass = "hep-th",
    doi = "10.1007/JHEP05(2018)060",
    journal = "JHEP",
    volume = "05",
    pages = "060",
    year = "2018"
}

@article{Prochazka:2019bhv,
    author = "Prochazka, Vladimir",
    title = "{Boundary gauge and gravitational anomalies from Ward identities}",
    eprint = "1901.10920",
    archivePrefix = "arXiv",
    primaryClass = "hep-th",
    reportNumber = "UUITP-4/19",
    doi = "10.1007/JHEP07(2019)047",
    journal = "JHEP",
    volume = "07",
    pages = "047",
    year = "2019"
}

@article{Callan:1984sa,
    author = "Callan, Jr., Curtis G. and Harvey, Jeffrey A.",
    title = "{Anomalies and Fermion Zero Modes on Strings and Domain Walls}",
    reportNumber = "Print-84-0860 (PRINCETON)",
    doi = "10.1016/0550-3213(85)90489-4",
    journal = "Nucl. Phys. B",
    volume = "250",
    pages = "427--436",
    year = "1985"
}
\bibliographystyle{JHEP}

\end{document}